# *Gaia* Data Release 4: The Exoplanet Candidate Catalogue

*Gaia* Collaboration, A. Sozzetti, M. Pinamonti, U. Abbas, C. Babusiaux, A. Binnenfeld, Y. Damerdji, E. Gosset, et al.

*(Full author list and affiliations details can be found after the references)*

**ABSTRACT**

*Context.* Exoplanetary science has long been awaiting for key contributions to exoplanet demographics from high-precision astrometry with the *Gaia* mission.

*Aims.* Leveraging 66 months of *Gaia* data utilized to produce the Data Release 4 (DR4) archive, we present here a large catalogue of candidate exoplanets and illustrate some aspects of its impact in the field based on investigations of its information content, quality, and limitations aimed at demonstrating the planet discovery potential achieved by *Gaia* within the DR4 boundaries.

*Methods.* We selected candidates detected by *Gaia* astrometry, spectroscopy and photometry using a combination of criteria, which include mass thresholds ($< 30\ \mathcal{M}_\mathrm{J}$), statistical measures of the confidence of a companion being in the planetary regime, period searches, and visual inspection.

*Results.* The catalogue of astrometric candidates contains $\sim 8\,200$ entries, including $\sim 500$ in multiple systems and $\sim 100$ known exoplanets. Of these, $\sim 3\,600$ have mass $< 13\ \mathcal{M}_\mathrm{J}$, and $\sim 2\,800$ candidates are classified as high-confidence detections (exoplanet probability $> 50\%$). About 40 new short-period spectroscopic candidates are selected. The sample of transit candidates amounts to $\sim 1\,000$, approximately one third of which are new detections. We discuss the basic statistical properties of the candidates, including benchmark statements on planetary parameters distributions and correlations with the stellar properties. We further demonstrate the *Gaia* performance by comparison with external data and catalogues, producing a small sample of new confirmed exoplanets (Gaia-7b through Gaia-14b). Finally, we provide illustrative examples of the future scientific exploitation of the catalogue, with a special focus on candidates around the nearest stars, young stars, binaries, white dwarfs, ultra-cool dwarfs, as well as a representative exercise of giant planet occurrence rate calculation within 100 pc.

*Conclusions.* The *Gaia* DR4 catalogue of exoplanet candidates presented here constitutes an enormous treasure trove for exoplanet science. It is provided for immediate exploitation by the community of reference.

## 1. Introduction

We have just passed the thirty-first anniversary of the landmark announcement by Michel Mayor and Didier Queloz (Mayor & Queloz 1995) of the discovery of the first planetary-mass companion orbiting a main-sequence star other than the Sun. More than three decades after the radial-velocity (RV) detection of 51 Peg b, over 6 300[1] exoplanets are now known (see, e.g., the NASA Exoplanet Archive (Christiansen et al. 2025) at `https://exoplanetarchive.ipac.caltech.edu/index.html` and the Encyclopaedia of Exoplanetary Systems at `https://exoplanet.eu/home/`), the Doppler and photometric transit techniques having contributed the overwhelming majority (93%) of the discoveries thus far. Despite having been used historically to carry out searches for planetary companions orbiting nearby stars for over 80 years (for a review, see e.g., Malbet & Sozzetti (2018)), the contribution of the astrometric technique to the exoplanet field has been, until recently, rather limited.

Data from the *Gaia* space astrometry mission (Gaia Collaboration et al. 2016) has progressively enabled important advancements in key aspects of exoplanetary science. *Gaia* data release 2 (DR2; Gaia Collaboration et al. 2018) and early data release 3 (EDR3; Gaia Collaboration et al. 2021) delivered high-precision parallaxes and proper motions for $\sim 1.3$ billion and $\sim 1.5$ billion point sources, with a limiting magnitude of $G \approx 21$ mag. The five-parameter astrometric solutions were accompanied by quality indicators, such as the renormalized unit weight error (RUWE; see Lindegren et al. 2018).

On the one hand, *Gaia* precise and accurate parallaxes were leveraged to significantly reduce the uncertainties (by up to a factor of ten) in the radii of the stellar hosts of transiting exoplanets. Using the improved knowledge of the stellar radii, new studies of the radius distribution of close-in ($P < 100$ days), small-size ($R_p \leq 4.0\ R_\oplus$) planets orbiting bright, unevolved F-G-K-type stars in the original field of the Kepler mission unveiled its clear bimodality, whose most notable feature, characterized as a suppression of the occurrence rate in the range $1.5 - 2.0\ R_\oplus$, is usually referred to as the 'radius valley' (Fulton et al. 2017; Fulton & Petigura 2018). This result is one of the most profound results obtained in the field: the physical interpretation for the existence of the radius valley and in-depth studies of these two classes of small planets are the objective of much of recent research in the field (for a review, see e.g., Biazzo et al. 2022b, and references therein).

On the other hand, the *Gaia* DR2 and EDR3 proper motion catalogues where cross-calibrated with that of the Hipparcos mission (van Leeuwen 2007), taking advantage of the $\sim 25$ yr time baseline between the two missions, to effectively determine high-accuracy mean long-term proper-motion vectors of nearby stars that could then be subtracted from the instantaneous proper motions of the two catalogues to obtain a pair of “proper motion difference", "astrometric acceleration", or "proper motion anomaly" values (i.e. $\Delta\mu$). In the case of a binary system, a statistically significant $\Delta\mu$ can be assumed to entirely describe the projected velocity of the photocentre around the barycentre at the Hipparcos and *Gaia* DR2/EDR3 mean epochs. Catalogues of astrometric accelerations were constructed by Kervella et al. (2019, 2022) and Brandt (2018, 2021), and they have been extensively used for two main purposes. First, evidence of statistically significant astrometric accelerations, indicating the likely presence of an intermediate- to wide-separation companion, have been used to select targets for follow-up measurements with direct imaging instrumentation, effectively increasing the efficiency of detection of directly imaged substellar-mass companions, including a few highly prized young planets orbiting HIP 99770 (Currie et al. 2023; Winterhalder et al. 2025; Bovie et al. 2025), AF Lep (Mesa et al. 2023; De Rosa et al. 2023; Franson et al. 2023; Denis et al. 2025), and HIP 54515 (Currie et al. 2026). Second, astrometric accelerations were used in combination with relative astrometry (direct imaging) and/or Doppler spectroscopy to obtain accurate dynamical mass and orbit constraints for young and mature substellar companions. Important constraints on the orbital architectures and masses have been obtained for the young multiple giant planets systems around $\beta$ Pic (Snellen & Brown 2018; Dupuy et al. 2019; Brandt et al. 2021a; Sutlieff et al. 2026; Gibbs et al. 2026) and HR 8799 (Brandt et al. 2021b; Thompson et al. 2023) and for several tens of RV-detected exoplanets (e.g., Kervella et al. 2020; Llop-Sayson et al. 2021; Li et al. 2021; Feng et al. 2019, 2021, 2022, 2023, 2025; Errico et al. 2022; Venner et al. 2022, 2024; Xiao et al. 2023, 2024; Sozzetti 2023; Van Zandt & Petigura 2024; An et al. 2025; Thompson et al. 2025; Wu et al. 2026; Piccinini et al. 2026; Van Zandt et al. 2026. Finally, for a growing sample of system combined RV+Hipparcos-*Gaia* absolute astrometry analyses have enabled the determination of the mutual inclination between pairs of planetary orbits. Notable results were reported for systems hosting close-in transiting planets and distant giant planets (HAT-P-11: Basilicata et al. 2024; An et al. 2025; $\pi$ Men: Damasso et al. 2020b; Xuan & Wyatt 2020; De Rosa et al. 2020; Hatzes et al. 2022; Larsen et al. 2026; HD 73344: Zhang et al. 2025; HD 118023: Zhang et al. 2024) and systems with pairs of cold giant planets at intermediate separations (14 Her: Bardalez Gagliuffi et al. 2021, 2025; HD 164604: Xiao et al. 2026a).

[1] As of September 2026.

Within the context of *Gaia* data release 3 (DR3; Gaia Collaboration et al. 2023b), the first catalogue of $>$ 800 000 non-single-star (NSS) solutions was delivered to the community (Gaia Collaboration et al. 2023a). From these, the first list of exoplanet candidates was produced based on information from all the three observational channels of *Gaia* (see `https://www.cosmos.esa.int/web/Gaia/exoplanets`). Specifically, based on knowledge of the primary masses and under the assumption of null flux ratio, 72 astrometrically detected companions with $M_c < 20\ \mathcal{M}_\mathrm{J}$ were labeled as Gaia-ASOI-*. This sample encompasses 9 known Doppler-detected exoplanets from ground-based RV surveys (see Gaia Collaboration et al. 2023a, Holl et al. 2023b for details), and is dominated by systems with low-mass K- and M-type primaries (see e.g., Sozzetti 2024). Ten spectroscopic companions with $M_c \sin i < 20\ \mathcal{M}_\mathrm{J}$ were labeled as Gaia-RVOI-*, including the known transiting planet WASP-18b. Finally, 214 transiting exoplanet candidates were identified in photometry (Eyer et al. 2023), and labeled as Gaia-TROI-*. Of these, 173 were known transiting giant planets from ground-based photometric surveys, while two of the 41 new candidates were validated and confirmed with ground-based RV follow-up (Panahi et al. 2022), and were named Gaia-1b and Gaia-2b.

The first-ever sample of astrometric exoplanet candidates from *Gaia* DR3 has been the objective of intensive ground-based RV follow-up work. As a matter of fact, just like the Doppler and transit techniques, also astrometry has to deal with astrophysical false-positive scenarios mimicking the signal due to a planet. There is an intrinsic ambiguity in the interpretation of the nature of the companion that stems from the accessible information on its mass based on astrometry alone. The astrometric mass function:

$$f(\mathcal{M}) = (\mathcal{M}_1 + \mathcal{M}_2)\left(\frac{\mathcal{M}_2}{\mathcal{M}_1 + \mathcal{M}_2} - \frac{F_2/F_1}{1 + F_2/F_1}\right)^3 = \frac{(a_0/\varpi)^3}{(P/365.25)^2} \tag{1}$$

relates the mass ratio $\mathcal{M}_2/\mathcal{M}_1$ and the flux ratio $F_2/F_1$ to the angular size of the perturbation on the photocentre $a_0$, the parallax $\varpi$ and the orbital period $P$. A very small value of $a_0$, and therefore of $f(\mathcal{M})$, is then obtained when $F_2/F_1 \approx 0$ and $\mathcal{M}_2$ is small, corresponding to the configuration of a star orbited by a dark, low-mass companion, but also when $\mathcal{M}_2/\mathcal{M}_1 \simeq F_2/F_1$, corresponding to the configuration of a quasi-equal-mass binary, and the scenarios are entirely indistinguishable without additional information. High-resolution spectroscopy has been instrumental to ascertain the planetary nature of the astrometric candidates and to reveal false positives through the identification of double-lined spectra. As of today, confirmed *Gaia* DR3 planet and low-mass brown dwarf (BD) discoveries from the list of 72 astrometric candidates include Gaia-3b[2] (Sozzetti et al. 2023), Gaia-4b and Gaia-5b (Stefánsson et al. 2025), and Gaia-6b (Pinamonti et al. 2026). RV and direct-imaging follow-up campaigns have also allowed to confirm a number of BD companions (Fitzmaurice et al. 2024; Winterhalder et al. 2024; Barbato et al. 2026), and to determine observationally a significant fraction ($\sim 30\% - 50\%$) of masquerading quasi-equal-mass binaries (Marcussen & Albrecht 2023; Stefánsson et al. 2025; Barbato et al. 2026) in systems with cool M dwarf primaries.

It is common knowledge that *Gaia* DR3 has only been whetting our appetite for exoplanet discoveries, simply scratching the tip of the iceberg of the exoplanet population expected to be unveiled by the two principal data releases, DR4 and DR5. Over more than a quarter century, a significant body of work has provided initial assessments and progressively refined predictions on Gaia's exoplanet yield both across a variety of spectral types of the primaries and for specific object classes (Lattanzi et al. 2000; Perryman et al. 2001; Sozzetti et al. 2001; Casertano et al. 2008; Sozzetti 2014; Sozzetti et al. 2014; Perryman et al. 2014; Silvotti et al. 2015; Sahlmann et al. 2015; Sozzetti & de Bruijne 2018; Baycroft et al. 2026; Lammers & Winn 2026; Yahalomi et al. 2026). The convergent view emerging from all the above works entails the astrometric detection by *Gaia* of up to tens of thousands giant planets with typical separations in the range $0.5 - 5$ au from the host stars. The global all-sky stellar reservoir for which *Gaia* will achieve sensitivity to planetary-mass companions could reach $\sim 10^6$ sources. *Gaia* DR4 constitutes a leap forward from DR3, leveraging an almost doubled temporal baseline (66 months, six months beyond the full time baseline of the nominal mission) and number of measurements, as well as significant improvements in the treatment of systematics in the epoch astrometry, particularly in the bright-star regime for $G < 13$ mag (Gaia Collaboration et al. 2023b; Hernandez et al. 2026). As a result, the sensitivity to giant planetary companions is greatly increased. In this Performance Verification Paper we present the *Gaia* DR4 catalogue of exoplanet candidates detected through *Gaia* astrometry, RVs, and transit photometry, providing illustrative examples of its scientific exploitation. The paper is organized as follows: Section 2 describes the *Gaia* DR4 data products used and the adopted data selection criteria for identification of exoplanet candidates. Sections 3 and 4 describe the statistical properties of the single- and two-companion astrometric solutions. We provide in Section 5 a comparison of the astrometric solutions obtained for known exoplanets with respect to literature results. Section 6 details a spectrum of validation checks of the astrometric candidates using internal and external catalogue. In Section 7 we describe the statistics of the results of orbital fits to *Gaia* DR4 epoch astrometry of known exoplanet host using prior information from spectroscopic orbital solutions and via direct combinations with RV times-series, and discuss in detail a number of notable systems. Sections 8 and 9 provide an overview of the properties of the *Gaia* DR4 spectroscopic exoplanet candidates uncovered in RV time-series gathered by the Radial Velocity Spectrometer (RVS) and of the transiting exoplanet candidates. In Section 10 we outline a number of possible science cases that can be tackled by exploiting the wealth of information of the *Gaia* DR4 exoplanet candidate catalogue, focusing on different properties of the primaries (evolutionary state, age, mass) and their environment (binarity/multiplicity). We present in Section 11 an illustrative example of occurrence rate calculation including basic recipes to account for catalogue completeness in order to exemplify the potential but also the complexities of future systematic demographics studies that will incorporate the *Gaia* DR4 exoplanet candidate catalogue. Section 12 provides a brief description of the main catalogue table data model. We conclude in Section 13 with a summary of the results and discussion of the prospects for future scientific exploitation of the *Gaia* DR4 exoplanet candidate catalogue. In the paper we cite the names of many Gaia DR4 archive tables and solution types. We provide their full definitions in Table C.4, and provide pointers throughout the text to relevant elements of the *Gaia* DR4 online documentation, which the interested readers are strongly encouraged to use.

[2] Shortly after the publication of the spectroscopic orbital solution for Gaia-3b, the DR3 astrometric solution was declared invalid due to a software bug, and withdrawn (see `https://www.cosmos.esa.int/web/Gaia/dr3-known-issues`). The planetary companion does exist at a period similar to that indicated by the spurious DR3 solution, therefore the naming is retained.

## 2. Data Selection

We describe below the logic behind the production of the catalogue of exoplanet candidates, including the types of data products access through the Gaia DR4 archive and the selection criteria for the astrometric and spectroscopic candidates (candidates uncovered by *Gaia* transit photometry are presented in detail in Binnenfeld et al. (2026)). We conclude by outlining a number of assumptions, caveats, and limitations that should be kept in mind by the interested users.

### 2.1. The DR4 NSS masses table

As described in Gaia Collaboration et al. (2023a), the main table containing DR3 orbital solutions, `Gaiadr3.nss_two_body_orbit`, did not have information on the masses of the primary and secondary. A separate table `Gaiadr3.binary_masses` was constructed and delivered to the *Gaia* DR3 archive, which contained estimates of the masses, the flux ratio, and the lower and upper limits of these, wherever possible.

In DR4, this table is called `Gaiadr4.nss_masses` and is computed directly within the NSS pipeline. It is described in detail in the online documentation (Chapter 11.9 of Arenou et al. 2026)[3]. In short, `nss_masses` table takes as input NSS solutions produced in output by the astrometric (Arenou 2026; Sahlmann et al. 2026a; Dsilva & et al. 2026), spectroscopic (Gosset et al. 2025; Damerdji 2026) and photometric (Siopis 2026) components of the NSS pipeline, as well as information on the astrophysical parameters of the primaries (Creevey et al. 2026a). It combines the astrometric mass function (Eq. 1), the spectroscopic mass function, the double-lined spectroscopic binary (SB2) or resolved pair mass ratio and the inclinations of eclipsing binaries to derive the masses and the flux ratios of the components of the binary. The primary mass is taken directly from FLAME (Creevey et al. 2026b) for the SB1 while for the astrometric binaries the primary mass is estimated through isochrone fitting of the location of the system in the absolute magnitude - colour ($M_{G_0}$-$(G_{\rm BP} - G_{\rm RP})_0$) diagram testing different flux ratios. We used the metallicity provided by GSP-Spec (Palicio et al. 2026), GSP-Phot (Andrae et al. 2023), or a default solar one when none are available. The input information used to derive the primary mass are summarized in the field `m1_ref`. For all the stars considered here which are quite nearby, the extinction is taken from the 3D map of Lallement et al. (2022). The PARSEC isochrones (Bressan et al. 2012) were rescaled for the low-mass stars to fit both the Chevalier et al. (2023) mass-$M_G$ and the Mann et al. (2019) mass-$M_K$ relations. For stars with $16.4 < M_G < 14.4$, the isochrones are completed with a single mass-$M_G$ derived from the Mann et al. (2019) mass-$M_K$ relation and for fainter stars a single value of $0.05 \pm 0.025$ is used. Similarly, white dwarfs are assigned a single mass value of $0.65 \pm 0.16\,M_\odot$.

Only the combination of an astrometric and a spectroscopic solution allows to derive the flux ratio and to safely discriminate between the low-mass companion and the quasi-equal-mass binary scenarios for the low astrometric mass functions. However Figure 47 of Gaia Collaboration et al. (2023a) showed that the Hertzsprung-Russell diagram (HRD) of low mass function binaries presents two distinct sequences along the main sequence, except in the fluffy region between $9 < M_G < 12$ and for hot stars. The second sequence corresponds to the expected –0.753 luminosity shift of the stellar twins. We used this information in DR4 to provide two statistical measures of the probability that the primary lies on the main sequence and the companion is dark, `lowmass_candidate_hrd_proba` and `exoplanet_candidate_hrd_proba`, which correspond to two different upper mass limits of $M_{\rm max} = 80\ \mathcal{M}_{\rm J}$ and $M_{\rm max} = 20\ \mathcal{M}_{\rm J}$, respectively. They depend both on the mass uncertainty and on the HRD position and therefore also on the metallicity information used. Both `lowmass_candidate_hrd_proba` and `exoplanet_candidate_hrd_proba` allow to determine an interval of permitted companion masses [`m2_lower`,`m2_upper`] that brackets the range of flux ratios compatible with the primary to be on the main sequence. Figure 1 shows how the mass uncertainty and the limit of $20\ \mathcal{M}_{\rm J}$ impact the difference between `lowmass_candidate_hrd_proba` and `exoplanet_candidate_hrd_proba` so that interested users can choose a different mass limit criterion. `exoplanet_candidate_hrd_proba` is not provided for evolved stars (subgiants and giants), for which the twin sequence does not exist and the isochrones are sparse. `lowmass_candidate_hrd_proba` is not valid for low-mass primary stars for which the low mass companion can have a significant flux ratio. For multiple stars, the flux ratio cannot be tested anymore to distinguish systems on the twin sequence and the outer component mass is then provided assuming no flux contribution and a flag is raised on the mass estimate. Figure 2 illustrates how poorly constrained is the fluffy region of the HRD. When estimating these parameters, stars above the twin sequence were fitted with pre-main-sequence tracks, for which the twin-sequence test does not work (see Sect. 10.3).

[3] https://www.cosmos.esa.int/web/Gaia-users/archive/gdr4-documentation

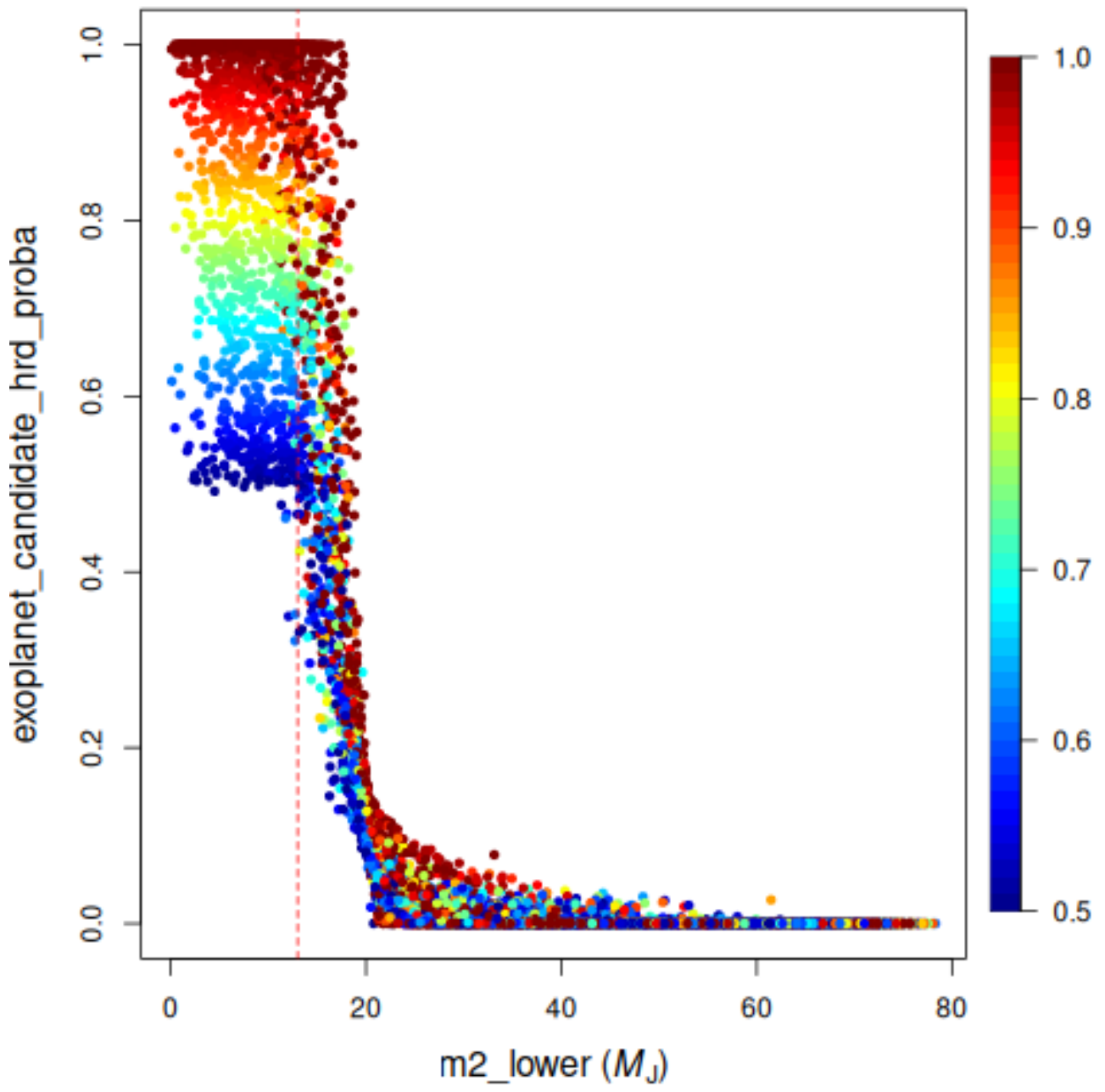

**Fig. 1.** Exoplanet candidate probability `exoplanet_candidate_hrd_proba` as a function of the lower bound to the companion mass `m2_lower` for systems with low-mass candidate probability `lowmass_candidate_hrd_proba` $> 0.5$ (indicated in the colourbar). The dotted red vertical line corresponds to $13\mathcal{M}_J$.

## *2.2. Initial Selection criteria*

We initially selected exoplanet candidates from `nss_masses` and `nss_masses_supp` with the following criteria:

1) `m2_lower` $< 30\ \mathcal{M}_J$;
2) `exoplanet_candidate_hrd_proba` $= \mathcal{P}_{exo} > 0.1$;
3) `lowmass_candidate_hrd_proba` $= \mathcal{P}_{low} > 0.5$;
4) `m2_upper` $< 30\ \mathcal{M}_J$

The list was then used to select the corresponding orbital solutions utilized for mass computations from `nss_two_body_orbit`, `nss_two_body_orbit_supp`, `nss_multiple_orbits` and `nss_multiple_orbits_supp`, considering in particular `solution_type=Orbital`, `OrbitalAlternative`, `OrbitalPoorlyConstrained`, `SB1`, `AstroSpectroSB1`, `OrbitalAlternativeAcceleration`, `OrbitalAlternativeJerk`, and `OrbitalAlternativeMultiple`. For astrometric orbits, the selection produced 7 535 unique `source_id` with two-body orbital (TBO) solutions (an increase by a factor of 105 with respect to the DR3 sample presented in Gaia Collaboration et al. 2023a and Holl et al. 2023b), 401 unique `source_id` with multiple astrometric orbital (MAO) solutions and 73 unique `source_id` with multiple companions identified by a mixture of spectroscopic and astrometric solutions (no multiple solutions were output in DR3). Their properties are discussed in detail in Sections 3 and 4. For spectroscopic orbits, a sample of 7 657 `SB1` solutions was initially selected but additional aggressive filtering procedures were implemented that eventually allowed to retain a sample of 45 `SB1` solutions (see Section 8 for details). Finally, the sample of candidates was augmented by the contents of the `vari_planetary_transit` table, which contains 1 007 sources with transit-like signals in the *Gaia* photometry, as described in Section 9.2.

## *2.3. Assumptions, caveats, and limitations*

The readers and users of the *Gaia* DR4 exoplanets candidates catalogue must be made aware of a number of important elements of the process that led to the production of the main catalogue table (described in detail later on in Section 12).

First of all, the logic adopted for the initial candidate selection is as follows:

a) the operational identification of exoplanet candidates as companions with `m2_lower` $< 30\ \mathcal{M}_J$ does not correspond to standard exoplanet definitions based on lower mass thresholds, such as the IAU-sanctioned 13-$\mathcal{M}_J$ value or the 20-$\mathcal{M}_J$ value adopted to compile the catalogue of astrometric candidates in DR3 (Gaia Collaboration et al. 2023a). The choice of the threshold for the DR4 exoplanet candidate catalogue is driven by the most recent evidence for the driest region of the BD desert to reside at $\sim 30\ \mathcal{M}_J$ (Cui et al. 2026; Ségransan & et al. 2026);
b) the choice of $\mathcal{P}_{exo} > 0.1$ constitutes an empirical threshold that attempts to strike a compromise in maximizing the number of selected candidates while avoiding inclusion of too many astrophysical false positives across the widest-possible range of spectral types of the primaries;
c) the choice of $\mathcal{P}_{low} > 0.5$ overlaps with criterion 2) when $\mathcal{P}_{exo} > 0.5$, but adds sources with high probability of being substellar when $\mathcal{P}_{exo} < 0.1$, strictly reported as 0.0, or not computed at all (see online documentation), and allows to effectively include most of the candidates in the $20 - 30\ \mathcal{M}_J$ regime;
d) the choice of `m2_upper` $< 30\ \mathcal{M}_J$ overlaps with criteria 2) and 3) for the highest $\mathcal{P}_{exo}$ and $\mathcal{P}_{low}$ candidates, but adds a sample of candidates around sources with multiple solutions (mostly coming from different observational channels) for which no $\mathcal{P}_{exo}$ and $\mathcal{P}_{low}$ computations were performed as the triple nature of those systems prevents the usage of the single / twin sequence separation on the HRD.

Second, the selection function of the solutions used for companion mass computation is rather complex. For instance, a source could have multiple solutions from different archive tables and from multiple observational channels. These might or might not be effectively combined and might or might not be used. For example, as described in the online documentation, for astrometry the same source can have multiple solutions in the archive tables: `Orbital`, `OrbitalPoorlyConstrained` and `OrbitalAlternative`. In such cases the latter is the reference solution used for mass calculation only if the astrometric jitter is better than that from the `Orbital` solution at the $3\sigma$ level. Furthermore, two NSS pipeline processing runs were executed, the second to recover solutions in the very bright-star regime (see Arenou 2026 for details). A solution from the supplementary run, used for mass calculation in `nss_masses_supp`, is only published if the original table does not contain a solution with the same `solution_type` for the same source. In a small fraction of cases, the same source has an entry in both `nss_masses` and `nss_masses_supp`, and the choice was made to select the one from the latter table, under the assumption that the new `solution_type` assigned from the supplementary run was preferred.

Third, there are two NSS astrometric processing pipelines producing orbital solutions corresponding to exoplanet candidates. While the ’exoplanet pipeline’ (Sahlmann et al. 2026a) and the ’unresolved binary pipeline’ (Arenou 2026) are shown to produce statistically very compatible results on a common list of sources with a single companion (only the ’exoplanet pipeline’ fits multiple orbital solutions), as detailed in Arenou (2026) and in the online documentation, the fine-structure details can differ, as the orbit fitting algorithms are not the same, the input lists (and therefore the noise properties of the time-series) are different, and the orbital model parameters are not the same (for example, Arenou (2026) fits for the transit unit weight error, while Sahlmann et al. (2026a) does not).

Finally, the mass-based selection criteria do not use other metrics that could in principle be considered, such as the significance of the angular semi-major axis $a_0$ or thresholds on the value of the mass function, but allow to automatically select candidates folding in the knowledge of the primary mass (and its uncertainties), while effectively probing the low significance regime of the astrometric signals down to $a_0/\sigma_{a_0} \simeq 1$.

## 3. Astrometry: Single-companion solutions

The fraction of astrometric TBO candidates with $\mathcal{P}_{\rm exo} > 0.5$ is exactly 33% (2503 objects), with 855 companions having $\mathcal{P}_{\rm exo} = 1.0$. An additional 2291 systems with low or without $\mathcal{P}_{\rm exo}$ have $\mathcal{P}_{\rm low} > 0.5$, bringing the overall fraction of high-probability candidates to 64%. A well-known issue potentially limiting the reliability of the solutions (and therefore the inferred mass of the companions) is due to the presence of partially resolved sources that generate spurious astrometric signal. Two parameters can be used to assess the likelihood of these configuration, `ipd_frac_multi_peak` and `astro_scanangle_ampl35_over_error` from the *Gaia* DR4 tables `Gaia_source` and `spurious_signal`, respectively. Following e.g. Holl et al. (2023a) and Arenou (2026), we find that in the full TBO sample 11 sources have `ipd_frac_multi_peak` $>$ 10 and 9 sources have `astro_scanangle_ampl35_over_error` $> 5$ and $P < 1$ yr. We suggest the reader exercises caution when dealing with these specific cases, although the fact that one of the sources with `astro_scanangle_ampl35_over_error` $> 5$ and $P < 1$ yr corresponds to GJ 876, for which the *Gaia* solution confirmed the planetary companion GJ 876b already in DR3, reinforces the notion that the TBO candidate sample is almost completely free of spurious solutions due to scan-angle effects.

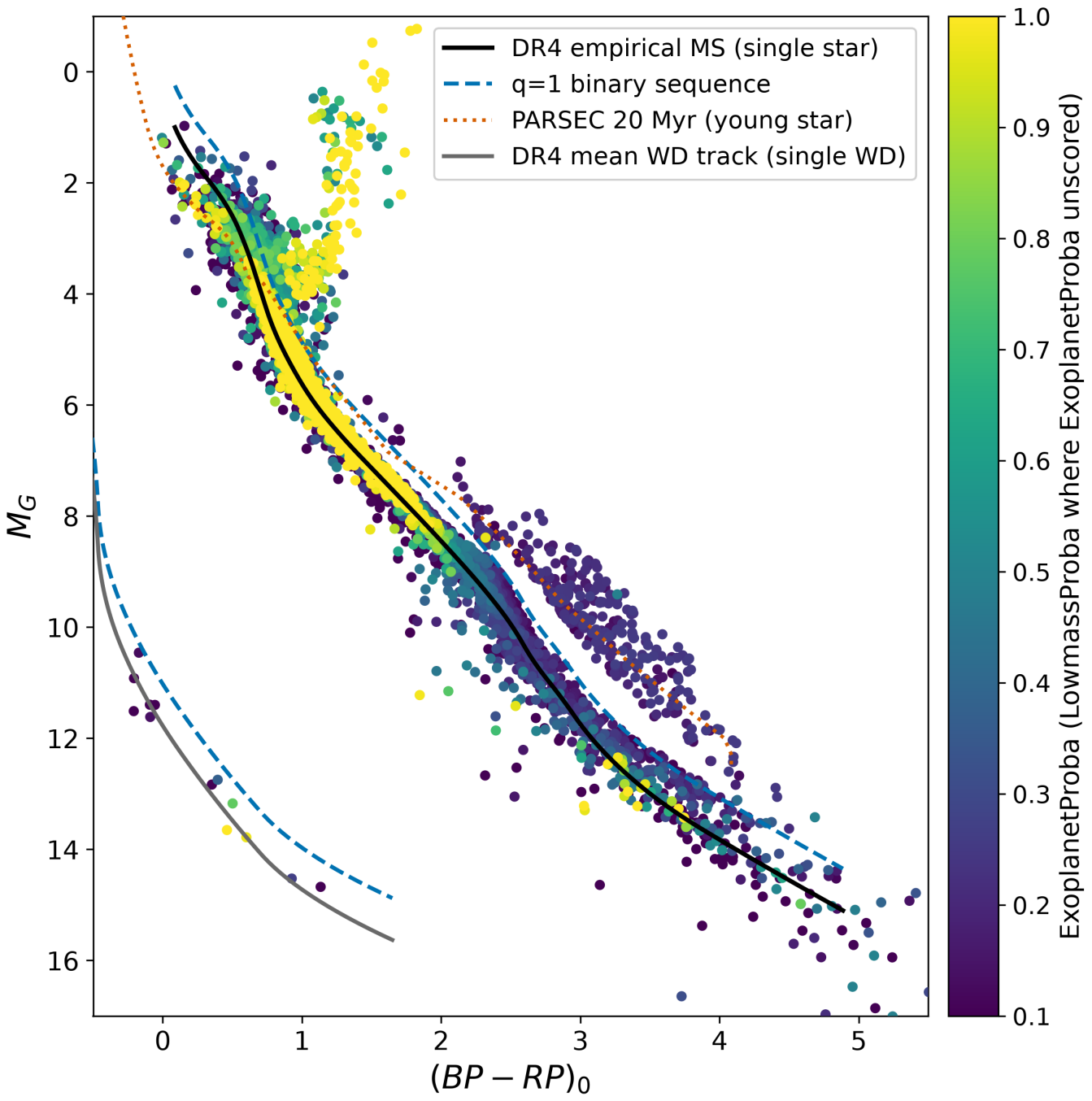

**Fig. 2.** Hertzsprung–Russell diagram of the *Gaia* DR4 exoplanet candidates restricted to candidates with a single detected companion ($N = 7\,535$), excluding all solutions classified as multiple-companion (see Sect. 2.2 for details). Points are colour-coded by $\mathcal{P}_{\rm exo}$ (`exoplanet_candidate_hrd_proba`), substituted by $\mathcal{P}_{\rm low}$ (`lowmass_candidate_hrd_proba`) where the former is below threshold or is not provided (e.g., for evolved primaries); values below 0.1 are shown at the lower end of the colour scale. Overplotted are the empirical *Gaia* DR4 single-star main sequence (see Babusiaux et al. 2026), the equal-mass ($q = 1$) unresolved-binary sequence, a 20 Myr PARSEC pre-main-sequence isochrone, and a $0.6\,M_\odot$ DA white dwarf cooling track.

### 3.1. Statistical properties

The full sample of 7 535 astrometric TBO candidates is plotted in the Hertzsprung-Russell diagram (HRD) of Fig. 2. As discussed earlier, $\mathcal{P}_{\rm exo}$ was not provided for (sub-)giant primaries, therefore the candidates around (primarily mildly) evolved stars are identified based on the $\mathcal{P}_{\rm low} > 0.5$ criterion alone. Otherwise, candidates are found across the full main sequence (MS), down to the lowest primary masses in the L-dwarf regime. A small number of candidates is also identified around white dwarfs (WDs). The sample of candidates with $\mathcal{P}_{\rm exo} > 0.5$ is found mostly around solar-type primaries. The lower MS exhibits clear structures: first, a sub-sample of candidates with $\mathcal{P}_{\rm exo} \lesssim 0.3$ is found around primaries with a brightness excess above the MS of $\sim 0.5 - 0.75$ mag, likely constituted in a significant fraction by quasi-equal-mass binary false positives. The over-luminous sample of low-mass stars sitting $> 1$ mag above the MS (283 single-companion hosts, or 305 including multiple-companion solutions) appears instead primarily composed of young stars (see Sects. 10.2 and 10.3).

We show in Fig. 3 the $G$ magnitudes and distances for the full astrometric TBO candidate sample, both as a scatter plot and in terms of histograms of the distributions of the two quantities. The candidates orbit primaries with median $G = 12.3$ mag, the brightest and faintest hosts having $G = 2.7$ mag and $G = 20.6$ mag, respectively. The median distance of a system with a candidate is $d = 214$ pc, the closest and furthest candidates being found at $d = 4.47$ pc (coinciding with the low-mass gas giant around the mid M dwarf GJ 9066, see Quirrenbach et al. (2022) and Table C.1) and $d = 2.1$ kpc, respectively. The highest probability candidates ($\mathcal{P}_{\rm exo} = 1.0$, filled blue circles in Fig. 3) reside at $d < 400$ pc around bright primaries with $9 \lesssim G \lesssim 13$ mag, a notion already implicitly shown in the HRD of Fig. 2, given that the bulk of high-probability candidates is around more luminous solar-type primaries.

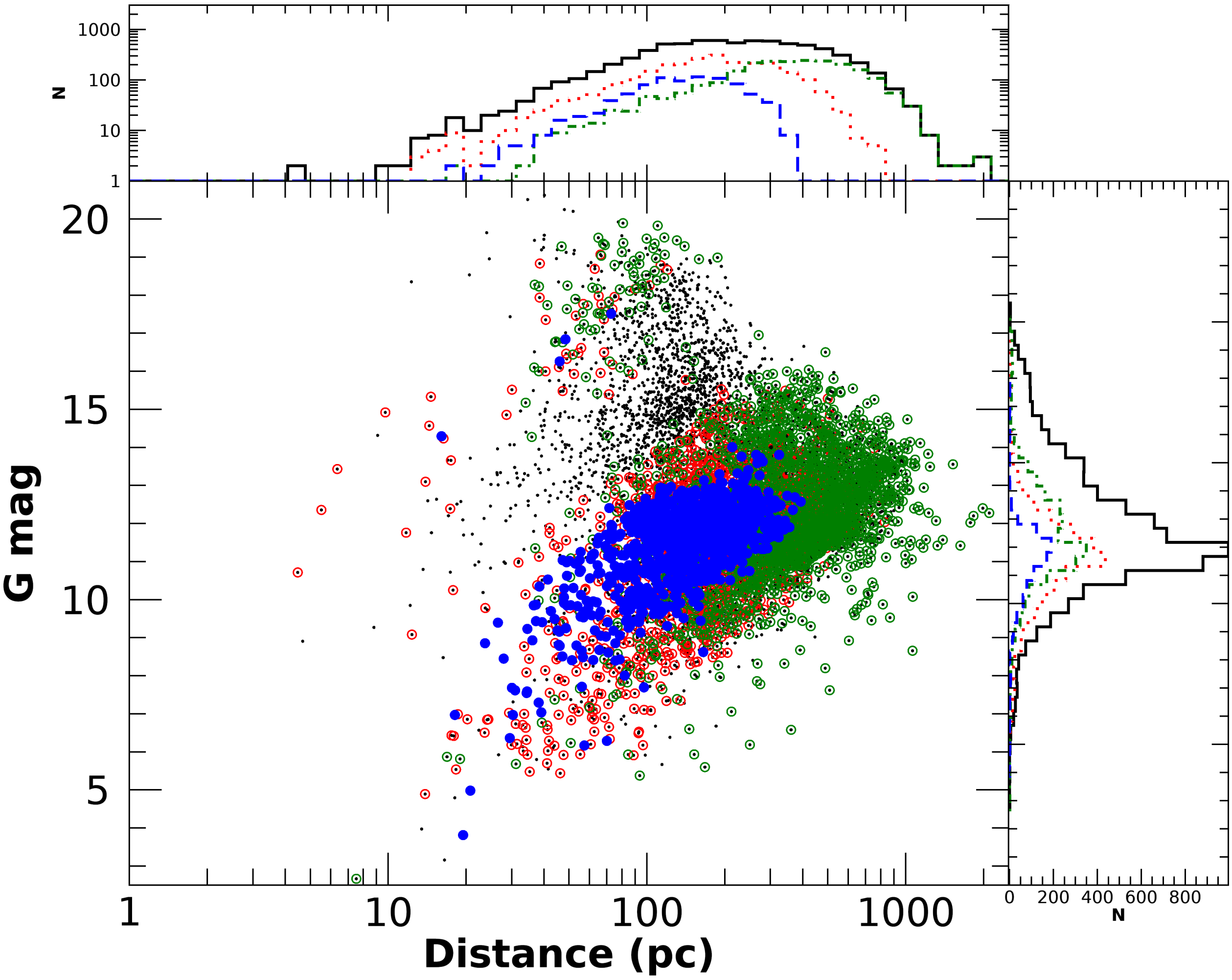

**Fig. 3.** Distance vs. G mag for the full sample of astrometric TBO candidates (black dots). Red and green open circles identify sub-samples with $\mathcal{P}_{\rm exo} > 0.5$ and $\mathcal{P}_{\rm low} > 0.5$, respectively. The blue filled circles correspond to the sub-samples with $\mathcal{P}_{\rm exo} = 1.0$. The histograms of the distributions of the two parameters for all the samples are shown in the top and right panels (black solid line: full sample; red dotted line: $\mathcal{P}_{\rm exo} > 0.5$; green dash-dotted line: $\mathcal{P}_{\rm low} > 0.5$; blue long-dashed line: $\mathcal{P}_{\rm exo} = 1.0$).

### 3.2. Orbital elements and masses

Figs. 4 and 5 show the distributions of the relevant orbital parameters of the TBO candidates (for the full sample and for three sub-samples of high-probability candidates already discussed). As expected, the period $P$ distribution peaks at $\approx 2000$ d, corresponding to the 5.5-yr duration of the *Gaia* observations processed in DR4, with median $P = 1511$ d. The eccentricity distribution has median $e = 0.44$, with a small tail of very high-eccentricity orbits with $e > 0.8$. The median of the angular semi-major axis is $a_0 = 163$ $\mu$as, the smallest detected signal having $a_0 = 25$ $\mu$as, the largest being in excess of 10 mas. The $e$ distributions of the various sub-samples are very similar, with the noticeable lack of very high-eccentricity ($e > 0.8$) solutions among the $\mathcal{P}_{\rm exo} = 1.0$ candidates. Other relevant differences seen in Fig. 4 include a lack of very long-period ($P \gtrsim 2500$ days) and very short-period ($P \lesssim 40$ days) solutions for the highest-probability exoplanet candidates, as well as a reduced orbit size for the $\mathcal{P}_{\rm exo} = 1.0$ TBO candidates, with $a_0 = 106$ $\mu$as (for reference, the smallest-amplitude signal detected for the known exoplanet HD 132406 b in *Gaia* DR3 was $a_0 = 160 \pm 40$ $\mu$as).

Under the assumption of random orientation of orbits in space, the inclination angle $i$, the argument of periastron $\omega$ and the longitude of the ascending node $\Omega$ should be recovered with uniform distributions over their allowed values (due to projection effects, $\cos i$ is expected to be uniformly distributed). Gaia Collaboration et al. (2023a) highlighted biases in the observed distributions of geometric elements in DR3 solutions, including (a) a pronounced suppression of edge-on ($i \simeq 90$ deg) and close to face-on ($i \simeq 0.0$ deg) orbits (the former feature expected based on sensitivity considerations); (b) a smooth modulation of the $\Omega$ distribution with a single minimum around 90 deg; and (c) a bimodality of the $\omega$ distribution, with minima at 90 deg and 270 deg. As shown in Fig. 5, we clearly recover the same behaviour in the case of the $\omega$ and $\Omega$ distributions of astrometric the TBO candidates, while the dip for $\cos i \simeq 0.0$ is not clearly present, if at all a mild excess of edge-on orbits is noticed in the full sample, which might be due to contamination by spurious solutions (see Sahlmann et al. (2026a) for additional insights on the the $\cos i$ distribution of orbits from the astrometric 'exoplanet pipeline').

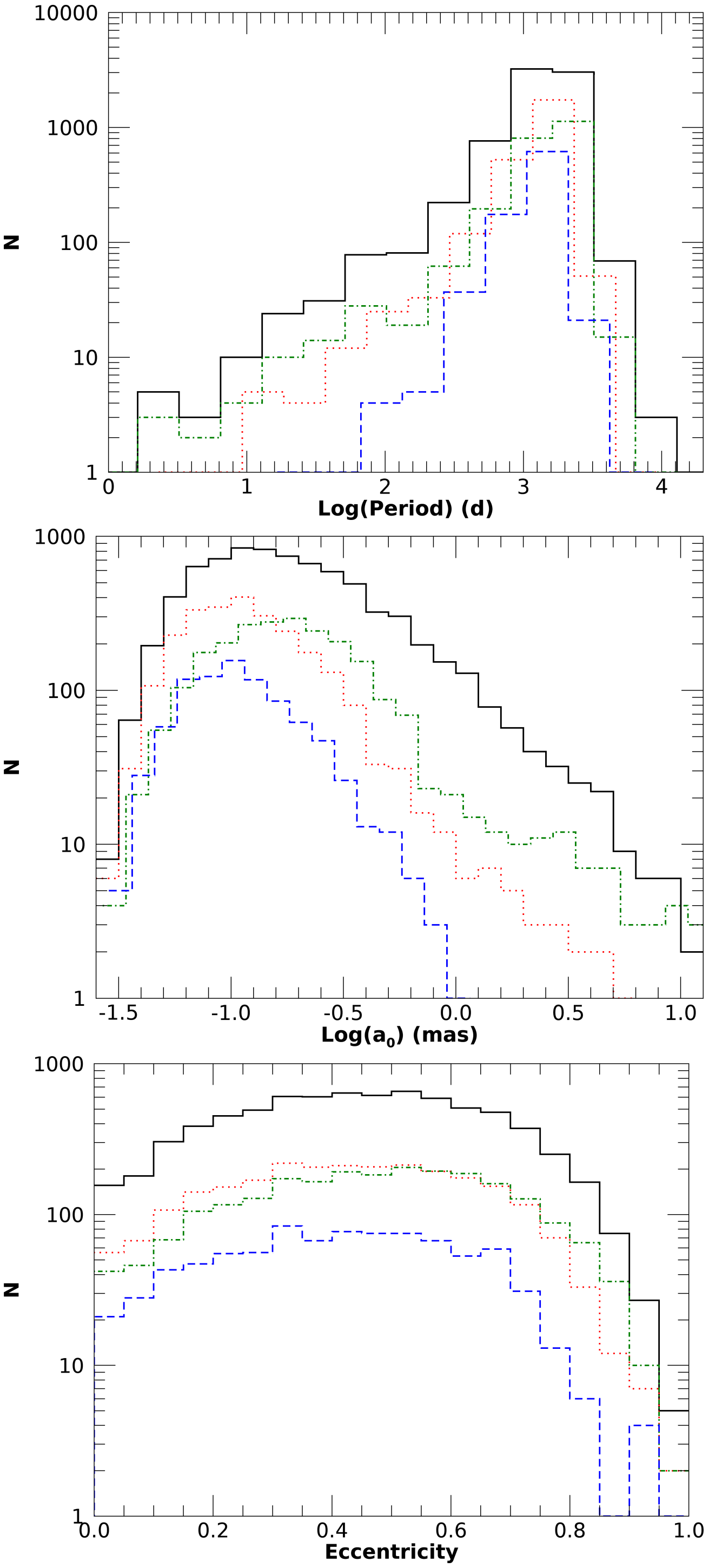

**Fig. 4.** Distributions of $P$ (top), $a_0$ (middle, and $e$ (bottom) parameters. Lines and colours as in Fig. 3.

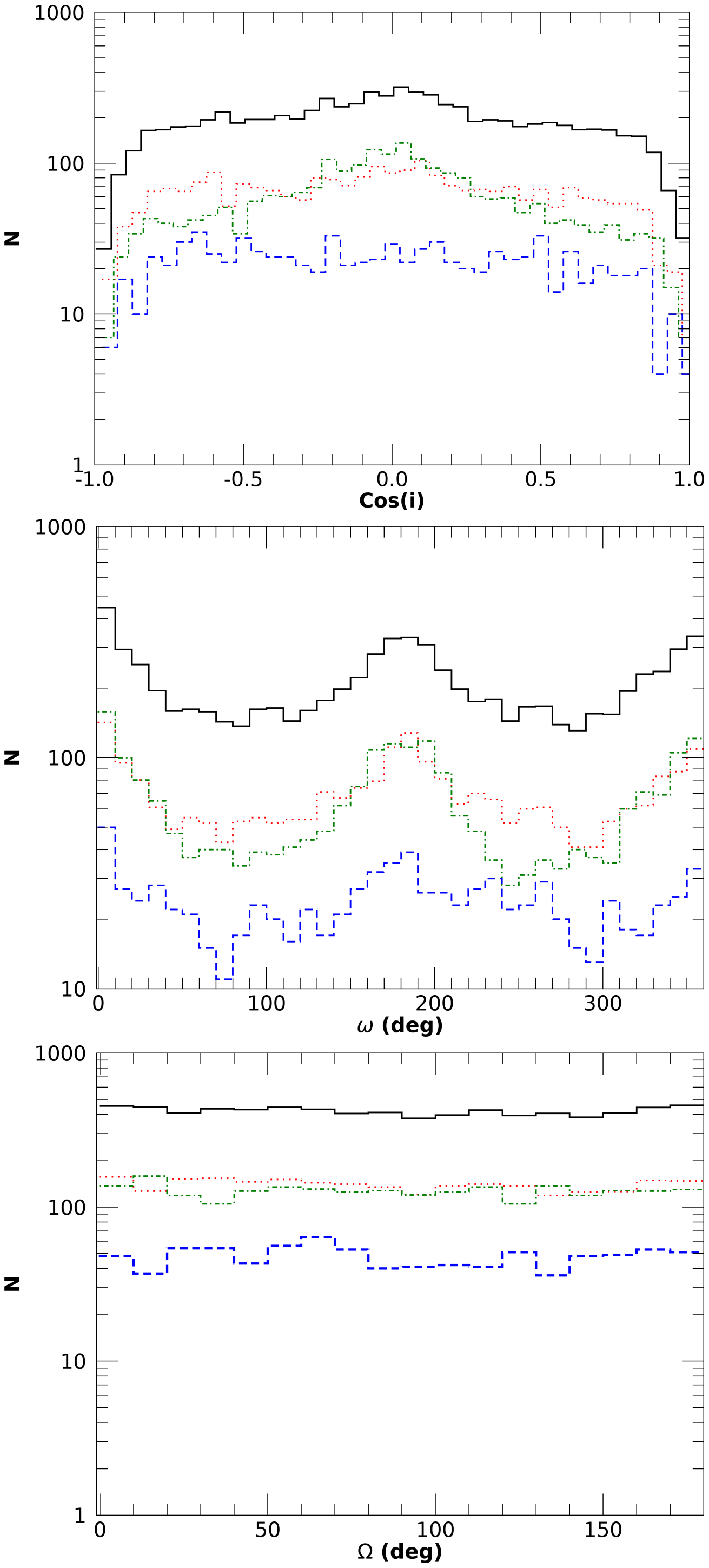

**Fig. 5.** Distributions of $\cos i$ (top), $\omega$ (middle), and $\Omega$ (bottom) parameters. Lines and colours as in Fig. 3.

As we see in the top panel of Fig. 6, the distribution of estimated companion masses (in the remainder of the paper we will operationally use $M_c$ in place of both `m2_lower` and `m2_upper`) shows two distinct plateaus in the ranges $5 \lesssim M_c \lesssim 20$ $\mathcal{M}_\mathrm{J}$ and $20 \lesssim M_c \lesssim 30$ $\mathcal{M}_\mathrm{J}$, as a consequence of the selection criteria. The full sample has median $M_c = 14.5$ $\mathcal{M}_\mathrm{J}$, while for the $\mathcal{P}_\mathrm{low} > 0.5$, the $\mathcal{P}_\mathrm{exo} > 0.5$ and the $\mathcal{P}_\mathrm{exo} = 1.0$ sub-samples the corresponding values are 25.1 $\mathcal{M}_\mathrm{J}$, 8.4 $\mathcal{M}_\mathrm{J}$, and 6.1 $\mathcal{M}_\mathrm{J}$, respectively. For $M_c < 5$ $\mathcal{M}_\mathrm{J}$ the decline in the distribution is connected to the decreasing value of $a_0$ and corresponding increasing difficulty (with DR4 quality level of the astrometric data) in detecting candidates with masses approaching the mass of Jupiter. The decreasing count of high-probability systems with $M_c > 5 - 6$ $\mathcal{M}_\mathrm{J}$ is instead a likely intrinsic feature of the mass distribution of giant exoplanets, with a negative slope reminiscent of that already observed in the sample of Doppler-detected exoplanets (e.g., Cumming et al. 2008; Mayor et al. 2011; Fulton et al. 2021; Naponiello 2026) . The lowest-mass TBO candidate has $M_c = 0.12\ \mathcal{M}_\mathrm{J}$ (orbiting the late M dwarf LP 368-128, further discussed in Section 6.5), but in general only 21 candidates have $M_c < 1.0\ \mathcal{M}_\mathrm{J}$. The bottom panel of Fig. 6 shows cumulative histograms of the mass distributions that more clearly highlight the fraction of TBO candidates withina given mass range for each sample. For example, 88% of $\mathcal{P}_\mathrm{exo} = 1.0$ candidates has $M_c < 10\ \mathcal{M}_\mathrm{J}$, while this fraction is only 30% in the full TBO candidate sample.

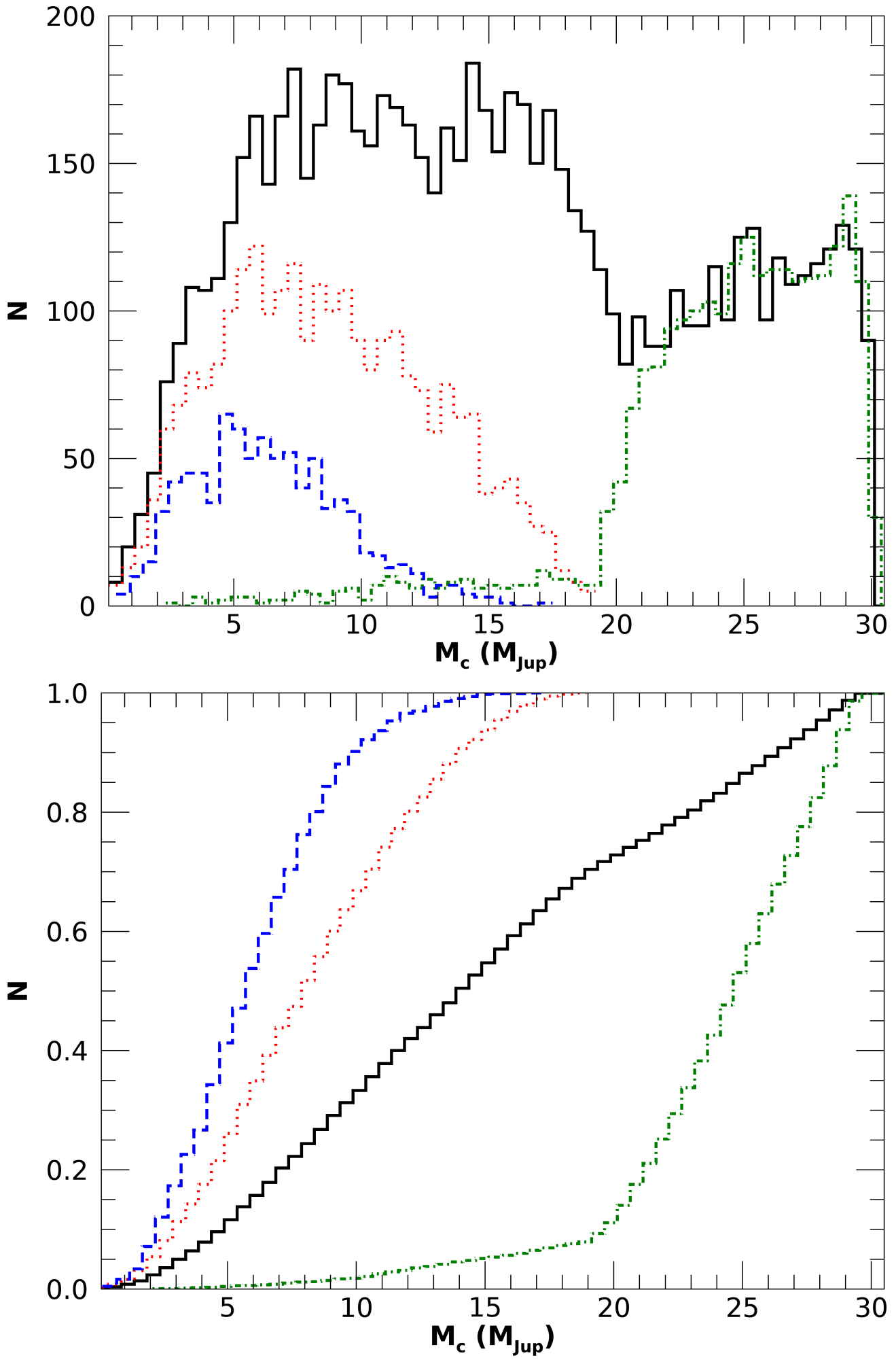

**Fig. 6.** Top: Distributions of estimated masses of the TBO candidates. Lines and colours coding as in Fig. 3. Bottom: Cumulative histograms of the same distributions. Lines and colours coding as in Fig. 3.

The $e - P$ diagram of Fig. 7 shows a clear similarity with that of known giant exoplanets, with the highest-$e$ companions orbiting at longer orbital periods, the upper boundary at $e \gtrsim 0.8$ reached for $P \gtrsim 100$ days (Bashi et al. 2024). We note how the $\mathcal{P}_\mathrm{exo} = 1.0$ candidates at shorter periods ($P \lesssim 500$ days or so) appear to have lower eccentricities than the higher-mass counterparts with $\mathcal{P}_\mathrm{low} > 0.5$ in particular. A very small number of solutions (0.6%) have $e = 0.0$ even at long periods.

The $M_c - P$ diagram of Fig. 8 shows the full sample and the three high-probability sub-samples of TBO candidates superposed to the (minimum) masses and periods for all known planets. As of September 2026, there are 632 known planets with $10 \le P \le 10\,000$ days and $1.0 \le M_c \le 30.0\ \mathcal{M}_\mathrm{J}$ in the NASA exoplanet archive. The *Gaia* DR4 contribution identifies over one order of magnitude more candidates in this region of parameter space, 861 of which being highest-confidence TBO candidates with $\mathcal{P}_\mathrm{exo} = 1.0$. The comparison of the $\mathcal{P}_\mathrm{exo} = 1.0$ TBO candidates with the mock catalogue of high-confidence detections representative of the expected DR4 yield compiled by Lammers & Winn (2026) shows in general broad agreement. We note that the latter over-predicts candidates with $P \lesssim 1\,500$ days, particularly at the high-mass end $M_c > 5\ \mathcal{M}_\mathrm{J}$.

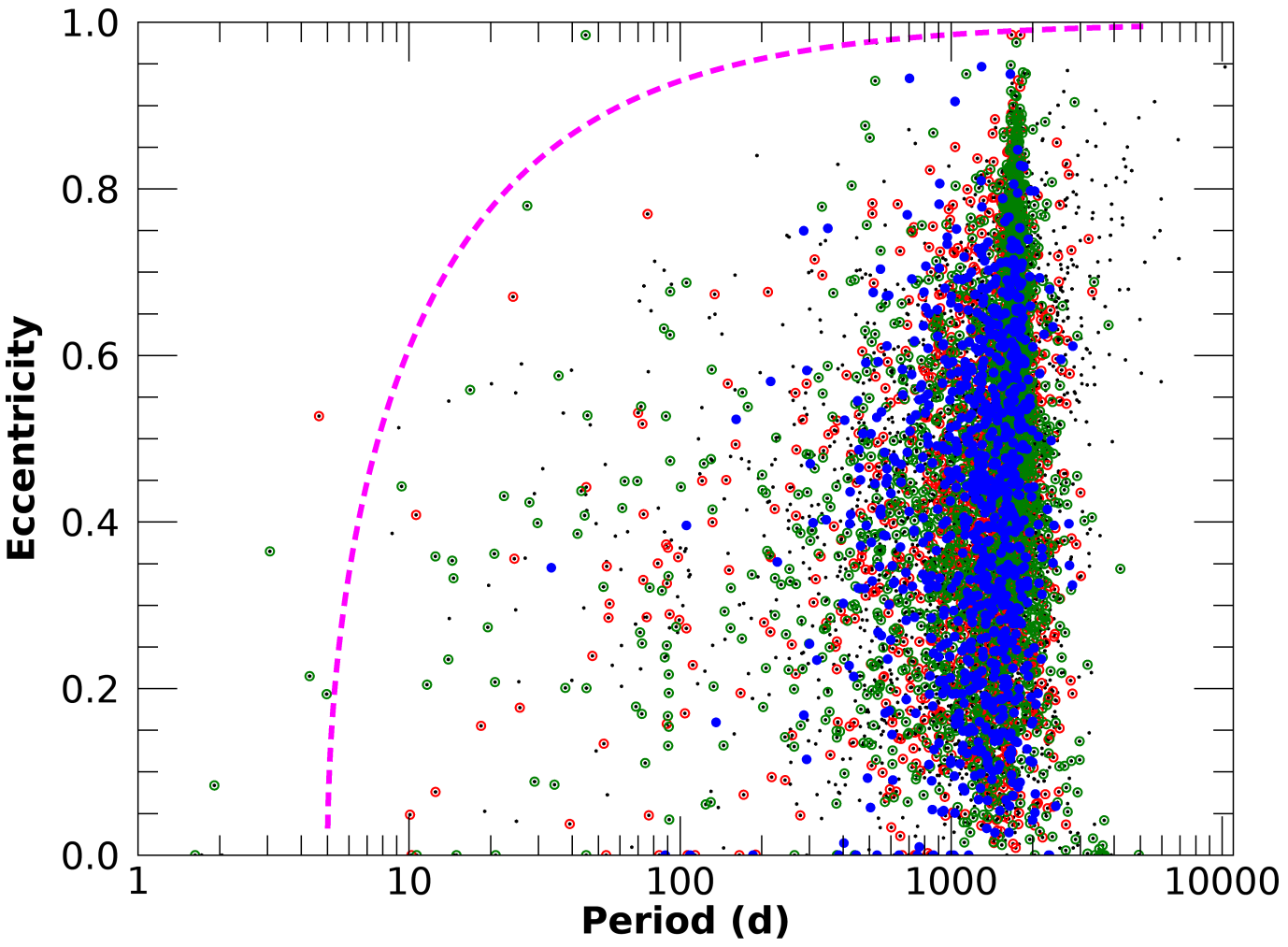

**Fig. 7.** Period-eccentricity diagram of the TBO candidates. Symbols and colours as in Fig. 3. The maximum eccentricity as a function of $P$ for a circularization limit at 5 days (see, e.g., Eq. 3 of Halbwachs et al. 2005) is shown as a green long-dashed line.

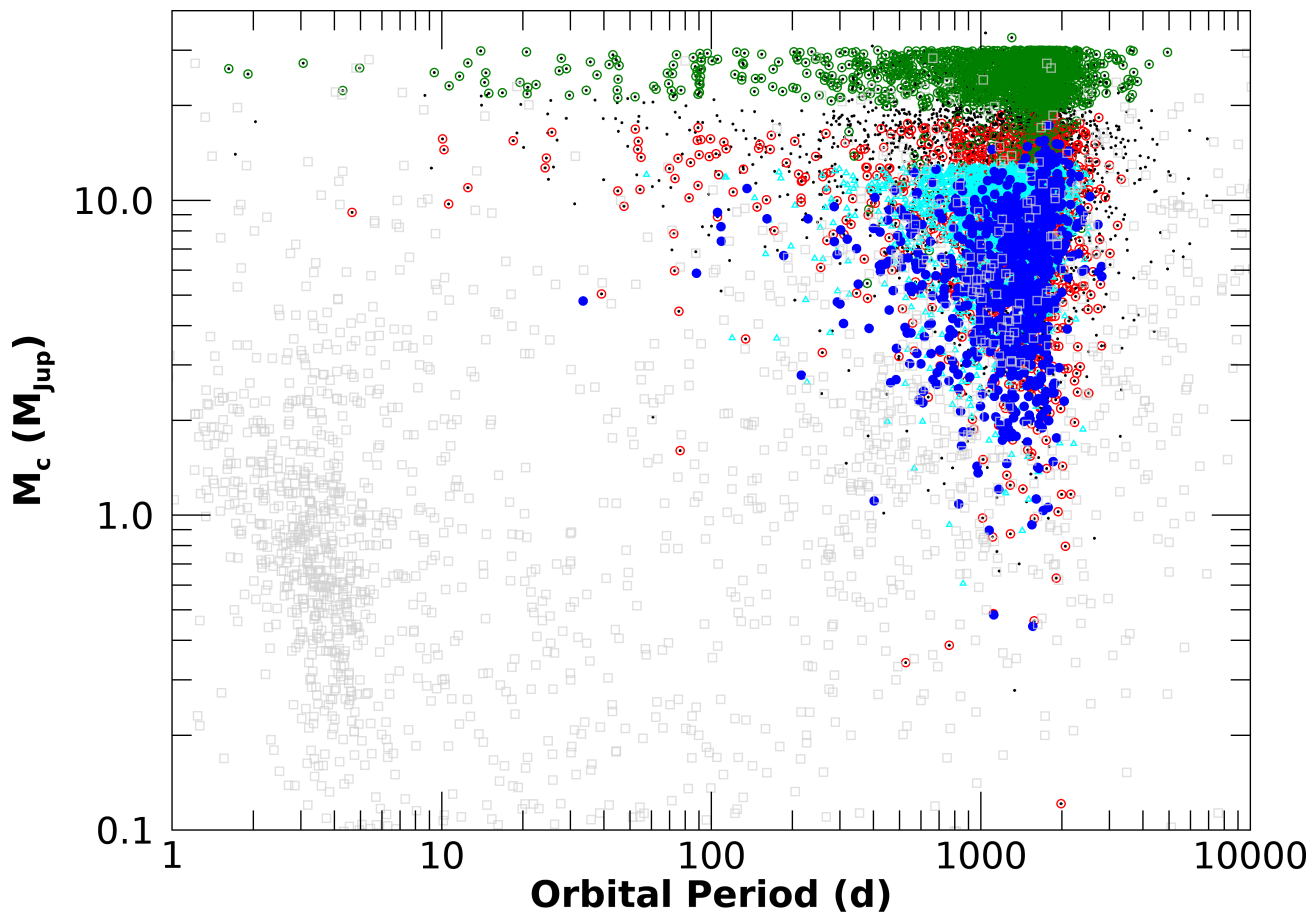

**Fig. 8.** Illustration of the mass-period plane for the *Gaia* planetary candidates. Legends for symbols and colours as in Fig. 3. The light grey background square corresponds to masses (true mass where available, else $M_c \sin i$) and periods of known planets from the NASA exoplanet archive (queried on September 11, 2026). Cyan triangles represent the DR4 mock catalogue of high-confidence detections constructed by Lammers & Winn (2026).

### 3.3. Correlations with stellar parameters

There are well-known trends of increasing giant planet occurrence with increasing stellar mass and metallicity (usually, adopting the iron abundance [Fe/H] as a proxy), which have been established through a body of works primarily focused on analysis of results from historical RV surveys (Fischer & Valenti 2005; Sozzetti et al. 2009; Johnson et al. 2010; Mortier et al. 2012; Fulton et al. 2021; Naponiello 2026). We show in Fig. 9 the estimated mass of the TBO candidates as a function of the two parameters (using [M/H] as a proxy in our case). As for trends of planetary mass with stellar mass, the fact that high-probability candidates are found around solar-type stars primarily was already apparent from the HRD of Fig. 2. For the $\mathcal{P}_{\rm exo} = 1.0$ TBO candidates, the highest-mass primaries mostly host high-mass companions, which is in line with past and recent inferences from RV surveys (Johnson et al. 2010; Naponiello 2026). While completeness studies and occurrence rate calculations are necessary in order to establish whether we are simply seeing the effect of the increasingly limited astrometric sensitivity to lower-mass gas giants around higher-mass primaries or an actual positive correlation between planet mass and stellar mass, we note that the trend can be understood in terms of larger gas reservoirs available for accretion onto planets in higher-mass protoplanetary disk, assuming disk mass scales with stellar mass (e.g., Savvidou & Bitsch 2023).

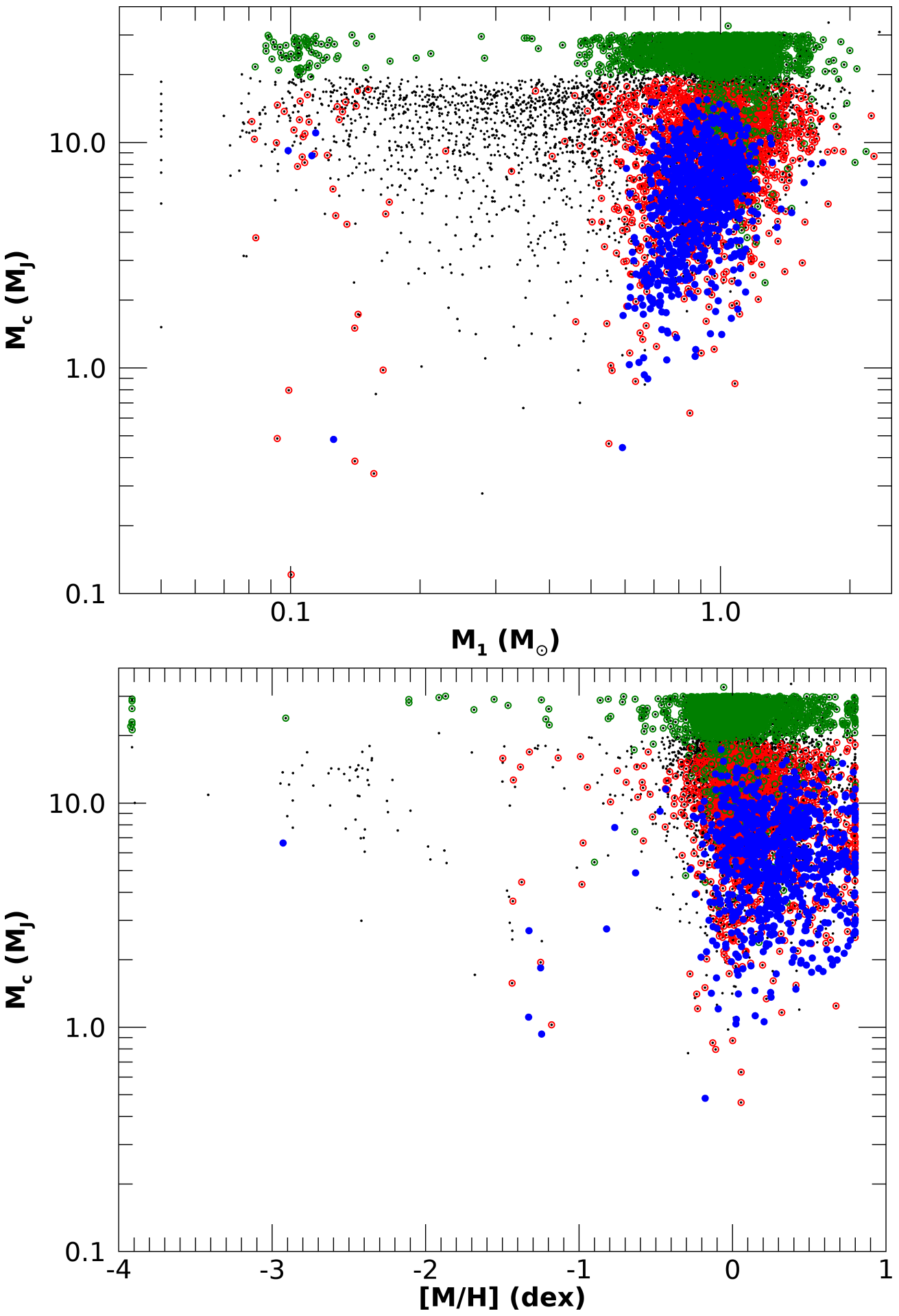

**Fig. 9.** Top: candidate mass as a function of primary mass. Bottom: candidate mass as a function of metallicity of the primary. Legend for the symbols as in Fig. 3.

The median metallicity of the full sample of TBO candidates is [M/H] = 0.04 (compared to a typical value for the solar neighbourhood [M/H]$\simeq -0.1$, see e.g. Nordström et al. 2004). The three high-probability sub-sample $\mathcal{P}_{\rm exo} > 0.5$, $\mathcal{P}_{\rm exo} = 1.0$ and $\mathcal{P}_{\rm low} > 0.5$ and have median [M/H] = 0.14, [M/H] = 0.26 and [M/H] = -0.02, respectively. These results are very much in line with values determined based on RV surveys and Kepler mission studies (e.g., Fischer & Valenti 2005; Buchhave et al. 2018; Adibekyan 2019; Naponiello 2026). For the $\mathcal{P}_{\rm exo} = 1.0$ TBO candidates we notice a tentative trend of decreasing planet mass with decreasing metallicity for [M/H] < 0.0. In the full sample of TBO candidates, 2.3% has [M/H]$< -0.5$. This fraction is 1.0% for the $\mathcal{P}_{\rm exo} > 0.5$ sub-sample. The tail of low-metallicity candidates extends as low as [M/H]$\simeq -4.0$ and [M/H]$< -1.5$, respectively. Past studies have discussed the existence of a limiting value of metallicity for giant planet formation, indicated at [Fe/H]$\simeq -1.2$ (Johnson & Li 2012) or [Fe/H]$\simeq -0.7$ (Hasegawa & Hirashita 2014). In this respect, the existence of a small sample of candidates with [M/H] clearly below the suggested theoretical thresholds for giant planet formation is potentially quite significant. We stress however how the [M/H] estimates used here come for the most part from *Gaia* spectro-photometry, and the reliability of the very low [M/H] values thus obtained must be further verified. For example, of the eight primaries with [M/H]$< -0.5$ hosting TBO candidates with $\mathcal{P}_{\rm exo} = 1.0$, only one, *Gaia* DR4 5331557897713152640 (CPD-43 3058), is found to have literature metallicity estimates (Anders et al. 2022; Eitner et al. 2025) that confirm it as a very metal-poor star. The source, with $G = 11.5$ mag and $d = 149$ pc, is a carbon-enhanced kinematic member of *Gaia* Sequoia (Aguado et al. 2021). The TBO candidate is a super-Jupiter with $M_c = 7.8\ \mathcal{M}_{\rm J}$, $P = 1703$, $e = 0.63$, and $a_0 = 185\ \mu$as.

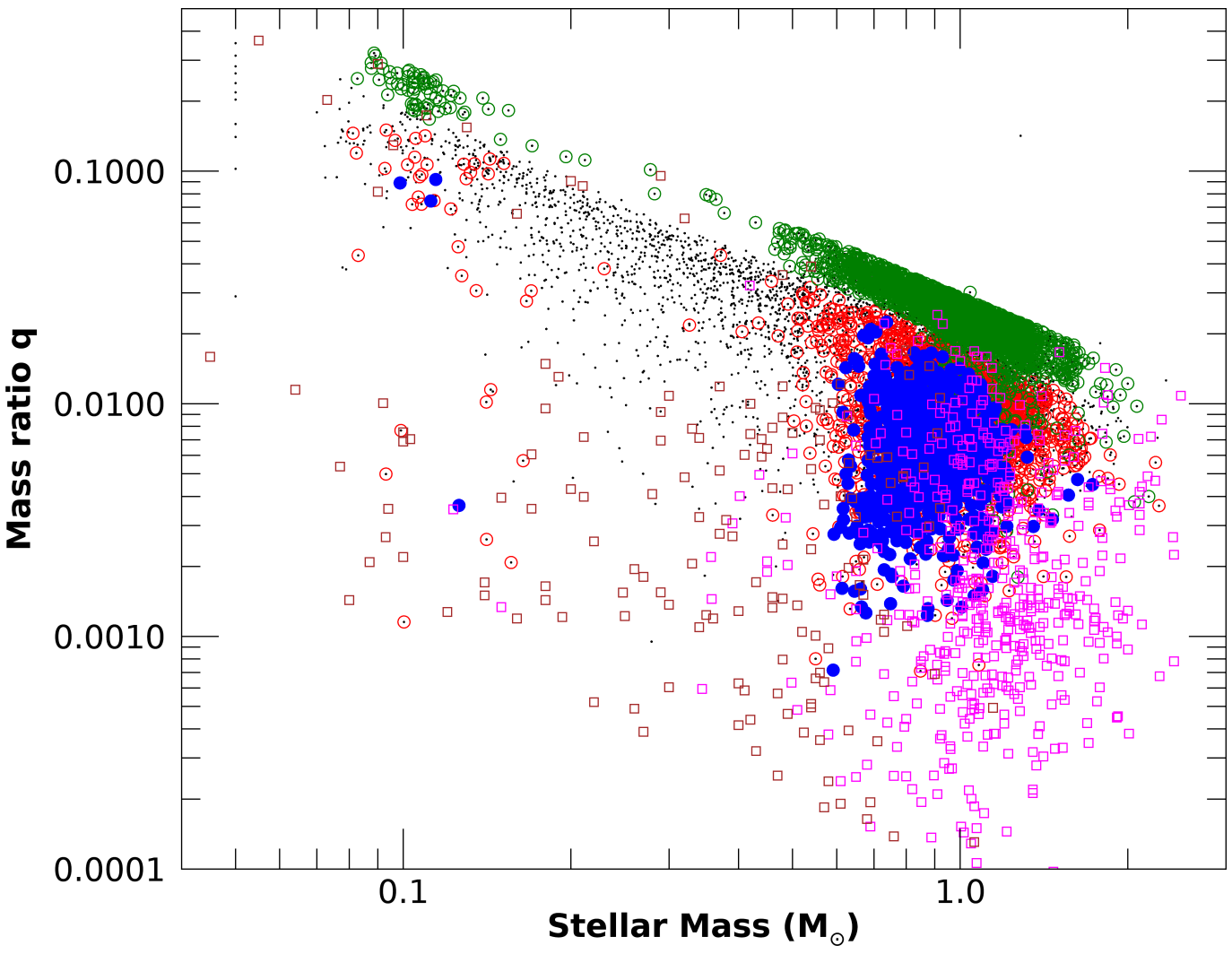

**Fig. 10.** Companion-to-host mass ratio, $q = M_c/M_1$, as a function of host mass. For the TBO candidates the legend for symbols and colours is the same in Fig. 3. Magenta open squares indicate known systems detected by RV, imaging, and transit techniques, while the brown open square are for planets uncovered by microlensing surveys, respectively.

The planet-to-host mass ratio, $q$, has been considered in recent works (Pascucci et al. 2018; Gaudi 2022; Zhu & Dong 2021; Edmondson & Kerins 2026) as a potentially more fundamental parameter than mass itself. In Fig. 10 we show $q$ as a function of host star mass for the full and the high-probability samples of astrometric candidates compared with the $q$ values for the present-day population of known planets with true or minimum mass $\geq 0.1\ \mathcal{M}_{\rm J}$ and $a$ in the $0.5 - 4$ au range orbiting primaries with $< 2.5\ {\rm M}_\odot$, basically superposed to the equivalent regimes encompassed by the TBO candidates. This selection of known systems (675 in total) is split into two sub-samples: companions identified in gravitational microlensing events (158, 23%) and companions discovered with other techniques, the latter dominated by RV-detected planets (475, 70% of the total). A few relevant features are worth underlining. First, the sub-sample of candidates with $\mathcal{P}_{\rm exo} > 0.5$ fully overlaps the sub-sample of known systems primarily detected in RV surveys around F-G-K dwarfs, but the former has a median $q = 0.0079$ while the latter has median $q = 0.0015$. *Gaia* DR4 might then provide an order-of-magnitude increase in the population of high-mass planets orbiting primarily G and K dwarfs up to just beyond the snowline. Second, the sample of microlensing planets found around M dwarfs in the galactic bulge has systematically lower $q$ than that of lower-confidence candidates around nearby low-mass stars. While it is certainly the case that the TBO candidates in this regime are contaminated by astrophysical false positive to a significant degree, this might also be an indication of statistically different populations of giant planets orbiting M dwarfs in the solar neighbourhood probed by *Gaia* and at $> 1$ kpc distances probed by microlensing techniques. Third, the small sample of $\mathcal{P}_{\rm exo} > 0.5$ candidates around very low-mass stars and ultra-cool dwarfs share the same regime of mass ratios (between 0.001 and 0.1) of the microlensing planets, but it is also characterized by a cluster of candidates with $q > 0.1$ (essentially all massive companions with $\mathcal{P}_{\rm low} > 0.5$ and $M_c > 20\ \mathcal{M}_{\rm J}$) that is not seen in microlensing surveys.

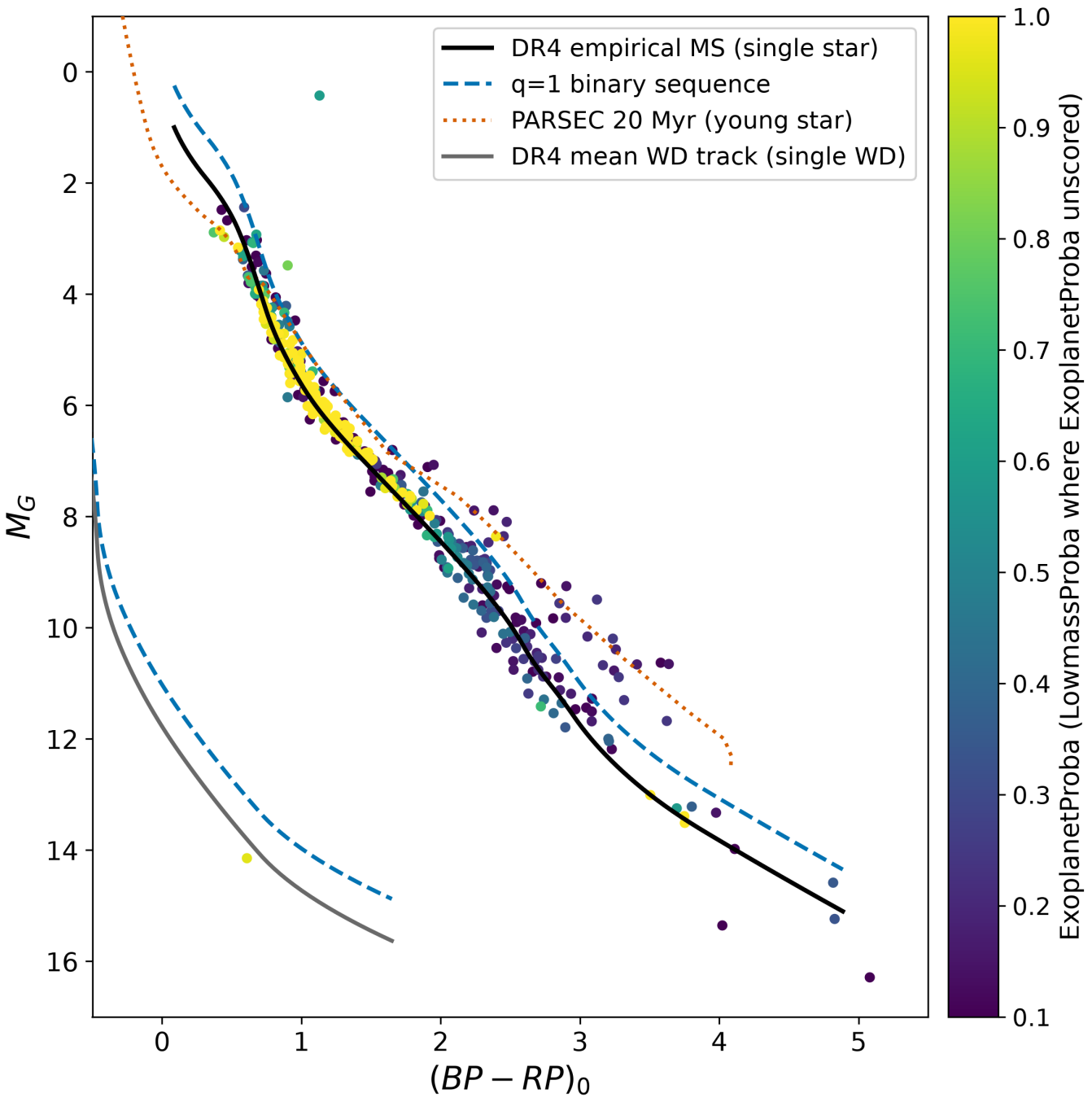

**Fig. 11.** HRD for the astrometric candidates with multiple-companion solutions ($N = 474$): a companion accompanied by an acceleration or jerk term, two fitted companions, or an inner spectroscopic solution combined with an outer astrometric companion (Sect. 2.2). Lines, symbols and colours follow the same nomenclature as in Figure 2.

## 4. Astrometry: Multiple companion solutions

There are 412 exoplanetary candidate solutions in the `nss_multiple_orbits`, and `multiple_orbits_supp` tables: 234 `OrbitalAlternativeAcceleration`, 156 `OrbitalAlternativeJerk`, and 22 `OrbitalAlternativeMultiple` in which only one of the two Keplerians corresponds to a companion with $M_c < 30\ \mathcal{M}_{\rm J}$. Eight sources with `OrbitalAlternativeAcceleration` and three sources with `OrbitalAlternativeJerk` solutions also have `SB1`, `SB2` and `EclipsingSpectroSB2` solutions. In addition, 62 sources have a long-period `Orbital`, `OrbitalAlternative` or `OrbitalPoorlyConstrained` solution and a short-period `SB1`, `SB2`, or `EclipsingSpectroSB2` solution. All sources with multiple solutions from different channels are further discussed in Section 10.2.

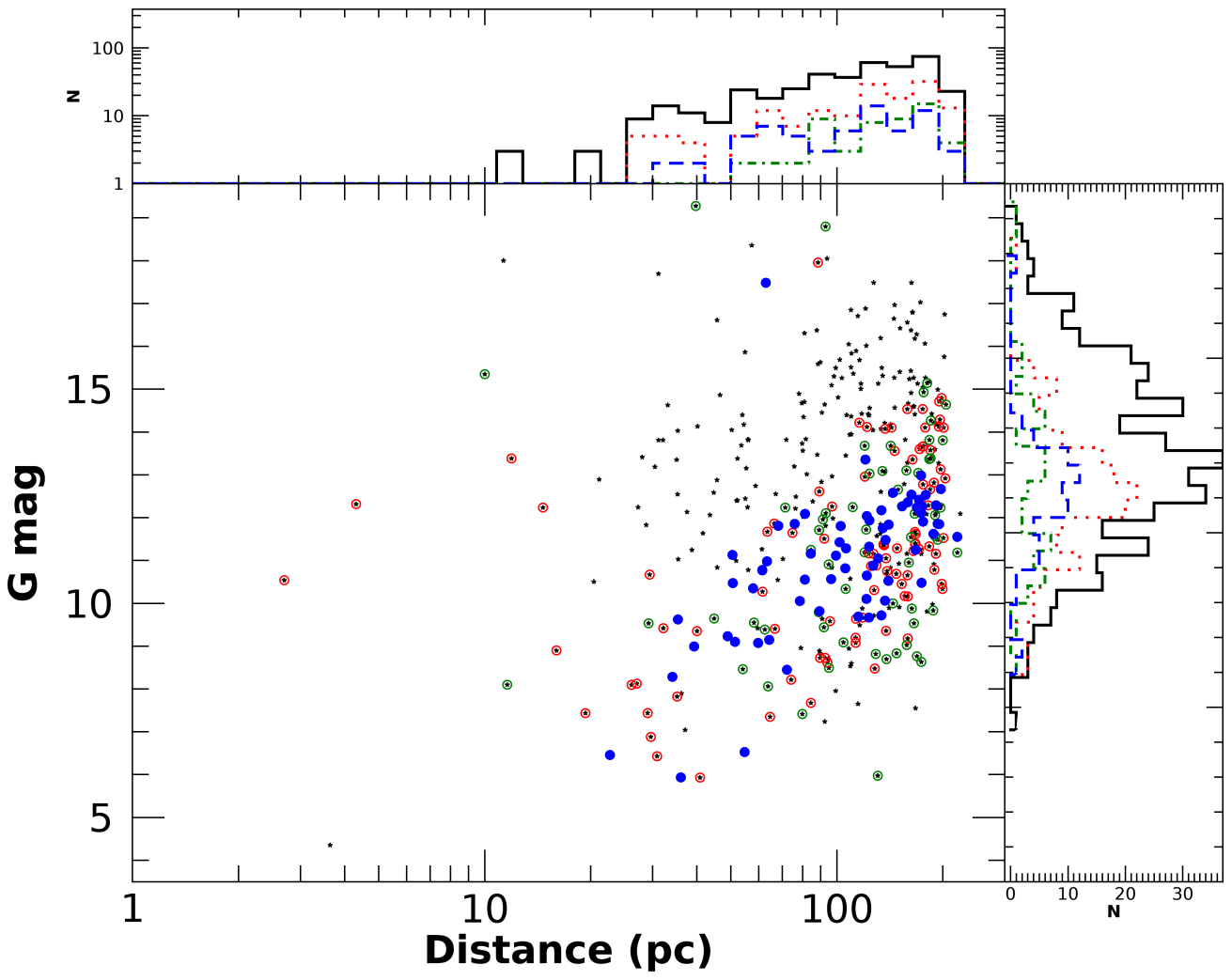

**Fig. 12.** Distance vs. G mag for the full sample of astrometric MAO candidates and for three high-probability sub-samples. The histograms of the distributions of the two parameters for all the samples are shown in the top and right panels. Legends for symbols, lines and colours as in Fig. 3.

The fraction of MAO candidates with $\mathcal{P}_{\rm exo} > 0.5$ is 39% (160 objects), slightly higher than that for the TBO candidates. Of these, 67 companions have $\mathcal{P}_{\rm exo} = 1.0$. Finally, an additional 59 candidates have with $\mathcal{P}_{\rm low} > 0.5$, bringing the overall fraction of high-probability candidates to 53%. In the MAO sample, 7 sources have `ipd_frac_multi_peak` $> 10$ and 9 sources have `astro_scanangle_ampl35_over_error` $> 5$ as well as $P < 1$ yr, with three of them (*Gaia* DR4 857154289781840128, *Gaia* DR4 1664523204156512640, and *Gaia* DR4 5081823966261670400) having both parameters above the thresholds. While all the solutions for the sources with such conditions pass the filtering procedures, indicating that the scan-angle terms do not lead to a noticeable change in the orbital parameters (and therefore signalling that the solution is not spurious), caution should be exercised when dealing with these specific cases.

The HRD of Figure 11 shows, similarly to Figure 2, that high-probability MAO candidates are primarily found around solar-type stars due to the selection bias. Around 20 candidates are found around over-luminous primaries with $> 1$ mag above the MS (see Section 10.3), a few are identified around ultra-cool dwarfs, and one around a WD (see Section 10.4). The median magnitude of the MAO sample, $G = 11.7$ mag, is similar to that of the TBO sample, with a minimum and maximum values at $G = 4.3$ mag and $G = 19.3$ mag, respectively (Fig. 12). The MAO solutions were produced only by the exoplanet pipeline processing (Sahlmann et al. 2026a), therefore the distance range reflects entirely the specific selection criteria of their input list. As shown in Fig. 12, all the MAO candidates, are identified within $\sim 200$ pc, with a median of $d = 119$ pc, the closest and furthest candidates found at $d = 2.69$ pc and $d = 224$ pc, respectively.

The already established trends in orbital elements and mass distributions as well as correlation with stellar parameters for TBO candidates are broadly confirmed looking at the sample of MAO candidates. The comparison between a selection of orbital and physical parameter distributions ($M_c$, $P$, $e$, $M_1$, and $\varpi$) derived for the multi-companion candidate solutions is illustrated in Figure 13. Globally, the $M_c$ distributions of MAO candidates with `OrbitalAlternativeAcceleration` and `OrbitalAlternativeJerk` solutions are statistically indistinguishable (a Kolmogorov-Smirnov test returns a p-value of 0.36). The $P$ distributions of the two samples are instead different, with K-S test p-value of 0.005. The difference stems from the slightly smaller periods of the Jerk solutions. A small number of very short-period, high-eccentricity orbits look dubious, and we further discuss some specific examples in the coming Sections. The lowest-mass candidate ($M_c = 0.09$ $\mathcal{M}_J$) is found with a Jerk solution around the nearest star in the full sample of exoplanet candidates, the $M_1 = 0.11$ $M_\odot$ M dwarf GJ 65 A. This system is further discussed in Section 10.2. There are 17 candidates with [M/H] $< -0.5$ (three with $\mathcal{P}_{exo} > 0.5$), the lowest having [M/H]$= -2.4$ ([M/H]$= -1.3$ in the case of $\mathcal{P}_{exo} > 0.5$). The same warning on the reliability of the values of [M/H] discussed in Section 4 applies here.

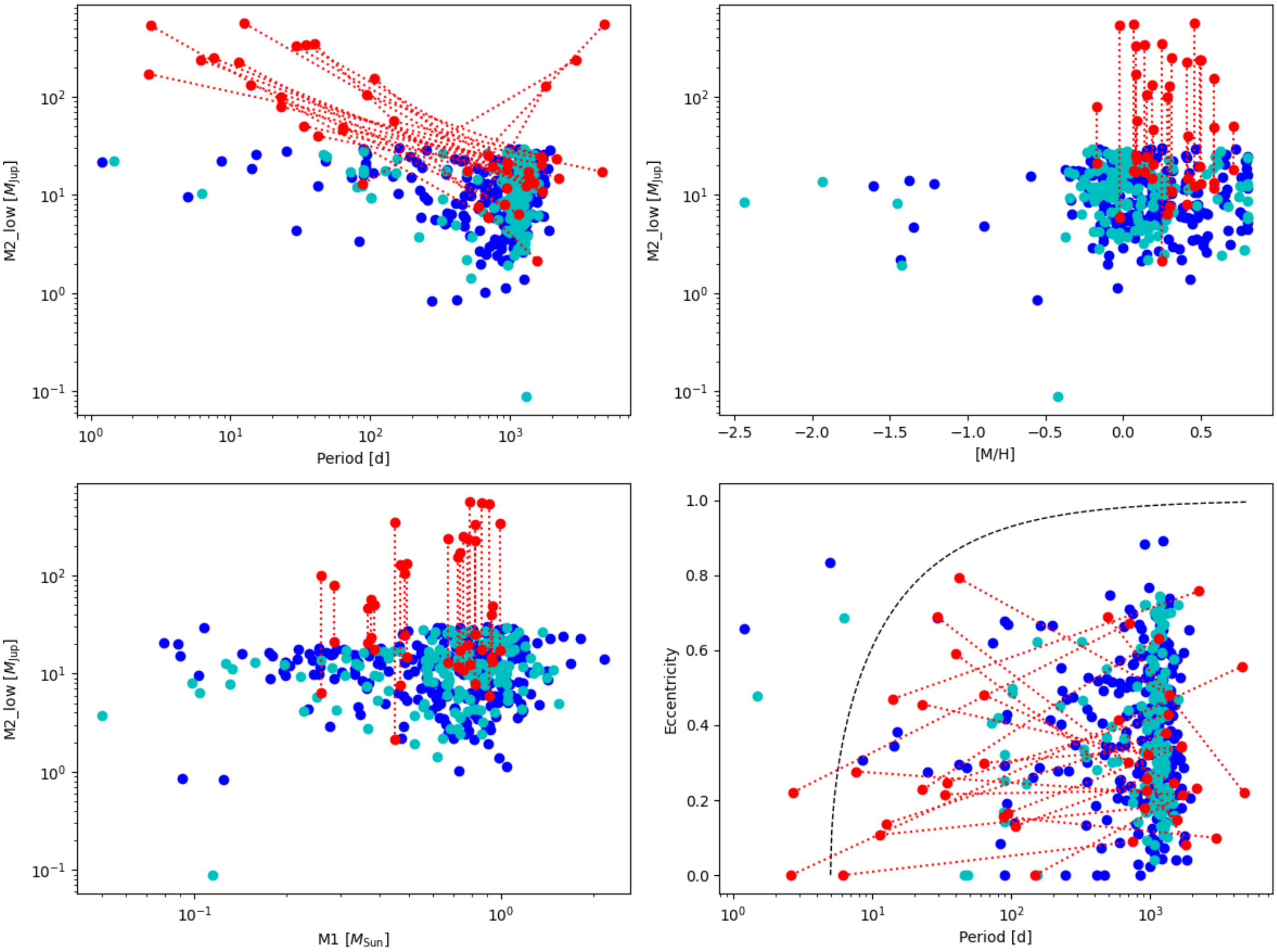

**Fig. 13.** Properties of candidate exoplanet systems with multi-companion solutions. *Top left:* $M_c$ as a function of $P$. *Top right:* $M_c$ as a function of [M/H]. *Bottom left:* $M_c$ as a function of $M_1$. *Bottom right:* the $e - P$ diagram. In all panels, blue and cyan circles represent candidates in (`OrbitalAlternativeAcceleration`) and (`OrbitalAlternativeJerk`) solutions, while red circles connected by dotted lines link companion pairs found in (`OrbitalAlternativeMultiple`) solutions.

The four panels of Fig. 13 also show the connections between the two companions in `OrbitalAlternativeMultiple` solutions. As mentioned, there is no MAO solution with two Keplerians corresponding to exoplanet candidates, but one of the two is always found to correspond to a companion with $M_c > 30$ $\mathcal{M}_J$. In 19 cases, such companions are the inner ones in the systems, while in three cases the planetary mass candidate is the one with the shorter period. The non-planetary companions are typically low-mass M dwarfs, with a handful identified as high-mass BDs. The primaries in this sample have [M/H]$> 0.0$, with one exception. There is a trend for the inner companions to typically have lower eccentricities. The sub-sample of 22 MAO candidates in systems with inner or outer stellar or high-mass brown BD companions is further discussed in Section 10.2.

Additional discussion of statistical properties of the TBO and MAO solutions in connection to their noise properties is provided in Appendix B.

## 5. Astrometry: Comparison with known exoplanets

### *5.1. Known exoplanets: statistics, notable examples*

A simple cross-match using `source_id` with the NASA exoplanet archive[4] (taking into account `source_id` changes be-tween DR3 and DR4 for 3% of the primaries) returns a total of 76 matches for sources with TBO candidates and 13 matches for sources with MAO candidates. A cross-match of the known exoplanets catalogue with the `nss_masses`, `nss_two_body_orbit` and `nss_two_body_orbit_supp`, `nss_multiple_orbits`, and `multiple_orbits_supp` tables identifies an additional 16 TBO solutions and 1 MAO solutions for known exoplanets with excellent period agreement. These sources escape selection based on the criteria listed in Section 2.2 because of $\mathcal{P}_{\rm exo}$ and $\mathcal{P}_{\rm low}$ values below the adopted thresholds, but they are bona fide results that we decide to include manually in the final catalogue of candidates, and we fold them into the analysis and discussion of the following Sections, bringing the total number of matches of sources with known exoplanets to 92 `source_id` with TBO candidates and 14 `source_id` with MAO candidates. We report in Tables C.1 and C.2 the comparison of relevant orbital elements and masses between literature values and the *Gaia* DR4 solutions.

[4] Queried on September 11, 2026: a total of 6 366 confirmed and validated planets.

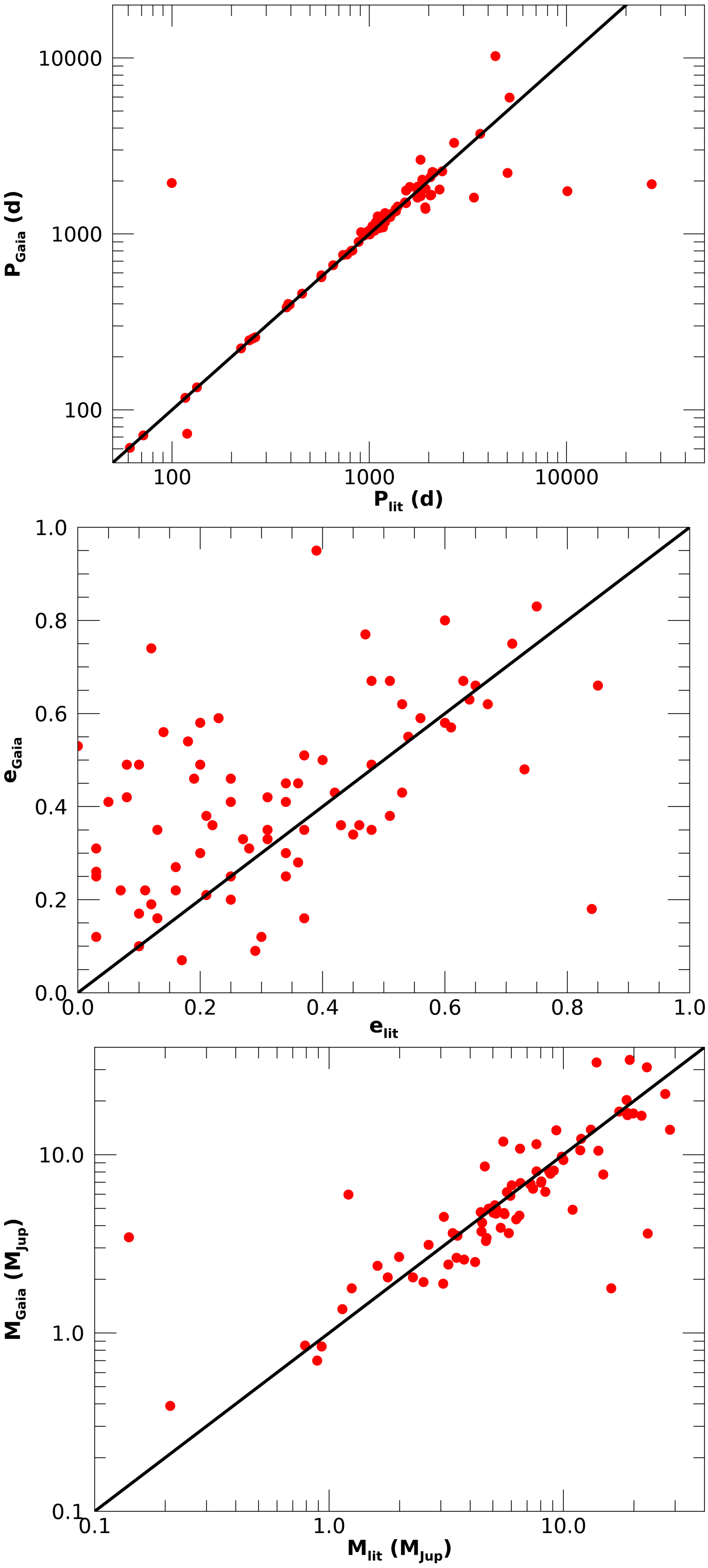

**Fig. 14.** Top: Literature values of orbital periods from RV surveys vs. values derived from the *Gaia* DR4 orbital solutions for a sub-sample of 80 known exoplanets in Table C.1. Center: the same for orbital eccentricities. Bottom: the same for companion masses. The solid black lines in the three panels correspond to the 1:1 relation.

### 5.1.1. TBO solutions: $P$, $e$ and $M_c$

Inspection of Table C.1 reveals that for 79 systems the *Gaia* period ($P_{Gaia}$) is typically very closely matching the literature value ($P_{\rm lit}$), with a median fractional difference of 3.1%, while this quantity is $\sim 33\%$ and $\sim 17\%$ when it comes to comparing $e_{Gaia}$ vs. $e_{\rm lit}$ and $M_{Gaia}$ vs. $M_{\rm lit}$, respectively. The median value of the angular orbit size measured by *Gaia* for this sub-sample is 270 $\mu$as, with a minimum of 61 $\mu$as obtained for the sub-Jovian-mass companion around HD 197037.

Fig. 14 visualizes the relative agreement between the literature and *Gaia* values for $P$, $e$, and $M_c$. Some notable differences are worth discussing. In the long-period regime increased scatter along the 1:1 relation is expected, with $P_{Gaia}$ typically underestimated, as is the case for HD 221420, HD 27894, HD 89839, and HIP 70849. For HR 5183 b, the periastron passage of this highly eccentric super-Jupiter (Blunt et al. 2019) occurred during the DR4 observation time-span, and the significant curvature in orbital motion was then modelled with a full Keplerian with much shorter period and low eccentricity. As for HD 75302 b, $P_{Gaia}$ is overestimated, but with large uncertainty that still makes it compatible with $P_{lit}$. At short periods, the reason for the underestimation of the period of HD 52265 b (73 d instead of 119 d) is not immediately clear, although the fact that the mass value is also highly discrepant might point to the fact that the relatively low-confidence *Gaia* orbit could be spurious. In the case of HD 199509 b, instead, the discrepancy (both in period and mass) is due to the fact that the dominant signal in the *Gaia* astrometry is the long-term trend due to the known low-mass binary companion at $\sim$ 19 au (Feng et al. 2022), which is modelled as a long-period full Keplerian.

Given the low-amplitude astrometric signals, the fact that $e_{Gaia}$ is usually not well constrained, particularly in the limit of very small eccentricities, is entirely expected. As for large discrepancies in mass estimates, besides the already mentioned cases of HD 221240 b, HD 52265 b, HD 199509 b connected to large period differences, a number of other causes can be identified. For example, in the case of the massive companion around the ultra-cool dwarf (UCD) DENIS-P J082303.1-491201, initially identified by Sahlmann et al. (2013) and already detected in *Gaia* DR3, the discrepancy is entirely due to the adopted ranges for the primary mass: the NASA exoplanet archive only contains the 75 $\mathcal{M}_{\rm J}$ estimate for the mass of the primary originally reported by Sahlmann et al. (2013), while Sahlmann et al. (2015) indicate its value (and therefore that of the companion) might be lower, more in line with the fixed 50 $\mathcal{M}_{\rm J}$ estimate reported in the `nss_masses` table for UCDs.

In the case of HD 66428 b, the *Gaia* DR4 orbit has a slightly shorter period and higher eccentricity than the published RV solution and it does not take into account the orbital effect from the outer companion HD 66428 c reported by Feng et al. (2022), Rosenthal et al. (2021) and An et al. (2025). For HD 211403 b, the discrepancy is ascribable in part to the inclination angle, and partly to the high eccentricity measured for the *Gaia* orbit, while the RV solution corresponds to a circular orbit at $< 2\sigma$.

Finally, the case of $\upsilon$ And d stands aside, as the inferred $M_c \sim 190\ \mathcal{M}_J$ from the Gaia solution is a symptom of the limitations in the computation of the interval of possible masses for the companion to this very bright late-F dwarf. We note in fact that that angular orbit size is fully compatible with that produced of a super-Jupiter mass companion, as further elaborated in Section 7.3.

### 5.1.2. TBO solutions: comparison with DR3

Out of the nine exoplanets with orbital solutions in DR3 reported in Table 11 of Gaia Collaboration et al. (2023a), four are also found in Table C.1: HD 175167 b, HD 132406 b, BD-17 63 b, HD 81040 b, and GJ 876 b. Most notably, $a_0$, $i$ and $M_c$ for GJ 876 b now much more closely agree with the literature estimates (e.g., Benedict et al. 2002; Correia et al. 2010; Trifonov et al. 2018). Multiple solutions are obtained for HD 164604 b and HD 111232 b, as reported in Table C.2 and further discussed below.

No solutions are reported in the archive for HR 810 b and HD 142 b, a likely result of the filtering procedures adopted by the binary and exoplanet processing pipeline described in Arenou (2026) and Sahlmann et al. (2026a), respectively. It is worth noticing that an `SB1` solution for HR 810 b is reported in the DR4 archive with $P = 21.3$ days and $K = 197$ m s$^{-1}$, effectively spurious as the $K$-value for HR 810 b at $P \simeq 310$ days is $\sim 60$ m s$^{-1}$ and a short-period companion with a much larger $K$-value would have been clearly detected by ground- based RVs.

Only one of the confirmed planets and low-mass brown dwarf companions from *Gaia* DR3 is listed in Table C.1, Gaia-4 b. The *Gaia*-only DR4 solution is in very good agreement with the joint RV+astrometry solution presented by Stefánsson et al. (2025) and Barbato et al. (2026). As discussed in Sahlmann et al. (2026a), the signal of Gaia-3 b remains undetectable in *Gaia* DR4. Gaia-5 b appears in the archive with a spurious `OrbitalAlternativeMultiple` solution having $P_1 \simeq 76$ days and $P_2 \simeq 96$ days. As for Gaia-6 b, it also received a multiple solution, reported in Table C.2 and further discussed below. We finally note that the only other exoplanet candidate inferred by astrometry (GJ 896 A b, Curiel et al. 2022) is not detected by Gaia: the archive contains only `nss_acceleration_astro` solutions for both GJ 896 A and GJ 896 B, despite the expectedly well-sampled period of $\sim 238$ days and angular orbit size of $\sim 0.5$ mas.

### 5.1.3. TBO solutions: young planets

While the sample of known exoplanets successfully detected by *Gaia* reported in Table C.1 is dominated by objects discovered by RV surveys around mature main-sequence stars or slightly evolved subgiants, a few of the entries correspond to the identification of planetary-mass companions around young stars. First, the signal of $\beta$ Pic c (Lagrange et al. 2019; Nowak et al. 2020; Feng et al. 2022; Sutlieff et al. 2026) is clearly detected by Gaia, with $P$, $e$, $i$ and $M_c$ in very good agreement with the literature estimates for the innermost companion in this multiple planetary system around a 20-Myr old A-type star that also contains two outer directly-imaged companions with $\sim 10\ \mathcal{M}_J$ and $\sim 3\ \mathcal{M}_J$ at $\sim 10$ au and $\sim 25$ au, respectively (Lagrange et al. 2009; Sutlieff et al. 2026). To illustrate the quality of the orbital solution, we show in 15 the photocentric orbital model describing the astrometric signal due to $\beta$ Pic c.

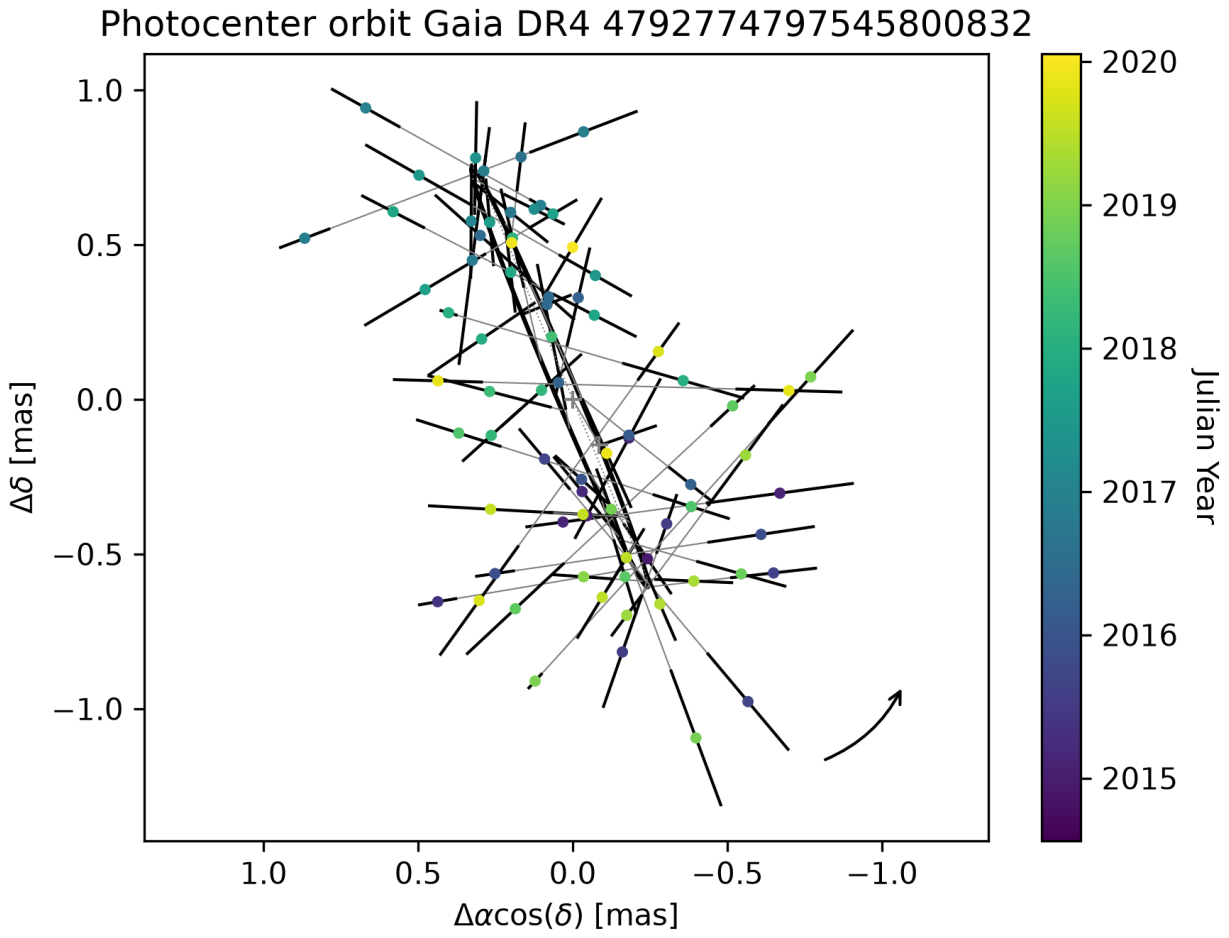

**Fig. 15.** Astrometric orbit of the TBO solution of $\beta$ Pic (*Gaia* DR4 4792774797545800832). The black solid line shows the fitted photocentric orbital model, while coloured points indicate observational epoch astrometry, colour-coded by epoch time. Gray line segments connect observed positions ($\Delta\alpha \cos\delta, \Delta\delta$) to their corresponding modelled positions, and black bars represent astrometric measurement errors.

Second, high-mass exoplanet candidates with $M_c \simeq 7\ \mathcal{M}_J$ and $M_c \simeq 13\ \mathcal{M}_J$ and periods $P \simeq 540$ days and $P \simeq 852$ days are detected around the $30 - 40$ Myr M dwarf 2MASS J02192210-3925225 and the very young ($5 - 6$ Myr) T Tauri K-dwarf PDS 70. The former hosts a directly-imaged $\sim 14\ \mathcal{M}_J$ on a very wide, $\sim 156$ au orbit (Artigau et al. 2015), while the latter is orbited by two directly-imaged protoplanetary companions (still actively accreting) with $2 - 10\ \mathcal{M}_J$ and $1 - 13\ \mathcal{M}_J$ at $\sim 20$ au and $\sim 35$ au, respectively (Müller et al. 2018; Haffert et al. 2019; Keppler et al. 2018; Wang et al. 2020, 2021; Trevascus et al. 2025). The orbital solutions found with *Gaia* DR4 astrometry for these two sources clearly cannot correspond to any of the known companions, although the existence of a third candidate interior to PDS 70 b,c has been debated, but still at orbital separations of $10 - 15$ au (Mesa et al. 2019; Christiaens et al. 2024; Trevascus et al. 2026; Balsalobre-Ruza et al. 2026). While the $\mathcal{P}_{\rm exo}$ value in both cases is not very high, the two solutions deserve particular attention as they potentially highlight the power of high-precision astrometry to unveil the presence of exoplanets around very young stars in a regime of orbital separations not yet accessible by direct-imaging techniques and very difficult to probe with RVs due to the extremely high levels of RV jitter from the primaries.

### 5.1.4. TBO solutions: transiting planets

There are seventeen companions in Table C.1 that are detected in systems with at least one transiting planet. The most notorious system is HD 39091 ($\pi$ Mensae), around which Gaia, insensitive to the presence of the transiting hot super Earth HD 39091 c (Huang et al. 2018; Gandolfi et al. 2018), successfully detects the signal of the outer, massive, non transiting companion HD 39091 b (originally found by RV surveys) with $P$ and $e$ in excellent agreement with the literature values, and with $i$ and $M_c$ compatible with the values obtained in combined RV+PMA analy-ses (Damasso et al. 2020b; Xuan & Wyatt 2020; De Rosa et al. 2020; Feng et al. 2022; Hatzes et al. 2022; Piccinini et al. 2026).

Orbital solutions in very good agreement with the literature values are also obtained for the outer non-transiting companions Kepler-94 c, TOI-2537 c, TOI-1736 c, TOI-2295 c, and WASP-132 d. The former two solutions are compatible with slightly misaligned orbits of the outer companions with respect to the close-in transiting planets, while the latter three have $i \simeq 90$ deg, effectively indicating very small relative inclinations.

The long-period candidate detected around the M dwarf TOI-756 does not match the period of the Doppler-detected TOI-756 c, however Parc et al. (2025) showed that a linear trend of 146 m s$^{-1}$ yr$^{-1}$ was present in the RV data collected with the NIRPS spectrograph, and we can therefore interpret the *Gaia* result as corresponding to the detection of TOI-756 d.

Similarly, a clear long-term RV trend is visible in the RV dataset that led to the confirmation of the warm Jupiter TOI-677 b (Jordán et al. 2020), which is compatible with the outer massive companion identified by Gaia, to be dubbed TOI-677 c.

No outer companions are known in the TOI-1533 system of two transiting super-Neptune-mass planets, but the short timespan of the HARPS-N RVs gathered for mass confirmation by Mantovan et al. (2026) leaves room for the presence of a super-Jupiter-mass companion on a long-period orbit, therefore the *Gaia* DR4 candidate, on a quasi-edge-on orbit, appears viable.

No outer companion has also been detected in the system with the transiting hot Jupiter-mass planet TOI-3693 b, but the *Gaia* orbital solution with $P = 708$ days, $i \simeq 90$ deg and inferred $M_c \simeq 3\,\mathcal{M}_{\rm J}$ is not ruled out by the few RVs collected by Yee et al. (2022) with HIRES and TRES over just two months.

The transiting planets K2-284 b, TIC 390586021 b, TOI-929 b, and TOI-5614 b have only been statistically validated (Lafarga et al. 2026). As no RVs for mass confirmation have been gathered, the long-period candidates on quasi-edge-on orbits (except for that around TOI-5614) found by *Gaia* await confirmation.

The late K-dwarf TOI-1260 is known to host a compact trio of sub-Neptunes (Georgieva et al. 2021; Lam et al. 2023). The 33 HARPS-N RVs collected over a period of six months (Lam et al. 2023) have a post-fit rms of the residuals that does not exceed 1-2 m s$^{-1}$, and although the period of the candidate identified by *Gaia* is $> 4$ yr, it appears unlikely that a $\sim 2.5\,\mathcal{M}_{\rm J}$ companion with that period would not be seen as a trend in the RVs. In this case, the quasi-edge-on orbital solution could possibly be spurious, pending additional observations.

Instead, the extensive RV monitoring for mass determination of the hot super-Earth TOI-1416 b (Deeg et al. 2023), spanning $\sim 800$ days, conclusively rules out the existence of a massive companion on a 12.5-d orbit, therefore the *Gaia* DR4 solution in this case should be considered spurious.

Finally, the low-confidence long-period *Gaia* DR4 candidate around WASP-68 deserve additional investigation, as it is not clear that it might simply correspond to an incorrectly modelled long-term trend due to the known co-moving stellar companion WASP-68 B (Evans et al. 2018), given its wide projected separation ($> 3\,000$ au).

In Appendix D we show illustrations of the best-fit photocentric orbital models for the three known planets orbiting HD 2039 (Fig. D.1), GJ 9066 (Fig. D.2), and TOI-2295 (Fig. D.3).

#### 5.1.5. MAO solutions

Among the 14 known systems listed in Table C.2, none has been fitted with a two-Keplerian solution. This is not surprising, as the two dozens or so of two-giant-planet systems with orbital periods in the range 100-2500 d around nearby dwarfs within 100 pc from the Sun, where *Gaia* DR4 sensitivity peaks, have only been found by RV surveys around very bright stars with $G \lesssim 6$ mag, a regime in which limited calibrations begin to impact the quality of *Gaia* astrometry (see e.g., Fig. 6 of Sahlmann et al. (2026a)). Inspection of Table C.2 allows to appreciate both limitations and powers of fitting multiple-companion solutions to *Gaia* DR4 astrometry.

For instance, `OrbitalAlternativeAcceleration` solution for $\varepsilon$ Ind A has the inner Keplerian orbit with $P = 1.20$ days. While the orbital acceleration from the known long-period companion $\varepsilon$ Ind A b (Feng et al. 2019; Matthews et al. 2024; Sanghi et al. 2026) is clearly identified, a very short-period massive companion would not have escaped RV detection, therefore the inner Keplerian appears spurious.

The `OrbitalAlternativeJerk` solution for HD 128717 (Gaia-6b) has a much shorter period and lower eccentricity than the published RV solution that confirmed the DR3 candidate Gaia-ASOI-009 (Pinamonti & et al. 2026). The insufficient time baseline and the fact that *Gaia* sampled the periastron passage of a very eccentric orbit allowed for an incorrect orbit determination, with large residuals that were more successfully described using acceleration terms, although the target is not known to host additional longer-period companions (Pinamonti & et al. 2026). It should be noted that the archive contains an `OrbitalPoorlyConstrained` solution with both $P$ and $e$ fully compatible (albeit still underestimated) with the published values, but the selection criteria for inclusion in the table `nss_masses` made for the multiple solution to be the one adopted for mass computation.

The `OrbitalAlternativeAcceleration` solution for HIP 5763 is also dubious. The CHIRON RV residuals after removal of the signal due to the $P = 30$ days, $M_p \sin i = 0.5\,\mathcal{M}_{\rm J}$ companion discovered by Paredes et al. (2021) have an rms of $\sim 17$ m s$^{-1}$, while the *Gaia* DR4 solution would imply a companion inducing $K \sim 100$ m s$^{-1}$, which is essentially incompatible with the evidence from RVs, unless the inclination angle ($i \simeq 35$ deg in the *Gaia* solution) is effectively much smaller (see also Section 6.3).

In the HD 156279 multi-planet system (Díaz et al. 2012; Bryan et al. 2016; An et al. 2025) the 133-d, $\sim 10\,\mathcal{M}_{\rm J}$ companion is successfully detected as `SB1` by RVS (see Section 8). The MAO solution identifies a candidate at $\sim 342$ d that is presumably spurious, while the acceleration due to HD 156279 c ($\sim 5\,000$ d, $\sim 10\,\mathcal{M}_{\rm J}$) is effectively detected.

For nine other Doppler-detected multiple systems, the *Gaia* DR4 multiple solutions provide instead important confirmations of the outer system architectures, successfully detecting the orbital motion of the giant planets at intermediate separations with orbital periods between $\sim 300$ d (HD 113337 b) and $\sim 1200$ d (HD 141399 b) and fitting the astrometric accelerations due to the outer companions with orbital periods in the range between $\sim 5\,000$ d (HD 141399) and $\sim 30\,000$ d (HD 111232).

For HD 13908, the initial detection by Moutou et al. (2014) of the $P = 19$ d warm Jupiter and $\sim 930$ d super-Jupiter companions based on a SOPHIE dataset spanning $\sim 600$ days did not identify any residual long-term RV trends. However, inspection of the more extended public SOPHIE dataset in the Data & Analysis Center for Exoplanets[5] (DACE) clearly shows curvature of $\sim 3\,000$ days, therefore the acceleration detected by *Gaia* effectively indicates the presence of a massive outer companion.

[5] `https://dace.unige.ch/`

As mentioned earlier, improved models are obtained in particular for *Gaia* astrometry of HD 164604 and HD 111232, which had already allowed to detect the signals of HD 164604 b AND HD 111232 b in DR3. These results boost the confidence that the majority of the multiple signals whose statistical properties are discussed in Section 4 are genuine.

#### HR 8799

Finally, the `OrbitalAlternativeAcceleration` solution reported for HR 8799 deserves a dedicated discussion. This nearby ($d \simeq 41$ pc), young ($t \approx 30 - 60$ Myr) A-type star is known to be orbited by four $5 - 10\ \mathcal{M}_J$ companions at wide separations ($\sim 16$ au, $\sim 24$ au, $\sim 38$ au, and $\sim 68$ au), the first multi-planet system to be directly imaged and tracked moving along their orbits, potentially locked in a mean-motion resonance chain (Marois et al. 2008, 2010; Zurlo et al. 2016; Konopacky et al. 2016; GRAVITY Collaboration et al. 2019; Fabrycky & Murray-Clay 2010; Goździewski & Migaszewski 2014; Wang et al. 2018; Brandt et al. 2021b; Zurlo et al. 2022). The *Gaia* solution identifies an astrometric acceleration on top of a Keplerian signal with $P = 471$ d, $a_0 = 127\ \mu$as and $i \simeq 52$ deg, corresponding to a companion mass $M_c \sim 5.0\ \mathcal{M}_J$. The candidate planet uncovered by *Gaia* shows the power of high-precision absolute astrometry in a regime of orbital separations, a few aus, that is highly challenging for RVs in the case of young, active, variable, early type stars such as HR 8799 as well as for high-contrast imaging due to the very small angular separations. The presence of the companion detected by *Gaia* is possibly necessary to provide a complete picture of the morphology of the extended debris disk that surrounds HR 8799, in particular the inner warm belt at $5 - 6$ au (Su et al. 2009; Booth et al. 2016; Wilner et al. 2018; Boccaletti et al. 2024). Indeed, recent claims have been made for the presence of a $4 - 7\ \mathcal{M}_J$ companion at $4 - 5$ au (Thompson et al. 2023), although independent studies did not confirm it (Wahhaj et al. 2021; Dallant et al. 2023). Two very recent announcements have re-affirmed the possible presence of an inner companion in the HR 8799 system. Nguyen et al. (2026) have presented JWST/NIRISS observations supporting the existence of a $2 - 3\ \mathcal{M}_J$ at $\sim 7$ au, close to a 3:1 mean-motion resonance with HR 8799 e. Lagrange et al. (2026) have used combined constraints from DR3 RUWE, PMA, RVs, and high-contrast imaging to assess the existence of a companion with $10 - 15\ \mathcal{M}_J$ in the $\sim 0.3 - 6$ au (most likely $2 - 3$ au) separation regime. Fig. 16 (adapted from Lagrange et al. 2026) shows the mass-separation ranges for the companions identified by Thompson et al. (2023), Nguyen et al. (2026) and Lagrange et al. (2026) along with the *Gaia* DR4 candidate. Given the MAO solution obtained for *Gaia* astrometry, the acceleration could possibly be due to the orbital effect of a longer-period companion in between the $a \sim 1.3$ au candidate and HR 8799 e. The *Gaia* DR4 astrometric time-series will be key in future combined analyses to ascertain the actual architecture of the HR 8799 planetary system in the innermost 5-6 au.

In Appendix D we show the best-fit photocentric orbital model for HR 8799 after removal of the astrometric acceleration (Fig. D.5).

### 5.2. Known exoplanets: re-assignments and new assignments

A few specific examples of the *Gaia* DR4 potential to identify the true nature of objects both included in and excluded from the September 11, 2026 of the NASA exoplanet archive are provided here:

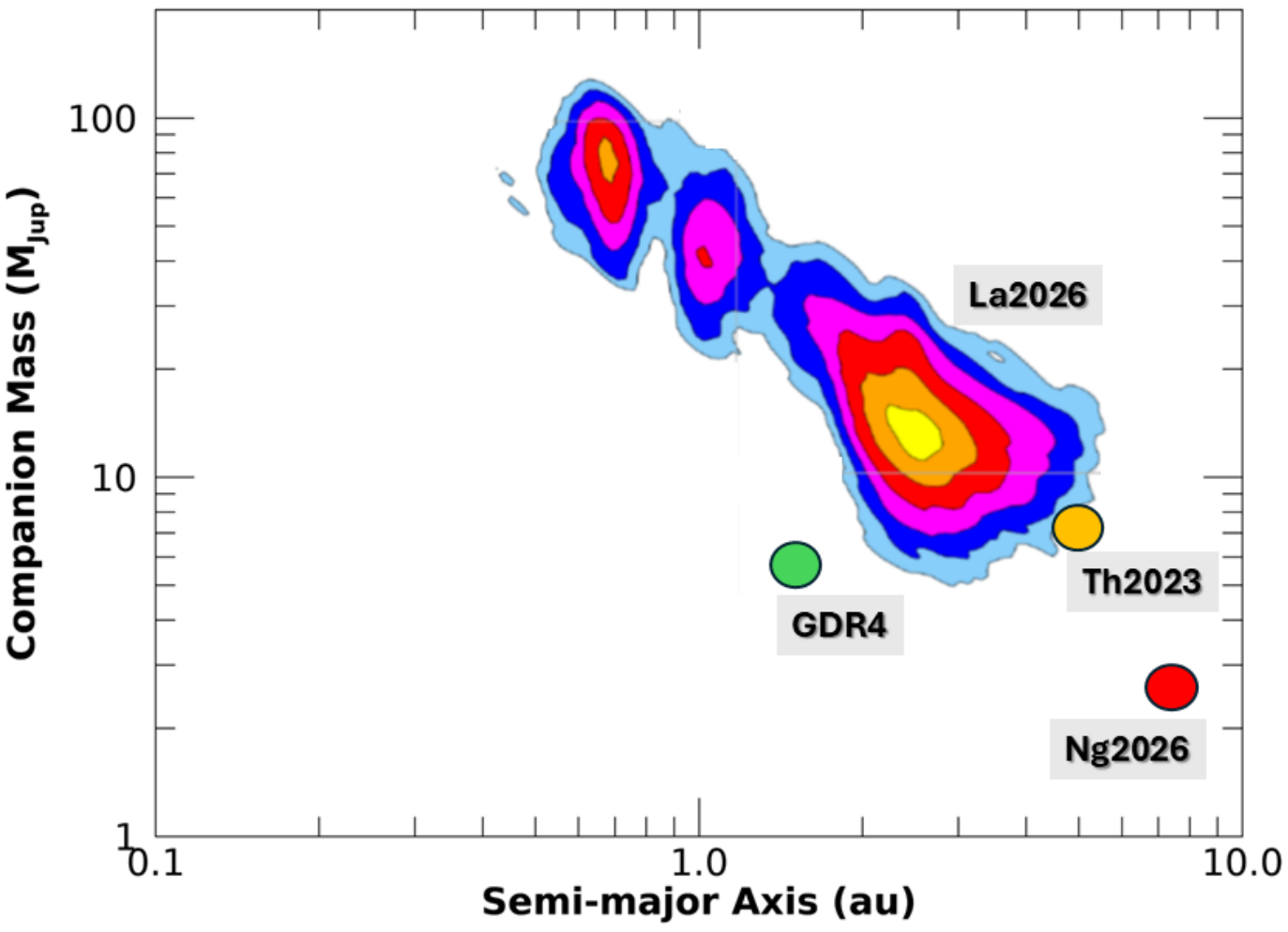

**Fig. 16.** Constraints on mass and orbital separation for an inner planetary companion in the HR 8799 system. The contours identify the region of parameter space allowed by combined astrometry, RV, and high-contrast imaging constraints from Lagrange et al. (2026). The orange, red, and green large filled circles correspond to the direct-imaging inferences from Thompson et al. (2023), Nguyen et al. (2026) and this work, respectively. Figure adapted from Lagrange et al. (2026).

a) HD 16760 b was announced by Sato et al. (2009) and Bouchy et al. (2009) as a $\sim 13\ \mathcal{M}_J$ companion on a $P = 466$ d orbit. Piccinini et al. (2026) inferred a true companion mass of $\sim 20\ \mathcal{M}_J$ based on a RV+PMA combined fit. However, Evans et al. (2012) provided evidence for direct detection of the companion with Keck/NIRC-2, implying the object is a low-mass star of $0.28 \pm 0.04\ M_\odot$ seen face-on ($i = 2.6 \pm 0.5$ deg). The *Gaia* DR4 solution reaffirms the published DR3 astrometric orbit, determining i=$4 \pm 2$ deg, $a_0 = 6.66 \pm 0.01$ mas, and `m2_lower`= $0.33\ M_\odot$. HD 16760 b is thus conclusively retained as a stellar companion, and not a planet;

b) The DR4 TBO solutions for HD 162020 b Udry et al. (2002) and KIC 7917485 Murphy et al. (2016) confirm the DR3 results: the former has $P = 8.4286 \pm 0.0003$ d, $i = 160 \pm 4$ deg, $a_0 = 0.93 \pm 0.02$ mas, and `m2_lower`= $0.40\ M_\odot$, while the latter has $P = 838 \pm 3$ d, $i = 17 \pm 5$ deg, $a_0 = 0.404 \pm 0.008$ mas, and `m2_lower`= $0.43\ M_\odot$. Both companions are stellar in nature, rather than confirmed planets as reported;

c) The *Gaia* view of the HD 202206 system initially discovered by Correia et al. (2005) is presented in detail in Sections 7.3, 8, and 10.2.1. *Gaia* DR3 allows to conclusively determine the substellar nature of both HD 202206 b and HD 202206 c.

d) The hot Jupiter HD 73256 b Udry et al. (2003b) is flagged as false positive in the NASA exoplanet archive due to to a claimed non-detection by Ment et al. (2018), but the `SB1` solution discussed in Section 8 independently confirms the presence of a $M_c \sin i \sim 2\ \mathcal{M}_J$ companion with $P = 2.5$ d in this system.

e) Among the MAO candidates, an `OrbitalAlternativeAcceleration` solution is obtained HD 33636. A planetary mass companion was originally detected in Doppler surveys with $M_c \sin i \sim 9\ \mathcal{M}_J$ and $a \sim 3.3$ au (Perrier et al. 2003; Butler et al. 2006). Bean et al. (2007) combined RVs and HST/FGS relative astrometry to refute the planet hypothesis: the companion is rather a low-mass M dwarf ($M_c \sim 0.14\ M_\odot$) with an orbit viewed face-on ($i \sim 4$ deg). The large inferred angular orbit size, $\sim 14$ mas, was found in tension with the *Gaia* DR3 RUWE of 1.88 and with the moderate SNR ($\sim 5.4$) of the PMA with a mass threshold at 3 au of just $6 - 7$ $\mathcal{M}_J$ by Xiao et al. (2023), Kiefer et al. (2025), who proposed (much) lower true masses for the companion of $\sim 78\ \mathcal{M}_J$, and $\sim 15\ \mathcal{M}_J$, respectively. The MAO solution that was adopted for mass calculation has $P = 1650 \pm 466$ d, $e = 0.53 \pm 0.04$, $a_0 = 0.72 \pm 0.29$ mas, $i = 77 \pm 5$ deg and a derived $M_c \sim 6.3 \pm 2.0$ $\mathcal{M}_J$, with statistically not significant acceleration terms. The candidate has $\mathcal{P}_{\mathrm{exo}} = 0.95$. The DR4 archive also contains an `Orbital` solution with $P = 1890 \pm 151$ d, $e = 0.54 \pm 0.04$, $a_0 = 0.87 \pm 0.05$ mas, $i = 77 \pm 2$ deg, very much in line with the expectations from the original RV detection assuming a close to edge-on orbit. We therefore conclude that a) HD 33636 b is confirmed by *Gaia* as a planetary-mass companion and should be included again in the NASA exoplanet archive, b) the baseline of HST/FGS astrometry, covering less than 20% of the orbital phase, might have been insufficient to correctly characterize the angular orbit size, and c) future detailed combinatory studies that will take advantage of *Gaia* DR4 epoch astrometry will help addressing the possible presence of additional long-period companions beyond the orbit of HD 33636.

## 6. Astrometry: validation with internal and external catalogues

### 6.1. *Confirmation with* Gaia *RVS*

The list of TBO candidates contains 7 companions for which `AstroSpectroSB1` solutions are obtained. As a successful combination was performed during pipeline processing based on matching periods (see Arenou 2026 and the online documentation), this step constitutes a direct confirmation of the planetary nature of the companions.

Three of the `AstroSpectroSB1` solutions are for known exoplanet hosts (70 Vir, HD 178911 B, and HD 202206), and are further discussed in Section 8, with HD 202206 being the subject of additional analyses described in Sections 7.3, 8, and 10.2.1, as also mentioned in Section 5.2.

The other four `AstroSpectroSB1` solutions are obtained for *Gaia* DR4 606064303438971713920 (HD 120056) *Gaia* DR4 5245128209236783616 (HD 89703), *Gaia* DR4 5464191469967685504 (HD 85801), and *Gaia* DR4 1289189723013472000 (HD 131724). The primaries are not known to be planet hosts, therefore these constitute new confirmed planet discoveries with *Gaia* DR4, which we detail below.

The companion around *Gaia* DR4 606064303438971713920 / HD 120056 has $P = 324.5 \pm 2.5$ d, $e = 0.3 \pm 0.1$, $i = 92 \pm 10$ deg, $a_0 = 83 \pm 11$ $\mu$as and $M_c = 10 \pm 1$ $\mathcal{M}_J$. Kervella et al. (2022) report a PMA value at the *Gaia* DR3 epoch of moderate significance ($SNR = 7$), but at $a \sim 1$ au the detected companion cannot be the responsible for the astrometric acceleration. The primary is a $G = 7.8$ mag, mildly evolved early G-type star at $d = 96$ pc.

The companion around *Gaia* DR4 1289189723013472000 / HD 131724 has $P = 539 \pm 6$ d, and a lies on a circular orbit with $i = 83 \pm 7$ deg and $a_0 = 80 \pm 10$ $\mu$as. The derived mass is $M_c = 19 \pm 2$ $\mathcal{M}_J$. The primary is a $G = 6.9$ K-giant at $d = 185$ pc. Also in this case the entry in the Kervella et al. (2022) catalogue of astrometric acceleration indicates a significant PMA with $SNR \sim 9$, but the companion sensitivity for this source is well into the upper BD and M dwarf mass regime, so it is unlikely to be due to the object discovered by *Gaia*.

The companion around *Gaia* DR4 5245128209236783616 / HD 89703 has $P = 457 \pm 4$ d, $e = 0.52 \pm 0.06$, $i = 111 \pm 8$ deg and $a_0 = 116 \pm 15$ $\mu$as. The derived mass is $M_c = 16 \pm 2$ $\mathcal{M}_J$. HD 89703 is a another K-giant with $G = 7.6$ and $d = 139$ pc. In this case the PMA is not significant ($SNR = 2.7$), but the best mass sensitivity of the technique in the $3 - 10$ au range is around $\sim 10 - 15$ $\mathcal{M}_J$. The companion separation is shorter, at $\sim 1.3$ au, but future combined analyses might tell whether the PMA is indeed compatible with the *Gaia*-discovered companion. Fig. 17 the best-fit *Gaia*-only photocentric and RV orbital models for the newly discovered exoplanet around HD 89703.

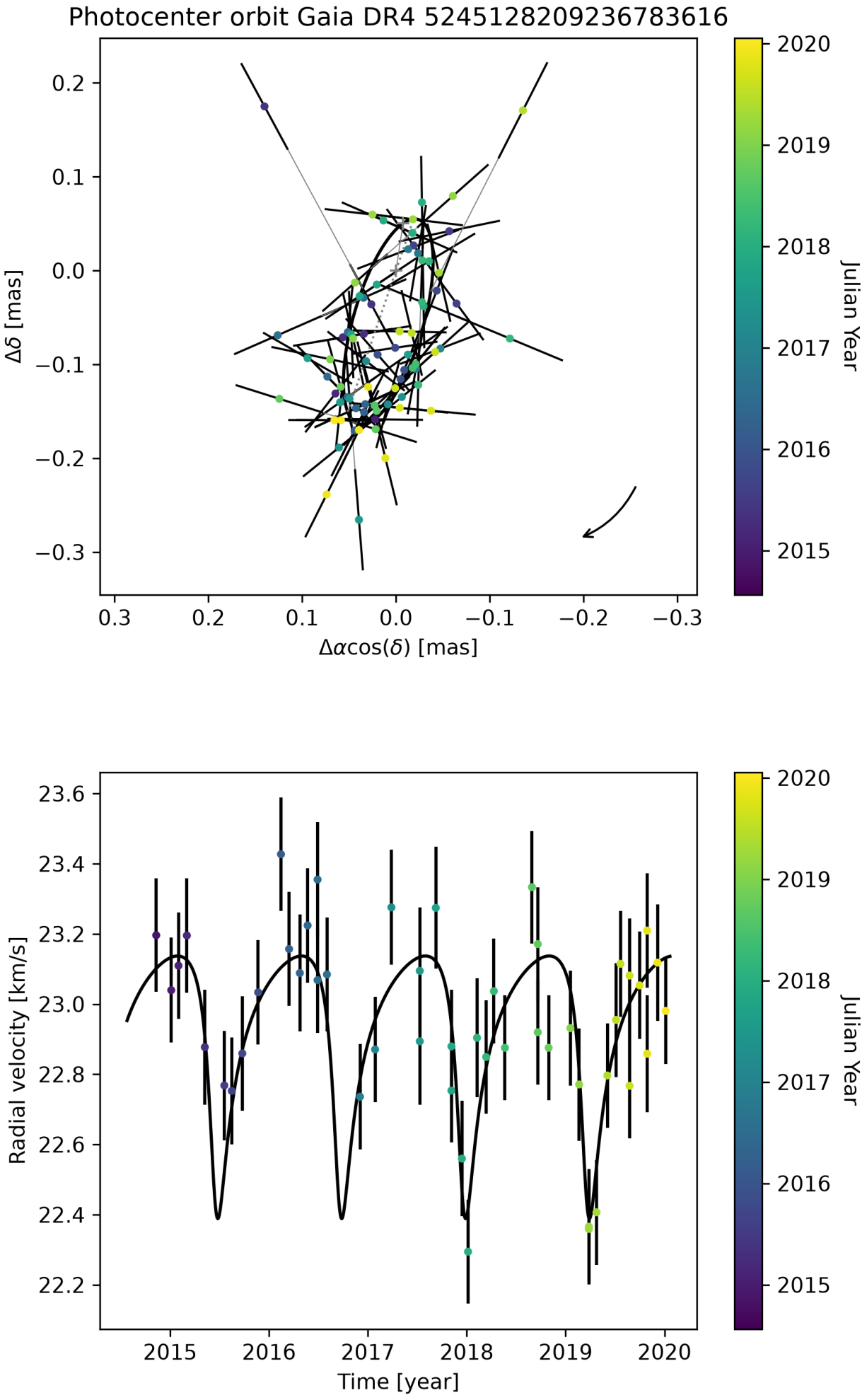

**Fig. 17.** Astrometric (top) and RV (bottom) orbital motion of HD 89703 (*Gaia* DR4 5245128209236783616) as fitted in the `AstroSpectroSB1` model. The black solid line shows the fitted orbital model, while coloured points indicate observational epoch astrometry, colour-coded by epoch time, and black bars represent measurement errors.

Finally, *Gaia* DR4 5464191469967685504 / HD 85801 is orbited by a $M_c = 24 \pm 6$ $\mathcal{M}_J$ companion with $P = 1612 \pm 50$ d, $e = 0.6 \pm 0.1$, $i = 79 \pm 4$ deg and $a_0 = 244 \pm 17$ $\mu$as. HD 85801 is a bright ($G = 9.0$ mag) red giant lying at $d = 446$ pc, and it has not been observed by Hipparcos, therefore no PMA information is available. It must be noted that the original NSS spectroscopic solution leading to the `AstroSpectroSB1` combination is a `TrendSB1`, indicative of the presence of an additional long-period companion.

Appendix D contains illustrative examples of the best-fit *Gaia*-only photocentric and RV orbital models for the known planets 70 Vir b (Fig. D.11) and HD 178911 B b (Fig. D.10).

### 6.2. Comparison with DR3 astrometric candidates

Of the 57 DR3 astrometric candidates that do not correspond to known or confirmed planets or were found to be spurious, 25 have been proven to be astrophysical false positive belonging to the classes of single- and double-line spectroscopic binaries, directly imaged and speckle-imaging binaries (Latham et al. 2002; Horch et al. 2020; Bonavita et al. 2022; Holl et al. 2023b; Marcussen & Albrecht 2023; Sahlmann & Gómez 2025; Stefánsson et al. 2025). The DR4 orbits for this sample have $P$ in typically very good agreement with the DR3 solutions, except for Gaia-ASOI-005 and Gaia-ASOI-013 (DR4 values of $\sim$ 3800 d and $\sim$ 2000 instead of $\sim$ 1000 d and $\sim$ 780 d for the DR3 orbits, respectively). For Gaia-ASOI-041 an `OrbitalAlternativeJerk` solution is obtained, indicating possible higher system multiplicity. The median value of $\mathcal{P}_{\mathrm{exo}} = 0.07$, with maximum probability of 0.45, as a corroboration of the metric robustness in identifying low-probability systems indeed corresponding to binaries with flux ratio similar to the mass ratio. In this lot, Gaia-ASOI-005 and Gaia-ASOI-006 are further characterized in DR4 with `AstroSpectroSB1` and `AstroSpectroSB2` solutions respectively, allowing to obtain true companion masses of $\sim 0.22\ \mathrm{M}_\odot$ and $\sim 0.87\ \mathrm{M}_\odot$, respectively, corresponding to $q \simeq 0.3$ and $q \simeq 1$.

For the remaining 32 ASOIs from DR3 yet to be confirmed, the DR4 solutions have matching periods with the DR3 estimates, except for Gaia-ASOI-049 ($\sim$ 1800 d in DR4 as opposed to $\sim$ 800 d in DR3), Gaia-ASOI-018 and Gaia-ASOI-058 (both with DR4 `nss_acceleration_astro` solutions). For Gaia-ASOI-002 and Gaia-ASOI-017 `OrbitalAlternativeJerk` and `OrbitalAlternativeAcceleration` solutions are obtained, respectively, also in this case indicating the possible presence of additional, long-period objects in the systems. None of the candidates in this sample has $\mathcal{P}_{\mathrm{exo}} > 0.5$, although this does not imply they are only false positives. For example, Gaia-ASOI-047/Gaia-4 has $\mathcal{P}_{\mathrm{exo}} = 0.38$, and the status of the single-lined sources Gaia-ASOI-002, Gaia-ASOI-016, Gaia-ASOI-030, Gaia-ASOI-049 and Gaia-ASOI-050 (with $\mathcal{P}_{\mathrm{exo}}$ in the range $0.01 - 1.0$), with insufficient RV observations to claim orbit confirmations, has yet to be determined (Winn 2022; Marcussen & Albrecht 2023; Stefánsson et al. 2025). It should also be noted that in the two cases of Gaia-ASOI-002 and Gaia-ASOI-042 the value of `flux_ratio_upper`=0.0 indicates that the companion should really be dark, just as in the cases of the confirmed and known exoplanets Gaia-ASOI-047/Gaia-4, Gaia-ASOI-071/HD 81040, and Gaia-ASOI-069/BD-17 63.

### 6.3. Exoplanet candidates in PMA catalogues

As mentioned in the introduction, the PMA technique, in combination with RV and/or imaging data, has allowed to obtained improved orbital characterization and true mass determination for a significant number of exoplanets. As an illustration of the possible future detailed explorations of the DR4 astrometric data for accelerating stars, we cross-matched the catalogue of astrometric accelerations of Kervella et al. (2022) to the samples of TBO and MAO astrometric candidates. As a result we obtained 330 TBO and 48 MAO candidates (including 71 and 13 known RV planets, respectively) around bright stars with a PMA value.

The three left panels of Fig. 18 show the estimated $M_c$ value based on the *Gaia* TBO solutions vs. the companion mass $M_c$ responsible for the observed PMA effect assuming a 3 au orbit (close to the typical separation of this TBO sub-sample), colour-coded by the value of the derived linear semi-major axis $a$ of the TBO solutions, by the signal-to-noise ratio SNR of the PMA, and by the difference between the two mass values expressed in terms of number of standard deviation $n-\sigma$. For 20%, 38%, and 51% of the sample the mass difference does not exceed $1-\sigma$, $2-\sigma$, and $3-\sigma$, respectively. These are systems for which the derived $a$ is typically around $2.4 - 2.6$ au, with typical values of SNR in the range $2.0 - 2.6$, expected to be low if the companions are truly of planetary mass.

These could be considered candidates that are statistically validated based on the good agreement with the PMA sensitivity constraints, pending full confirmation based on combined orbital fits to PMA+Gaia DR4 time-series astrometry. Corroboration in this sense comes from the subset of known RV planets in the sample: Fig. 18 shows with magenta-coloured star symbols 24 known companions with $M_c < 30\ \mathcal{M}_{\mathrm{J}}$, $a > 2$ au, SNR of the PMA $\lesssim 10$ and $\leq 2\sigma$ mass difference from the PMA sensitivity estimate at 3 au. A total of 88 systems fulfils these conditions, including 48 new candidates.

Further inspection of the three left panels of Figure 18 shows two other broad regimes worth discussing. Below the 1:1 curve, the set of TBO candidates with much larger $M_c$ than the sensitivity threshold at 3 au from the PMA tend to have $a < 2$ au, entering a regime in which the PMA technique loses sensitivity due to a well-known smearing effect (see Kervella et al. 2019 for details). A significant mass difference in the face of SNR of the PMA of order unity might then imply that the candidate is marginally or not at all detected by the latter technique. In this regime we find twelve known RV planets, and for all but one in fact no attempt has been made to combine RV and PMA, the one exception being HD 213240 b (Santos et al. 2001), with the largest orbital separation of the sample ($a = 1.94$ au), for which Xiao et al. (2023) obtain $M_c = 5.2 \pm 1.0\ \mathcal{M}_{\mathrm{J}}$, in excellent agreement with the *Gaia* solution with $M_c = 4.7 \pm 0.2\ \mathcal{M}_{\mathrm{J}}$.

At the opposite side of the 1:1 relation we find a cluster of 21 candidates with $a > 2.5$ au and large mass discrepancies ($> 5\sigma$) despite high values of SNR of the PMA ($> 10$). In such cases the PMA mass sensitivity threshold at 3 au is always much higher (ranging between $\sim 40\ \mathcal{M}_{\mathrm{J}}$ and $\sim 900\ \mathcal{M}_{\mathrm{J}}$) than the derived companion mass from the *Gaia* orbital solution (ranging between $\sim 2\ \mathcal{M}_{\mathrm{J}}$ and $\sim 30\ \mathcal{M}_{\mathrm{J}}$). The DR3 RUWE statistics for this sample is in the range $0.80 - 1.40$, rising slightly but systematically for all systems to the DR4 range $1.05 - 3.31$. The candidates all have $\mathcal{P}_{\mathrm{exo}}$ in the range $0.2 - 1.0$, about 35% of them having only a $\mathcal{P}_{\mathrm{low}} > 0.5$ estimate. One possibility is that the companion seen in *Gaia* DR4 astrometry is not the one inferred by the PMA, therefore they would be systems with a massive planet and distant low-mass stellar companions. Alternatively, the *Gaia* orbit might be significantly underestimating the true orbital period, so that this sample would be composed of truly binary systems only. Detailed combinations of *Gaia* DR4 and PMA time-series astrometry and PMA data might be telling.

When it comes to comparing MAO solutions with existing PMA values (right panels of Figure 18), we first note that 13 multiple solutions discussed in Section 5.1 appear in the plot, with SNR of the PMA in the range $4 - 16$, the missing source being GJ 317 that was not observed by Hipparcos. With three exceptions, the mass difference never exceeds the $2\sigma$ level. Combined RV+astrometry fits carried out for GJ 676 Ab (Sahlmann et al. 2016; Feng et al. 2022), HD 164604 b (Xiao et al. 2026a), HD 111232 b (Feng et al. 2022; Xiao et al. 2023) and HD 128717 b/Gaia-6 b (Pinamonti & et al. 2026) confirm that the inner companions detected by *Gaia* are responsible at least in part for the observed PMA effect: the longer-period companions around HD 164604, GJ 676 A and HD 111232, fitted as astrometric accelerations in the MAO solutions, have also received improved orbital and mass constraints based on the above combined analyses, while we have already mentioned in Section 5.1 that the MAO solution fitted for Gaia-6 b is incorrect.

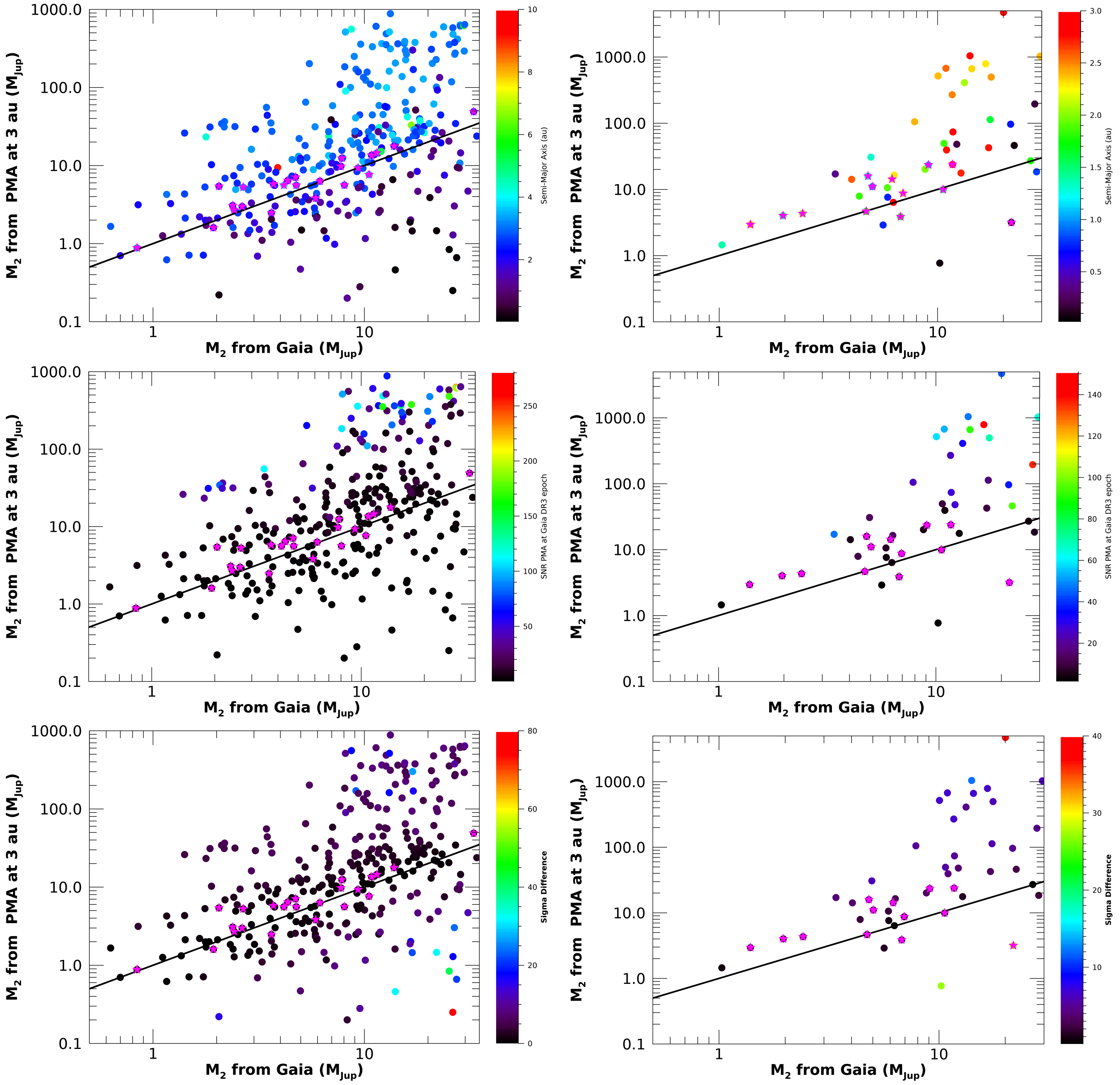

**Fig. 18.** Left: derived companion mass from *Gaia* vs. mass of the companion assuming a 3 au orbit for TBO astrometric candidates in the Hipparcos-Gaia catalogue of astrometric accelerations of Kervella et al. (2022). The plots are colour-coded by the value of the linear semi-major axis (top), SNR of the PMA (center), and $n - \sigma$ difference between the two mass values. Right: the same, for the sample of 35 MAO astrometric candidates. In both set of plots the black solid line corresponds to the 1:1 relation. Star symbols in magenta colour identify in all panels known exoplanets with masses and orbital separations in close agreement with the inference from PMA (see text for details).

No attempts have yet been published to use the PMA technique to further characterize the inner companions detected by *Gaia* in the HD 65216, HD 181433, HD 141399, HD 13908 and HIP 5763 systems. For the last system, we note again that the MAO solution is doubtful based on available RV data (see Section 5.1), however the PMA has SNR$\sim 4$, which warrants further investigations. As for the three systems with larger mass differences, in the case of $\varepsilon$ Ind A ($\sim 24\sigma$ difference) we have already noted the inner Keplerian in the *Gaia* solution is spurious. For HR 8799 ($\sim 2.5\sigma$ difference) combined fits presented by Brandt (2021) and Zurlo et al. (2022) point to the PMA effect with modest SNR ($\sim 5$) being entirely due to the combined gravitational pull by the four outer companions, therefore the new candidate at $a \sim 1.4$ au uncovered by *Gaia* should not contribute significantly, a conclusion also reached recently by Lagrange et al. (2026). Similarly, in the HD 113337 system only the outer companion HD 113337 c (seen as an acceleration in the *Gaia* MAO solution) has been modelled with the PMA technique (Xuan et al. 2020; Feng et al. 2022), therefore HD 113337 b is likely not contributing to the PMA signal, which explains the $\sim 3\sigma$-level mass discrepancy.

The evidence provided by the known RV exoplanet systems allows us to infer that the typically elevated value of SNR for the PMA ($\sim 13$, as opposed to a median of 3.3 for the cross-matched TBO candidates) for the sample of MAO candidates could possibly be due in part to the inner companion modelled with a Keplerian orbit, but more likely correspond to the effect due to a long-period substellar or stellar companion in the system, captured by acceleration terms in the *Gaia* MAO solutions. As an illustrative example, of the 17 MAO candidates with a PMA SNR$> 20$, four already received either `Acceleration7` (HD 150436, HD 202686, and HD 205738) or `Acceleration9` (CD–45 12035) solutions in DR3, while for two others (GJ 5361 and HD 148653) `ResolvedPairAcceleration` solutions in DR4 identify the outer companions at $\sim 2.4$ arcsec and $\sim 1.6$ arcsec, respectively. In addition, for HD 7951, HD 58551, HD 150436, CD–45 12035, HD 166149 there are long-period `Orbital` and `OrbitalPoorlyConstrained` solutions in the DR4 archive, while BD+16 4316 is a known astrometric binary with accelerating proper motion in Hipparcos (Makarov & Kaplan 2005). Finally, for HD 58551 an SB1 solution is also reported, with $P = 461$ d and $K = 0.7$ km s$^{-1}$, implying $M_c \sin i \sim 20\ \mathcal{M}_J$ in sharp contrast with the Keplerian orbit from the MAO solution. Future detailed analyses will allow to distinguish between the scenarios in which the MAO solutions correctly identify the presence of the inner planetary companion and those in which the inner orbit is spurious and only the outer substellar/stellar companion is present.

### 6.4. Exoplanet candidates in the GaiaPMEX catalogue

We cross-matched the catalogue of TBO and MAO candidates with the GaiaPMEX catalogue of substellar companion candidates (Kiefer et al. 2025), which contains 9 698 sources that have a likely companion with $M_c < 13.5\ \mathcal{M}_J$ and $a \sim 1 - 3$ au, identified based on the significance of the magnitude of the astrometric signal inferred from the DR3 RUWE values.

Overall, 100 TBO candidates and 13 MAO candidates are present in the GaiaPMEX catalogue. The sample includes 9 known exoplanets, and the DR4 RUWE statistics is typically slightly elevated with respect to the DR3 value (medians of 1.37 and 1.30, respectively), which is reassuring (see discussion in Appendix B). We plot in the two panels of Fig. 19 the $M_c$ and $a$ values for the TBO and MAO candidates in comparison with the expected values from the GaiaPMEX catalogue. Overall, the agreement is reasonable. The ranges of orbital separation and mass for the companions are wider for the TBO and MAO candidates, which is entirely expected given the intrinsic $M_c - a$ degeneracy for the inferences in the GaiaPMEX catalogue. For example, the $\mathcal{P}_{\rm exo} = 1.0$ candidates span the $1 \lesssim a \lesssim 3$ au range while they are expected to be clustered around 2 au, although the range of masses broadly overlaps in the two catalogues. A handful of TBO and MAO solutions correspond to companions with very short orbital periods, a possible indication that the results are spurious.

We conclude that the majority of the TBO and MAO candidates with a GaiaPMEX counterpart have properties approximately matching those predicted in the latter catalogue, which adds confidence in their bona-fide planetary nature, pending full-fledge confirmation via independent techniques.

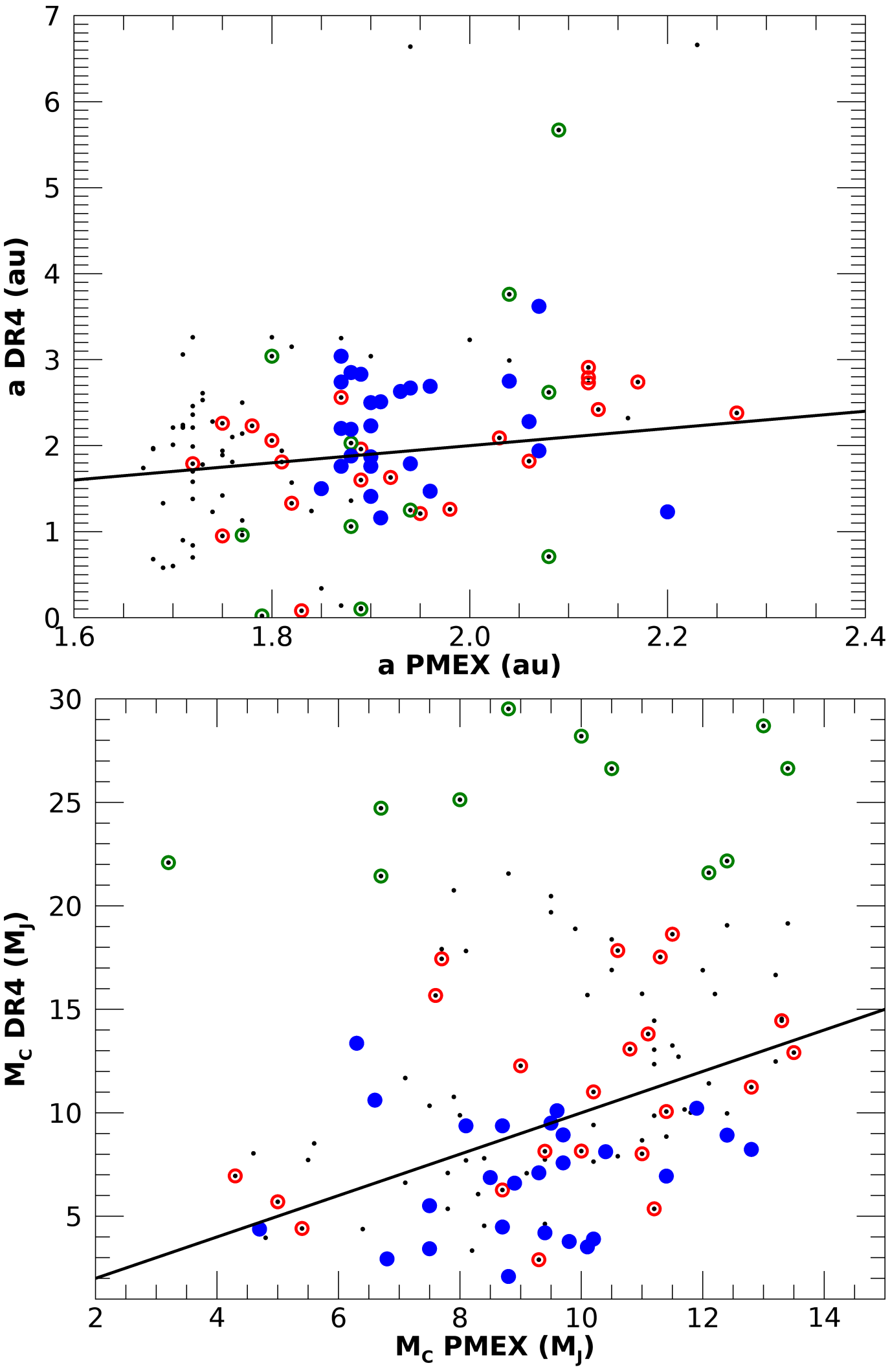

**Fig. 19.** Top:comparison between orbital separations for TBO and MAO candidates and the corresponding values for candidates cross-matched in the GaiaPMEX catalogue. Bottom: the same for companion masses. Symbols and colours as in Fig. 3. The solid black lines correspond to the 1:1 relation.

### 6.5. Exoplanet candidates in RV databases

As an illustration of the potential, and also of the challenges, for future studies that will systematically combine RVs and *Gaia* astrometric time-series, we have cross-matched our TBO and MAO catalogues with three public databases of precision RVs: the Keck/HIRES RV catalogue of Teklu et al. (2025), the HARPS RV database of Perdelwitz et al. (2024) and the CARMENES GTO data release 1 RV catalogue of Ribas et al. (2023). In the Keck/HIRES database we cross-matched 36 sources, 9 of which not corresponding to known planet hosts to our knowledge. In the HARPS RV catalogue we cross-matched a total of 67 sources, 21 of which not known to host planets. In the CARMENES GTO DR1 catalogue we cross-matched six sources, four of which without reported planet discoveries. We discuss in turn the outcome of our validation checks.

#### 6.5.1. Validation with HIRES RVs

The bright, evolved mid-F star 20 Ari hosts a TBO candidate with $\sim 11\ \mathcal{M}_J$ and $P \sim 1850$ d, with inferred $K \sim 140$ m s$^{-1}$.

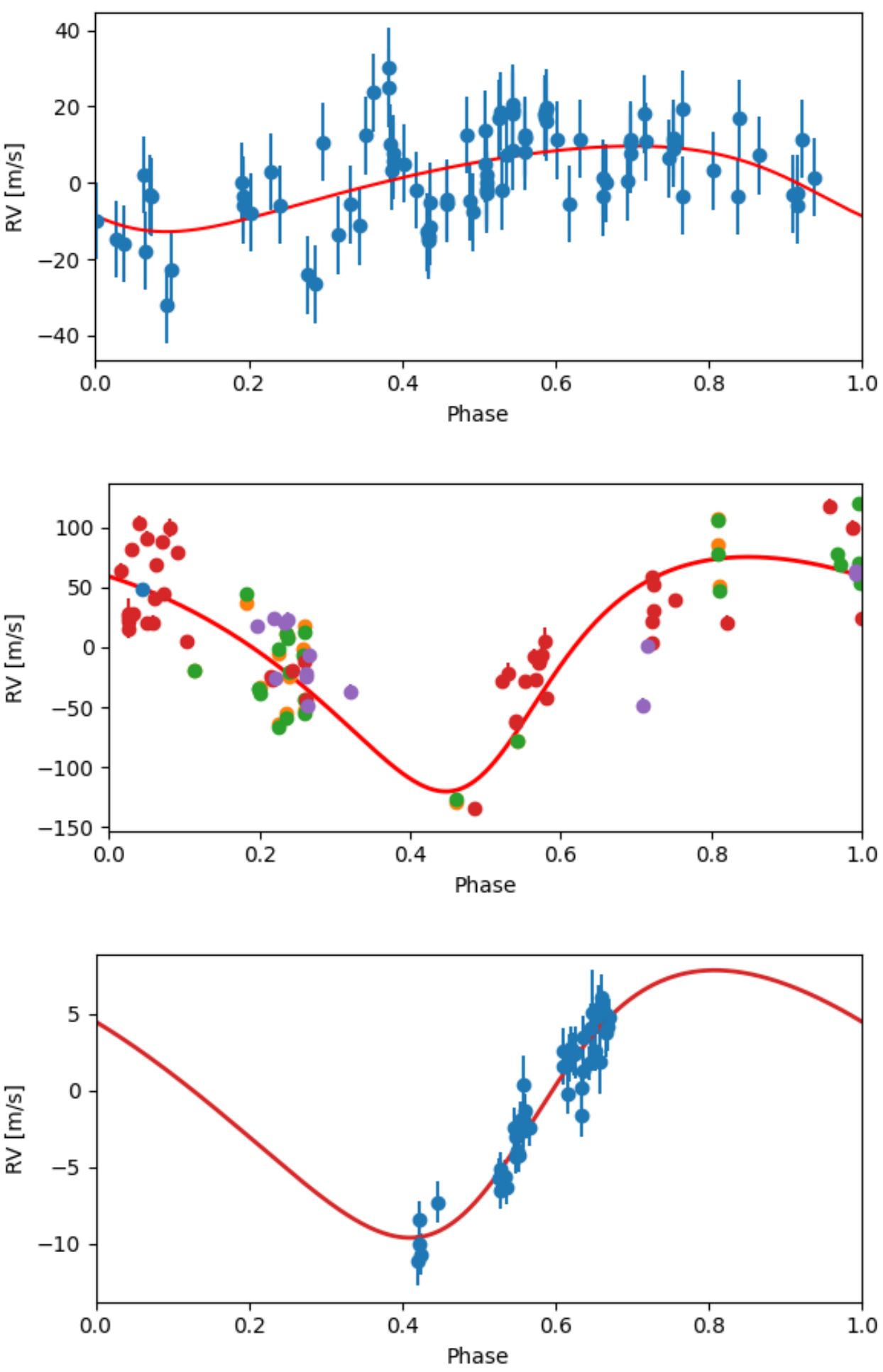

**Fig. 20.** Top: phase-folded RV curve for the TBO candidate around $\sigma^1$ CrB, after removal of the long-term trend due to the stellar companion $\sigma^2$ CrB. An uncorrelated RV jitter of 10.6 m s$^{-1}$ has been added in quadrature to the formal uncertainties of the data. Center: phase folded RV plot for the TBO candidate orbiting HD 26736. Points with different colours correspond to public RVs obtained with different spectrographs. Bottom: phase folded RV plot for the TBO candidate orbiting HD 200297. In all plots the red solid line represents the best-fit orbital model.

With a baseline of only 157 d, the 25 public HIRES RVs exhibit a large scatter (rms of $\sim$ 48 m s$^{-1}$) and do not allow to make any clear inferences. In the DACE database there are also sparse SOPHIE and HARPS RVs that however do not improve our understanding.

The TBO candidate with $M_c \sim 14$ $\mathcal{M}_J$ and $P = 1.7$ d around the M0 dwarf G 85-52 is likely spurious: the 45 HIRES RVs collected over more than 18 years have an rms below 5 m s$^{-1}$. Sparse, public RV times-series gathered with CARMENES (GTO) and SOPHIE further corroborate this notion.

The $V = 6.4$ mag G dwarf $\sigma^1$ CrB is one of the components of the notable quintuple stellar system $\sigma$ CrB. The MAO solution for this source includes a candidate companion with $M_c = 1.1$ $\mathcal{M}_J$ and $P = 932$ d (inferred $K \sim 15$ m s$^{-1}$), with the acceleration terms capturing the orbital effect due to the primary of the star system, $\sigma^2$ CrB. The HIRES time-series is composed of 105 RVs spanning over 22 years clearly reveals the long-term drift due to the binary motion (the main binary period is 736 yr). A GLS (Zechmeister & Kürster 2009) periodogram analysis on the RV residuals after removing the linear trend shows power at the approximate period of the astrometric candidate. We then performed an orbital fit to the original time-series including a Keplerian and the trend. The RV signal of the inner companion is successfully modelled with $K = 11 \pm 2$ m s$^{-1}$, $P = 952 \pm 9$ d, and $e = 0.22 \pm 0.15$ (see top panel of Fig. 20), in excellent agreement with the *Gaia* solution, and therefore validating the candidate.

The G dwarf HD 26736 hosts a candidate with $M_c = 3.6$ $\mathcal{M}_J$ and $P = 1320$ d, with inferred $K \sim 75$ m s$^{-1}$. The sparse HIRES RV time-series spans almost 16 years, with peak-to-peak variation of $\sim$ 240 m s$^{-1}$ and rms of $\sim$ 62 m s$^{-1}$. The GLS analysis shows a dominant signal with $P \sim 1460$ d and $K \sim 84$ m s$^{-1}$. We used DACE to perform a fit to the available HIRES data supplemented by HARPS and SOPHIE RVs using the *Gaia* orbital elements as priors, obtaining $K = 98 \pm 1$ m s$^{-1}$, $P = 1446 \pm 2$ d, and $e = 0.28 \pm 0.01$ (see central panel of Fig. 20), in good agreement with the *Gaia* solution, and therefore validating the candidate.

For the G dwarf HD 19522 an `OrbitalAlternativeJerk` solution identifies a candidate with $P = 1214$ d and $M_c = 10.9$ $\mathcal{M}_J$, implying $K \sim 180$ m s$^{-1}$. The sparse HIRES data covers about one orbital cycle of the candidate, showing a strong, curved RV trend of $\sim$ 100 m s$^{-1}$ yr$^{-1}$. The residuals after removal of a quadratic trend have an rms of $\sim$ 5 m s$^{-1}$, indicating that the orbit of the inner companion is likely spurious. A combined RV+astrometry fit will be telling.

The candidate around the evolved K-type star HD 40397 has $P \sim 1600$ d, $e = 0.7$, and $M_c = 1.9$ $\mathcal{M}_J$. There is a clear long-term drift in HIRES, APF and HARPS public RV datasets, which might hint at a possibly spurious short-period in astrometry (no acceleration fitted). A combined fit should refine the understanding of this system.

The nearby K dwarf HD 13579 hosts a candidate with $P \sim 2000$ d and $M_c \sim 1.1$ $\mathcal{M}_J$, with expected $K \sim 21$ m s$^{-1}$. The sparse public HIRES dataset over $\sim$ 5000 days has peak-to-peak RV variations compatible with the inferred amplitude from the *Gaia* solution, but no clear solution in agreement with the astrometry priors could be onbtained.

Similar conclusions are drawn by the comparison of public HIRES RVs with the solution for the candidate around HD 180161: the sparse RV data show scatter with peak-to-peak amplitude compatible with the expected amplitude of 11 m s$^{-1}$, but a fit using priors from astrometry was inconclusive, with the presence of short-term RV variability complicating the interpretation.

HD 52711: The $P \sim 1$ d solution for HD 52711 is effectively spurious, as high-cadence, multi-instrument public RV data over $> 10\,000$ days have rms of 5 m s$^{-1}$). The HIRES dense time-series shows a clear long-term trend, so it is conceivable the astrometric solution converged to a short-period alias. The cases of the very short-period candidates around HD 52711 and G 85-52 are possibly illustrative of the significant contamination by spurious orbits for $P < 10$ days shown by Sahlmann et al. (2026a) based on the $\cos i$ distribution analysis of short-period TBO solutions obtained by the 'exoplanet pipeline'.

### 6.5.2. Validation with HARPS RVs

The HARPS RV catalogue of Perdelwitz et al. (2024), besides the data discussed above for 20 Ari, HD 40397, and HD 26736, contains very few RVs, typically of order unity, for eight sources with TBO candidates, i.e. HD 86551, BD+12 168A, HD 285837, HD 208573, TYC 7752-648-1, HD 41255, 81 Tau, and HD 15394. No conclusion can therefore be drawn for this subset. It should also be noted that 81 Tau is a suspected spectroscopic binary, but no period estimate is provided in the literature (TBC!), and with a low SNR of the PMA it is one of the candidates with a period and mass potentially compatible with the observed Hipparcos-Gaia astrometric acceleration.

There are sparse RV datasets for the four early-type A stars HD 50445, HD 112934, V* EX Eri (= HD 30422; Sect. 10.3, Fig. 43), V* WZ Scl (the latter two are known $\delta$ Scuti variables) with RV variations of typically several km $s^{-1}$, much larger than the inferred RV signals due to the TBO candidates identified by Gaia. In such cases independent confirmation will be very challenging.

The late G dwarf HD 59648 (DR3 5493588665684618752, DR4 5493588665685635584) hosts a candidate with $M_c \sim 17$ $\mathcal{M}_\mathrm{J}$ and $P \sim 76$ d, with inferred $K \sim 900$ m $s^{-1}$. The extensive HARPS time-series is composed of 168 binned RVs spanning about 15 years. The rms of the data is 1.3 m $s^{-1}$, with no hint of periodicity at the period of the *Gaia* solution. We therefore conclude this short-period orbit is spurious for reasons to be understood.

The candidate around the K dwarf HD 223340 has $M_c \sim 2$ $\mathcal{M}_\mathrm{J}$ and $P \sim 1760$ d, with inferred $K \sim 30$ m $s^{-1}$. The 15 RVs available from HARPS span less than half the period, with an rms of $\sim 8$ m $s^{-1}$. An attempt at fitting the data using priors from the *Gaia* solution was unsuccessful. It must be noted that HD 223340 is a young star ($t \sim 150$ Myr, Grandjean et al. 2021, so the intrinsic stellar RV jitter might prevent to draw definitive conclusions based on their sparseness and incomplete phase coverage.

The candidate orbiting the G dwarf HD 200297 has $M_c = 1.4$ $\mathcal{M}_\mathrm{J}$ and $P \sim 1630$ d, with inferred $K \sim 25$ m $s^{-1}$. The Perdelwitz et al. (2024) HARPS RV catalogue contains only a handful of data points, but the DACE database encompasses 46 RV measurements over 412 days. A clear long-term drift is seen in the data, with a peak-to-peak variation of $\sim 16$ m $s^{-1}$. Also in this case we used DACE to perform a fit to the available HARPS RV data using the *Gaia* orbital elements as priors, obtaining $K = 9 \pm 2$ m $s^{-1}$, $P = 1651 \pm 282$ d, and $e = 0.19 \pm 0.13$ (see bottom panel of Fig. 20), in good agreement with the *Gaia* solution, and therefore validating the candidate.

The `OrbitalAlternativeAcceleration` solution for HD 67578 implies the presence of a candidate with $P \sim 28$ d and $M_c \sim 28$ $\mathcal{M}_\mathrm{J}$. The public HARPS RVs cover > 3 000 days and show a clear curvature, that can be fitted with a companion with $P > 4\,000$ d and $K \sim 1$ km $s^{-1}$. The rms of the residuals is $\sim 12$ m $s^{-1}$ and there is no evidence of a massive, short-period companion. We conclude the inner orbit is spurious.

The comparison with public RVs of the two candidates orbiting the nearby stars $\beta$ Hyi and HD 76151 is detailed in Section 10.1.

#### 6.5.3. Validation with CARMENES RVs

The CARMENES GTO RVs for G 85-52 were discussed above. As for the remaining three candidates, the public archive accessible at `http://carmenes.cab.inta-csic.es/gto/jsp/dr1Public.jsp` contains 25 spectra for 2MASS J05082729-2101444, which hosts a candidate with $M_c \sim 5$ $\mathcal{M}_\mathrm{J}$ and $P \sim 780$ d, with inferred $K \sim 300$ m $s^{-1}$, but the extracted RV time-series is not available.

The M4 dwarf LP 768-113 hosts a candidate with $M_c \sim 0.30$ $\mathcal{M}_\mathrm{J}$ and $P = 1635$ d, with inferred $K \sim 14$ m $s^{-1}$. The 28 sparse CARMENES GTO RVs span 1523 days, and have an rms of $\sim 12$ m $s^{-1}$. The available detection map indicates only marginal sensitivity to a companion with the period and mass of the *Gaia* candidate. A fit using as priors the *Gaia* orbital elements returns $P \sim 1490$ d, and $K \sim 40$ m $s^{-1}$, implying a companion mass a factor of 2 larger than that found by *Gaia* astrometry, but given the gaps in phase coverage we deem it overall compatible with the *Gaia* orbit.

The low-significance (3.4), long-period ($P \sim 2000$ d) orbit obtained for the late M dwarf LP 368-128 ($d = 6.3$ pc) implies a companion of $M_c \sim 0.1$ $\mathcal{M}_\mathrm{J}$, the lowest-mass TBO candidate found. There are 25 CARMENES GTO RVs spanning 1793 days. However, the star is a fast rotator with $v \sin i \simeq 15$ km $s^{-1}$ (Reiners et al. 2018) and $P_\mathrm{rot} = 0.43$ d (Pass et al. 2023). The RV time-series has an rms of $\sim 35$ m $s^{-1}$ and typical internal errors of 20 m $s^{-1}$, making the independent confirmation of this candidate a challenging task.

## 7. Astrometry: validation with the use of external (RV) data

As a first performance verification test of *Gaia* DR4 astrometry in detecting signals in the planetary mass regime, we obtained a small number of ground-based high-resolution spectra with the twin goal of validating the nature of the companion for a representative sample (a few tens) of systems with TBO candidates encompassing the full range of computed exoplanet probabilities. For 19 TBO candidates we obtained multiple-epoch RVs showing variations in good agreement with the periods (in the range $\sim 200$ d and $\sim 1800$ d) and with the expected $K$-values (between $\sim 30$ m $s^{-1}$ and $\sim 300$ m $s^{-1}$) from the *Gaia* orbits. For an additional 16 TBO candidates we gathered a single spectrum that allowed to confirm the twin-binary scenario or to rule out the presence of a double-lined binary for a mixture a systems with low and high $\mathcal{P}_\mathrm{exo}$. The results are reported in detail in Appendix A.

As a second verification test of *Gaia* performance with astrometric data for exoplanetary science, we retrieved from the NASA Exoplanet Archive all RV-detected planets with orbital period $P > 100$ d and minimum mass $M_c \sin i > 0.1$ $M_\mathrm{Jup}$, supplemented by a few notable systems such as GJ 876 and Proxima Centauri. Full details of the sample selection criteria are given in Pinamonti & et al. (2026), where the NSS pipeline element that carried out orbital fits to this sample using prior information from spectroscopic orbital solutions available in the literature is described. In total, the selection comprises 671 planets in 572 systems. The full sample and a chosen subset were analysed with a double strategy that exploits the availability of external RV data: 1) orbital fits of *Gaia* astrometry using the spectroscopic orbital elements as priors; 2) *Gaia* astrometry + RV combined fits.

### *7.1. RvConstrained analysis*

As part of the *Gaia* DR4 pipeline processing, the *Gaia* astrometric time series of these known systems were analysed using a Markov Chain Monte Carlo (MCMC) algorithm fitting an orbital model initialized with Gaussian priors derived from the known orbital parameters of the planetary companions. The RvConstrained MCMC algorithm is described in detail in Pinamonti & et al. (2026). Five systems in the sample (7 CMa Luque et al. (2019), HD 196067 Marmier et al. (2013), HD 220842 Hébrard et al. (2016), Kepler-93 Marcy et al. (2014), and gam Psc Teng et al. (2022)) were excluded from this step because insufficient astrometric data were retained after the filtering, outlier rejection, and combination procedure described in Sahlmann et al. (2026a), while three systems (GJ 508.2 Morales et al. (2025), HIP 63242 Jones et al. (2013), and Kepler-97 Marcy et al. (2014)) were removed since the orbital parameters had only lower limits, which didn't allow for constraints to be used, as discussed in Pinamonti & et al. (2026). The final sample of analysed systems contained 662 planets around 564 stars. For the RvConstrained analysis, four distinct models were tested for each star:

1. single-companion orbital model (`OrbitalAlternativeExtRvConstrained`);
2. single companion plus linear acceleration (`OrbitalAlternativeAccelerationExtRvConstrained`);
3. single companion plus quadratic acceleration/jerk (`OrbitalAlternativeJerkExtRvConstrained`);
4. two-companion orbital model (`OrbitalAlternativeMultipleExtRvConstrained`).

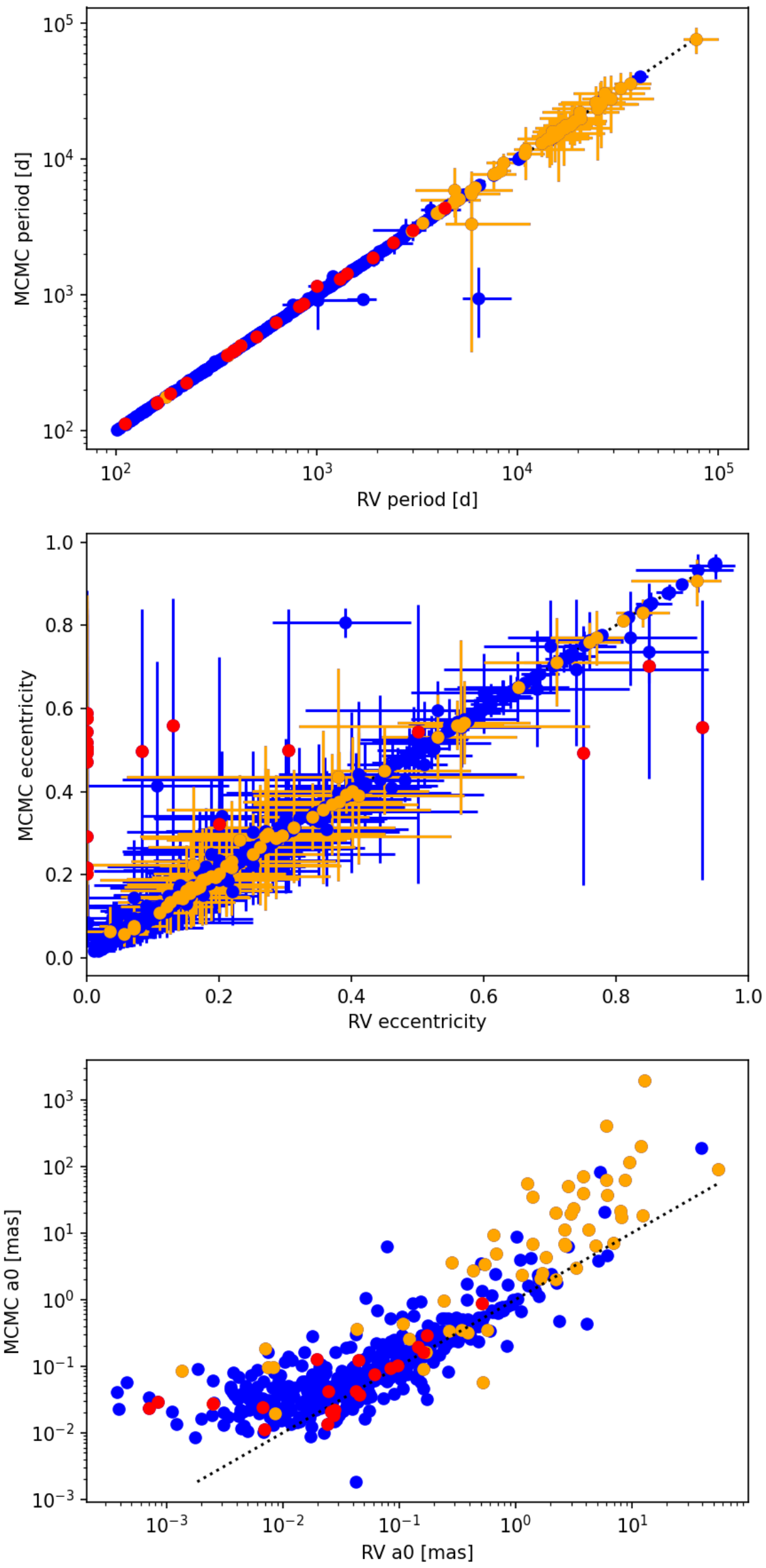

**Fig. 21.** Comparison of fitted orbital parameters from the `OrbitalAlternativeExtRvConstrained` model against known values from RV orbital solutions in the literature for the single-planet sample. *Top:* Orbital period $P$ in days. *Middle:* Orbital eccentricity $e$. *Bottom:* Photocentric semi-major axis $a_0$ in mas. The RV-derived quantity corresponds to the minimum or true value of the angular semi-major axis depending on availability of $M_c \sin i$ or $M_c$. In all panels, the black dotted line denotes the 1:1 identity relation. Filled blue circles depict the full set of evaluated systems, filled orange circles highlight systems with low significance, i.e. $a_0/\sigma_{a_0} < 3$, and filled red circles indicate solutions fitted without an eccentricity prior. Error bars represent asymmetric $1\sigma$ uncertainties.

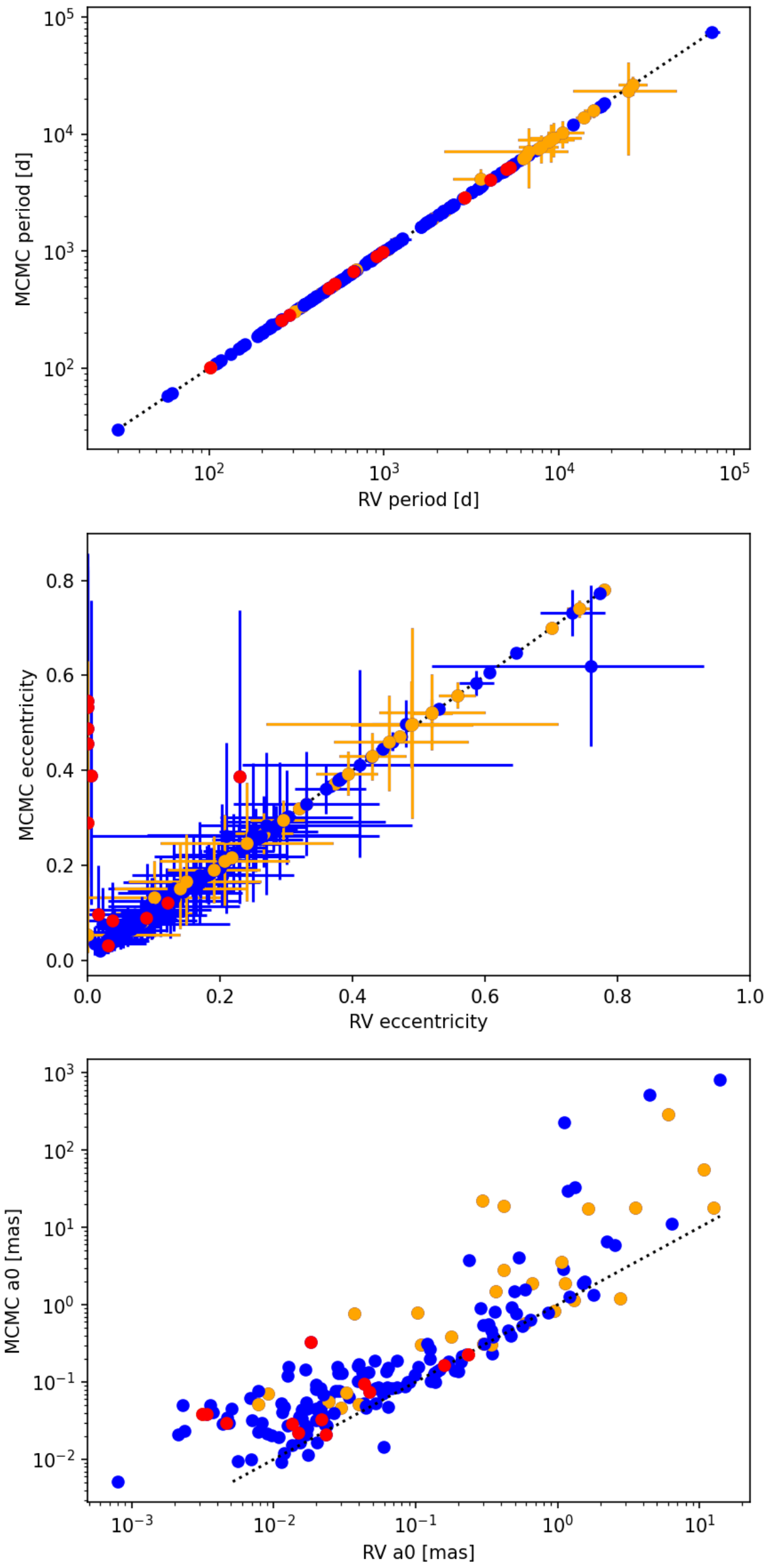

**Fig. 22.** Comparison of fitted orbital parameters from the `OrbitalAlternativeMultipleExtRvConstrained` model against known values from RV orbital solutions in the literature for the multi-planet sample. *Top:* Orbital period $P$ in days. *Middle:* Orbital eccentricity $e$. *Bottom:* Photocentric semi-major axis $a_0$ in mas. In all panels, the black dotted line denotes the 1:1 identity relation. LInes, symbols, colours and error bars as in Fig. 21.

The candidate models were evaluated and compared using the Bayesian Information Criterion (BIC; Schwarz

1978). For systems with a single known planet meeting the selection criteria, the results of the highest-ranking model alongside the simpler baseline models are listed in Table `RvConstrainedSingleSystems`. Systems hosting more than one known companion are presented in Table `RvConstrainedMultipleSystems`, where the two-companion model fit is always reported together with the overall highest-ranking model if different.

We show in Fig. 21 the comparison between the literature $P$, $e$ and $a_0$ values (the former two output of orbital fits, the latter computed using the $M_c \sin i$ value or the true $M_c$ estimate when available) and the corresponding quantities obtained in the `OrbitalAlternativeExtRvConstrained` solutions (475 in total). Overall, the agreement between literature and fitted values for $P$ and $e$ is excellent, particularly in the regime of significance $a_0/\sigma_{a_0} > 3$. In the top left panel of Fig. 21 a few systems have fractional period differences $> 20\%$. For HD 150706 b $P$ value is still compatible within the large uncertainties on both the RV and *Gaia* orbital solutions that cover less than half the periods. In the case of TOI-969 c, the phase coverage of the RV dataset is clearly sub-optimal, and the multi-instrument campaign introduces additional complexities in the interpretation of long-term RV trends when dealing with RV offsets from different spectrographs of variable precision. In this case the *Gaia* data appear to be decisive in that they cover two full orbit cycles, thereby improving the constraints on the orbital parameters of the outer non-transiting massive planet in the TOI-969 system. The much shorter period obtained for HD 80883 could be due to the fact that it was fitted by Feng et al. (2022) combining with PMA to a long period when only a linear RV trend spanning $\sim 500$ days was available. However, the $P$ value obtained in the `OrbitalAlternativeAccelerationExtRvConstrained` solution (reported in Table `RvConstrainedMultipleSystems`) for HD 80883 is much closer to that reported by Feng et al. (2022). It is therefore possible that the system hosts multiple long-period companions, a hypothesis that will be tested in future combined analyses of all available data.

In the central panel of Fig. 21 we note that in the case of no available priors on $e$ the fitted eccentricity is typically unconstrained. This is understood in that looking at the bottom panel of Fig. 21 we see that the angular orbit sizes are close to the 100 $\mu$as level, or below. One notable difference is seen for HD 75302 b: the fitted eccentricity of the *Gaia* orbit favours a much higher $e$ than the published value, even in the presence of a stringent prior. The difference is significant at the $3.6\sigma$ level, and likely stems from the fact that the publicly available RVs are not those used by Philipot et al. (2023), who detrended them noticing an important correlation with activity indices.

The bottom panel of Fig. 21 shows that the $a_0$ values from the *Gaia* solutions is typically equal or larger than that predicted from RV data (which is expected as the latter is primarily the minimum value of orbit size), with a median value of the ratio $a_0(MCMC)/a_0(RV) \simeq 1.7$. Two clear biases of the RvConstrained procedure are also apparent. First, for long-period, low-significance signals much larger fitted $a_0$ values are obtained (and corresponding inferred true masses, as reported in Table `RvConstrainedSingleSystems`, as an indication of the limited information content in the insufficient phase coverage of the orbits. The very large difference in $a_0$ (expected 78 $\mu$as, fitted 6.2 mas) for the planetary companion to $\nu$ Oct A is due to the fact that the systems selected from the NASA archive were not checked for close binary companions. The white dwarf companion to $\nu$ Oct A has $a \sim 2.6$ au (Ramm et al. 2016; Cheng et al. 2025), therefore it is the dominant signal both in RV and astrometry. The DR4 archive contains `Orbital` and `OrbitalAlternative` solutions for the binary companion. Second, in the low-amplitude limit of the signals ($a_0 < 50$ $\mu$as) the fitted $a_0$ values systematically align around a threshold of $\sim 30$ $\mu$as, which is representative of the per-transit systematic noise floor achievable by DR4 astrometry (see Fig. A.1 of Hernandez et al. (2026) for a CCD-level description and Fig. 6 of Sahlmann et al. (2026a) for a transit-level description based in the binned time-series astrometry). In such cases we cannot claim that the planetary signal is present in the *Gaia* data.

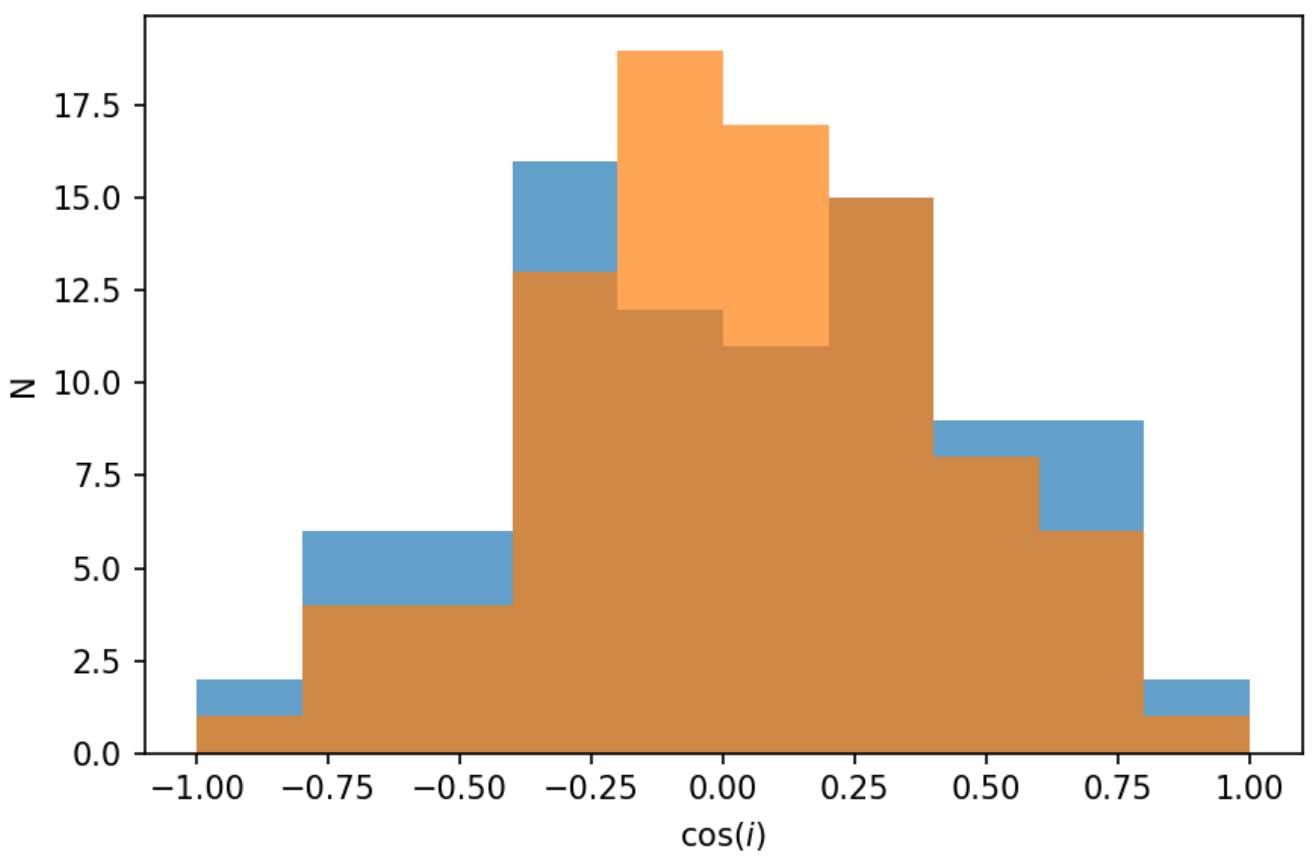

**Fig. 23.** Distribution of $\cos i$ of the inner (blue) and outer (orange) companions in the RvConstrained multiple systems

In a few cases the fitted astrometric signal is much smaller than the minimum $a_0$ expected. For HIP 65891 (Jones et al. 2015), this might point to a misinterpretation of the origin of the RV variations measured for the K-giant primary. Feng et al. (2022) and Piccinini et al. (2026) obtain PMA+RV solutions in close agreement with each other, but given the absence of significant astrometric acceleration, the orbital fit is completely driven by the RV dataset. Renewed RV monitoring for this system would be helpful. In the cases of the two long-period companions orbiting HIP 55057 and HD 97037 the discrepancy might arise from the fact that the formally precise period constraints from a combined PMA+RV fit (Feng et al. 2022) where the RV time-series only shows a linear trend might be underestimated.

The three panels of Fig. 22 show the same information of Fig. 21 but in the case of the two-Keplerian solutions OrbitalAlternativeMultipleExtRvConstrained (88 systems in total). The results closely reproduce all the trends and biases already discussed for the OrbitalAlternativeExtRvConstrained solutions. Notably, the $a_0$ value for HD 99706 c is over 4 times smaller than the predicted minimum from RVs. The two companions in the system, with periods of 841 d and 1278 d (Bryan et al. 2016; Luhn et al. 2019), are very close to the 3:2 mean-motion resonance, and this might introduce confusion in the astrometry.

For multiple systems it would be tempting to investigate the mutual inclination distribution. However, the combination of low amplitude signals for the inner companions (with a median fitted $a_0 \sim 70$ $\mu$as) and the often limited phase coverage of the outer companion orbits (median $P > 2000$ days) severely limits the usefulness of the analysis. Fig. 23 shows the inclination angle distributions for the two fitted components that clearly highlights biases towards edge-on configurations for the outer orbits and far from uniform $i$ distribution for the inner orbits. Unsurprisingly, the mutual inclination distribution (not shown) is completely random. In the limit of larger-amplitude signals the deter-mination of mutual inclinations is instead effective and informative, as shown for multiple stellar systems by Ségransan & et al. (2026) and in this work in Sections 7.3 and 10.2.4 for selected known multiple-planet systems and for a sample of circumbinary candidates with MAO solutions, respectively.

## 7.2. RvCombined analysis

To fully leverage the synergy between *Gaia* astrometry and ground-based spectroscopic observations, we developed the RvCombined framework. This numerical tool is not part of the official NSS pipeline, but it was specifically developed in `python` for the purpose of the illustrative analyses of this work.

Unlike the prior-constrained RvConstrained pipeline, RvCombined performs a direct, fully integrated MCMC joint fit of the *Gaia* astrometric time series simultaneously with multi-instrument radial velocity (RV) time series. This simultaneous approach fits a unified Keplerian orbital model to both datasets, naturally breaking the $M_c \sin i$ mass-inclination degeneracy and preventing biases that can arise from multi-step prior propagation. The joint model parameter space encompasses both global geometric/orbital properties and dataset-specific noise parameters. This includes for the astrometry, the five components of the Single-source model, $\Delta\alpha^*, \Delta\delta, \mu_{\alpha^*}, \mu_\delta$, and $\varpi$, and the seven orbital elements, $P$, $T_{\rm peri}$, $e$, $\omega$, $i$, $\Omega$, and $a_0$. The radial velocity model uses four of the orbital elements from the astrometric model, $P$, $T_{\rm peri}$, $e$, and $\omega$, while the semi-amplitude $K$ can be derived from the other parameters via the relation:

$$K = \frac{2\pi}{P} \frac{a_0 \sin i}{\varpi \sqrt{1 - e^2}}. \tag{2}$$

This direct coupling enforces physical consistency between the astrometric and RV modelling. To account for heterogeneity across $N_{\rm inst}$ distinct RV instruments and astrometric noise floor variations, the model also incorporates $2N_{\rm inst} + 1$ nuisance parameters: individual velocity offsets ($\gamma_j$) and instrumental jitter terms ($\sigma_{{\rm jit},j}$) added in quadrature to the velocity errors for each instrument $j$, alongside an astrometric jitter term ($\sigma_{\rm astro}$) added in quadrature to the *Gaia* epoch positional uncertainties. Parameter posterior sampling is executed using the affine-invariant ensemble sampler `emcee`, with convergence explicitly monitored via the integrated autocorrelation time $\tau$ (Foreman-Mackey et al. 2013). Uniform or log-uniform priors are adopted across physical domain boundaries, initialized around preliminary solutions obtained from RvConstrained or individual dataset fits.

The RvCombined fit was performed on an illustrative subsample of the RvConstrained catalogue, since not all public RV time-series were readily available from the main RV archives, comprised of 152 single planets (for which one-companion solution where attempted) and 11 multiple systems (for which two-companions solutions were attempted), which include HD 202206 and BEBOP-4 that had not been initially selected as part of the RvConstrained run. All RvCombined solutions are presented in Table `RvCombinedOrbitalSolutions`. For this analysis we used the published *Gaia* DR4 epoch astrometry, including the data filtering, binning and outlier rejection process described in Sahlmann et al. (2026a). In systems where one or more components were not fitted with *Gaia* astrometry the corresponding RV signals were not removed a priori as they typically correspond to small-mass planets with much smaller RV semi-amplitudes than those of the gas giant(s) in the systems. The one exception is the RvCombined analysis for Proxima Cen, detailed below in Section 7.3. Neither modelling of stellar activity was performed on the RVs nor dynamical perturbations were considered for inclusion in the orbital fits.

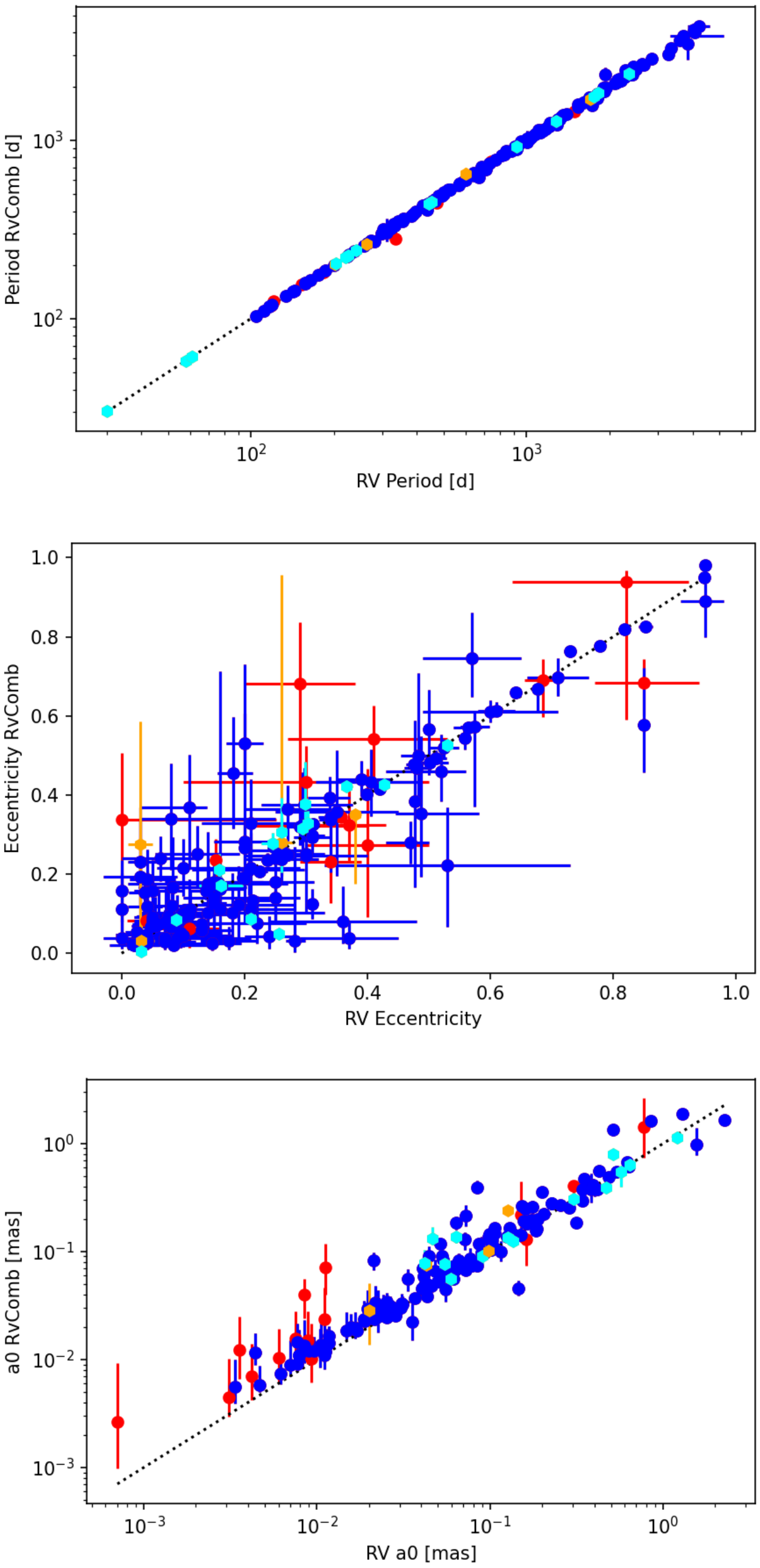

**Fig. 24.** Comparison between the fitted orbital parameters obtained from the RvCombined astrometry–RV fit and the priors from RV orbital solutions from the literature used in the RvConstrained analysis. Red/orange symbols represent low-significance solutions for the single/multiple systems, respectively, while blue/cyan circles highlight significant detections ($a_0/\sigma_{a_0} > 3$). The black dotted line indicates the 1:1 identity relation. Error bars represent asymmetric $1\sigma$ posterior uncertainties. Top: orbital period $P$ (in days) Center: orbital eccentricity $e$. Bottom: photocentric semi-major axis $a_0$ (in mas).

The general properties of the joint astrometry + RV solutions reinforce the notion that the availability of both time-series allows to attain a more self-consistent picture of the orbital ar-chitectures and true masses of the companions. The agreement between fitted period values and the original RV priors is excellent (as seen in the top panel of Fig. 24), even in the limit of low significance of the astrometric signals (for 14 companions we obtain $a_0/\sigma_{a_0} < 3$). One $< 2\sigma$ outlier is noted: the combined fit for HD 142022 A b (Eggenberger et al. 2006) converges to $P = 2345$ d instead of $P = 1926$ d, possibly due to the incomplete RV phase coverage (missing periastron passage).

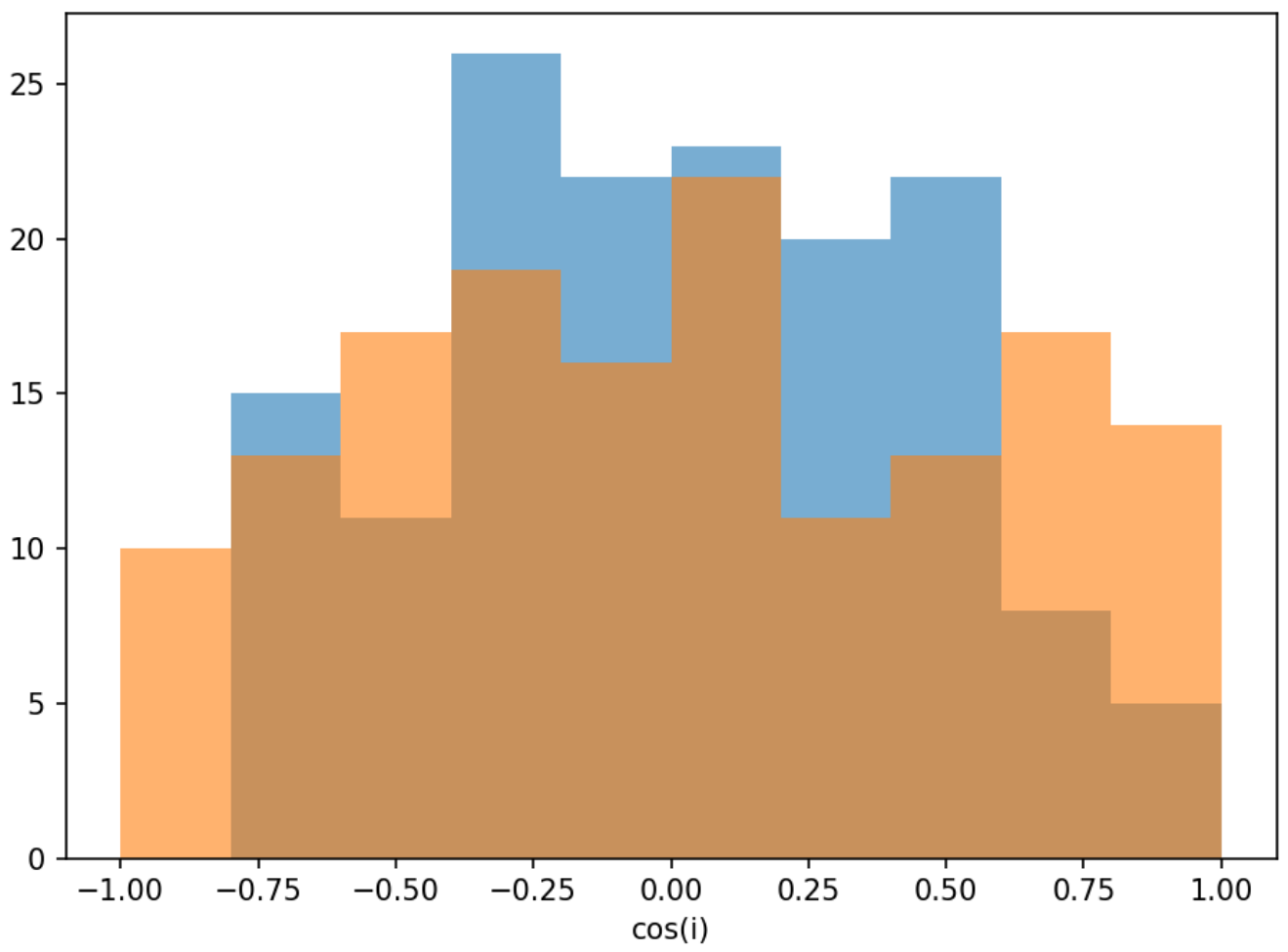

**Fig. 25.** Distribution of $\cos i$ for the RvConstrained (blue) and RvCombined (orange) single-planet solutions.

The fitted orbital eccentricities (central panel of Fig. 24) are typically in line with the original RV priors, with a clear trend of improved $e$ determination for low-eccentricity systems without prior on $e$ that in the RvConstrained analysis led to unconstrained eccentricities. We notice the presence of a small number of $< 2\sigma$-level outliers, primarily in correspondence of low significance detections and/or long periods.

The bottom panel of Fig. 24 shows how the measured $a_0$ in the joint RV+astrometry fits much more closely agrees with the inferred minimum value from RVs with respect to that obtained from the RvConstrained analysis. The distribution of $\cos(i)$ is also much more uniform in the joint fits with respect to the RvConstrained case, as seen in Fig. 25. improved agreement of fitted a0 with respect to the inferred minimum value from RVs.

A few notable apparent outliers are worth mentioning: a) the combined solution for HD 28254 b (Naef et al. 2010) has $a_0 = 45$ $\mu$as, while the expected minimum $a_0(RV) = 146$ $\mu$as. It should be noted that the default solution appearing in the NASA archive is the one obtained by Philipot et al. (2023), who reported $M_c = 3.8$ $\mathcal{M}_\mathrm{J}$ and $i = 162$ deg. The combined Gaia+RV solution converges to $i = 82$ deg and a true mass close to the $M_c \sin i$ value originally determined by Naef et al. (2010); 2) for HD 170469 b (Fischer et al. 2007) and HD 164604 b (Arriagada et al. 2010) the much larger values of $a_0$ (393 $\mu$as and 83 $\mu$as, respectively) with respect to the minimum expected from RVs (84 $\mu$as and 21 $\mu$as, respectively) are due to the close to face-on orbital configurations obtained in the combined fits ($i = 18$ deg and $i = 167$ deg, respectively) and true masses significantly larger than the $M_c \sin i$ estimates. The results for HD 164604 b are in excellent agreement with those obtained by Xiao et al. (2026a).

### *7.3. Notable systems*

We conclude by illustrating the results of RvCombined and RvConstrained fits for a number of representative cases in comparison with the knowledge from the literature.

1) *Proxima Cen c*: the cold ($P = 1900$ d) super-Earth ($M_c \sin i = 5.8$ $\mathrm{M}_\oplus$) candidate announced by Damasso et al. (2020a) has an expected minimum $a_0 \sim 170$ $\mu$as. A significant body of literature has debated the existence of the candidate. Artigau et al. (2022) argue against its existence, while Suárez Mascareño et al. (2025) found hints of the presence of a signal at a similar period to that proposed by Damasso et al. (2020a), but with only half the RV semi-amplitude. Libralato et al. (2026) placed a $1\sigma$ upper limit of 8.6 $\mathrm{M}_\oplus$ on the mass of Proxima c using HST/WFC3 astrometry, while Kervella et al. (2020) performed constrained the properties of Proxima c using *Gaia* DR2 PMA informed by the spectroscopic orbital elements from Damasso et al. (2020a) to derive $i = 28 \pm 14$ deg, and $M_c = 12^{-12}_{-5}$ $\mathrm{M}_\oplus$. Benedict & McArthur (2020b) revisited the available HST/FGS astrometry to infer $i = 18 \pm 4$ deg, $a_0 = 0.5 \pm 0.1$ mas and $M_c = 18 \pm 5$ $\mathrm{M}_\oplus$, while Benedict & McArthur (2020a) folded in additional VLT/SPHERE imaging constraints from Gratton et al. (2020) to obtain $i = 133 \pm 1$ deg, $a_0 = 200 \pm 30$ $\mu$as and $M_c = 7 \pm 1$ $\mathrm{M}_\oplus$.

No *Gaia*-only non-single-star solution was obtained for Proxima Cen as part of the pipeline processing. Kervella & et al. (2026) performed an independent analysis of *Gaia* DR4 astrometry for Proxima tentatively identifying a signal with $P = 2106 \pm 730$ d $i = 73 \pm 8$ deg, $a_0 = 155 \pm 111$ $\mu$as and $M_c = 5.2 \pm 3.9$ $\mathrm{M}_\oplus$ (imposing $e = 0.0$). The RvConstrained solution for Proxima c has $e = 0.5 \pm 0.3$ (unconstrained as Damasso et al. 2020a fitted a circular orbit), $i = 70 \pm 2$ deg, $a_0 = 161^{+27}_{-14}$ $\mu$as and $M_c \sim 6$ $\mathrm{M}_\oplus$. The RvCombined solution converges on $e = 0.16 \pm 0.08$, $i = 35 \pm 3$ deg, $a_0 = 251 \pm 14$ $\mu$as and $M_c \sim 10$ $\mathrm{M}_\oplus$. We conclude that there is clearly a long-period signal in *Gaia* DR4 astrometry that corresponds to a low-mass companion likely in the super-Earth mass regime. Its exact orbital properties and mass are still not ironclad, as in the extensive RV dataset used in our analysis the signals of the inner planets and the stellar activity contribution were removed a priori to simplify the analysis. Any full re-analysis of the system will need to carefully re-evaluate the approaches to activity modelling and RV extraction, as the RV time-series will continue to drive the combined fits with *Gaia* DR4 astrometry.

2) *GJ 876 b,c*: The two giant planets discovered in the GJ 876 system (Marcy et al. 2001a) are locked in a 2:1 mean-motion resonance (motion resonance, which has been the subject of many studies (e.g. Rivera et al. 2005, 2010; Correia et al. 2010; Nelson et al. 2016; Trifonov et al. 2018). The dynamical studies infer a close-to-coplanar configuration for the two interacting planets, and a likely inclination of $50 - 60$ deg. The Benedict et al. (2002) investigation using HST/FGS astrometry obtained $a_0 = 0.25 \pm 0.06$ mas, $i = 84 \pm 6$ deg, and $M_c = 1.9 \pm 0.5$ $\mathcal{M}_\mathrm{J}$ for GJ 876 b. The *Gaia*-only TBO solution has $a_0 = 280 \pm 60$ $\mu$as, $i = 126 \pm 7$ deg, and $M_c = 2.05 \pm 0.05$ $\mathcal{M}_\mathrm{J}$. The RvCombined and RvConstrained solutions report $a_0 = 306 \pm 14$ $\mu$as, $i = 123$ deg, and $M_c = 2.45$ $\mathcal{M}_\mathrm{J}$, $a_0 = 309 \pm 2$ $\mu$as, $i = 121$ deg, and 2.42 $\mathcal{M}_\mathrm{J}$, respectively. In addition, GJ 876 c orbit is recovered with $a_0 = 56 \pm 10$ $\mu$as, $i = 87$ deg, and $M_c = 0.71$ $\mathcal{M}_\mathrm{J}$, $a_0 = 70 \pm 2$ $\mu$as, $i = 85$ deg and $M_c = 0.84$ $\mathcal{M}_\mathrm{J}$ in the RvCombined and RvConstrained solutions, respectively. The derived mutual inclination in both cases is $i_\mathrm{rel} \sim 36$ deg. The emerging picture thanks to *Gaia* DR4 astrometry is that the orbital architecture and mass of GJ 876 b closely matches the expectations from dynamical studies (except for the direct rather than retrograde orbit). The evidence for significant mutual inclination will require further, in-depth studies that combine all available information and take into account the effects of dynamical perturbations in the system, which were ignored for the purpose of this illustrative analysis.

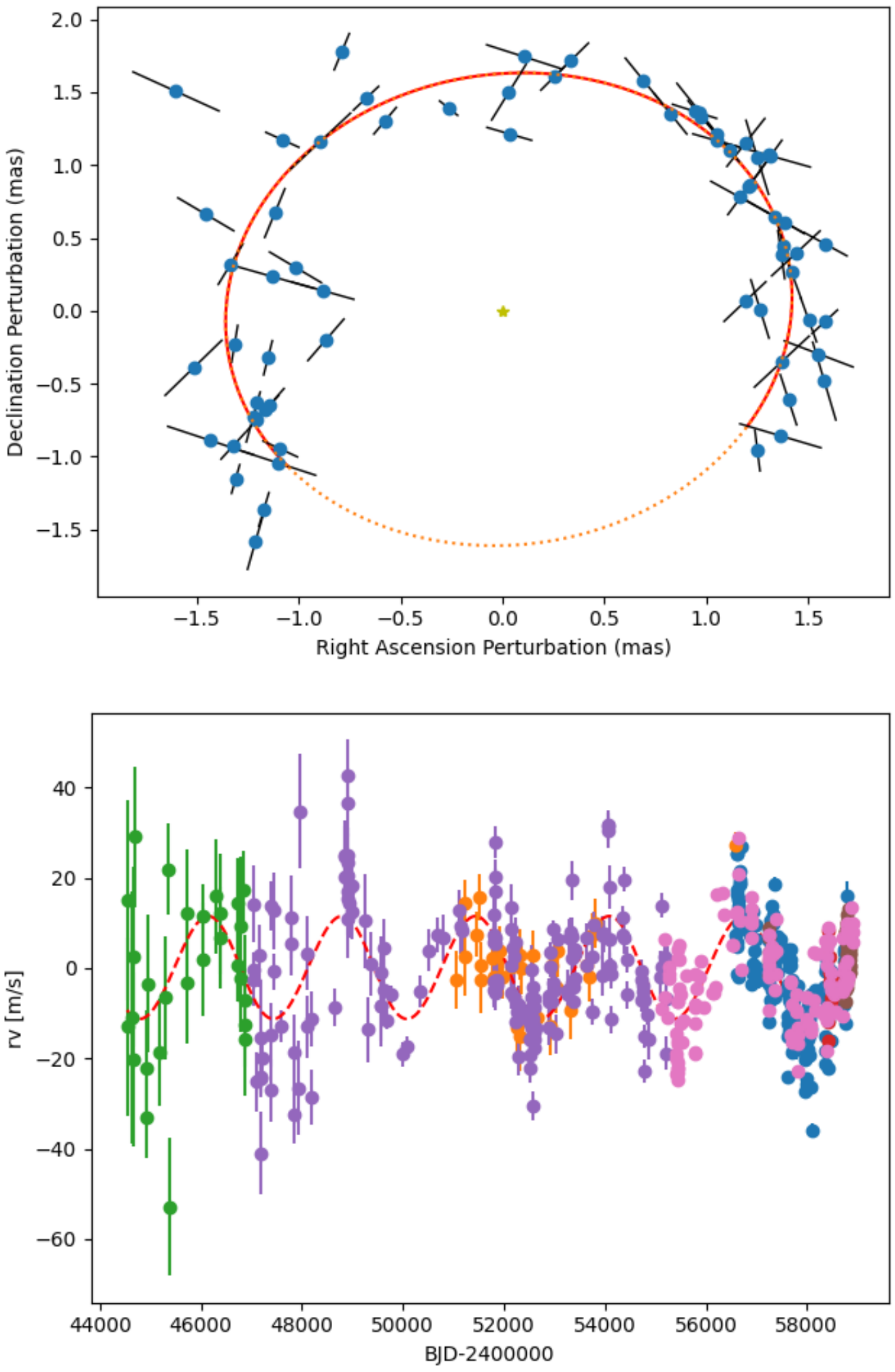

**Fig. 26.** Astrometric (top) and RVs (bottom) orbital motion of $\epsilon$ Eri (*Gaia* DR4 5164707970261890560) as fitted in the single-Keplerian RvCombined model. Top: the red solid line shows the fitted photocentric orbital model during Gaia DR4 observations, while the red dotted line shows the remaining part of the orbit. The blue points indicate observational epoch astrometry, and black bars represent astrometric measurement errors. Bottom: the red dashed line represent the RV Keplerian model, while the coloured points show the literature RV measurements (after offset correction), with different colours indicating different instruments.

3) *HD 38529 c*: the long-period companion with $M_c \sin i \simeq 13\ \mathcal{M}_J$ (Butler et al. 2006; Wright et al. 2009) was found to have a true mass close to its RV minimum based on PMA+RV fits (Feng et al. 2022), while Xuan et al. (2020) determined $i = 135$ deg and $M_c = 18 \pm 3\ \mathcal{M}_J$, providing evidence for misalignment of HD 38529 c with with the known debris disk around the host star. Using HST/FGS astrometry, Benedict et al. (2010) found $a_0 = 1.05 \pm 0.06$ mas and $M_c \sim 18\ \mathcal{M}_J$. The *Gaia* DR4 RvConstrained and RvCombined solutions have $e = 0.343 \pm 0.006$, $i = 120.2 \pm 0.2$ deg, $a_0 = 778 \pm 6\ \mu$as and $M_c = 12.7\ \mathcal{M}_J$, and $e = 0.356 \pm 0.005$, $i = 30^{+51}_{-15}$ deg, $a_0 = 1.4^{+1.2}_{-0.7}$ mas and $M_c \sim 24\ \mathcal{M}_J$, respectively. The RvCombined solution is not reliable because in the historic RV dataset a curved long-term trend is present, indicative of a long-period companion beyond HD 38529 c, and it is not accounted for in the fitting procedure. Pending future more detailed analyses, the evidence points towards orbit and mass for HD 38529 c in agreement with the findings by Benedict et al. (2010) and Xuan et al. (2020).

4) *HD 136118 b*: this Doppler-detected (Fischer et al. 2002), massive companion with $M_c \sin i \sim 12\ \mathcal{M}_J$ has marginally discrepant true mass values from Feng et al. (2022) and Xiao et al. (2023) based on PMA+RV fits, due to different $i$ estimates (116 deg and 46 deg, respectively). Martioli et al. (2010) found a close to face-on orbit ($i = 163 \pm 3$ deg), $a_0 = 2.36 \pm 0.05$ mas and a much larger true mass ($M_c = 42^{+11}_{-18}\ \mathcal{M}_J$) for HD 136118 b using HST/FGS astrometry. The *Gaia*-only solution has $a_0 = 0.52 \pm 0.03$ mas and $i = 128 \pm 4$ deg, while the RvConstrained orbit has $a_0 = 0.54$ mas and $i = 127$ deg. We conclude that HD 136118 b's orbit and true mass as determined by the RvCombined solution are in line with the Xiao et al. (2023) estimates.

5) *$\epsilon$ Eri b*: The long-period ($P \sim 2500 - 2600$ d) Jupiter-mass companion to the bright ($G = 3.48$ mag), nearby ($d = 3.2$ pc) debris-disc K dwarf $\epsilon$ Eri was initially announced by Hatzes et al. (2000). A quarter-century of multi-technique investigations of the system provide consensus on the orbital separation of the planet but differ in details of the orbital architecture and mass. For example, Benedict et al. (2006) used HST/FGS astrometry to infer $e = 0.70 \pm 0.04$, $i = 30 \pm 4$ deg, $a_0 = 1.88 \pm 0.20$ mas, and $M_c = 1.55 \pm 0.24\ \mathcal{M}_J$. Successive analyses using combinations of RVs, direct imaging and Hipparcos-Gaia PMA information (Mawet et al. 2019; Rosenthal et al. 2021; Llop-Sayson et al. 2021; Thompson et al. 2025) converge on a close-to circular orbit, but are still somewhat discrepant in the inclination angle estimates, determining either a close-to edge-on configuration or $i \sim 40$ deg, possibly aligned with the outer debris disc. The inferred true mass values range between $\sim 0.6\ \mathcal{M}_J$ and $\sim 1.1\ \mathcal{M}_J$.

No TBO solution for $\epsilon$ Eri is present in the DR4 archive as part of the pipeline processing output. An independent analysis of the astrometric data for the target by Kervella & et al. (2026) finds strong evidence for the presence of the signal, measuring (under the assumption of a circular orbit) $a_0 = 1.41 \pm 0.09$ mas $i = 59 \pm 4$ deg, and $M_c = 1.1 \pm 0.07\ \mathcal{M}_J$. The RvCombined solution for $\epsilon$ Eri provides $e = 0.04 \pm 0.03$, $a_0 = 1.62 \pm 0.12$, $i = 32 \pm 3$, while the RvConstrained orbit has $e = 0.07 \pm 0.05$, $a_0 = 1.69 \pm 0.04$, $i = 54 \pm 2$. We conclude that the self-consistent RvCombined fit indicates that $\epsilon$ Eri's true mass is $M_c \sim 1.3\ \mathcal{M}_J$ and the planetary orbit is more likely aligned with the outer debris disc. Fig. 26 shows the best-fit photocentric and RV orbital models for $\epsilon$ Eri.

6) *55 Cnc d*: the outermost companion ($a \sim 5.5$ au) in the five-planet system around the late G-dwarf 55 Cnc was discovered by Marcy et al. (2002). A number of successive analyses of RV data have refined the spectroscopic orbital elements of this rich system (Moutou et al. 2026, and references therein). The exact orbital period and $K$-value for 55 Cnc d remain a matter or debate due to the interference with a long-term magnetic activity cycle, with recent investigations casting doubts on the existence of the planet itself (Harrell & Dodson-Robinson 2025; Thompson et al. 2026). McArthur et al. (2004), in the initial discovery announcement of 55 Cnc e (reported to have $P = 2.808$ d while its true period was later revised to be $P = 0.74$ d), reported results from an as of yet unpublished analysis of HST/FGS astrometry that constrained a perturbation size $a_0 = 1.94 \pm 0.4$ mas and inclination $i = 53 \pm 7$ deg for 55 Cnc d, resulting in $M_c = 4.9 \pm 1.1$ $\mathcal{M}_\mathrm{J}$.

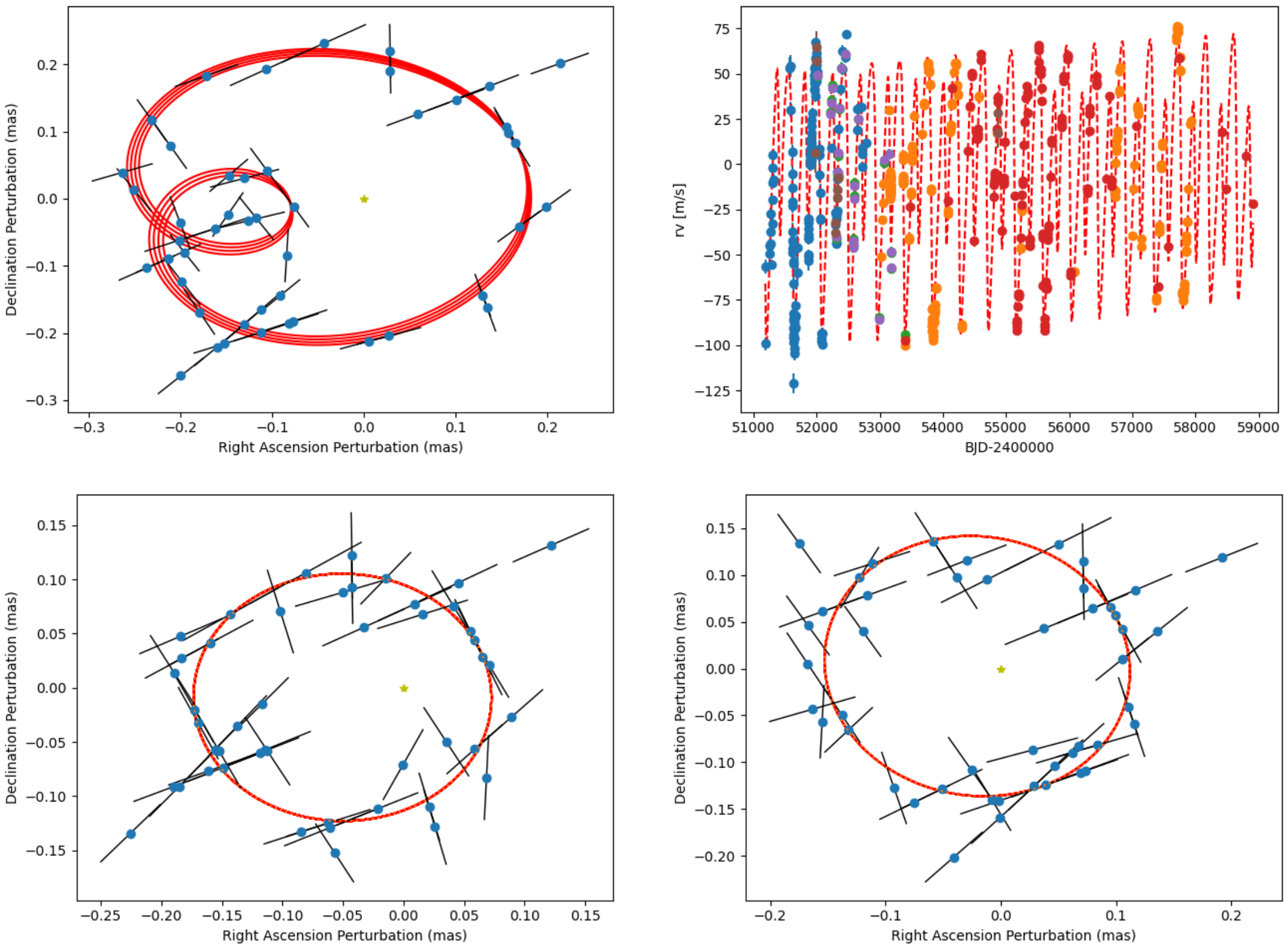

**Fig. 27.** Astrometric and RVs orbital motion of HD 82943 (*Gaia* DR4 5691782130578684544) as fitted in the two-Keplerian RvCombined model. The top panels show the astrometric and RV combined motion, while the bottom panels show the individual astrometric orbits of the two companions.

The RvConstrained solution for 55 Cnc d is part of an `OrbitalAlternativeMultipleExtRvConstrained` two-planet fit with 55 Cnc f (the signal of the latter is not detected). The default RV priors provided are those from Bourrier et al. (2018), which include a period value $\sim$ 800 days longer than that estimated by Moutou et al. (2026). The solution has $a_0 = 2.0 \pm 0.2$ mas, $i = 77 \pm 2$ deg, and an inferred $M_c \sim 3.8$ $\mathcal{M}_\mathrm{J}$, in line with Moutou et al. (2026) in terms of true mass and with McArthur et al. (2004) in terms of angular semi-major axis. Pending future detailed studies that will incorporate *Gaia* DR4 astrometry in a re-analysis of the full system architecture, the signal of 55 Cnc d appears to be clearly present in the *Gaia* data, with a nearly coplanar orbit with the transiting hot super-Earth 55 Cnc e, as inferred by e.g. Xiao et al. (2026b).

7) *HD 128311 b,c*: The two known companions orbiting HD 128311 were discovered by Butler et al. (2003) and Vogt et al. (2005). They have orbital periods of $\sim$ 453d and $\sim$ 918 d, respectively, which places them very close to a 2:1 mean-motion resonance. Based on HST/FGS astrometry, McArthur et al. (2014) determined $a_0 = 0.45 \pm 0.09$ mas, $i = 56 \pm 15$ deg, and $M_c = 3.8 \pm 0.6$ $\mathcal{M}_\mathrm{J}$ for HD 128311 c, placing a lower limit of 30 deg to the inclination angle of HD 128311 b. The RvCombined solution has $a_0 = 126 \pm 10$ $\mu$as, $i = 72 \pm 7$ deg for HD 128311 b and $a_0 = 396 \pm 7$ $\mu$as, $i = 78 \pm 2$ deg for HD 138211 c, and corresponding masses of $\sim 1.65$ $\mathcal{M}_\mathrm{J}$ and $\sim 3.14$ $\mathcal{M}_\mathrm{J}$, respectively. The clear detection of both signals allows to make a meaningful statement on the mutual inclination: we find $i_\mathrm{rel} = 14$ deg, indicating a close to coplanar configuration. The same conclusions are reached looking at the RvConstrained solution for the system.

8) *$\upsilon$ And c,d*: The three giant planets around $\upsilon$ And have periods of 4.6 d, $\sim$ 240 d and $\sim$ 1280 d (Butler et al. 1999; Naef et al. 2004). Using HST/FGS astrometry, McArthur et al. (2010) determined low inclinations for $\upsilon$ And c and d, $8 \pm 1$ degm and $24 \pm 1$ deg, respectively. The measured $a_0 = 0.62 \pm 0.08$ mas and $a_0 = 1.38 \pm 0.07$ mas implied true masses of $\sim 14$ $\mathcal{M}_\mathrm{J}$ and $\sim 10$ $\mathcal{M}_\mathrm{J}$ for $\upsilon$ And c and d, respectively. Furthermore, by determining the full set of orbital elements for $\upsilon$ And c and d, McArthur et al. (2010) could derive for the first time an estimate of the mutual inclination between the orbits of two companions in an exoplanetary system, which turned out to be significant: $i_\mathrm{rel} = 30 \pm 1$ deg. As the first multi-planet system discovered around a solar-type star, a host of dynamical studies of $\upsilon$ And had already been performed prior to the astrometric detection of planets c and d (Deitrick et al. 2015, and references therein), and new investigations (Deitrick et al. 2015; Caracciolo et al. 2022) gauged the long-term stability of the system based constrained by the knowledge of the full three-dimensional orbital architecture for $\upsilon$ And c and d.

The TBO solution for $\upsilon$ And d presented in Table C.1 has $a_0 = 530 \pm 70$ $\mu$as and $i = 100 \pm 8$ deg, compatible with a true mass close to the RV minimum of $\sim 4$ $\mathcal{M}_\mathrm{J}$ (the incorrect ranges reported in `nss_masses` were already discussed in Section 5.1). The RvConstrained analysis finds $a_0 = 99$ $\mu$as, $i = 85$ deg and $a_0 = 535$ $\mu$as, $i = 121$ deg for $\upsilon$ And c and d, respectively, with a corresponding $i_\mathrm{rel} = 45$ deg and true masses $M_c = 2.1$ $\mathcal{M}_\mathrm{J}$ and $M_c = 3.8$ $\mathcal{M}_\mathrm{J}$, respectively. The RvCombined solution converges on $a_0 = 90$ $\mu$as, $i = 81$ deg and $a_0 = 551$ $\mu$as, $i = 104$ deg for $\upsilon$ And c and d, respectively, with a corresponding $i_{\rm rel} = 108$ deg and true masses $M_c = 1.9\ \mathcal{M}_{\rm J}$ and $M_c = 3.9\ \mathcal{M}_{\rm J}$, respectively. Given that $\upsilon$ And has $G = 3.98$ mag, a word of caution is granted when considering the $i_{\rm rel}$ values obtained, as the angular orbit size for $\upsilon$ And c is effectively below the systematic error floor for very bright stars (Hernandez et al. 2026; Sahlmann et al. 2026a). The RvCombined solution should also be considered with caution because the signal of the hot Jupiter $\upsilon$ And b was not fitted for. This is a negligible effect in *Gaia* DR4 astrometry but its RV signal is of the same magnitude as that of the planets c and d. Everything considered, *Gaia* DR4 astrometry appears to confirm that the two outer giants $\upsilon$ And c and d are indeed mutually inclined, although the magnitude of the detected signals and inclinations not far from edge-on value point to true masses of the two companions close to the $M_c \sin i$ estimates.

9) *BEBOP-4 B,c*: The $P = 72$ d, bright ($G = 9.4$ mag) eclipsing binary HD 111065 / BEBOP-4 was found by Triaud et al. (2025) to be accompanied by a $M_c \sin i = 20.9\ \mathcal{M}_{\rm J}$ companion on an $e = 0.43$ orbit, $P \sim 1800$ d orbit, effectively the second circumbinary planet discovered with the RV technique.

As discussed in Sections 8 and 10.2.1, *Gaia*-only `AstroSpectroSB1` and `OrbitalAlternativeJerk` solutions are present in the DR4 archive. The RvCombined solution converges to $a_0 = 425 \pm 1\ \mu$as, $i = 90 \pm 2$ deg, and $a_0 = 158 \pm 3\ \mu$as, $i = 88 \pm 5$ deg for BEBOP-4 B and c, respectively. The inferred mass for BEBOP-4 c is therefore identical to the RV minimum value obtained by Triaud et al. (2025). The BEBOP4 B,c system is found on almost coplanar orbits with mutual inclination $i_{\rm rel} = 7$ deg.

10) *HD 169830 b,c; HD 60532 b,c; HD 168443 b,c*: The RvCombined analysis for the two-planet systems orbiting HD 169830 (Naef et al. 2001; Mayor et al. 2004), HD 60532 (Desort et al. 2008) and HD 168443 (Marcy et al. 2001b) allows to derive large mutual inclination angles $i_{\rm rel} = 46$ deg, $i_{\rm rel} = 106$ deg, and $i_{\rm rel} = 59$ deg, respectively. The outer companions HD 169830 c and HD 168443 c are also identified as TBO candidates (see Table C.1), and the values of of $i$ and $M_c$ are found in line with the results from PMA+RV analyses (Feng et al. 2022; Philipot et al. 2023; An et al. 2025). Future detailed investigations will allow to firmly establish whether significant misalignment of the planetary orbits is dynamically permitted, but we notice that the small angular orbit sizes of the inner companions in these systems (ranging between $\sim 30\ \mu$as and $\sim 80\ \mu$as) might bias the determination of both $i$ and $\Omega$.

11) *HD 82943 b,c; HD 12661 b,c; HD 202206 b,c; GJ 3512 b,c*: The RvCombined analysis for the two-planet systems orbiting HD 82943 (Mayor et al. 2004), HD 12661 (Fischer et al. 2001, 2003), HD 202206 (Correia et al. 2005) and GJ 3512 (Morales et al. 2019, 2025; Lopez-Santiago et al. 2020) allows to derive low mutual inclination angles $i_{\rm rel} = 8$ deg, $i_{\rm rel} = 3$ deg, $i_{\rm rel} = 11$ deg, and $i_{\rm rel} = 17$ deg, respectively.

The inner, 254-day companion of HD 202206 has $a_0 = 310 \pm 38\ \mu$as and $i = 121 \pm 7$ deg, implying a true mass $M_c = 19.7\ \mathcal{M}_{\rm J}$, while for HD 202206 c ($P = 1273$ d) we obtain $a_0 = 119 \pm 7\ \mu$as and $i = 119 \pm 6$ deg, implying $M_c = 2.6\ \mathcal{M}_{\rm J}$. The result broadly agrees with findings from dynamical analyses (Couetdic et al. 2010; Cao et al. 2026), which established the system to be in a 5:1 mean-motion resonance and, assuming coplanarity, having most likely inclination $i \sim 51$ deg and masses of $\sim 21\ \mathcal{M}_{\rm J}$ and $\sim 3\ \mathcal{M}_{\rm J}$ for HD 202206 b and c, respectively. The RvCombined solution is in strong tension with the Benedict & Harrison (2017) inferences from HST/FGS astrometry on the properties of HD 202206 b, which converged on $a_0 = 1.4$ mas, $i = 10.9 \pm 0.8$ deg and a derived true companion mass $\sim 90\ \mathcal{M}_{\rm J}$, corresponding to a late M dwarf.

The HD 12661 b,c planets have both $i \sim 30$ deg, the outer one being compatible with the value of $i = 136^{+11}_{-21}$ deg determined by An et al. (2025) and still permitted by dynamical stability considerations that impose $\sin i > 0.3$ (Lee & Peale 2003). The corresponding true masses are a factor of $\sim 2$ larger than the $M_c \sin i$ estimates.

The combined solution for GJ 3512 confirms the presence of two sub-Jovian ($M_c \sim 0.45\ \mathcal{M}_{\rm J}$) companions on close to edge-on orbits around this very low-mass star.

Finally, HD 82943 b,c, which are locked in a 2:1 mean-motion resonance, are found to have $i = 16 \pm 2$ deg and $i = 22 \pm 3$ deg, respectively. The quasi-coplanar, close to face-on configuration determined in the RvCombined solution closely agrees with self-consistent dynamical modelling of the system that the most likely inclination for both planets is $20 \pm 4$ deg (Tan et al. 2013) and boosts the notion that the planets, the central star (with the pole possibly inclined by $28 \pm 4$ deg from our line of sight) and the known debris disc (measured to have $i = 27 \pm 4$ deg) might all be aligned (Kennedy et al. 2013). Future detailed studies will further elucidate the rich architecture of the system and probe for the presence of additional inner and/our outer companions (e.g., Baluev & Beaugé 2014). Fig. 27 shows the best-fit photocentric and RV orbital models for HD 82943.

Appendix D contains additional illustrative examples of the best-fit photocentric and RV orbital models for Proxima Cen (Fig. D.12), GJ 876 (Fig. D.13), GJ 3512 (Fig. D.14), HD 202206 (Fig. D.15), and BEBOP-4 (Fig. D.16). The derived masses and key orbital elements from both the RvConstrained and RvCombined solutions for the notable systems discussed in this Section are reported in Table 1.

**Table 1.** RvConstrained and RvCombined solutions for the notable systems discussed in Sect. 7.3, extracted from `rv_constrained_single_systems`, `rv_constrained_multiple_systems`, and `rv_combined_orbital_solutions`.

| Name | $P_1$ | $e_1$ | $a_{0,1}$ | $i_1$ | $P_2$ | $e_2$ | $a_{0,2}$ | $i_2$ | $M_*$ | $M_{c,1}$ | $M_{c,2}$ |
|---|---|---|---|---|---|---|---|---|---|---|---|
| | (d) | | ($\mu$as) | (deg) | (d) | | ($\mu$as) | (deg) | ($M_\odot$) | ($M_J$) | ($M_J$) |
| Proxima Cen[1] | $1882^{+89}_{-90}$ | $0.49^{+0.31}_{-0.30}$ | $161^{+27}_{-14}$ | $70^{+2}_{-2}$ | – | – | – | – | 0.12 | 0.0 | – |
| Proxima Cen[3] | $1976^{+25}_{-22}$ | $0.159^{+0.076}_{-0.078}$ | $251^{+15}_{-14}$ | $35^{+4}_{-4}$ | – | – | – | – | – | – | – |
| GJ 876[2] | $30.0882^{+0.0082}_{-0.0081}$ | $0.25591^{+0.00092}_{-0.00093}$ | $70.5^{+2.3}_{-5.0}$ | $85^{+2}_{-2}$ | $61.1149^{+0.0086}_{-0.0086}$ | $0.0324^{+0.0013}_{-0.0013}$ | $309.9^{+1.6}_{-1.7}$ | $121.5^{+0.6}_{-0.7}$ | 0.35 | 0.9 | 2.4 |
| GJ 876[4] | $30.22848^{+0.00081}_{-0.00078}$ | $0.0484^{+0.0097}_{-0.0095}$ | $55.9^{+10.3}_{-3.8}$ | $87^{+33}_{-28}$ | $61.0347^{+0.0011}_{-0.0011}$ | $0.0060^{+0.0042}_{-0.0040}$ | $306^{+13}_{-13}$ | $123^{+3}_{-4}$ | – | – | – |
| HD 38529[1] | $2127.6^{+1.5}_{-1.5}$ | $0.3566^{+0.0050}_{-0.0049}$ | $777.6^{+6.4}_{-6.2}$ | $120.2^{+0.2}_{-0.2}$ | – | – | – | – | 1.41 | 12.7 | – |
| HD 38529[3] | $2121.6^{+1.6}_{-2.3}$ | $0.3433^{+0.0056}_{-0.0059}$ | $1418^{+1195}_{-674}$ | $31^{+51}_{-15}$ | – | – | – | – | – | – | – |
| HD 136118[1] | $1187.4^{+2.3}_{-2.2}$ | $0.341^{+0.013}_{-0.013}$ | $540.5^{+2.8}_{-2.8}$ | $127.1^{+0.3}_{-0.3}$ | – | – | – | – | 1.26 | 14.7 | – |
| eps Eri[1] | $2671^{+20}_{-19}$ | $0.071^{+0.052}_{-0.043}$ | $1687^{+49}_{-36}$ | $54^{+2}_{-3}$ | – | – | – | – | 0.82 | 1.3 | – |
| eps Eri[3] | $2645^{+17}_{-17}$ | $0.039^{+0.042}_{-0.027}$ | $1616^{+120}_{-116}$ | $32^{+3}_{-3}$ | – | – | – | – | – | – | – |
| 55 Cnc[2] | $259.89^{+0.29}_{-0.29}$ | $0.082^{+0.043}_{-0.041}$ | $365.87^{+0.23}_{-0.21}$ | $90^{+2}_{-2}$ | – | – | – | – | 0.97 | 5.8 | – |
| 55 Cnc[2] | $259.88^{+0.29}_{-0.29}$ | $0.082^{+0.044}_{-0.041}$ | $20.35^{+0.91}_{-1.15}$ | $78^{+4}_{-3}$ | $5563^{+90}_{-91}$ | $0.136^{+0.020}_{-0.020}$ | $2019^{+221}_{-110}$ | $78^{+1}_{-2}$ | 0.97 | 0.3 | 3.8 |
| HD 128311[2] | $453.04^{+0.40}_{-0.40}$ | $0.303^{+0.011}_{-0.011}$ | $131.1^{+1.3}_{-1.2}$ | $69.1^{+0.2}_{-0.2}$ | $921.4^{+1.1}_{-1.1}$ | $0.1592^{+0.0060}_{-0.0060}$ | $396.18^{+0.79}_{-0.79}$ | $78.500^{+0.000}_{-0.000}$ | 0.81 | 1.7 | 3.1 |
| HD 128311[4] | $452.52^{+0.61}_{-0.63}$ | $0.329^{+0.030}_{-0.031}$ | $123.8^{+10.2}_{-8.9}$ | $72^{+8}_{-7}$ | $916.4^{+1.2}_{-1.2}$ | $0.212^{+0.039}_{-0.047}$ | $394.4^{+7.3}_{-7.3}$ | $78^{+2}_{-2}$ | – | – | – |
| ups And[2] | $241.257^{+0.064}_{-0.063}$ | $0.2596^{+0.0078}_{-0.0079}$ | $99.02^{+0.67}_{-0.66}$ | $75.0^{+0.2}_{-0.2}$ | $1276.46^{+0.56}_{-0.56}$ | $0.2986^{+0.0071}_{-0.0071}$ | $535.0^{+1.5}_{-1.5}$ | $101.400^{+0.000}_{-0.000}$ | 1.28 | 2.1 | 3.8 |
| ups And[4] | $241.40^{+0.70}_{-0.92}$ | $0.306^{+0.087}_{-0.101}$ | $90^{+26}_{-14}$ | $81^{+35}_{-36}$ | $1282.9^{+5.9}_{-104.2}$ | $0.377^{+0.108}_{-0.077}$ | $551^{+40}_{-155}$ | $105^{+9}_{-11}$ | – | – | – |
| BEBOP-4[4] | $71.96865^{+0.00014}_{-0.00014}$ | $0.26886^{+0.00011}_{-0.00011}$ | $425.2^{+1.1}_{-1.1}$ | $90^{+2}_{-2}$ | $1821.0^{+4.9}_{-4.8}$ | $0.427^{+0.016}_{-0.016}$ | $158.5^{+3.6}_{-3.4}$ | $88^{+6}_{-6}$ | – | – | – |
| HD 169830[2] | $225.673^{+0.060}_{-0.061}$ | $0.294^{+0.011}_{-0.011}$ | $133.6^{+6.4}_{-6.2}$ | $124^{+4}_{-4}$ | $1818.9^{+6.0}_{-5.9}$ | $0.247^{+0.018}_{-0.018}$ | $770.2^{+4.3}_{-4.2}$ | $160.5^{+0.4}_{-0.4}$ | 1.35 | 8.3 | 12.2 |
| HD 169830[4] | $225.677^{+0.037}_{-0.038}$ | $0.3152^{+0.0072}_{-0.0074}$ | $78^{+26}_{-23}$ | $147^{+9}_{-17}$ | $1837.8^{+4.6}_{-4.7}$ | $0.278^{+0.028}_{-0.029}$ | $795^{+26}_{-26}$ | $164.4^{+0.7}_{-0.7}$ | – | – | – |
| HD 60532[2] | $201.90^{+0.29}_{-0.29}$ | $0.260^{+0.020}_{-0.020}$ | $83.56^{+0.91}_{-0.89}$ | $119.4^{+0.5}_{-0.5}$ | – | – | – | – | 1.53 | 4.4 | – |
| HD 60532[2] | $201.91^{+0.30}_{-0.30}$ | $0.260^{+0.020}_{-0.020}$ | $80.31^{+0.83}_{-0.82}$ | $109^{+1}_{-1}$ | $599.9^{+2.4}_{-2.4}$ | $0.032^{+0.019}_{-0.017}$ | $123.3^{+1.1}_{-1.0}$ | $66.7^{+0.3}_{-0.3}$ | 1.53 | 4.2 | 3.1 |
| HD 60532[4] | $201.8^{+4.2}_{-17.3}$ | $0.281^{+0.675}_{-0.071}$ | $29^{+22}_{-15}$ | $125^{+29}_{-51}$ | $645^{+52}_{-34}$ | $0.27^{+0.31}_{-0.25}$ | $102^{+10}_{-13}$ | $74^{+20}_{-12}$ | – | – | – |
| HD 168443[2] | $58.11187^{+0.00021}_{-0.00021}$ | $0.5300^{+0.0015}_{-0.0015}$ | $85.39^{+0.48}_{-0.48}$ | $101.0^{+0.2}_{-0.2}$ | $1753.12^{+0.74}_{-0.73}$ | $0.2103^{+0.0025}_{-0.0025}$ | $1261.6^{+2.8}_{-2.8}$ | $79.900^{+0.000}_{-0.000}$ | 0.98 | 11.3 | 17.5 |
| HD 168443[4] | $58.11190^{+0.00061}_{-0.00062}$ | $0.5251^{+0.0041}_{-0.0042}$ | $77^{+14}_{-12}$ | $134^{+8}_{-13}$ | $1751.3^{+1.5}_{-1.5}$ | $0.0865^{+0.0075}_{-0.0074}$ | $1129.3^{+10.0}_{-9.8}$ | $80^{+2}_{-2}$ | – | – | – |
| HD 82943[2] | $220.080^{+0.050}_{-0.050}$ | $0.3664^{+0.0096}_{-0.0095}$ | $135.2^{+8.6}_{-9.9}$ | $36^{+4}_{-4}$ | $441.49^{+0.35}_{-0.34}$ | $0.163^{+0.036}_{-0.036}$ | $151.4^{+2.8}_{-1.9}$ | $35^{+1}_{-1}$ | 1.14 | 5.6 | 4.1 |
| HD 82943[4] | $219.793^{+0.026}_{-0.027}$ | $0.4218^{+0.0074}_{-0.0078}$ | $131^{+37}_{-15}$ | $16^{+2}_{-4}$ | $442.72^{+0.20}_{-0.23}$ | $0.172^{+0.022}_{-0.025}$ | $136^{+14}_{-15}$ | $23^{+3}_{-2}$ | – | – | – |
| HD 12661[2] | $262.709^{+0.083}_{-0.083}$ | $0.380^{+0.010}_{-0.010}$ | $101.3^{+8.0}_{-2.2}$ | $43^{+6}_{-2}$ | $1710^{+14}_{-14}$ | $0.033^{+0.021}_{-0.019}$ | $268.3^{+5.5}_{-3.8}$ | $46.0^{+0.9}_{-0.9}$ | 1.08 | 4.9 | 3.8 |
| HD 12661[4] | $262.397^{+0.188}_{-0.040}$ | $0.352^{+0.013}_{-0.176}$ | $75^{+20}_{-29}$ | $35^{+33}_{-8}$ | $1701.1^{+22.5}_{-6.8}$ | $0.033^{+0.045}_{-0.021}$ | $241^{+30}_{-19}$ | $31^{+6}_{-3}$ | – | – | – |
| HD 202206[1] | $1259^{+11}_{-11}$ | $0.223^{+0.030}_{-0.029}$ | $201^{+11}_{-23}$ | $94^{+3}_{-1}$ | – | – | – | – | 1.05 | 3.9 | – |
| HD 202206[4] | $1271.6^{+8.6}_{-8.8}$ | $0.196^{+0.033}_{-0.034}$ | $119.3^{+7.3}_{-6.4}$ | $119^{+6}_{-6}$ | $256.314^{+0.019}_{-0.020}$ | $0.4252^{+0.0017}_{-0.0017}$ | $315.1^{+9.7}_{-9.4}$ | $124^{+2}_{-3}$ | – | – | – |
| GJ 3512[2] | $203.107^{+0.034}_{-0.033}$ | $0.4279^{+0.0035}_{-0.0035}$ | $384.3^{+2.1}_{-5.2}$ | $99^{+3}_{-12}$ | – | – | – | – | 0.13 | 1.4 | – |
| GJ 3512[2] | $203.108^{+0.034}_{-0.034}$ | $0.4279^{+0.0035}_{-0.0035}$ | $103.6^{+7.6}_{-16.0}$ | $52^{+4}_{-6}$ | $2356^{+33}_{-32}$ | $0.089^{+0.012}_{-0.012}$ | $645^{+15}_{-14}$ | $83^{+1}_{-1}$ | 0.13 | 0.3 | 0.5 |
| GJ 3512[4] | $203.1136^{+0.0011}_{-0.0166}$ | $0.4275^{+0.0034}_{-0.0036}$ | $135.8^{+6.8}_{-4.9}$ | $68^{+6}_{-6}$ | $2359.9^{+4.6}_{-2.4}$ | $0.085^{+0.012}_{-0.021}$ | $640^{+11}_{-11}$ | $84^{+4}_{-4}$ | – | – | – |

[1] RvConstrained single;
[2] RvConstrained multiple;
[3] RvCombined single;
[4] RvCombined multiple;

# 8. Spectroscopy: `SB1` solutions with $M_c \sin i$ in the planetary regime

Our goal is to investigate the spectroscopic-channel capability to identify planetary companions. As a first step we commence by cross-matching *Gaia* `SB1` solutions with the catalogue of confirmed planets from The NASA Exoplanet Archive[6].

The `SB1` orbital solutions obtained by the NSS spectroscopic pipeline (Damerdji 2026) are systematically inspected. If the source also has an `Orbital` solution (issued from the astrometric NSS channel) with a similar astrometric period, a combined fit is attempted. The combination process is explained elsewhere for DR3 sources (see Sect. 7.2 of Gosset et al. 2025, and Sect. 2.1 of Gaia Collaboration et al. 2023a). When the combination improves the orbital solution, it is considered as successful and the object enters the `AstroSpectroSB1` class, along with the corresponding combined solution. For objects where the tentative combination fails, the pure `SB1` solution is retained, and after additional filtering, the surviving solutions enter the `SB1` class. No other combination type is relevant here (Damerdji 2026).

## *8.1. Cross-matching the DR4* `AstroSpectroSB1` *class*

In the *Gaia* `AstroSpectroSB1` dataset, we identified two exoplanets and recovered their exact period through the reflex motion of the host stars *HD178911 B* (*HD 178911 B b*; Zucker et al. 2002; Stassun et al. 2017), and *70 Vir* (*70 Vir b*; Naef et al. 2004). In the cross-match, we also detected and recovered the period of the inner component of the *HD 202206* system, which is present in the NASA archive as the substellar object *HD 202206 b* (Benedict & Harrison 2017, see also the discussion in Sect. 7.3). The NSS pipeline also successfully derived the periods of the inner systems orbited by circumbinary substellar objects. They are three: *Kepler-16 b* (Doyle et al. 2011), *BEBOP-3 b* (Baycroft et al. 2025) and *BEBOP-4 (AB) b* (Triaud et al. 2025). These three objects are characterized by a reflex motion of the primary with semi-amplitude between 13 and $20\,\mathrm{km\,s^{-1}}$.

Another example is the inner binary system orbited by exoplanets *TOI-1338 (AB) b* and *TOI-1338 (AB) c*. The inner stellar system AB (spectral-type F8+M) has a Gaia `SB1` period $P = 14.6070 \pm 0.0018$ d which compares well with the $P = 14.6086$ d from the literature (Standing et al. 2023). It is also detected in *Gaia* DR4 epoch astrometry and appears in the classes `Orbital` and `OrbitalAlternative` which both give a period of 14.6215 d. The `SB1` and the `Orbital` solutions have been tentatively combined during pipeline processing (to enter the class `AstroSpectroSB1`) but this degraded the astrometric part of the potential global combined solution. The combined solution was thus rejected. The inner system is present in the `SB1` class, but this solution corresponds to the inner stellar binary.

The *Gaia* solutions are very precise and in good agreement with the literature. In addition, we obtain *TIC 437041147* from the cross-match. This star has been claimed by Lafarga et al. (2026) to be an exoplanet candidate with a transit period of 3.823 d. In contrast, with the *Gaia* NSS spectroscopic processing we find a large amplitude orbit in RV leading to $K = 18.40 \pm 0.48\,\mathrm{km\,s^{-1}}$ with a larger period of $P = 34.23 \pm 0.01$ d and a small eccentricity, suggesting a stellar pair. Due to the disagreement, this object warrants further studies. However, we note that the transit dips are very faint (see Fig. C.1 of Lafarga et al. 2026).

[6] https://exoplanetarchive.ipac.caltech.edu on 2026-07-09T12:05:08

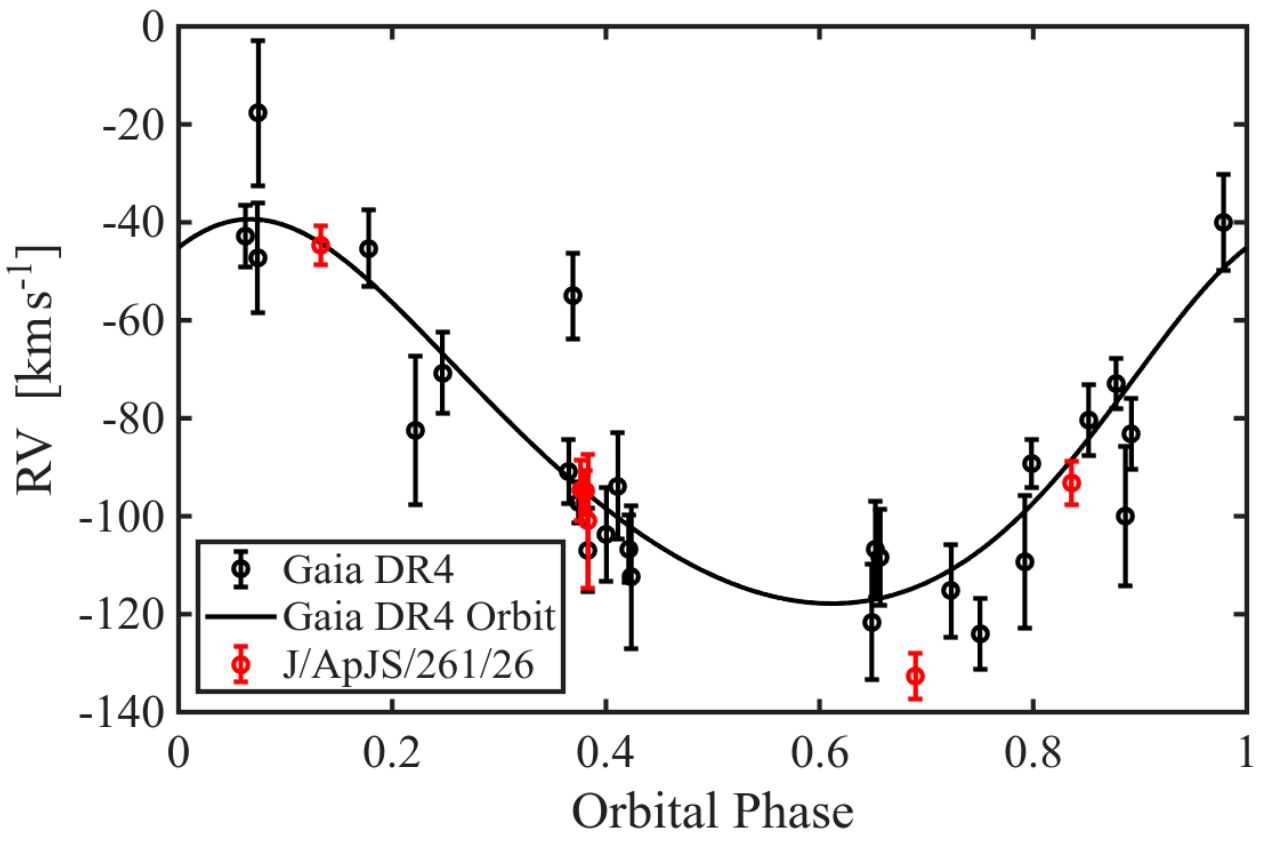

**Fig. 28.** The phase (with $P = 8.406$ d) folded radial velocities of Kepler-1541 with 6 observations from LAMOST spectrograph in red (Su et al. 2022). The large semi-amplitude indicates that this is definitely not a planetary system.

## *8.2. Cross-matching the DR4* `SB1` *class*

The subset of purely `SB1` contains 8 systems with successfully recovered periods in DR4. The system *HD 195019 b* (Rosenthal et al. 2021) has the smallest amplitude ($K = 255 \pm 31\,\mathrm{m\,s^{-1}}$). It is followed by *tau Boo b* (Rosenthal et al. 2021), *HD 156279 b* (Feng et al. 2022), *HIP 65 A b* (TESS Project Candidate, Nielsen et al. 2020; Kokori et al. 2022), *WASP-18 b* (Kokori et al. 2022; Nediyedath et al. 2026). The systems *TOI-5882 b* (TESS Project Candidate, Vowell et al. 2025) and *KELT-1 b* (Siverd et al. 2012), which feature companion masses of 24.29 and 27.23 $\mathcal{M}_\mathrm{J}$, respectively, represent the most massive objects in this category. The last system *Kepler-1541 b* (Morton et al. 2016; Holczer et al. 2016) is at the faint end of the spectroscopic sample ($G_\mathrm{RVS} = 12.94$ mag) and has a *Gaia* `SB1` period $P = 8.406$ d in good agreement with ground-based data. Its semi-amplitude $K = 39.2 \pm 4.7\,\mathrm{km\,s^{-1}}$ indicates that it is not a transiting planet but rather an eclipsing binary. In Figure 28, 6 measurements from the LAMOST spectrograph (Su et al. 2022) are over-plotted with the *Gaia* DR4 phase folded radial velocity curve. They corroborate that *Kepler-1541 b* is a false positive planetary detection. This star has an `Orbital` solution with a different period (11.46 d) and an `OrbitalAlternative` solution with a period $P = 8.407$ d. Unfortunately, the latter class was, intentionally, never considered for possible combination.

It is tempting to add *HD 73256 b* (*CS Pyx b*) to this successful list which is not actually a part of the recovery list because it is considered in the NASA Exoplanet Archive as a false positive (essentially due to the paper by Ment et al. 2018), and thus has been excluded from the cross-matching. However, the *Gaia* `SB1` spectroscopic channel reports the detection of a RV variation with period $P = 2.54732 \pm 0.00026$ d, an eccentricity $e = 0.162 \pm 0.163$, a semi-amplitude $K = 316 \pm 51\,\mathrm{m\,s^{-1}}$, a systemic velocity $\gamma = 29.606 \pm 0.030\,\mathrm{km\,s^{-1}}$ and finally an argument of periastron $\omega = 319 \pm 48$ deg . The *Gaia* spectroscopic observations thus definitively confirm the hot Jupiter (1.87 $\mathcal{M}_\mathrm{J}$) discovered by Udry et al. (2003a), and further support the derived value for the orbital parameters. The object and its *Gaia* radial velocity curve are also discussed by Lobel et al. (2026). It is interesting to note that an `OrbitalAlternative` astrometric solution exists for this star that reports a long-period companion ($\sim 3000$ d) that could be the one discussed by Philipot et al. (2023) as *HD 73256 c*. This system has been introduced in Sect. 5.2.

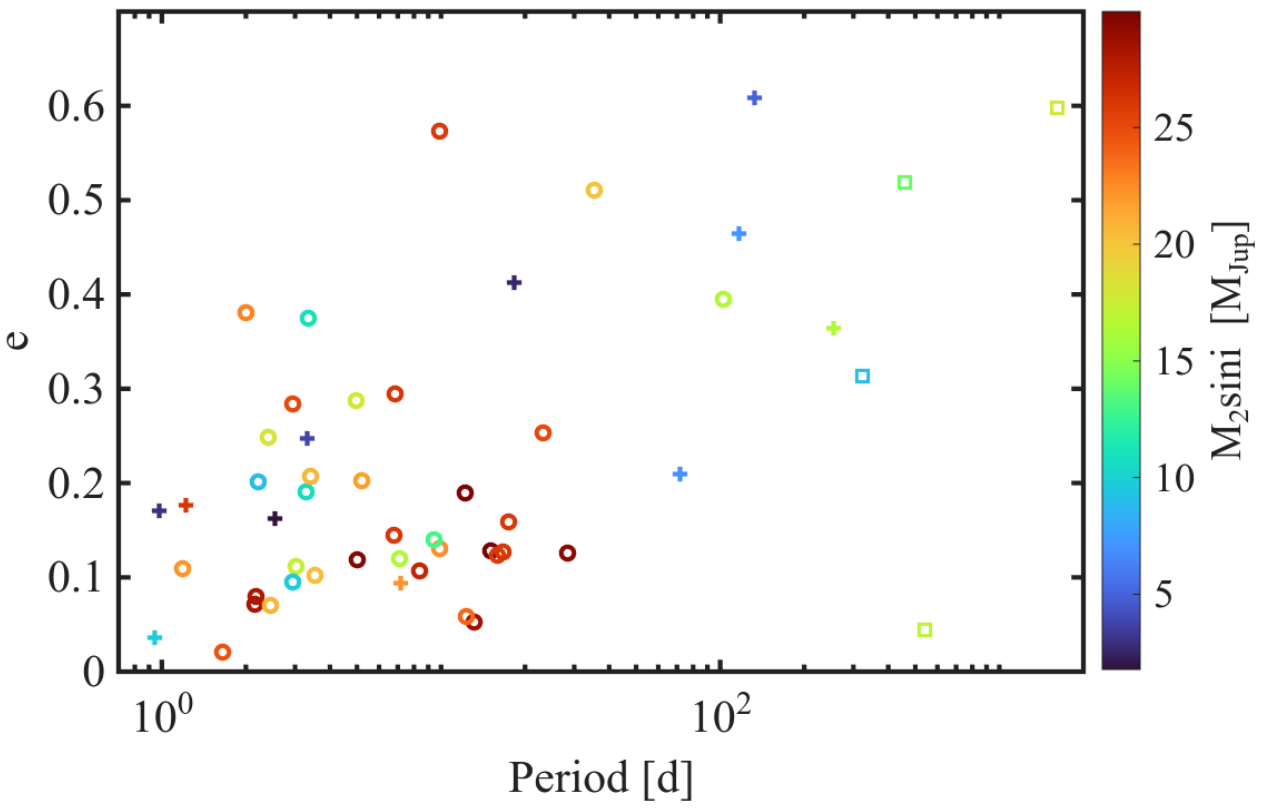

**Fig. 29.** The $e - \log P$ distribution of the 36 retained `SB1` (circles) and 4 `AstroSpectroSB1` (squares) candidates for planetary systems, with points colour-coded by minimum companion mass. Confirmed planets ($N = 11$, 3 `AstroSpectroSB1` and 8 `SB1`) are indicated by crosses. In order of increasing period, they are *WASP 18 b*, *HIP 65 A b*, *Kelt-1 b*, *CS Pyx b*, *tau Boo b*, *TOI-5882 b*, *HD195019 b*, *HD 178911 b*, *70 Vir b*, *HD 156279 b* and *HD 202206 b*.

Instances of failure include *TOI-4492*, for which an aggressive outlier rejection scheme applied at the level of the final step of the NSS processing, precluded this object from appearing in the DR4 `SB1` class. Its RV signal was independently recovered from the *Gaia* epoch measurements by Binnenfeld et al. (2026).

The confirmed detection of substellar objects through the reflex motion seen in the radial velocities from the *Gaia* RVS instrument is encouraging and thus suggests that the *Gaia* `SB1` class could contain exoplanetary system candidates. This certainly implies the search in the very low mass-function and thus low RV semi-amplitude and low-significance regime. When considering the identification of candidates giving signals with low signal-to-noise ratio it is necessary to be extremely cautious and to carefully design the filtering of the solutions. At very low $K$-values, we are also entering the domain of RV variations generated by several physical phenomena such as undetected pulsations, spotted stars, and many others.

### 8.3. Searching for good candidates from RVS

In a second step, we looked for `SB1` solutions that could be candidates for substellar systems and particularly planetary ones. We analysed the selected sample of 7 657 single-lined spectroscopic binary `SB1` systems with lower companion masses not exceeding 30 $\mathcal{M}_J$ (see Sect. 2.2) from which were excluded objects classified as variables as indicated by their belonging to the following list of *Gaia* DR4 archive tables containing information on specific classes of physical variables and other types of photometric variability (see Table C.4 for details): `vari_eclipsing_binary`, `vari_agn`, `vari_cepheid`, `vari_rrlyrae`, `vari_yso`, `vari_flaring_star`, `vari_long_period_variable`, `vari_rotation_modulation`, `vari_microlensing`, `vari_pms_oscillator`, `vari_short_timescale`, or `vari_compact_companion`.

The minimum mass of the companion $M_c \sin i$ is estimated from the mass function of the `SB1` solution combined with the mass attributed to the star along the lines of the work described in Arenou et al. (2026).

In the framework of the present work, we have performed an offline re-analysis of the published *Gaia* DR4 RV time series for the full sample of 7 657 `SB1` candidates, as the NSS DR4 processing was performed with an outdated version of the data. The more stringent difference in the new data set concerns the invalidation process of certain epoch RVs. This re-analysis has been performed with the very same pipeline as for the DR4 processing. However, in this new treatment, we reduced the false alarm probability, originally set at 5% in operations, to 0.27% (3-$\sigma$ level). The resulting sample size decreased to 1830 `SB1`. Subsequently, a rigorous filter was applied to the remaining sources, retaining only solutions with a `bootstrap_probability` of unity, a `significance` larger than 8 and either a period exceeding 2 days or a minimum of 50 observations. All these changes were motivated by an attempt to improve the robustness of the final list of candidates. We also eliminated solutions based on a wavelength scale corrected for the supposed astrometric binary nature of the object (flag `astrometric_motion_corrected` = True in Table `all_source_rvs`, see Appendix A.6 of Sartoretti et al. 2026). In the very low semi-amplitude regime explored here, these corrections can introduce artefacts (such as outliers), leading to variability in the RV time series that could be misinterpreted as being due to very low $M_c \sin i$ companions. The sample was subsequently reduced to 96 `SB1`. To further eliminate weak variations intrinsic to an isolated star, the final filtering consisted in a visual inspection of the TESS light curves. As a result, only 36 `SB1` were found to exhibit flat, featureless light curves. Evidently, this strict filtering we imposed does not exclude erroneous periods due to aliasing. Another problem could arise from the existence of fake `SB1` solutions that actually correspond to never-deblending SB2s. These solutions are usually characterized by a very low RV semi-amplitude (see Sect. 8.2.3 in Gosset et al. 2025).

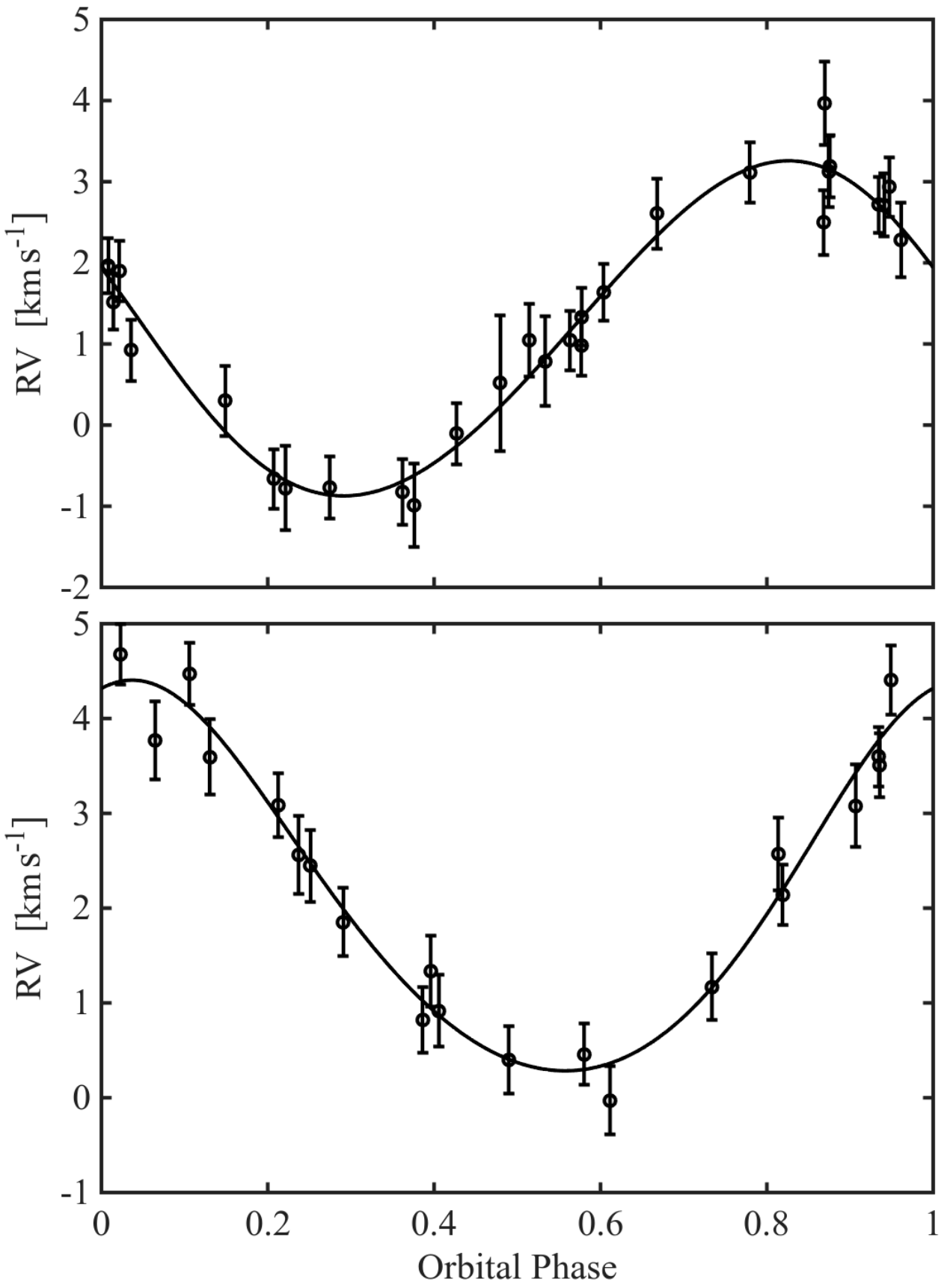

**Fig. 30.** Orbital solutions for two `SB1` candidate systems hosting planetary-mass companions. Top panel: *HD 207424* ($P = 12.37$ d, $M_c \sin i = 23.8$ $\mathcal{M}_J$). Bottom panel: *BD+47 3103* ($P = 3.015$ d, $M_c \sin i = 17.3$ $\mathcal{M}_J$).

Inspection of the TESS light curves revealed four stellar sources exhibiting shallow eclipses. Subsequent modelling of these light curves using PHOEBE software Conroy et al. (2020) confirms a quasi-face-on configuration. Specifically, *BD+30 4691*, *TYC 8026-679-1*, and *TYC 9057-20-1* feature orbital periods shorter than one day, consistent with contact binary systems, with derived inclination angles of $11.031^{+0.018}_{-0.017}$ deg, $5.097^{+0.044}_{-0.045}$ deg, and $5.473^{+0.025}_{-0.027}$ deg, respectively. Furthermore, the B9-type star *HD 163076* displays a primary eclipse depth of 0.04% and a longer orbital period of 1.956 days, yielding an orbital inclination of $1.770^{+0.013}_{-0.015}$ deg. Its absolute $G$-magnitude (`absmag_g_gspphot` = –0.43) is notably brighter than expected for a single star with a colour index (`BP – RP` = –0.01 mag), confirming a semi-detached binary configuration and ruling out the presence of a substellar companion.

Another noteworthy object is *TYC 4361-96-1*, which exhibits a high astrometric `RUWE` value of 13.7 and lies above the main sequence for its given colour. Furthermore, its TESS light curve is blended with that of the nearby, short-period detached eclipsing binary *Gaia DR4 1096049201238750976*, with which it shares a comparable parallax. In addition to these five `SB1` solutions, we also rejected 8 other sources having an astrometric `ruwe` larger than 2.

The $e - \log P$ diagram for our final sample—consisting of 36 new `SB1` and 4 `AstroSpectroSB1` candidates (see Section 6.1), as well as 11 successfully recovered known planets—is presented in Figure 29. Large eccentricities at short periods are generated by the very low S/N ratio of the orbits (Lucy & Sweeney 1971). We opted not to include any circularization filtering in our processing (Gosset et al. 2025). Figure 30 displays the orbital solutions of two retained `SB1`, *HD 207424* and *BD+47 3103*.

Finally, we note that a cross-match with the DR3 list of 10 RVOIs returns only RVOI-001 (WASP-18 b) in the DR4 list of `SB1` candidates. The other 9 do not pass the different data cleaning and solution filtering approaches adopted in the DR4 NSS (post-)processing. In some cases the RV variability is also seen in *Gaia* photometry (Gaia DR4 1960397110271260416/Gaia-RVOI-003, *Gaia* DR4 4293641151861579392/Gaia-RVOI-005), others do not survive the filtering/cleaning process (Gaia DR4 4640118087748205440/Gaia-RVOI-006, *Gaia* DR4 2091616538785078144/Gaia-RVOI-007, *Gaia* DR4 6807915831546579968/Gaia-RVOI-008, *Gaia* DR4 234837576111708288/Gaia-RVOI-010), whereas others are assigned different solutions (Gaia DR4 5811053234960161408/Gaia-RVOI-002 and *Gaia* DR4 5815783196559681024/Gaia-RVOI-004 are given `StochasticSB1ScanAngle` solutions, *Gaia* DR4 2850121988181063680/Gaia-RVOI-009 is recognized as `SB1ScanAngle`).

## 9. Transit photometry: known planets and transit-like candidates

The *Gaia* DR4 epoch photometry enables a systematic search for transit-like variability on an all-sky scale. Compared with dedicated transit surveys, the *Gaia* time series are sparse and irregularly sampled, with observation times determined by the astrometrically-optimized scanning law rather than by the requirements of transit detection. At the same time, the long temporal baseline, homogeneous processing, and high angular resolution of *Gaia* provide a complementary observational regime in which transit signals from known and candidate systems can be measured (see Panahi et al. 2022).

The transit-photometry processing described in Binnenfeld et al. (2026) and summarized here resulted in the published `vari_planetary_transit` table. The full analysis sample comprises 1239 sources: 436 in the known-planet group, 355 previously reported candidates or transit-like detections, and 448 sources without a match in the checked transit catalogues. Of the latter, 86 were excluded as likely false positives, leaving 362 transit-like candidates. Possible transit signals were found in TESS data for at least 155 of these candidates; these data can inform follow-up prioritization. The purpose of this section is to describe the construction and broad properties of this catalogue. A detailed analysis of the transiting systems available in DR4, including the recovery of known planets, empirical selection effects, comparison with the TESS population, additional photometric and spectroscopic checks, and the characterization of the new candidates, is presented in Binnenfeld et al. (2026).

### 9.1. Classifier-based selection and transit search

The classifier-based DR4 transit search was performed in two stages: supervised classification followed by a dedicated transit-period search. The classifier identified sources whose *Gaia* photometric variability broadly resembled that of known transiting planetary systems, thereby defining the parent sample for the transit search. Classification alone was not considered evidence for a transit.

Known transiting systems with detectable *Gaia* signals provided examples for classifier development. The reference hosts do not necessarily coincide with the complete positive training sample. The general *Gaia* DR4 supervised classification framework is described in Chornay et al. (2026).

The classifier-selected sources were subsequently searched for periodic box-shaped dimming events. The calibrated photometry in the three bands was normalized separately and analysed jointly, following the approach used for the *Gaia* DR3 transit search (Panahi et al. 2022). We used SparseBLS (Panahi & Zucker 2021), an implementation of the Box-fitting Least Squares algorithm (BLS; Kovács et al. 2002) designed for sparse and irregularly sampled time series. We scanned trial periods between 0.5 and 100 d, with a frequency step of $\Delta f = 10^{-5}\,\mathrm{d}^{-1}$. The preferred peak was characterized using the signal detection efficiency (SDE; Kovács et al. 2002) and the transit signal-to-noise ratio ($\mathrm{SNR_T}$; Panahi et al. 2022).

The new-candidate analysis was restricted to $\boldsymbol{G < 15}$ mag. We required $\mathbf{SNR_T \geq 7}$ and at least three sampled transit events in the cleaned $G$-band photometry. An event was counted when its median flux deficit exceeded $\boldsymbol{5\sigma_G}$, where $\sigma_G$ is the robust out-of-transit scatter. At least ten out-of-transit measurements and at least one such measurement between successive counted events were required. We visually inspected the unfolded and phase-folded photometry.

### 9.2. Construction of the published catalogue

The `vari_planetary_transit` table contains 1007 sources. Together with 232 additional reference sources in the known-planet group, these form the full analysis sample of 1239 sources.

For each source, the catalogue provides an adopted period $P$, a representative mid-transit epoch $T_c$, the fitted transit depth $\delta$, the transit duration $w$, and `num_in_transit`, defined as the total number of in-transit observations across the three *Gaia* photometric bands. The reported quantities describe a periodic box-shaped model and do not result from detailed modelling of ingress, egress, limb darkening, dilution, impact parameter, or transit-timing variations (see Winn 2010). The classifier-selected sources were searched blindly using *Gaia* photometry. For known planets, the search was instead restricted to within $\pm 3\sigma$ of the published period, epoch, and duration, requiring $\mathrm{SNR_T} > 6$ and visual acceptance. The Gaia-derived values should therefore be regarded as preliminary estimates rather than as precise physical transit parameters.

### 9.3. Properties of the transit sample

Figure 31 provides a catalogue-level comparison of the three groups. The distributions overlap substantially, with most of the systems having periods of a few days and transit depths of several to a few tens of millimagnitudes. The known-planet sample extends over the broadest range of both orbital period and host-star magnitude and contains a prominent population at very short periods. The previously reported sources are more concentrated in host-star magnitude and show a relatively narrow concentration in transit depth, whereas the retained new candidates extend farther toward larger transit depths.

The distributions reflect the *Gaia* sampling, photometric precision, and sample selection. These effects and the properties of the three groups are examined in Binnenfeld et al. (2026).

### 9.4. Representative Gaia transit signals

Figure 32 illustrates the appearance of transit signals in the sparsely sampled *Gaia* epoch photometry. Two representative examples are shown for each of the three groups: known planets, previously reported transit-like sources, and new *Gaia* candidates. The examples were chosen to illustrate sparsely sampled transit-like signals. Even in favourable cases, only a small number of individual *Gaia* measurements may fall within transit. Nevertheless, when those measurements recur coherently at a common orbital phase, a transit-like feature can be clearly identifiable.

The known planets in the upper row illustrate the *Gaia* photometry of established transiting systems. The TOIs in the middle row provide examples of independently identifiable signals in sources first selected by TESS, while the lower row illustrates the corresponding morphology among sources classified here as new transit candidates. The examples also illustrate why a simple box-shaped model is appropriate for the catalogue-level processing. The sparse sampling generally provides strong constraints on the presence, depth, and approximate duration of a recurring dimming event, but usually contains insufficient information to constrain the detailed transit shape.

### 9.5. Interpretation and limitations

The newly identified sources should be regarded as transit-like candidates rather than confirmed planets. Eclipsing stellar companions, intrinsic variability, discrepant measurements, and sampling aliases can all produce apparently periodic transit-like signals in sparse photometry. Compared with wide-field surveys, the higher angular resolution of *Gaia* reduces confusion with resolved neighbours. Unresolved blends remain possible, particularly with the wider $G_{\mathrm{BP}}$ and $G_{\mathrm{RP}}$ windows. External photometry, spectroscopy, and other source-level information remain necessary for validation.

The catalogue values of $P$, $T_0$, $\delta$, and $w$ should likewise be treated as initial estimates rather than precision transit parameters. Sparse sampling can permit aliases or harmonics of the physical period and limits the precision with which the transit epoch and duration can be determined.

Despite these limitations, the *Gaia* epoch photometry provides a complementary all-sky view of transiting systems through an independent instrument, passband, temporal baseline, and source association. Detailed analyses of the recovery of known planets, the selection effects affecting the catalogue, comparison with TESS, *Gaia* epoch radial velocities, and the vetting and prioritization of new candidates are presented in Binnenfeld et al. (2026).

## 10. Special cases

The following Sections provide an overview of astrometric planet candidates found around specific stellar samples, as a further illustration of the breadth of discoveries in the exoplanet field from the *Gaia* mission in fulfilment of the expectations (e.g., Sozzetti 2024, and references therein).

### 10.1. Candidates around the nearest stars

The stars in the immediate backyard of the Sun ($< 10-20$ pc) can be studied in great detail with a host of techniques, enabling fundamental measurements that can place key constraints on a variety of topics of stellar and galactic physics, such as multiplicity studies, mass function analyses kinematics and membership studies in thin and thick disc populations and stellar moving groups and associations (Henry et al. 2018; Reylé et al. 2021, 2022, and references therein). In the exoplanet field, the nearest stars have been benchmark targets of historical RV surveys (e.g., Butler et al. 2006; Mayor et al. 2011; Howard & Fulton 2016; Wittenmyer et al. 2020; Rosenthal et al. 2021). A sample of $\sim 100-200$ F-G-K dwarfs within 20 pc from the Sun will eventually be selected as the main list of potential targets for the detailed atmospheric characterization of directly detected temperate terrestrial exoplanets both in the visible and infrared with proposed future space missions such as Habitable Worlds Observatory (HWO; Feinberg et al. 2026) and Large Interferometer For Exoplanets (LIFE; Quanz et al. 2022), respectively[7]. It will be key to achieve accurate and precise measurements of the full architectures (i.e., orbits and masses) of the planetary systems containing Earth-analogue exoplanets, in order to correctly interpret atmospheric spectra given the foreseeable lack of radius measurements, and to assess (long-term) habitability metrics when these planets will be directly imaged (Plavchan et al. 2024; Stark et al. 2024; Kane et al. 2024; Painter et al. 2025; Damiano et al. 2025). Recent work (Painter et al. 2025) has investigated the contribution of Hipparcos-Gaia DR3 astrometric accelerations in uncovering (or placing limits to) the presence of massive outer companions around nearby stars in the HWO reference sample that might jeopardize the existence of temperate terrestrial planets, stressing how *Gaia* DR4 will allow a more comprehensive assessment of planets in the HWO systems.

[7] For example, the present HWO reference sample contains 164 F-G-K dwarfs (Mamajek & Stapelfeldt 2024; Tuchow et al. 2025)

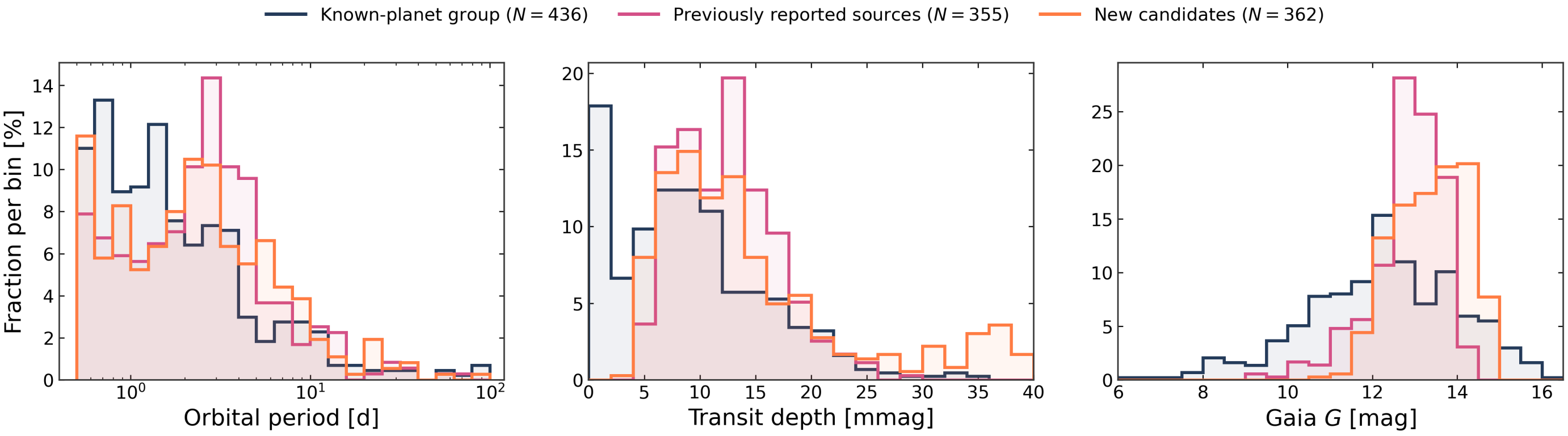

**Fig. 31.** Distributions of the known-planet group (blue; $N = 436$), previously reported transit-like sources (pink; $N = 355$), and new candidates retained after vetting (orange; $N = 362$). From left to right, the panels show the adopted *Gaia*-based orbital period, fitted transit depth, and host-star *Gaia G* magnitude.

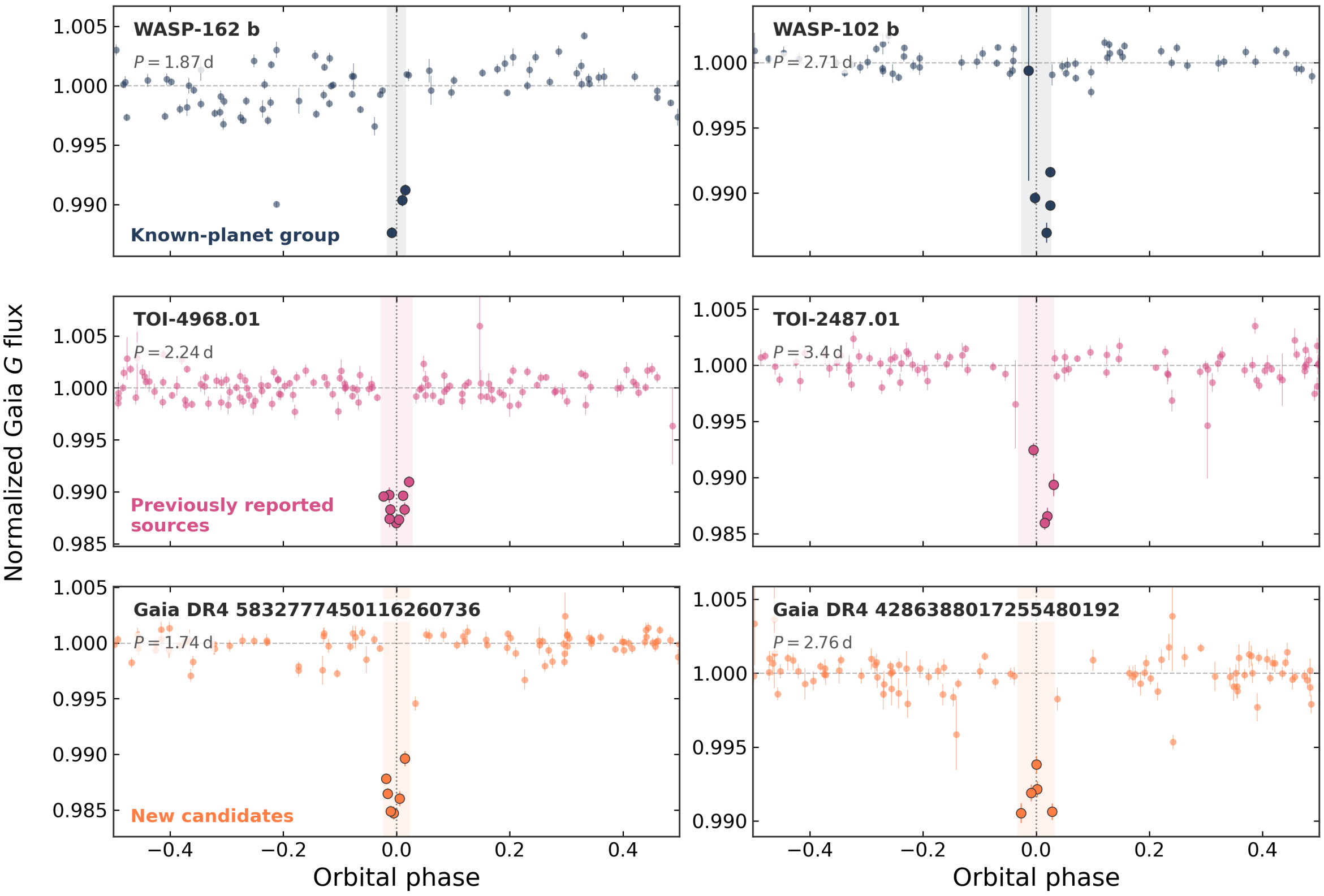

**Fig. 32.** Representative phase-folded *Gaia G*-band epoch photometry. The upper row shows the known planets WASP-162 b and WASP-102 b; the middle row shows the previously reported candidates TOI-4968.01 and TOI-2487.01; and the lower row shows *Gaia* DR4 5832777450116260736 and *Gaia* DR4 4286388017255480192, two retained new candidates. In each panel, the normalized flux is folded using the adopted *Gaia* period and reference epoch. The vertical dotted line marks phase zero, the shaded interval indicates the fitted transit duration, and the horizontal dashed line marks unit normalized flux.

*Gaia* DR3 delivered orbital solutions for two known exoplanets within 20 pc: GJ 876 b and HR 810 b. This sample grows by a factor of six in DR4, with *Gaia*-only solutions for GJ 876 b, GJ 9066 b, GJ 849 b, $\varepsilon$ Ind A b ($d < 10$ pc), HD 113538 c, GJ 3021 b, $\pi$ Men b, $\beta$ Pic c, 47 UMa b, $\upsilon$ And d, 70 Vir b, 14 Her b, and GJ 317 b ($d < 20$ pc). Of the fourteen known exoplanets detectable by *Gaia* within 10 pc forecasted by Reylé et al. (2021), we have seen how they are successfully recovered by RvConstrained solutions, indicating the clear presence of the signals in *Gaia* DR4 astrometry. Five new TBO and two MAO candidates are uncovered within 10 pc, while an additional twenty eight TBO and seven MAO candidates are identified out to 20 pc. Table C.3 reports the relevant information on the candidates, with the exception of the five candidates around the WDs *Gaia* DR4 470826482637310848/Stein 2051 B, *Gaia* DR4 2349916559152267008/LHS 1126, *Gaia* DR4 2552928187080872832/van Maanen 2, *Gaia* DR4 5867776696271127424/VVV J141159.32-592045.7 ($d < 10$ pc), and *Gaia* DR4 1711005951573009792/EGGR 199 ($d < 20$ pc), which are discussed further in Section 10.4.

The sample of 37 TBO and MAO candidates reported in Table C.3 is dominated by low-mass primaries (80% with $M_1 < 0.6$ $M_\odot$). This is not surprising as the nearest solar-type stars fall in the very bright star regime for *Gaia* ($G < 5$ mag), which is more affected by calibration issues. Despite this, twenty one candidates are identified around sources included in the catalogue of $> 13\,000$ potential targets for the future HWO survey to directly image Earth analogues in the habitable zone assembled by Tuchow et al. (2025). The catalogue is split into three Tiers, with Tier 1 composed of the 164 most accessible targets for direct imaging of true Earth twins, Tier 2 made up of 495 targets that could still plausibly be observed by HWO, and Tier 3 containing 12 285 additional nearby, bright sources that are potential HWO targets. Two of the candidates orbit the Tier-1 targets $\beta$ Hyi and HD 76151, four are found around the Tier-2 targets $\alpha$ Cir, HD 13579, HD 52711, and GJ 348 B, while fifteen candidates are identified around Tier-3 targets (HD 175224 B, HD 75632 B, CD-51 10924, BD+45 2247 B, HD 148653 A, G 85-52, G159-34, StKM1-1049, UPM J0838-2843, L59-2, L714-88, Ross 1063, LP 768-113, GJ 569 B, and GJ 65 A.

To illustrate the possible impact of *Gaia* results, we briefly looked at the solutions for the Tier-1 and Tier-2 targets for HWO. The candidates around the Tier-1 targets $\beta$ Hyi and HD 76151 have $P = 379 \pm 6$ d, $M_c = 5.45 \pm 0.19$ $\mathcal{M}_\mathrm{J}$ and $P = 1.6220 \pm 0.0002$ d, $M_c = 26.2 \pm 0.2$ $\mathcal{M}_\mathrm{J}$, respectively. Public HARPS RVs for $\beta$ Hyi over $\sim 1400$ days show a long-term trend and an overall scatter below 10 m s$^{-1}$, casting doubts on the validity of the TBO solution, while the very short-period solution for HD 76151, as already discussed in previous sections, is likely spurious and possibly a symptom of aliasing at short periods of possibly long-period signals. As for the 4 Tier-2 targets, the candidates orbiting HD 13579, $\alpha$ Cir, HD 52711, and GJ 348 B have $P = 1995 \pm 553$ d, $M_c = 1.16 \pm 1.14$ $\mathcal{M}_\mathrm{J}$, $P = 347 \pm 5$ d, $M_c = 11.6 \pm 0.3$ $\mathcal{M}_\mathrm{J}$, $P = 1.9110 \pm 0.0002$ d, $M_c = 25.1 \pm 0.2$ $\mathcal{M}_\mathrm{J}$, and $P = 485 \pm 12$ d, $M_c = 2.7 \pm 0.3$ $\mathcal{M}_\mathrm{J}$, respectively. The candidates around HD 13579 and HD 52711 are already discussed in Section 6.5. The solution for $\alpha$ Cir appears compatible with the larger scatter in the public HARPS RVs for the target, but the time-series is dominated by short-period variability, which is typical for this late A-type star. No public RVs were found to further investigate the nature of the candidate around GJ 348 B.

## *10.2. Candidates in stellar systems*

Stars are born in dense environments that promote the formation of gravitationally bound, binary and higher-multiplicity systems (e.g., Bordier et al. 2024; Boffin & Jones 2025; Alves et al. 2026). While the multiplicity fraction declines as stars evolve out of star-forming regions, stellar binaries (and higher-order multiple systems) are still quite common in the field (Offner et al. 2023), with spectral-type dependent frequencies as high as $\sim 70 - 100\%$ for the massive O-B-A-type stars (Kouwenhoven et al. 2007; Sana et al. 2013; Caballero 2014), in the $50 - 60\%$ range for F-G-K dwarfs (Duquennoy & Mayor 1991; Raghavan et al. 2010; Duchêne & Kraus 2013; Moe & Di Stefano 2017), around $30 - 40\%$ for M dwarfs (Fischer & Marcy 1992; Janson et al. 2012; Winters et al. 2019), and $< 20\%$ for ultra-cool L-T-Y dwarfs (Burgasser 2007; Fontanive et al. 2018).

As a consequence of stars being often found in binary/multiple systems, it is then expected that this environmental effect impacts the formation and evolution of planetary systems, which are a by-product of star formation. From a theoretical standpoint, the presence of a stellar companion affects planet formation, by altering the circumstellar disk morphology and shortening its lifetime (Lissauer 1987; Artymowicz & Lubow 1996; Quintana & Lissauer 2006; Marzari & Thebault 2019; Hamers et al. 2021; Venturini et al. 2026), as well as the successive evolution of a planetary system, via mechanisms of dynamical interaction that can influence its architecture and long-term stability (Holman & Wiegert 1999; Pilat-Lohinger et al. 2003; Doolin & Blundell 2011; Marzari & Gallina 2016; Ávila-Bravo et al. 2026). This implies that the (orbital, physical) properties of planetary systems might differ depending on whether they orbit single stars or stars with at least one stellar companion, something that can be tested observationally.

Since the early studies on the subject (Patience et al. 2002; Udry et al. 2004) a large body of works has tackled the topic of planetary systems and stellar multiplicity (e.g., González-Payo et al. 2024, and references therein), particularly when it comes to planets in S-type systems, i.e. orbiting one of the components of a stellar binary/multiple. Some of the most important findings based on Doppler and transit surveys indicate that the properties of exoplanets around single and binary stars are indistinguishable if the binary separation is $> 100 - 300$ au. When comparing exoplanets around single stars and tighter binaries, giant planets tend to be more massive, orbit closer, and have higher eccentricities, while small-radius sub-Neptunes exhibit a suppressed population and a unimodal size distribution (Desidera & Barbieri 2007; Kraus et al. 2016; Moe & Kratter 2021; Sullivan et al. 2024; González-Payo et al. 2024; Messamah et al. 2026), corroborating the notion that this might be the binary separation regime that primarily affects the formation and/or migration and/or dynamical evolution history of planetary systems.

With increased sample sizes from RV, imaging, and transit surveys the multiplicity fraction of planet-hosting stars has become the subject of extensive studies over the last decade, converging towards a global rate of $\sim 20\%$ (Martin 2018; Fontanive & Bardalez Gagliuffi 2021; Hirsch et al. 2021; Offner et al. 2023; Michel & Mugrauer 2024; González-Payo et al. 2024; Thebault & Bonanni 2025; Messamah et al. 2026), less than one half of that for field stars. In this respect, the *Gaia* survey provides a critical addition to the statistics of massive planets in stellar systems.

### 10.2.1. Known planets in S-type and P-type systems

We cross-matched our lists of TBO and MAO candidates with the comprehensive catalogue of planets in S-type binaries presented by Thebault & Bonanni (2025), in its latest version (available at `https://exoplanet.eu/planets_binary/`) downloaded in August 2026 that contains 853 systems, 83 of which (14%) are in higher-multiplicity systems. We cross-matched 22 TBO and 3 MAO solutions to known planets in binaries, which we display in the binary distance-separation diagram of Figure 33 (top panel). Interestingly, in the sub-sample with successful *Gaia* detections 24% of the primaries are in higher-multiplicity stellar systems. As one can see, RV surveys are the dominant source of data for the sample of planets in binaries within 100 pc from the Sun or so, with transit surveys providing the full extent of detections for $d > 100$ pc. In this respect, the *Gaia* DR4 astrometric sensitivity to planets in binaries appears to overlap entirely with the RV-survey distance horizon. However, this is at least in part due to the different sensitivities of RV and transit technique to orbital periods: the transiting planets are hosted by stars that are more distant and they have also typically very short periods.

In the samples of planets in stellar systems identified by RVs and transits the range of binary separations fully overlaps, as seen in the top panel of Figure 33. The one notable difference is an apparent overdensity of systems with separations of $\sim 1000$ au in the transiting planet sample that is not seen in the RV sample. The difference might simply be due by the combination of small-number statistics for the latter sample (77% of the catalogue is populated by transiting planets in binaries) and the fact that for the more distant binaries for transiting planets only a projected separation estimate (rather than the true semi-major axis) is known. The distribution of binary mass ratios $q$ in the two cases (shown in the bottom panel of Figure 33) is instead strikingly different. This effect is due to the different distance regimes encompassed by the two techniques, with the nearby, bright primaries in systems with RV detections being more effectively probed for faint, low-mass secondaries. The typical $q = 0.41$ for this sample, with the distribution peaking at the lowest $q$ values, while it is $q = 0.54$ for the sample of systems hosting transiting planets. About 7% of systems have $q > 1$, which is due to the combined effect of some secondaries being binaries themselves and some planets orbiting the secondary component in stellar system.

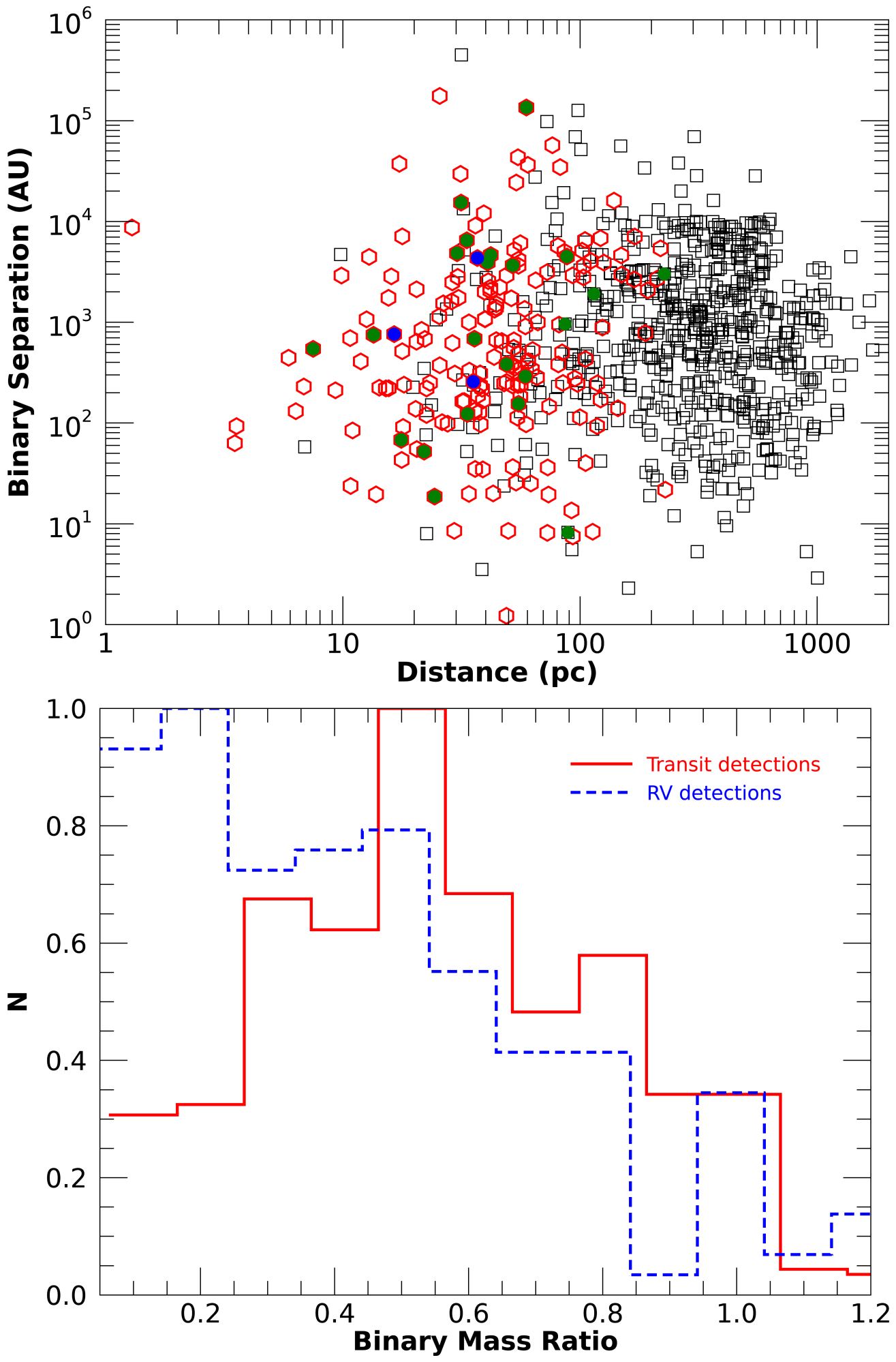

**Fig. 33.** Top: distance vs. separation for known planets in S-type binaries uncovered by RV (black squares) and transit (red open hexagons) surveys. Systems with *Gaia* TBO and MAO solutions are indicated with green and blue filled circles, respectively. Bottom: distribution of binary mass ratios for the two sub-samples.

The sample of known exoplanets in P-type stellar systems, i.e. orbiting both components of a binary systems, also known as circumbinary planets, is today small compared to that in S-type system. The present number counts range between 49 reported by Thebault & Bonanni (2025) at `https://exoplanet.eu/planets_binary_circum/` and 53 listed in the NASA exoplanet archive. They come under two broad categories: a) planets orbiting very short-period ($< 1$ day) post-common envelope binaries, detected via eclipse timing variation techniques, and b) planets orbiting main-sequence and young binaries with $P \gtrsim 5 - 6$ days, uncovered by transit, RV, and direct imaging techniques. Early statistical investigations have highlighted a lack of binary hosts of transiting planets with $P < 6 - 7$ days (Martin et al. 2015) and variable, technique-dependent inferences on the range of planetary masses and orbital distance from the inner binaries (e.g., Martin 2018, and references therein), including a pile-up close to the inner dynamical stability limit at $2 - 3$ times the binary separation (e.g., Li et al. 2016, and references therein). The landmark discovery of Kepler-16 b (Doyle et al. 2011) boosted theoretical modelling efforts aimed at identifying formation pathways for planets in circumbinary disks by planetesimal/pebble accretion (Pierens & Nelson 2008; Meschiari 2012; Lines et al. 2014; Marzari & Thebault 2019; Coleman et al. 2023) or disk fragmentation (Teasdale & Stamatellos 2026). Such studies must take into account the additional, complex, dynamical interplay between the central binary and its circumbinary disk, including the development of central cavities that effectively constitute forbidden regions where planets cannot form or reside on stable orbits (Holman & Wiegert 1999; Quarles et al. 2018; Penzlin et al. 2024).

Baycroft et al. (2026) have revised the potential of *Gaia* astrometry for circumbinary planet discovery, building on initial work carried out by Sahlmann et al. (2015). They suggested that *Gaia* DR4 astrometry would enable improved characterization of the HD 202206 and BEBOP-4 systems. As discussed in Section 8, `AstroSpectroSB1` solutions are obtained for the inner companions of three circumbinary systems: HD 202206, BEBOP-3, and BEBOP-4, while spectroscopic and astrometric orbits with the same period of the inner companion in the TOI-1338 system were obtained but eventually not combined. No *Gaia*-only solution is obtained for the circumbinary companion HD 202206 c, but the RvCombined solution is discussed in Section 7.3. In the case of BEBOP-4, there is an `OrbitalAlternativeJerk` solution from *Gaia* DR4 astrometry that implies that the $\sim 20\ \mathcal{M}_{\mathrm{J}}$ on a $\sim 1800$ days orbit is likely seen by Gaia, although a two-Keplerian fit was not selected as the preferred solution. The RvCombined solution is discussed in Section 7.3.

### 10.2.2. New candidates in S-type systems

Assuming the upper threshold for the M dwarf mass regime starts at $\sim 0.6\ \mathrm{M}_\odot$, $\sim 9\%$ of the sample of known planets in stellar systems is found around an M dwarf primary. We searched for candidates in binaries and higher-order multiples in the *Gaia* Bottom of the Main Sequence (GBMS) catalogue (Sarro & et al. 2026). The catalogue contains the least massive, coolest dwarfs with an absolute *Gaia* $G$-band magnitude $M_G > 9.5$ mag, with 37 866 930 sources in the abridged catalogue. Out of these, 2 115 396 are binaries and 2 887 258 are higher order multiples (multiplicity $\leq 4$) within 500 pc. Fig. 34 shows the colour-magnitude diagram of the various overlapping candidates: 917, 121 and 43 TBO candidates in the GBMS abridged, binary and higher-order multiple catalogues, respectively; 87, 22 and 7 MAO candidates in the GBMS abridged, binary and higher-order multiple catalogues, respectively. The primaries en-compass the range $0.05 - 0.46$ $M_\odot$, with median at $\sim 0.22$ $M_\odot$. This effectively almost triples the number of candidate exoplanets in low-mass stellar systems. We note that the fraction of candidates in higher-order multiples is consistently $\sim 25\%$ for primaries with both TBO and MAO solutions. We also note that the single exoplanet sources above the main sequence appear to be predominantly young stars due to their significantly higher best group membership probabilities, that is, $\sim 0.76$ versus the $\sim 0.1$ for the rest of the stars. These probabilities are calculated from BANYAN $\Sigma$ (Gagné et al. 2018), with higher membership probabilities associated to younger moving groups.

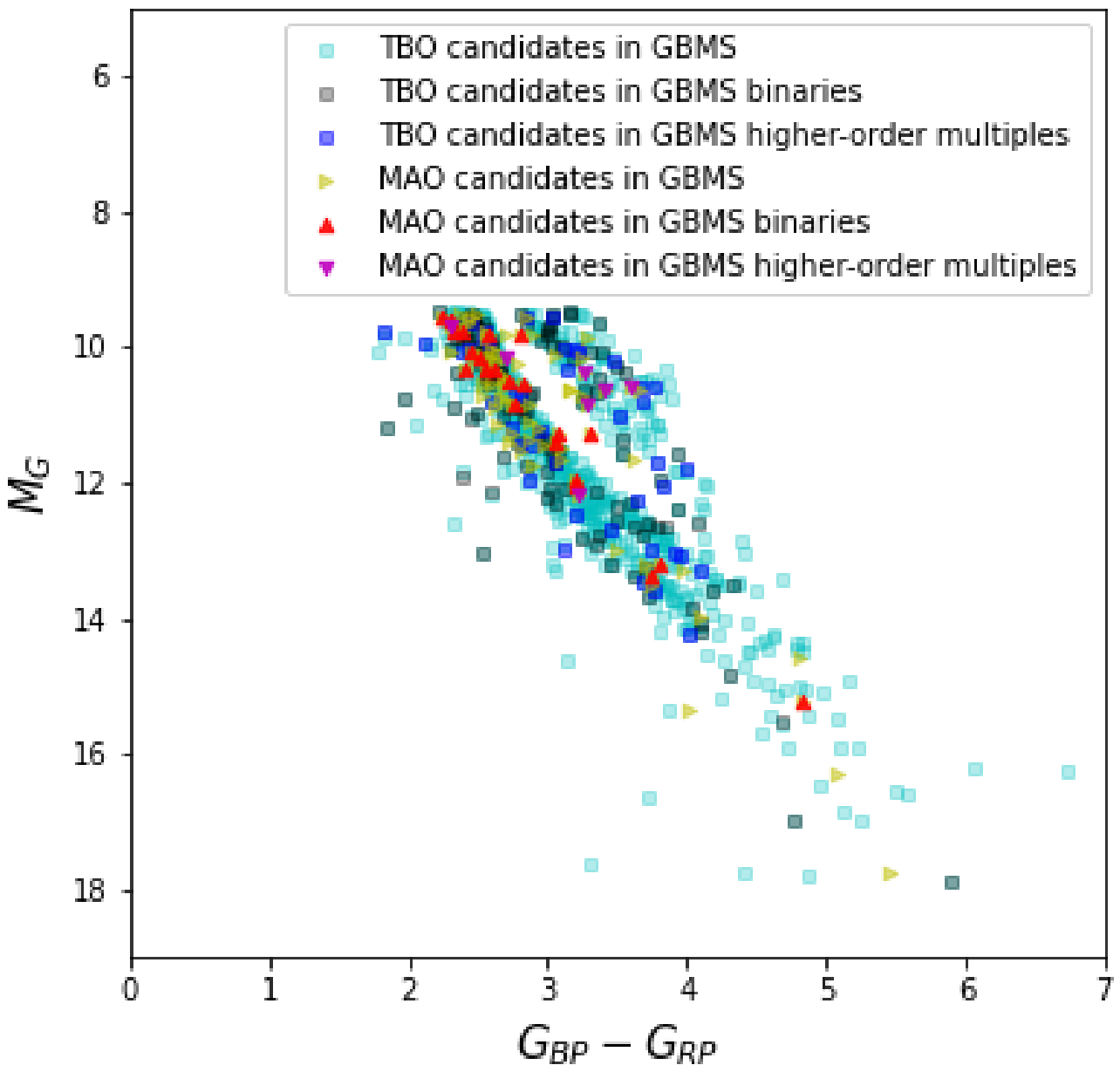

**Fig. 34.** The colour magnitude diagram of exoplanetary candidates found in the GBMS, its binaries and higher-order multiples.

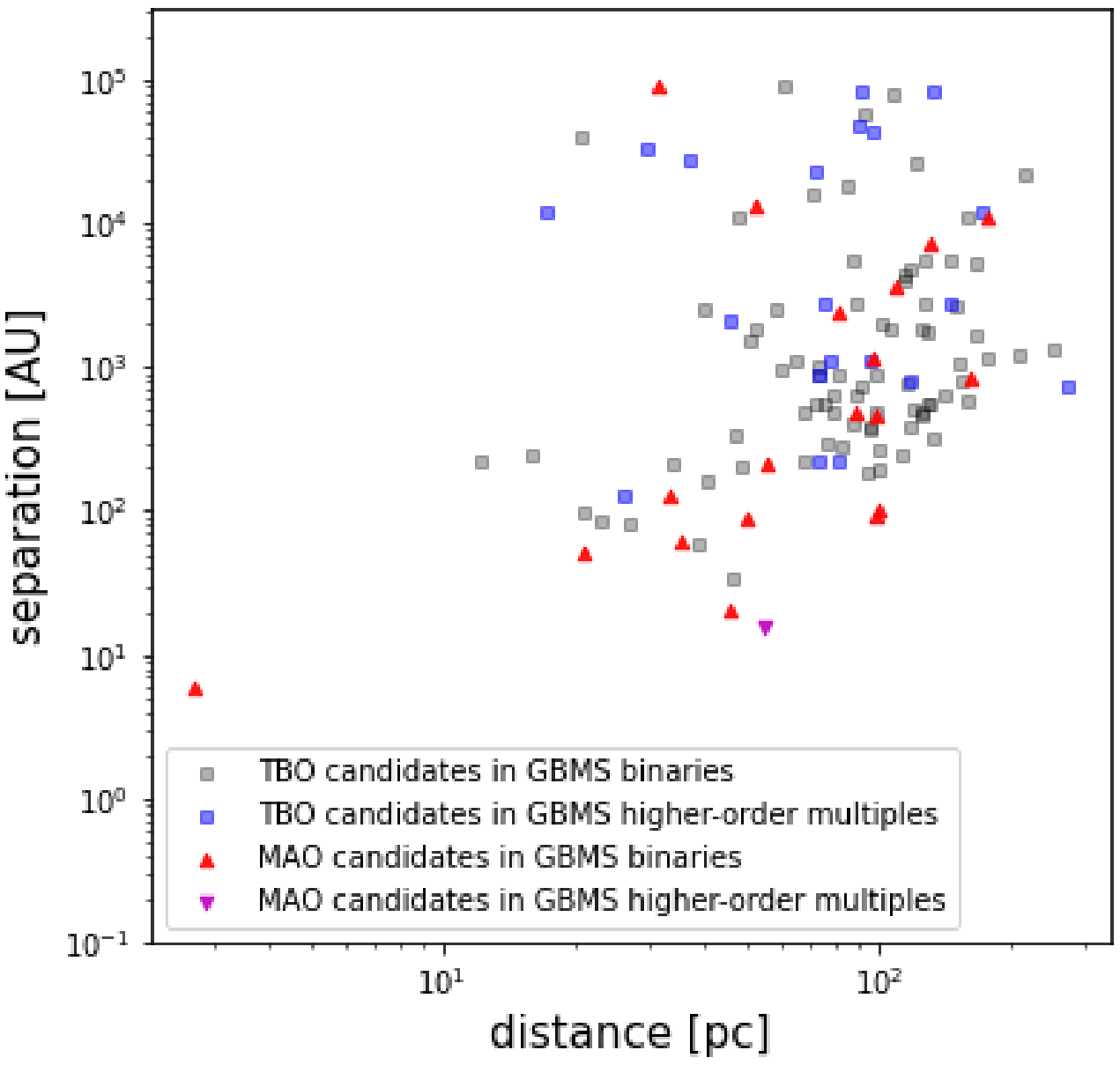

**Fig. 35.** The separations versus distance plot for TBO and MAO candidates found in the GBMS high-confidence binaries and higher-order multiples.

Fig. 35 shows candidates in high-confidence[8] binaries and higher-order multiples from the GBMS (61% and 72% of the full TBO and MAO samples in the GBMS, respectively) in the binary distance-separation space. As the primaries are intrinsically faint, the distance horizon is set at $\sim 200$ pc, with separations covering the wide range $5 - 10^5$ au. A notable feature is seen, in terms of a lack of candidates around binaries with $a \sim 200 - 10^4$ au and $d < 50$ pc. Stellar systems hosting MAO candidates have typically shorter separations than those hosting TBO candidates, with medians of $\sim 450$ au and $\sim 950$ au, respectively. This might indicate that the binary companion is often the one responsible for the measured acceleration in the MAO solutions, although a systematic check for compatibility was not performed.

About 52% and 27% of systems hosting TBO and MAO candidates, respectively, have $q > 1$, significantly exceeding the fraction of high mass ratio binaries hosting known planets. This can be understood in that the planet hosts in stellar systems in the GBMS are systematically low-mass stars, and they will be more often effectively secondaries in stellar systems with higher-mass primaries. In the $q < 1$ regime, the median binary mass ratios are 0.41 and 0.48 for systems with TBO and MAO candidates, respectively, not dissimilar from the values for the samples of stellar systems hosting known planets.

While the relatively small-number statistics prevents us from making solid statements, we note that exoplanet candidates in GBMS systems with TBO solutions tend to have lower masses, lower eccentricities, longer periods and orbit lower-mass primaries with respect to the MAO counterparts, translating in larger $a_0$ values.

Next, We cross-matched TBO and MAO candidates to the `nss_resolved_pair` and `nss_resolved_pair_supp` tables that contain 22.8M resolved binaries with angular separation $\rho < 4$ arcsec (Dsilva & et al. 2026). We found 419 and 43 TBO and MAO candidates, respectively, with 21 TBO candidates and 8 MAO candidates in common with the GBMS samples discussed above and contained in the `gbms_multiples` table. Of the 419 TBO candidates matched to `resolved_pair` and `resolved_pair_supp`, 381 are found around primaries and 38 around secondaries. As for the 43 MAO candidates, 33 are around primaries and 10 orbit secondaries. We did not identify TBO or MAO candidates around each components of a wide binary systems. This is to-date a rare occurrence, with only 5 such systems known: HD 20782/20781 (Jones et al. 2006; Udry et al. 2019), XO-2N/S (Burke et al. 2007; Desidera et al. 2014), HD 133131A/B (Michel & Mugrauer 2024), WASP-94A/B (Neveu-VanMalle et al. 2014) and the proposed candidate system TOI-2267A/B (Zúñiga-Fernández et al. 2025). Figs. 36 and 37 show the colour-magnitude and distance-separation plots for all TBO and MAO candidates around resolved binaries.

The sample of resolved binaries with TBO candidates identified around one of the two components of *Gaia* resolved binaries is dominated by bright solar-type primaries (median of 0.98 $M_\odot$), with only 14% of them having $M_\star < 0.6$ $M_\odot$, while the secondaries are typically M dwarfs with median mass $\sim 0.40$ $M_\odot$. As a consequence, the median $q = 0.42$, with an overall distribution (not shown) that very closely resembles the one in Fig. 10 of Duquennoy & Mayor (1991). The MAO candidates are found in binaries with typically slightly lower-mass primaries (median of 0.83 $M_\odot$), with an interestingly flat $q$ distribution with median $q \sim 0.6$. The selection criterion based on angular separation ensures physical association, with linear separations not exceeding a few thousand au for the most distant binaries at $\sim 1$ kpc, and median $a \sim 660$ au for the binaries with TBO candidates. The

[8] Defined based on chance alignment probability calculations (Sarro & et al. 2026).

MAO candidates are also in this case found around wide binaries almost exclusively within 200 pc, with a median separation $a \sim 320$ au.

The orbital periods of TBO candidates in *Gaia* resolved binaries are significantly longer (median $P \sim 1600$ d) than those of the MAO candidates (median $P \sim 950$ d). The masses of the former sample are typically larger (median $M_c \sim 16\ \mathcal{M}_{\rm J}$) than those of the latter sample (median $M_c \sim 11\ \mathcal{M}_{\rm J}$). The astrometric accelerations determined in the MAO solutions are likely due, at least in part, to the stellar companion, given the typical binary separations, and future analyses will clarify whether for a subset of the MAO candidates the effect can rather be explained by an additional body in systems in between the inner candidate and the outer binary companion.

In Figs. 35 and 37 one MAO candidate stands out as the only one within 10 pc from the Sun. The host is GJ 65 A, primary component of the nearest M-dwarf binary system to the Sun ($d = 2.67$ pc). Recent VLTI/GRAVITY interferometric observations have allowed to uncover the presence of a planet candidate in the residuals of the differential astrometry fit of the binary (Gravity Collaboration et al. 2024). The putative companion has $P = 156 \pm 1$ d, $i = 89 \pm 9$ deg and $M_c = 36 \pm 6\ \mathrm{M}_\oplus$, with an intrinsic ambiguity about which of the two binary components is the host. The expected angular orbit size of the perturbation is $\sim 90\ \mu$as, potentially accessible to Gaia. Kervella & et al. (2026) performed an independent analysis of *Gaia* DR4 astrometry to refine the orbital parameters of the binary, determining a slightly higher scatter of the post-fit residuals for GJ 65 B ($\sim 200\ \mu$as). The GJ 65 pair has a solution `DiverseJerk` from the resolved pair NSS pipeline (Dsilva & et al. 2026). The `OrbitalAlternativeJerk` solution for GJ 65 A clearly identifies the long-term acceleration due to GJ 65 B and a companion with $P = 1312 \pm 100$ d, $i = 94 \pm 10$ deg and $a_0 = 467 \pm 172\ \mu$as. The inferred companion mass is $M_c = 28\ \mathrm{M}_\oplus$. The low-significance *Gaia* DR4 detection corresponds to a companion with rather different properties than those derived by Gravity Collaboration et al. (2024). In Appendix D we show the best-fit photocentric orbital model for GJ 65 A after removal of the astrometric acceleration (Fig. D.4). (Babusiaux et al. 2026) derives an orbital solution for the GJ 65 pair and tested a triple orbital fit using the `OrbitalAlternativeJerk` solution as an initial value. The BIC criterion clearly ruled out the detection of a significant inner `OrbitalAlternative` solution, but this is not surprising given the low statistical significance of the angular orbit size. Future combined studies will allow to shed more light on the exact nature of the candidate.

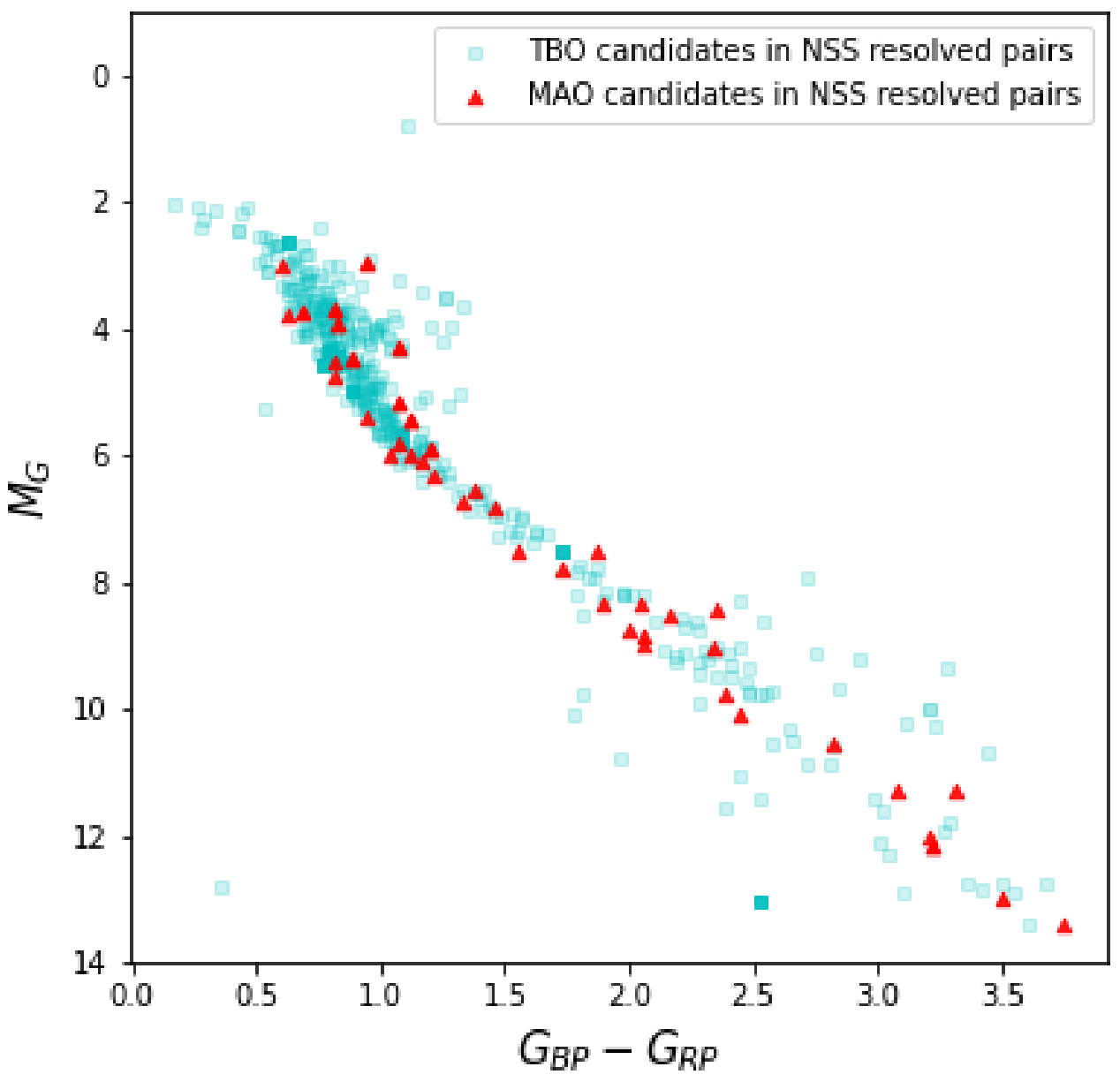

**Fig. 36.** The colour magnitude diagram of exoplanetary candidates found in the *Gaia* NSS resolved candidates tables.

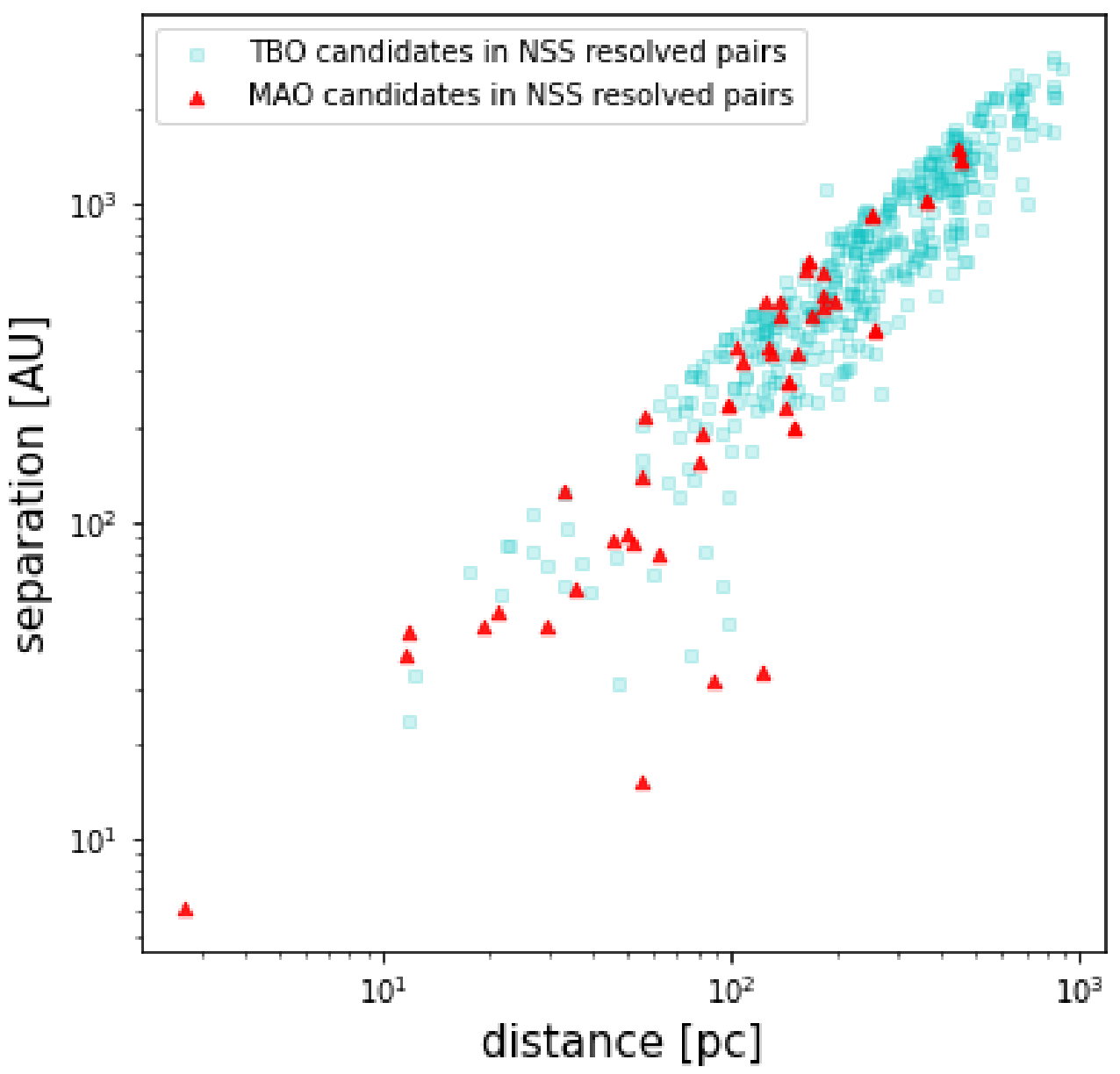

**Fig. 37.** The separations versus distance plot for exoplanetary candidates found in the *Gaia* NSS resolved candidates tables.

### 10.2.3. New candidates in P-type systems

In addition to the 19 MAO candidates in circumbinary configurations discussed in Section 4, another 50 sources have long-period astrometric candidates with $M_c < 30\ \mathcal{M}_{\rm J}$ and short-period companions with (minimum) masses $> 30\ \mathcal{M}_{\rm J}$ identified via `SB1`, `SB2`, and `EclipsingSpectroSB2` solutions. As described in detail in the online documentation (Sect. 11.9 of Arenou et al. 2026), the primary mass of the outer orbit is then assumed to be the sum of the masses of the 2 components of the inner orbit, therefore for the 33 sources with inner `SB1` solutions only the minimum mass of the outer companion is available.

Fig. 38 shows the semi-major axes of the inner binaries and of the outer exoplanet candidates compared with those of the sample of known circumbinary planets (the small sample of wide-orbit circumbinary planets found by imaging techniques is not shown). The *Gaia* circumbinary candidates cover a wide range of inner-binary semi-major axes, effectively bridging the regimes sampled by eclipse-timing variation, RV, and microlensing techniques. With two exceptions, the circumbinary companions reside at orbital separations that are at or beyond the critical semi-major axis prescription for dynamical stability by Holman & Wiegert (1999), but we warn that this comparison should be considered only illustrative, given that more recent formulations that take into account the planetary parameters (eccentricity, mass, mutual inclination) could be used (e.g., Mardling & Aarseth 2001; Quarles et al. 2018; Adelbert et al. 2023; Georgakarakos et al. 2024), and in general direct dynamical integrations are necessary (see, e.g., the case of Kepler-1661 Socia et al. 2020).

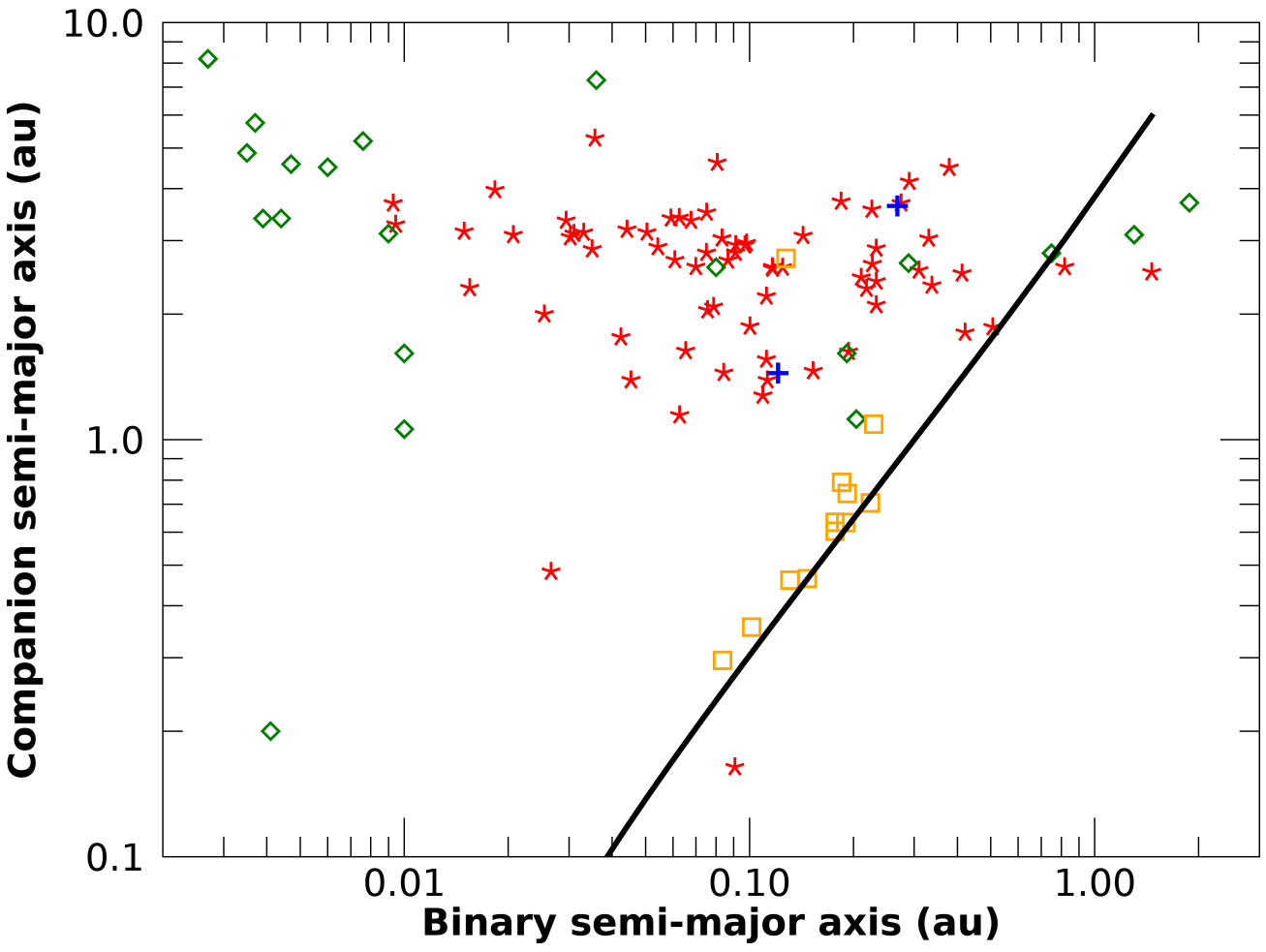

**Fig. 38.** Outer companion separation vs. inner binary separation for the sample of *Gaia* DR4 circumbinary candidates (red stars). Orange squares are circumbinary transiting planets, green diamonds correspond to microlensing candidates, the blue crosses to RV-detected circumbinary planets.

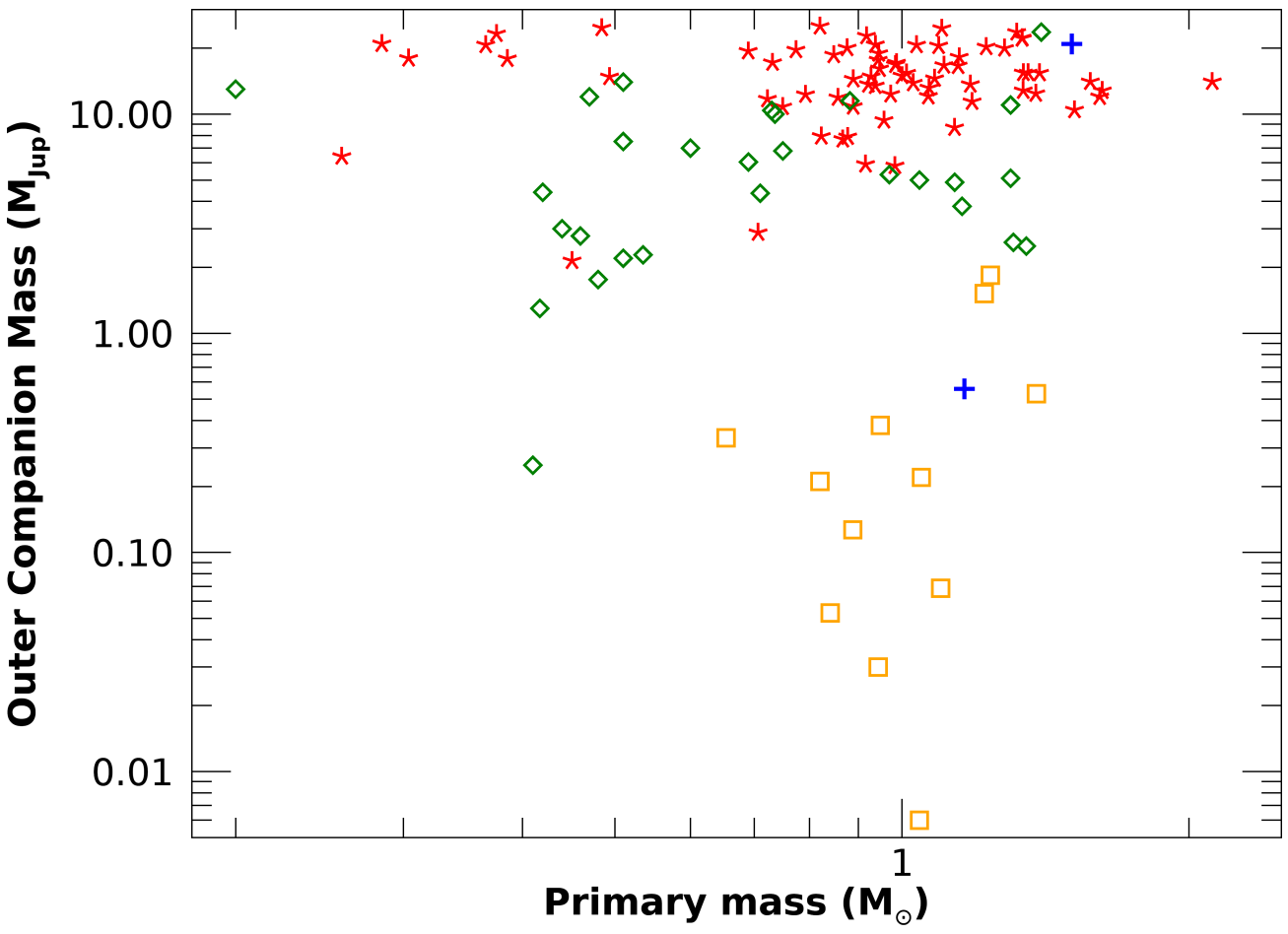

**Fig. 39.** Outer companion mass vs. mass of the primary of the inner binary for the sample of circumbinary candidates.

As shown in Figure 39, the *Gaia* astrometric circumbinary candidates populated the upper range of masses, typically $> 10\ \mathcal{M}_\mathrm{J}$ (sample median $\simeq 15\ \mathcal{M}_\mathrm{J}$), compared to the intermediate-mass regimes probed by imaging and microlensing and the lower-mass interval encompassed by transits. We note that one of the two RV-detected circumbinary companions, BEBOP-4 (Triaud et al. 2025) does fall in the range of masses of the *Gaia* candidates, and we showcased the result of the successful RvCombined solution in Section 7.3. We also note that the sample of *Gaia* circumbinary exoplanet candidates includes the circumbinary planet identified by Ségransan & et al. (2026) around the short-period binary HD 224810, which is further discussed in the next Section. Future systematic combinations of *Gaia* astrometry and RVs (such as those performed by Ségransan & et al. 2026) and additional ground-based follow-up will shed more light on the issue, but *Gaia* DR4 already bears potential to place important constraints on the population of circumbinary planets orbiting main-sequence binaries, possibly exceeding the expectations from Baycroft et al. (2025).

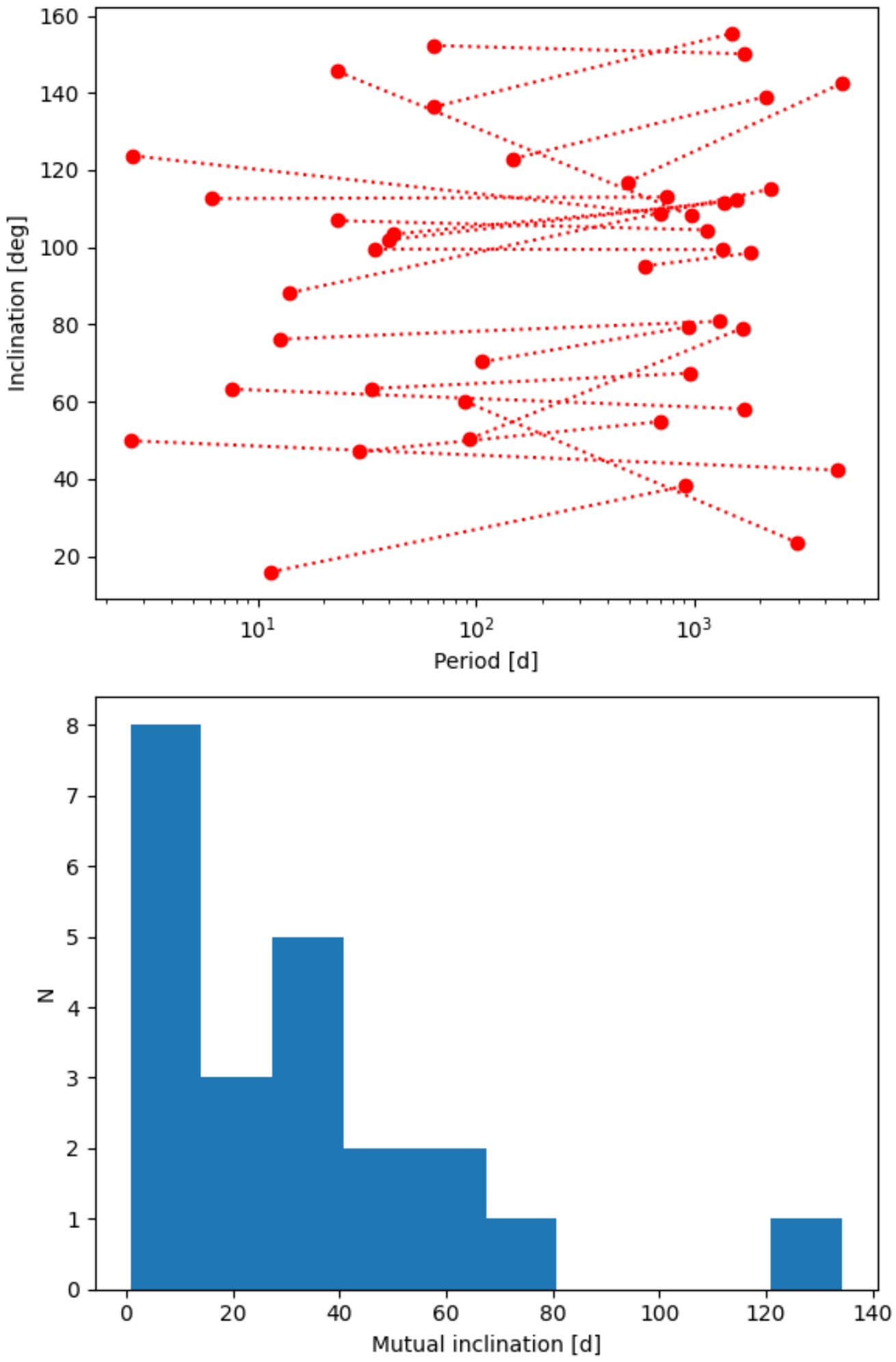

**Fig. 40.** Inclinations of candidate exoplanets with `OrbitalAlternativeMultiple` solutions. *Top:* inclination $i$ as a function of orbital period $P$. *Bottom:* distribution of the mutual inclination of the two companions.

#### 10.2.4. On the orbital alignment of S-type and P-type systems

The sample of transiting systems has been used as a laboratory to study the degree of orbital (mis)aligment of the transiting planets with distant stellar companions, as a key probe of planet formation processes in such systems. Wide stellar binaries that are transiting planet hosts (S-type systems) have been shown to have an abundance of systems in which the orbit of the transiting planet is aligned with the stellar orbit (Dupuy et al. 2022; Christian et al. 2022; Behmard et al. 2022; Lester et al. 2023; Rice et al. 2024), while this trend is less apparent in triple-star systems (Evans et al. 2024). As for P-type systems, the initial evidence for close alignment between stellar and planetary orbits provided by the discoveries of circumbinary transiting planets (e.g., Martin 2018, and references therein) has been somewhat diluted by the detection of other P-type systems with techniques that do not allow to directly probe the degree of alignment.

The sample of 22 MAO candidates in systems with inner (19) and outer (3) stellar and high-mass BD companions offers a renewed opportunity to verify the relative alignment between planetary and stellar orbits, as astrometry allows to directly determine the mutual inclination angle $i_\mathrm{rel}$ between pairs of orbits. The top panel of Fig. 40 shows that the inclination of orbits of the exoplanet candidates in these systems is typically rather similar to that of the binary. The bottom panel of Fig. 40 shows that the mutual inclination distribution is far from isotropic, with a median of $i_{\rm rel} = 22$ deg, and $\sim 30\%$ of the sample having $i_{\rm rel} < 10$ deg. The distribution closely resembles that shown by Ségransan & et al. (2026) for a sample of 60 high-confidence stellar triples. While not formally included in the sample, we note that it is worth mentioning the VZ Cep system (2224632053890971520). The `EclipsingSpectroSB2` solution for the inner F+G double-line eclipsing binary (Torres & Lacy 2009) with $P = 1.18$ d has $i = 78 \pm 0.3$ deg, while the astrometric orbit for the outer $\sim 10$ $\mathcal{M}_{\rm J}$ companion ($P \sim 1200$ d) has $i = 34 \pm 23$ deg, pointing to a significantly misaligned systems with $i_{\rm rel} \gtrsim 44$ deg.

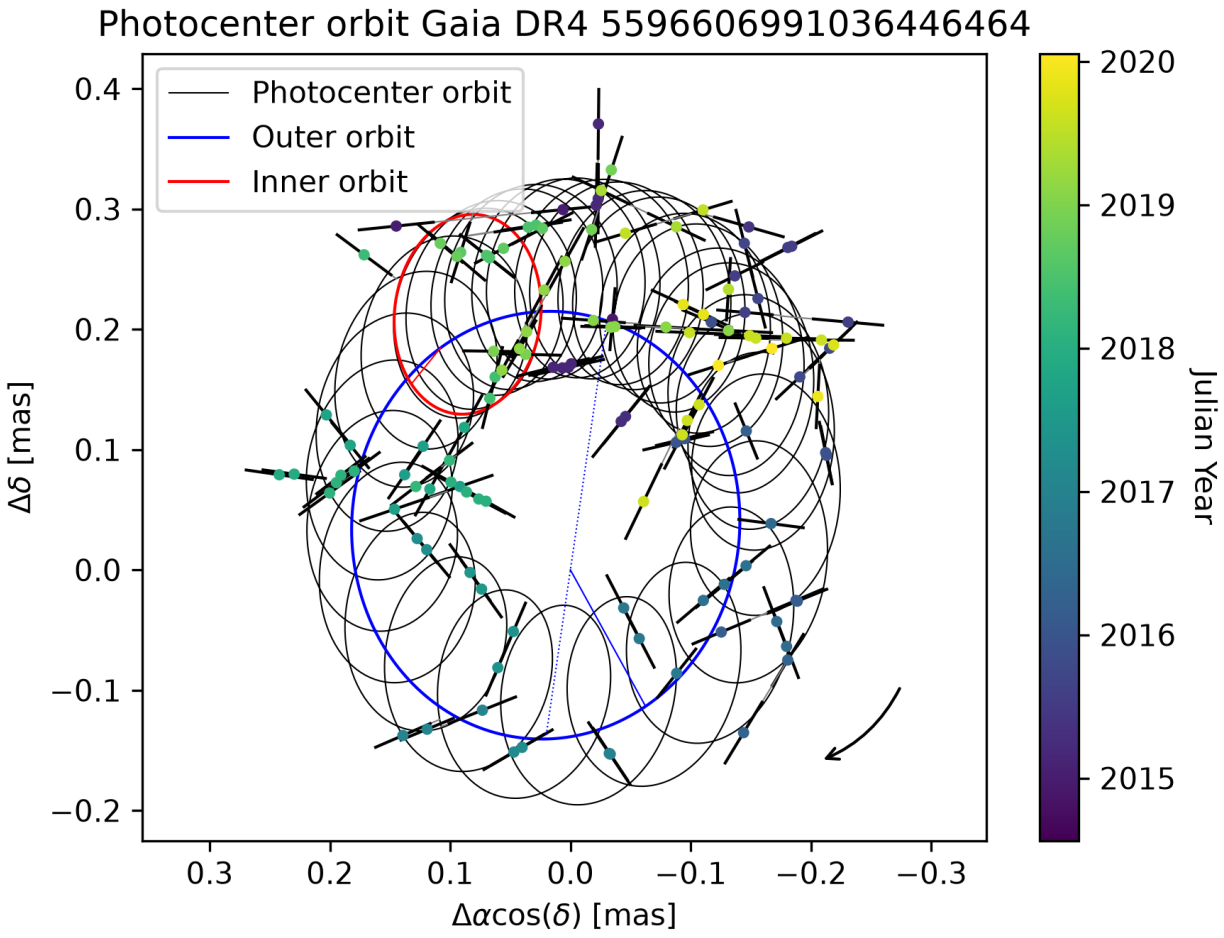

**Fig. 41.** Astrometric orbit of the MAO solution of *Gaia* DR4 5596606991036446464. The black solid line shows the fitted photocentric orbital model, while coloured points indicate observational epoch astrometry, colour-coded by epoch time. The blue and red solid lines show the individual orbit of the outer and inner companions respectively. Gray line segments connect observed positions ($\Delta\alpha\cos\delta, \Delta\delta$) to their corresponding modelled positions, and black bars represent astrometric measurement errors.

One of the 19 circumbinary candidates with MAO solutions corresponds to the $\sim 20$ $\mathcal{M}_{\rm J}$ companion orbiting on a quasi-coplanar orbit ($i_{\rm rel} \sim 5$ deg) the inner G+M binary ($P \sim 34$ d) HD 224810 AB that Ségransan & et al. (2026) confirmed based on a *Gaia*-only astrometry + RVS spectroscopy combined analysis. The configuration of the HD 224810 system has some similarities with the BEBOP-4 circumbinary system, and it helps boosting the confidence in *Gaia* DR4 astrometry to deliver precise measurements of masses and three-dimensional architectures (including mutual alignment) of multiple systems.

Fig. 41 shows the best-fit photocentric MAO models for the circumbinary candidate in the system *Gaia* DR4 5596606991036446464. In Appendix D we show additional illustrations of the best-fit photocentric MAO models for the four circumbinary candidates in the systems *Gaia* DR4 6034241519750043136 (Fig. D.6), *Gaia* DR4 2903754309959700224 (Fig. D.7), *Gaia* DR4 1391665478028661120 (Fig. D.8), and *Gaia* DR4 2205082599714592896 (Fig. D.9).

### 10.3. Candidates around young stars

Several young systems are discussed individually in Sect. 5.1: $\beta$ Pic c, a new inner candidate around HR 8799, and the candidates around the M dwarf 2MASS J02192210−3925225 and the T Tauri star PDS 70. Here we consider the young hosts as an ensemble. $\beta$ Pic and HR 8799 are A-type stars close to the main sequence, where the HRD test of the companion flux works as intended, and both have high $\mathcal{P}_{\rm exo}$ (1.00 and 0.75). The typical young host is different: a low-mass star lying well above the main sequence, like 2MASS J02192210−3925225 ($\mathcal{P}_{\rm exo} = 0.25$) and PDS 70 ($\mathcal{P}_{\rm exo} = 0.12$). The discussion below applies mainly to such systems.

We define the young sample from the position in the HRD. It contains 305 non-giant hosts with $1.5 < (G_{\rm BP} - G_{\rm RP})_0 \leq 4.4$ that lie more than 1 mag above the empirical *Gaia* DR4 single-star main sequence of Babusiaux et al. (2026). This is above the equal-mass binary sequence (+0.75 mag); only equal-mass triples (up to +1.19 mag) can reach just above the threshold. We add 45 hosts closer to the main sequence that are independently flagged as young, either by the *Gaia* DR4 YSO variability class, by H$\alpha$ emission (Delfini et al. 2025), or by membership of a young moving group according to BANYAN $\Sigma$ (Gagné et al. 2018). The total, 350 hosts, is about 5% of the non-giant astrometric candidates. About two thirds of the 305 elevated hosts are also flagged as young by these independent indicators. The hosts are mostly nearby (median distance 125 pc) M dwarfs of $\sim 0.2$ $M_\odot$. Their dark-companion masses (null flux ratio) are $M_c \approx 9$–$20\,\mathcal{M}_{\rm J}$ (16th–84th percentiles; `m2_lower` $\approx 7$–$15\,\mathcal{M}_{\rm J}$).

For main-sequence hosts, the HRD rules out luminous companions. A main-sequence M dwarf of a given colour has an almost fixed luminosity, and a companion bright enough to dilute the photocentre motion would lift the system by up to 0.75 mag. A host lying on the single-star main sequence therefore cannot have such a companion. This works because the main sequence is a thin, age-independent reference.

Pre-main-sequence stars have no such reference. They are still contracting, so their brightness at a given colour depends on their age. The extra 0.75 mag of an equal-mass companion is equivalent to being two to three times younger ($L \propto t^{-2/3}$ on the Hayashi track). A young single star and a slightly older near-equal-mass binary therefore occupy the same position in the HRD. In the computation of $\mathcal{P}_{\rm exo}$ and $\mathcal{P}_{\rm low}$, the single-star term is the best match of the isochrones (of all ages, including the pre-main sequence) for a null flux ratio, and the binary term is the best match for any non-zero flux ratio (Sect. 11.9.3.1 of Arenou et al. 2026). For young stars both are acceptable, and the documentation itself warns that the twin sequence can be confused with the pre-main-sequence location. The pre-main-sequence position also makes the primary mass poorly constrained (Sect. 11.9.2.1 of Arenou et al. 2026; median relative uncertainty of 29% for our young hosts).

This has three consequences for the catalogue:

- *Low probabilities.* Above $\sim 1.5$ mag, the HRD term settles at a value set by the isochrone priors, and both $\mathcal{P}_{\rm exo}$ and $\mathcal{P}_{\rm low}$ saturate at $\approx 0.25$, whatever the quality of the orbit. Only 7 young hosts have $\mathcal{P}_{\rm exo} > 0.5$, while a quarter of all candidates with $0.2 < \mathcal{P}_{\rm exo} < 0.3$ are young.
- *A gap in the HRD* between the equal-mass binary sequence and the young stars (Fig. 2). The gap is a selection effect: the heights above the main sequence of all *Gaia* NSS orbits within 500 pc are continuously distributed. Between 0.9 and 1.3 mag, a binary fit that places the primary on the main sequence is almost always preferred, so only $\sim 0.2\%$ of these orbits pass the selection. The same holds for stars independently known to be young.

- *Masses are lower limits.* The catalogue masses assume a dark companion. A luminous companion cannot be excluded, so the upper bounds `m2_upper` have a median of 323 $\mathcal{M}_J$ (0.3 $M_\odot$). Only 2.3% of the young candidates have `m2_upper` $< 30\,\mathcal{M}_J$, compared with 20% in the field.

**Planets, brown dwarfs, or stellar binaries?** The catalogue quantities cannot distinguish these possibilities for an individual young candidate, but several properties of the ensemble indicate that stellar binaries are common.

- A near-equal-mass M-dwarf pair ($q \approx 0.85$–$0.95$) has a strongly diluted photocentre orbit. Interpreted as a dark companion, it gives an apparent mass $M_c \approx 6$–$19\,\mathcal{M}_J$, matching the young candidates, and it adds 0.6–0.7 mag to the brightness of the system.
- At fixed host mass, period, magnitude and distance, the dark-companion mass of all NSS orbits decreases smoothly with height above the main sequence: the median $M_c$ falls from $\approx 71\,\mathcal{M}_J$ on the main sequence to $\approx 29\,\mathcal{M}_J$ among young stars, with no sign of a separate low-mass population. This is the behaviour expected if increasingly luminous companions dilute the orbits.
- The eccentricities of the young candidates match those of young stars with stellar-mass companions, not those of high-probability field candidates.

The other *Gaia* diagnostics do not help. RUWE, the astrometric excess noise and the image-parameter diagnostics measure the same photocentre motion. The hosts are too faint for *Gaia* spectroscopic orbits, and none has an SB1 or SB2 solution. The predicted reflex amplitudes ($\approx 0.3$–$1\,\mathrm{km\,s^{-1}}$) are below the *Gaia* radial-velocity uncertainties. We therefore regard this sample as a mixture of substellar companions and diluted stellar binaries, whose planetary fraction is unknown and possibly small. Its $\mathcal{P}_{\mathrm{exo}}$ values should not be compared with those of main-sequence hosts.

**Breaking the degeneracy.** The HRD test fails for young stars only because their single-star reference sequence is unknown. Where the age is constrained independently, for example by membership of an association or open cluster, the single-star sequence of the coeval members can replace the field main sequence as the reference. This requires enough members to define the sequence, but not the absolute age.

**Illustration: Scorpius–Centaurus.** We illustrate the coeval test with Sco-Cen, the richest young association in our sample. Of the young candidates, 66 (19%) are members of its two main subgroups, Upper Centaurus–Lupus (UCL) and Lower Centaurus–Crux (LCC), according to Ratzenböck et al. (2023b). The two subgroups have the same age ($\approx 15$ Myr; Ratzenböck et al. 2023a), and we treat them as a single coeval population. We exclude Upper Scorpius, which is younger ($\approx 10$ Myr), has a larger internal age spread and higher extinction, and would need its own reference sequence. We built the empirical single-star sequence from the 5 831 kinematic members of Ratzenböck et al. (2023b) with RUWE $< 1.4$, excluding the candidates, and measured the offset of each candidate from it, using *Gaia* DR4 photometry and parallaxes (NSS parallaxes for the candidates; Fig. 42).

- The reference members scatter around the sequence (median offset +0.02 mag; 16% lie more than 0.4 mag above it).
- The candidates lie +0.73 mag above it (16th–84th percentiles +0.39 to +1.05 mag), and 83% are more than 0.4 mag above. This matches the offset predicted if the orbits are due to luminous companions (median +0.60 mag, $q \approx 0.87$), computed from $a_0/\varpi$, $P$ and $M_1$.
- The other 215 UCL and LCC members with NSS orbits do not enter the catalogue, but they also lie above the sequence. Those with `m2_lower` $< 30\,\mathcal{M}_J$, which failed the probability cuts, are offset by +0.65 mag, like the candidates. The offset is therefore a property of stars with detectable orbits, not a result of the probability cuts.

A mixture model of the offsets gives a dark-companion fraction consistent with zero, with a 95% upper limit of 11%. For dark companions the model uses the offset distribution of the reference members; for luminous companions it uses the same distribution shifted by the predicted offset of each object. Building the reference sequence only from the 3 025 members with a SigMA membership stability of at least 90% gives the same result (candidate offset +0.67 mag; 95% upper limit 14%). In UCL and LCC at least, the young candidates are therefore predominantly unresolved near-equal-mass stellar binaries, whose diluted orbits mimic planetary-mass companions. Only five lie within 0.15 mag of the coeval sequence and remain viable substellar candidates. Applying the same test to other associations and clusters with well-defined membership is a natural next step.

**Debris-disc hosts.** Of the 154 debris-disc hosts with *Gaia* identifiers in the SPHERE sample of Engler et al. (2025), 23 have DR4 NSS solutions and four enter the catalogue: $\beta$ Pic, HR 8799 and HD 52265, discussed in Sect. 5.1, and HD 30422, the only new candidate (Fig. 43). At 0.4–0.7 Gyr (Iliev & Barzova 1995; David & Hillenbrand 2015), HD 30422 is not young, but its companion orbits well inside its resolved debris belts (Morales et al. 2016).

## 10.4. Candidates around white dwarfs

We identified candidates orbiting white dwarfs (WDs) as catalogue entries whose position in the HRD lies on the white dwarf sequence, close to the DR4 mean white dwarf track (grey line in Figs. 2 and 11). This selects 14 candidates (Table 2): 13 single-companion candidates (eight `Orbital`, four `OrbitalAlternative` and one `OrbitalPoorlyConstrained` solutions) and one multiple-companion candidate, van Maanen 2 (an acceleration plus jerk solution). The hosts lie at distances of 4.3–141 pc and have $10.5 < M_G < 14.7$. As described in Sect. 11.9.2.3 of Arenou et al. (2026), white dwarfs are assigned a fixed mass $M_1 = 0.65 \pm 0.16\ M_\odot$ instead of a mass from isochrone fitting, and the HRD part of $\mathcal{P}_{\mathrm{exo}}$ and $\mathcal{P}_{\mathrm{low}}$ is computed with respect to the mean white dwarf track instead of isochrones (see below).

The astrometric lower-bound masses of the companions span 1.4–30 $\mathcal{M}_J$ (median 19 $\mathcal{M}_J$), that is, from the planetary to the brown-dwarf regime. The upper bounds, however, are unconstrained: for all 14 candidates `m2_upper` $= 0.82$–$0.97\,M_\odot$, because the flux ratio of the pair is not constrained and the astrometric mass function (Eq. 1) cannot distinguish a dark low-mass companion from a luminous, more massive one. The classification probabilities span the full range: four candidates have $\mathcal{P}_{\mathrm{exo}} > 0.5$ (van Maanen 2, VVV J141159.32−592045.7, EGGR 199 and Stein 2051 B), four have $0.1 < \mathcal{P}_{\mathrm{exo}} \leq 0.5$, and six have $\mathcal{P}_{\rm exo} \leq 0.1$ (0.009–0.085) and are selected through $\mathcal{P}_{\rm low} \geq 0.89$. The latter have `m2_lower` = 22–30 $\mathcal{M}_{\rm J}$, so that most of the mass posterior lies above the 20-$\mathcal{M}_{\rm J}$ limit that defines $\mathcal{P}_{\rm exo}$.

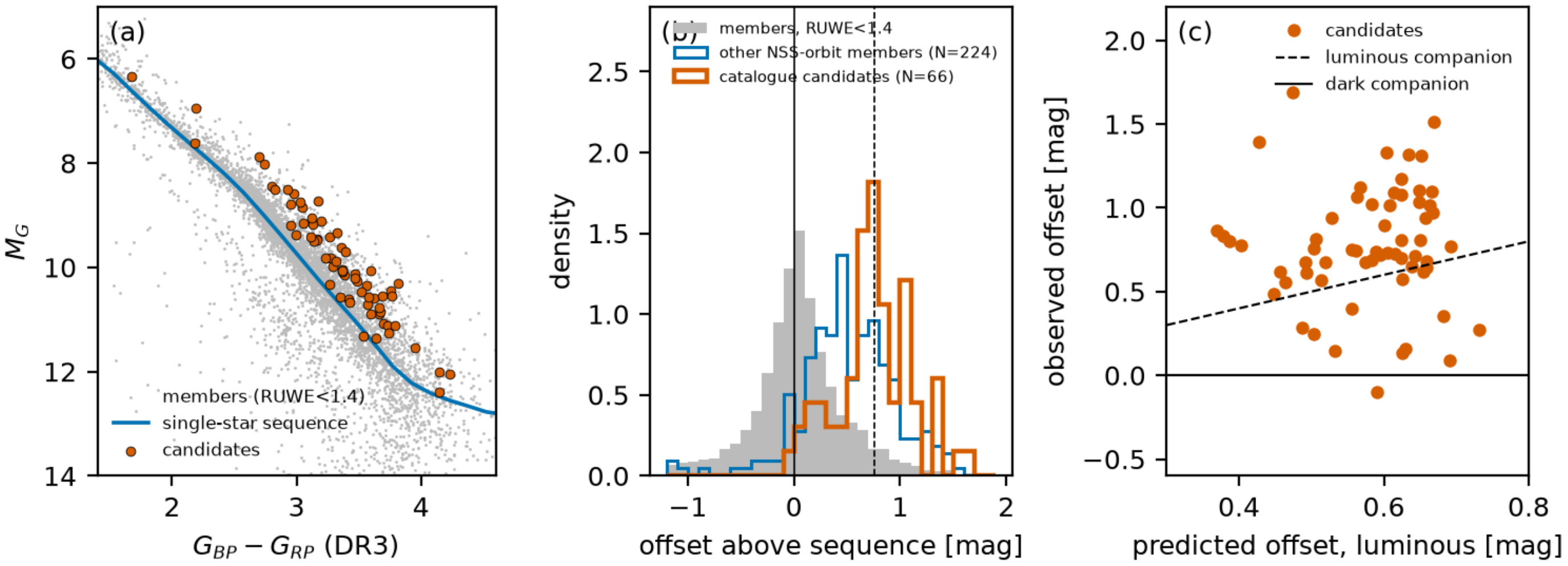

**Fig. 42.** Illustration of the coeval sequence test for the 66 young candidates in Upper Centaurus–Lupus and Lower Centaurus–Crux (*Gaia* DR4 photometry). (a) Colour–magnitude diagram of members from Ratzenböck et al. (2023b) with RUWE $< 1.4$ (grey), their empirical single-star sequence (blue line) and the catalogue candidates (orange). (b) Offset above the single-star sequence for the reference members (grey), for the other members with NSS orbits that are not in the catalogue (blue), and for the catalogue candidates (orange). The solid and dashed lines mark the single-star sequence and the equal-mass binary offset (0.75 mag). (c) Observed offset against the offset predicted if the orbit were caused by a luminous companion, whose mass ratio is fixed by $a_0/\varpi$, $P$ and $M_1$. A dark companion predicts zero offset (solid line), a luminous one the dashed line.

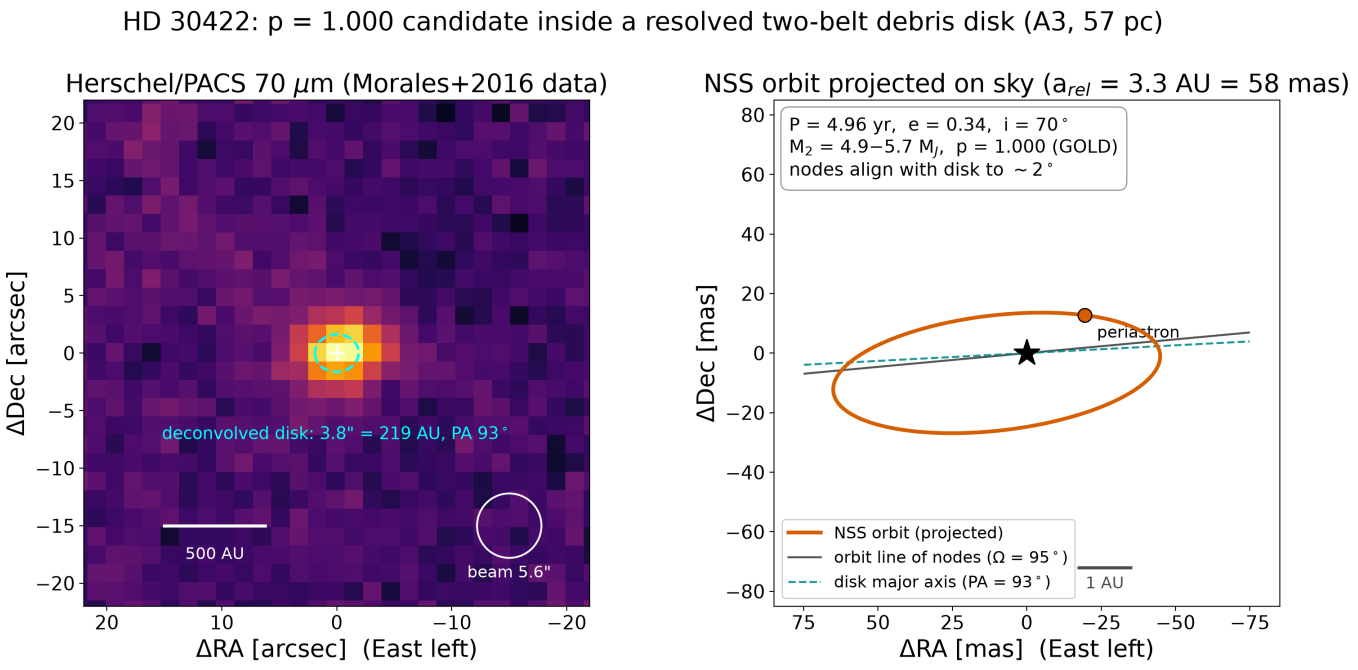

**Fig. 43.** The *Gaia* DR4 planet candidate inside the resolved debris disc of HD 30422 (EX Eri; A7, $\lambda$ Boo-type $\delta$ Sct star, 57 pc; $\mathcal{P}_{\rm exo} = 1.00$). *Left:* *Herschel*/PACS 70 $\mu$m image of the system (level-2.5 JScanam map from the Morales et al. 2016 programme). The dashed ellipse shows the deconvolved disc from the same data: major axis $3\farcs8$ = 219 AU at position angle 93 deg, inclination 31 deg. The cross marks the 70 $\mu$m centroid, which lies within $0\farcs5$ of the *Gaia* DR4 position; the PACS beam ($5\farcs6$) and a 500 AU scale bar are indicated. *Right:* the NSS orbital solution projected on the sky, on a $\sim 3000\times$ smaller scale ($P = 4.96$ yr, $e = 0.34$, $i = 70$ deg, $M_c = 4.9$–$5.7\,\mathcal{M}_{\rm J}$). The relative orbit ($a_{\rm rel} = 3.3$ AU = 58 mas) is scaled from the photocentre semi-major axis ($a_0 = 0.198$ mas) via Kepler's third law with $M_1 = 1.46\ M_\odot$; the star sits at the focus and periastron is marked. The orbit's line of nodes ($\Omega = 95.3$ deg, solid grey) is aligned with the disc major axis (dashed) to within $\sim$2 deg. The formal mutual inclination is 39 deg (79 deg under the retrograde fold), but the disc is only marginally resolved ($\sim$0.9 beams across), so the node alignment is the robust geometric statement; the companion orbits well interior to the disc, in the gap implied by the system's two-belt architecture (Morales et al. 2016).

#### Test against luminous companions.

For white dwarfs, the HRD test of the companion flux that protects the rest of the catalogue against luminous companions (Sect. 2.3) is carried out against an empirical mean white dwarf track (Sects. 11.9.2.3 and 11.9.3.1 of Arenou et al. 2026): the single-star term is computed from the distance to this fiducial line, with a dispersion of 0.07 mag for single white dwarfs, and the binary term from the same line shifted by the equal-luminosity offset of $-0.753$ mag (grey solid and blue dashed lines in Figs. 2 and 11). Since $\mathcal{P}_{\rm low}$ is the product of this HRD term and the probability that the companion mass lies below 80 $\mathcal{M}_{\rm J}$, $\mathcal{P}_{\rm low}$ is a lower bound on the HRD term, and the selection itself ($\mathcal{P}_{\rm exo} > 0.1$ or $\mathcal{P}_{\rm low} > 0.5$) already requires the candidates to lie close to the single white dwarf track. Eleven candidates have $\mathcal{P}_{\rm low} \geq 0.89$; for the six of them with low $\mathcal{P}_{\rm exo}$, the low value is due to the companion mass, not to the HRD position. For the three candidates with $\mathcal{P}_{\rm exo} \simeq \mathcal{P}_{\rm low}$, the mass posterior lies entirely below 20 $\mathcal{M}_{\rm J}$ and the probability directly measures the HRD term: 0.78 for EGGR 199, 0.38 for *Gaia* DR4 2055988582479610240 and 0.28 for L 279−25, which lie 0.31, 0.40 and 0.57 mag above the fiducial line, respectively. The last two are therefore displaced towards the equal-luminosity sequence, and a double white dwarf (allowed by `m2_upper`) cannot be excluded for them.

The HRD test does not, however, constrain companions much fainter than the white dwarf. A companion contributing less than $\sim 12\%$ of the $G$-band flux shifts the system by less than twice the single-star dispersion (0.14 mag); for our hosts this corresponds to companions with $M_G \gtrsim 12.6$–$16.8$, i.e. main-sequence stars below $\sim 0.15\ M_\odot$ for the brightest white dwarfs and down to the hydrogen-burning limit for the faintest, as well as brown dwarfs and cooler white dwarfs. No test on the maximum flux ratio is performed for white dwarfs, which is why `m2_upper` remains unconstrained. These objects should therefore be regarded as candidates only, and infrared photometry is the natural complementary test of the dark-companion assumption.

**Orbital architecture.** The orbital periods span 2.0 to 2 011 d. For $M_1 = 0.65\ M_\odot$ and the companion mass $M_c$ obtained from the astrometric mass function assuming a null flux ratio (of which `m2_lower` is the $1\sigma$ lower bound), the orbital separations are 0.03–2.7 au (Fig. 44), and the periastron distance of every candidate is smaller than 1.8 au. On the giant branches the progenitor reached radii of order 2.5 au (the value depends on the unknown progenitor mass), and its mass loss then expanded the orbits of any surviving companions, so that primordial planets are expected to survive only beyond $\sim 1.6$ au today (Sanderson et al. 2022, see below). The nine candidates inside this limit cannot be primordial: they must have survived a common-envelope phase or have migrated inwards after the formation of the white dwarf. This is the same situation as that of WD 1856+534 b (a transiting giant-planet candidate with $P = 1.4$ d; Vanderburg et al. 2020) and WD 0137−349 B (a brown dwarf in a post-common-envelope binary with $P = 116$ min; Maxted et al. 2006). The other five lie at 1.9–2.7 au, where survivors are possible, like the wide-orbit planet MOA-2010-BLG-477Lb detected by microlensing at $\sim 2.8$ au (Blackman et al. 2021). The eccentricity is measured at $\geq 2\sigma$ for only four candidates (van Maanen 2, 2MASS J18405933+3950016, EGGR 199 and Stein 2051 B); for the others it is consistent with zero. For EGGR 199 and Stein 2051 B, two of the five outer candidates, the eccentricity brings the periastron to $\approx 0.8$ and 1.3 au, which would require it to have been excited after the giant phases. The longest period, that of Stein 2051 B, is limited by the duration of the observations.

Two of the hosts have wide stellar companions. Stein 2051 B lies $\sim 10''$ from its M-dwarf primary, and GALEX J054625.8−203437 is the fainter component of a resolved pair in `nss_resolved_pair` (`ResolvedPairLinear` solution), with an M dwarf ($M_G \simeq 11.2$) at $3.9''$, i.e. 375 au at the common parallax of 10.48 mas; it is the white dwarf in the colour–magnitude diagram of candidates in resolved pairs (Fig. 36). Its 379-d candidate would therefore be an S-type companion of the white dwarf. However, its period differs from one year by only $2.2\sigma$ and the neighbour, $4''$ away, is $\sim 1.6$ mag brighter in $G$, a configuration known to produce spurious astrometric orbits (Holl et al. 2023a), so this candidate should be treated with particular caution.

**Comparison with predicted yields.** Two studies have predicted how many substellar companions to white dwarfs *Gaia* should find. Sanderson et al. (2022) evolved the known population of planets around main-sequence stars through the giant branches, including orbital expansion, tidal engulfment and the *Gaia* DR5 astrometric errors. They predicted $8 \pm 2$ detectable planets ($\leq 13\ \mathcal{M}_\mathrm{J}$) after the full 10-yr mission. About 90% of these lie at 3–3.9 au, and none lies inside 1.6 au, where planets are engulfed or tidally destroyed on the giant branches. The 5.5-yr baseline of DR4 restricts orbits to $P \lesssim 5.5$ yr, i.e. $a \lesssim 2.7$ au for a $0.65\ M_\odot$ white dwarf, so DR4 samples only the inner tail of that population, which contains $\sim$1 planet even in DR5.

- Nine of our 14 candidates lie inside 1.6 au, seven of them with $P < 1$ yr ($a = 0.03$–$0.67$ au). No primordial planets are expected there. With `m2_lower` mostly 17–30 $\mathcal{M}_\mathrm{J}$, these are better explained as brown dwarfs or low-mass stars that survived a common-envelope phase (like WD 0137−349 B), or as spurious solutions.
- The remaining five lie at 1.9–2.7 au with $P = 3.1$–$5.5$ yr, inside the DR4 window. Three of them have planetary lower-bound masses: *Gaia* DR4 2055988582479610240 (10.9 $\mathcal{M}_\mathrm{J}$), EGGR 199 (2.3 $\mathcal{M}_\mathrm{J}$) and Stein 2051 B (1.4 $\mathcal{M}_\mathrm{J}$). This already exceeds the $\lesssim 1$ planet expected at these separations. *Gaia* DR4 2055988582479610240 is, however, one of the two candidates displaced towards the equal-luminosity sequence, so its companion may instead be a white dwarf.

The earlier simulations of Silvotti et al. (2015) assumed a 5-yr mission, pre-launch errors and a simple orbital expansion without tides. For $P = 1$–$5$ yr they predicted a brown-dwarf-dominated sample: 3, 9, 26 and 106 companions in the 3–7, 7–13, 13–17 and 17–80 $\mathcal{M}_\mathrm{J}$ ranges. They noted that the $P < 2$ yr bin is probably overestimated because of the post-main-sequence period gap. The five candidates of our sample with $P = 1$–$5$ yr are also dominated by the higher masses: one below 13 $\mathcal{M}_\mathrm{J}$, one at 13–17 $\mathcal{M}_\mathrm{J}$, and three at 17–30 $\mathcal{M}_\mathrm{J}$. The numbers are much smaller than predicted, as expected from our `m2_lower` $< 30\ \mathcal{M}_\mathrm{J}$ and probability cuts.

Both comparisons point the same way. The short-period white dwarf candidates are unlikely to be primordial planets. At most one or two of the three long-period, planetary-mass candidates can be expected to be genuine planets, and DR5 will be needed to reach the 3–4 au region where most surviving planets should reside.

### 10.5. Candidates around ultra-cool dwarfs

Brown dwarfs and very low-mass stars (with masses $\lesssim 0.1\ \mathrm{M}_\odot$) are usually collectively dubbed as ultra-cool dwarfs (UCDs; Kirkpatrick et al. 1997; Reylé 2024). Multi-wavelength observations of accretion disks around UCDs (e.g., Pascucci et al. 2003; Apai et al. 2005; Ricci et al. 2012, 2017; Testi et al. 2016) have allowed to establish that dust grain growth, the first fundamental step of planet formation processes, might be ubiquitous even around UCDs. In standard models of core/pebble accretion UCDs typically host only small-mass planets (Liu et al. 2020; Shibata & Helled 2025), unless scenarios of multiple protoplanet formation, planet-planet collisions and long disc lifetimes are considered (Pan et al. 2024; Sanchez et al. 2026).

There are 50 known planets orbiting UCDs in the NASA archive, primarily discovered by microlensing techniques at intermediate separations and by direct imaging at wide orbital distances. A small but important sample of UCDs with planets discovered by transit and RV techniques is also present, which includes TRAPPIST-1 (Gillon et al. 2016), Teegarden's star (Zechmeister et al. 2019; Dreizler et al. 2024), and CD-35 2722 B (Hoy et al. 2026).[9] Ground-based astrometry has also contributed the discovery of a massive companion to TIC 388682292 / DENIS J082303.1-491201 (Sahlmann et al. 2013) and most recently the identification of a sub-Jovian-mass companion to DENIS-P J1253108-570924 (Sahlmann et al. 2026b). The global picture is that giant planetary companions ($M_c \gtrsim 0.3\ \mathcal{M}_\mathrm{J}$) to UCDs are not uncommon, as they make up $> 50\%$ of the presently known sample.

*Gaia* DR4 astrometry bears the potential to provide a fundamental observational test of planet formation around UCDs (Sozzetti 2014). In our catalogue we find 87 TBO candidates and 6 MAO candidates around UCD primaries with $\lesssim 0.1\ \mathrm{M}_\odot$. The sub-sample of candidates around BDs with $M < 75\ \mathcal{M}_\mathrm{J}$ is 14, of which 13 with TBO solutions and 1 with a MAO solution. This sub-sample includes TIC 388682292 (see Table

[9] Until consensus is reached on nomenclature, we do not consider the Jupiter-mass object orbiting the BD CD-35 2722 B as an exosatellite or exomoon, but simply the planetary companion around one of the two components of an M dwarf - BD binary system.

**Table 2.** White dwarf candidate sample (13 single-companion candidates and, for van Maanen 2, one multiple-companion candidate), ordered by orbital period. `m2_lower` and `m2_upper` are the astrometric lower- and upper-bound ($1\sigma$) companion masses in Jupiter masses, computed for a fixed host mass $M_1 = 0.65 \pm 0.16\ M_\odot$ (the upper bounds are unconstrained because the flux ratio is unknown); $\mathcal{P}_{\rm exo}$ and $\mathcal{P}_{\rm low}$ are the `exoplanet_candidate_hrd_proba` and `lowmass_candidate_hrd_proba` classification probabilities defined in Sect. 2.2.

| Name | `source_id` | `m2_lower` [$M_{\rm Jup}$] | `m2_upper` [$M_{\rm Jup}$] | Period [d] | Eccentricity | $\mathcal{P}_{\rm exo}$ | $\mathcal{P}_{\rm low}$ |
|---|---|---|---|---|---|---|---|
| LHS 1126 | 2349916559152267008 | 17.8 | 943 | $2.038 \pm 0.0002$ | $0.00 \pm 0.07$ | 0.269 | 1.000 |
| van Maanen 2 | 2552928187080872832 | 10.2 | 897 | $6.238 \pm 0.0006$ | $0.68 \pm 0.15$ | 0.960 | 1.000 |
| VVV J141159.32−592045.7 | 5867776696271127424 | 9.7 | 900 | $10.611 \pm 0.0045$ | $0.41 \pm 0.30$ | 0.973 | 0.999 |
| MCT 0128−3846 | 5009694457291031168 | 20.5 | 941 | $60.804 \pm 0.1109$ | $0.20 \pm 0.21$ | 0.136 | 0.997 |
| EC 09395−1518 | 5685624040829463552 | 29.0 | 1013 | $74.330 \pm 0.3983$ | $0.11 \pm 0.34$ | 0.032 | 0.961 |
| PG 0945+246 | 643183348419998336 | 29.6 | 976 | $124.3 \pm 0.2$ | $0.06 \pm 0.08$ | 0.009 | 1.000 |
| 2MASS J18405933+3950016 | 2098419251579450880 | 28.1 | 976 | $243.8 \pm 0.6$ | $0.14 \pm 0.07$ | 0.011 | 0.895 |
| GALEX J054625.8−203437 | 2966010445031835520 | 22.0 | 959 | $378.9 \pm 6.3$ | $0.14 \pm 0.31$ | 0.085 | 0.939 |
| L 279−25 | 6471102606408911360 | 16.9 | 922 | $462.4 \pm 3.1$ | $0.15 \pm 0.09$ | 0.126 | 0.281 |
| *Gaia* DR4 2055988582479610240 | 2055988582479610240 | 10.9 | 902 | $1149.8 \pm 37.8$ | $0.30 \pm 0.17$ | 0.373 | 0.380 |
| GALEX J175631.8−612005 | 5911567667393548288 | 23.9 | 964 | $1199.4 \pm 40.6$ | $0.11 \pm 0.14$ | 0.041 | 0.951 |
| LP 579−33 | 2707796667595813248 | 30.0 | 989 | $1525.3 \pm 102.9$ | $0.68 \pm 0.40$ | 0.013 | 0.996 |
| EGGR 199 | 1711005951573009792 | 2.3 | 857 | $1895.6 \pm 146.1$ | $0.69 \pm 0.09$ | 0.781 | 0.781 |
| Stein 2051 B | 470826482637310848 | 1.4 | 856 | $2011.4 \pm 263.1$ | $0.52 \pm 0.07$ | 1.000 | 1.000 |

C.1). In the main sample of candidates 23% have $M_c < 10\ \mathcal{M}_{\rm J}$, while this fraction grows to 42% for the candidates around BDs, with no companions identified with $M_c > 20\ \mathcal{M}_{\rm J}$ (with the caveat of the common 50 $\mathcal{M}_{\rm J}$ primary mass value provided in the `nss_masses` Table). The lowest-mass companion in the full UCD sample of TBO+MAO candidates is found around the M7.5 dwarf LP 655-48 (*Gaia* DR4 3200303384927512960) and has $P = 1114$ d and $M_c = 0.49\ \mathcal{M}_{\rm J}$, while around BDs it is the $M_c = 1.51\ \mathcal{M}_{\rm J}$ companion with $P = 716$ d around GJ 1001 BC (*Gaia* DR4 4996141155411984128). The latter system is of particular interest: GJ 1001 BC is the secondary of a stellar system with primary the mid-M dwarf GJ 1001 A ($d = 12.14 \pm 0.02$ pc), and it is a known L5+L5 binary BD (Golimowski et al. 2004), directly resolved by HST with a separation of $\sim 0.09$ arcsec. Golimowski et al. (2004) inferred an orbital period $P = 2.9 \pm 0.5$ yr, compatible at $\sim 2\sigma$ with the one from the *Gaia* solution. We therefore conclude that this TBO candidate is a false positive. The MAO candidate around the BD 2MASS J07003664+3157266 AB (*Gaia* DR4 890663968224294400) is also particularly interesting. It was resolved in an L3.5+L6 double system with a separation of $\sim 0.17$ arcsec by Reid et al. (2006) using HST/NICMOS. With $\Delta M \sim 1.2$ mag at J band, the inferred masses are in ballpark of $\sim 70\ \mathcal{M}_{\rm J}$ and $\sim 60\ \mathcal{M}_{\rm J}$. Konopacky et al. (2010) reported a separation of $\sim 0.2$ arcsec using Keck/NIRC2 in a program to determine orbital solutions of UCDs. At a distance of 11.3 pc, the linear separation of $\sim 2$ au would translate in a period of $\sim 15$ yr. The `OrbitalAlternativeJerk` solution for 2MASS J07003664+3157266 AB identifies a close-in companion with $P = 222 \pm 3$ d and $M_c = 3.8\ \mathcal{M}_{\rm J}$ in addition to the astrometric acceleration potentially due to the B component. The alternative explanation is that the inner orbit of the exoplanet candidate is effectively spurious.

## 11. A simple occurrence rate calculation

Exoplanet demographics focuses on statistical studies of the exoplanet population to establish planetary frequencies based on the knowledge of (and trends with) planetary and stellar host parameters. Today the field is in full bloom (for recent reviews of demographics studies see e.g., Gaudi et al. 2021; Biazzo et al. 2022a; Cloutier 2026).

To illustrate some aspects of the *Gaia* DR4 exoplanet candidate catalogue potential for demographics studies, we performed a preliminary completeness calculation on a volume-limited sample of solar-type stars. We started selecting all the TBO candidates with `Orbital` solutions (to homogeneity of filtering criteria) with $\varpi > 10$ mas orbiting FGK-type stars with mass $0.65 < M_1 < 1.4\ {\rm M}_\odot$, for a total of 276 candidate planets. We then defined a reference sample selecting from the *Gaia* DR4 archive all sources with $\varpi > 10$ mas and $0.65 < M_1 < 1.4$, for a total of 60 766 sources. To account for the observed stellar multiplicity fraction, we reduced the number of sources in the reference sample by $\sim 50\%$ (Raghavan et al. 2010) to 30 383.

To compute the completeness map, we adopted the injection-recovery framework from Pinamonti & Sozzetti (2026), and applied the `Orbital` selection criteria for validity of the solutions described in the online documentation[10]. To better describe the unmodelled errors not taken into account by the formal uncertainties (Hernandez et al. 2026), we added in quadrature an additional error of 30 $\mu$as and 60 $\mu$as for stars fainter and brighter than $G = 9$, respectively. To reduce computation time, the completeness map was computed on all 276 exoplanetary candidates, and a subsample of 1500 randomly-drawn sources from the nearby FGK sample.

The resulting period-mass map is shown in Fig. 45. As expected, we can see that the detectability drops rapidly after $P = 2000$ d (due to limitations in the phase coverage) as well at short periods (due to the decreasing amplitude of the perturbations and bad sampling). To compare with long-period giant planets (cold Jupiters, CJs) occurrence rates computed from RVs (e.g. Bonomo et al. 2025; Naponiello 2026), we computed the average completeness for periods between $365.25 < P < 3000$ d ($1 < a < 4$ au) and masses between $1 < M_c < 20\ \mathcal{M}_{\rm J}$. We obtain a completeness of 38.7%. From this and from the number of candidates detected within this region, 246, we can compute the occurrence rates via the Poisson distribution (e.g. Pinamonti et al. 2022, 2023), obtaining $f_{\rm CJ} = 2.08^{+0.16}_{-0.1}\%$. This value is lower by a factor of $\sim 2.5$ with respect to the latest examples of occurrence rates computed from RVs, $f_{\rm CJ,RV} = 5.40^{+0.62}_{-0.71}\%$ (Naponiello 2026).

While this can be an indication of a lower occurrence rate of CJs than previously thought, several factors can play a role and must be considered, which include:

- *Selection function*: long-term high-precision spectroscopic monitoring intrinsically introduces selection biases in the observed sample, as only quiet, bright, single stars would be observed over several years. On the other hand, the *Gaia*

[10] https://www.cosmos.esa.int/web/Gaia-users/archive/gdr4-documentation

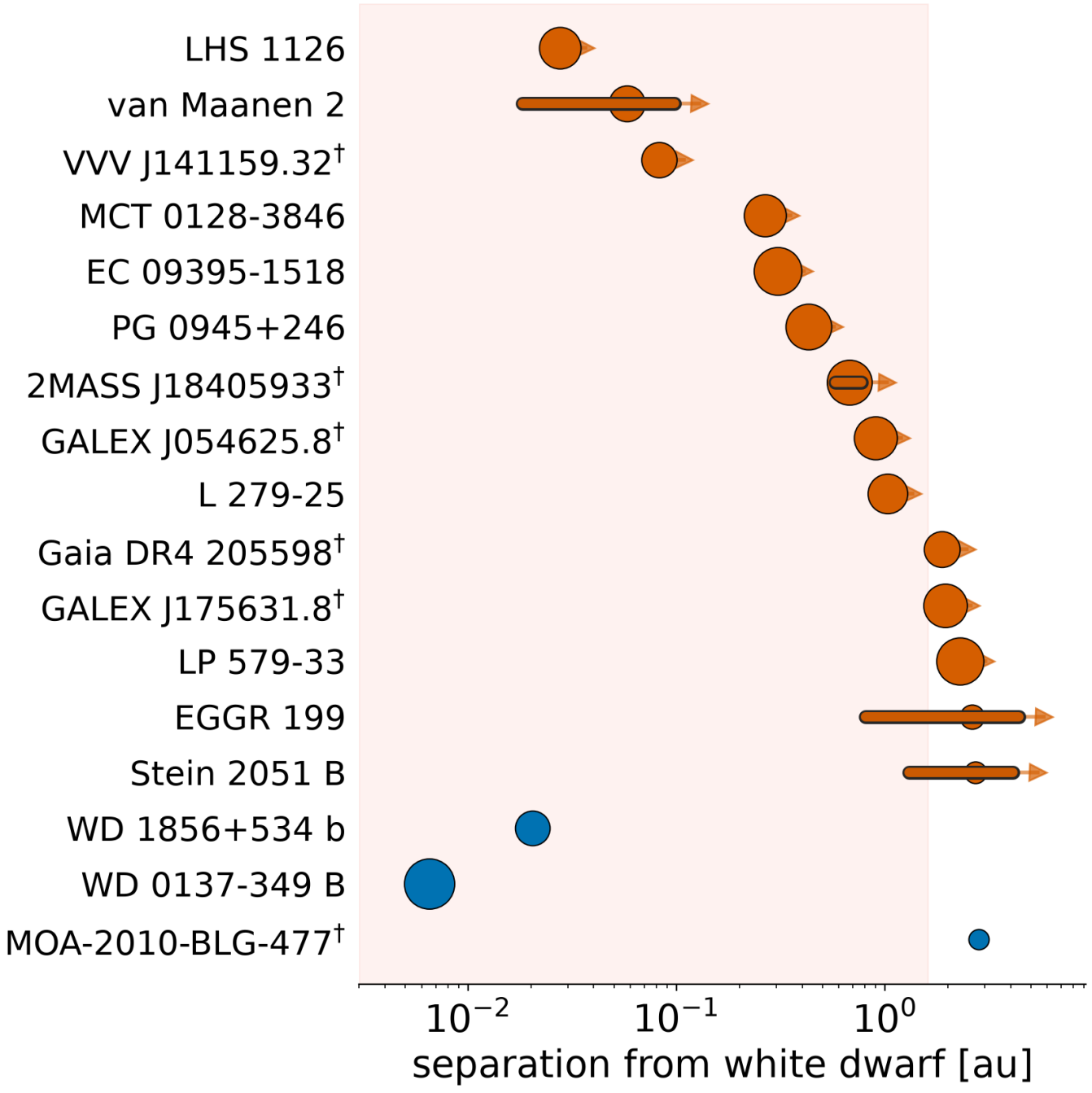

**Fig. 44.** Orbital architectures of the 14 white dwarf candidates (13 single-companion and one multiple-companion candidate; Sect. 10.4; orange), ordered by orbital separation, compared with three white dwarf companions found by other techniques (blue): WD 1856+534 b (transiting giant-planet candidate), WD 0137−349 B (brown dwarf that survived a common-envelope phase) and MOA-2010-BLG-477Lb (wide-orbit giant planet detected by microlensing). Names marked † are abbreviated; the full names are VVV J141159.32−592045.7, 2MASS J18405933+3950016, GALEX J054625.8−203437, Gaia DR4 2055988582479610240, GALEX J175631.8−612005 and MOA-2010-BLG-477Lb. Each point marks the relative semi-major axis for $M_1 = 0.65\,M_\odot$ and the companion mass $M_c$ derived from the astrometric mass function for a null flux ratio (`m2_lower` in Table 2 is its $1\sigma$ lower bound; using it instead changes the separations by less than 1%); the point size scales with $\sqrt{M_c}$. Horizontal bars span periastron to apastron for the four candidates whose eccentricity is significant at $\geq 2\sigma$ (van Maanen 2, 2MASS J18405933+3950016, EGGR 199 and Stein 2051 B); for the others the eccentricity is consistent with zero and no bar is drawn. The thin arrows extend the outer edge of each orbit to the separation implied by the same period for the unconstrained upper-bound mass `m2_upper` $= 0.82$–$0.97\,M_\odot$, i.e. ~30% further out. The shaded region ($< 1.6$ au) marks the separations inside which no primordial planets are expected to survive the giant-branch evolution of the progenitor (Sanderson et al. 2022): companions there must have survived a common-envelope phase or migrated inwards afterwards.

nearby FGK sample is a volume-limited sample with very little selection biases;

- $M_c$-$M_c \sin i$ degeneracy: although high-precision RV surveys are usually very complete to planetary signals of Jupiter-like planets, the mass-inclination degeneracy cannot be solved with RVs alone, and can affect the derived occurrence rates;
- *False positives*: ever since *Gaia* DR3, astrometric false positives have been a known problem in the detection of planetary-mass astrometric signals (Gaia Collaboration et al. 2023a; Marcussen & Albrecht 2023; Barbato et al. 2026). The selection criteria adopted to mitigate this issue are discussed in detail in Sect. 2. However, this selection is difficult to consistently take into account in an injection-recovery simulation, and this can affect both the number of candidates taken into account and the computation of the completeness;

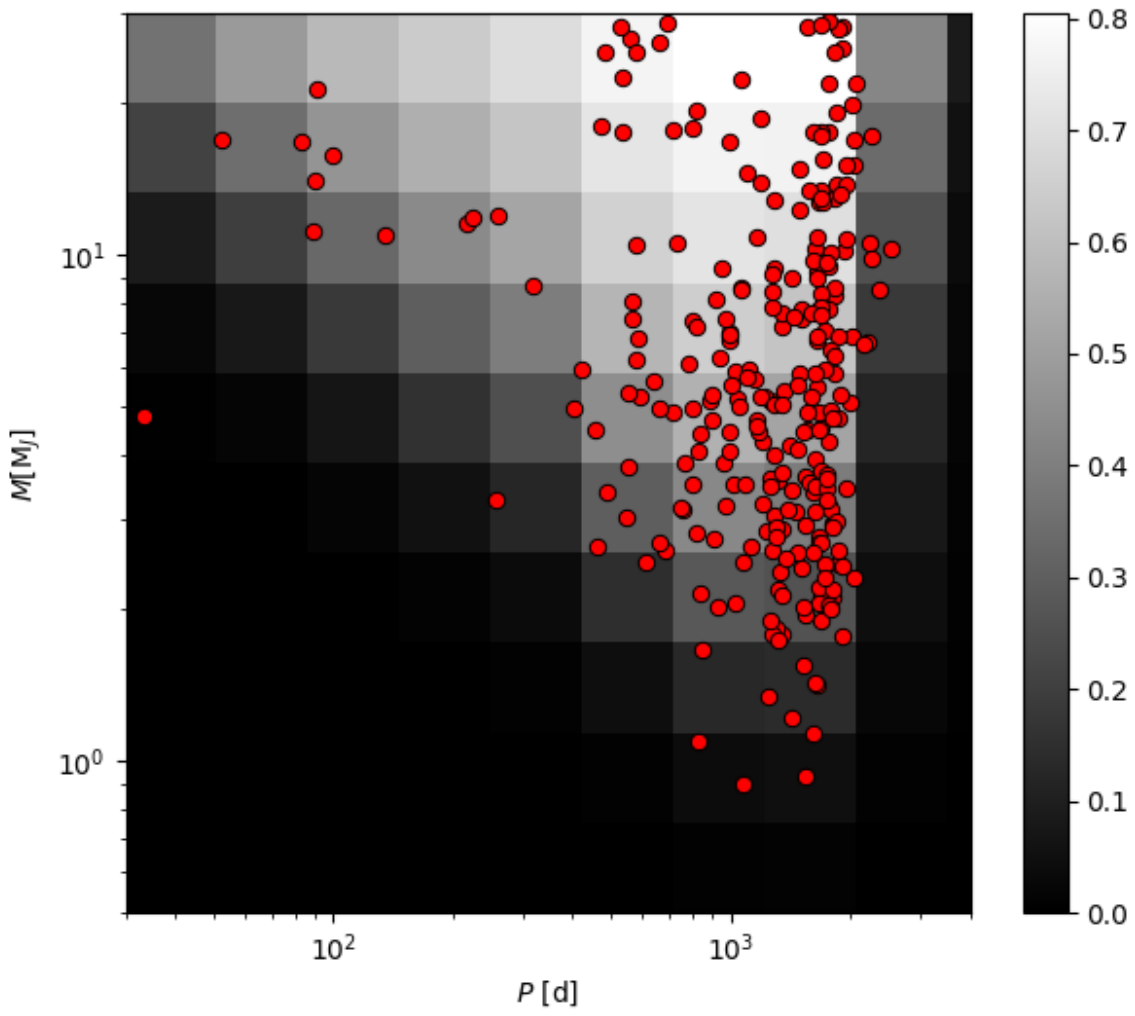

**Fig. 45.** Period-mass completeness map of the FGK 100 pc sample. Grey scale represents the completeness, while red circles mark the planetary candidates in the sample.

- *Exoplanet multiplicity*: a significant number (yet to be fully understood) of multiple giant planet systems is marginally accessible to *Gaia* DR4 astrometry, and taking into account confusion effects in astrometric signal detection due to the presence of unmodelled companions is a non-trivial task, even in the limit of modest (7%) occurrence rates of high-multiplicity giant-planet systems (e.g., Naponiello 2026; Li & Zhu 2026);
- *Astrometric uncertainties*: while we tried to take into account additional error sources using global figures of merit as discussed above, the *Gaia* astrometric error budget is difficult to simulate on a single-source basis in a straightforward injection-recovery framework, and this might cause our completeness to be overestimated;
- *Aliasing*: due to the uneven sampling of and intrinsic one-dimensional nature of the *Gaia* observations, short- and long-period aliases can greatly affect the detection of Keplerian signals, especially for low-mass companions. This can results in spurious solutions that are retained (Sahlmann et al. 2026a) and/or reduce the number of planetary candidates included in the analysis, as some bona-fide detectable Keplerian signals might have been overshadowed by aliases which were then discarded by the adopted filtering procedures, lowering the planetary occurrence rates computed from the sample.

All these factors combined mean that an accurate computation of planetary occurrence rates based on the *Gaia* DR4 astrometric exoplanet candidates is a complex matter that will require very careful definitions of the statistical modelling frameworks.

## 12. Final catalogue table description

The full *Gaia* DR4 exoplanet candidate catalogue is delivered in Table `gaia_exoplanet_candidates`. Following the naming of Gaia's exoplanet candidates initially defined for DR3[11], it is constructed assigning Gaia-ASOI, Gaia-RVOI and Gaia-TROI numbers to candidates identified by astrometry, RVs, and transit photometry. Table `gaia_exoplanet_candidates` contains following column: a) `gaia_candidate_id` contains the list of catalogue names; b) `gaia_confirmed_id` lists confirmed *Gaia* planets with the convention Gaia-#b; c) `known_system` contains identifiers of already known systems; d) `origin` contains identifiers for the candidate selection criteria from this work, from Ségransan & et al. (2026), or both; e) `solution_type` lists the corresponding solution(s) adopted from the DR4 archive; f) `comments` reports additional information, such as false positive identification.

[11] https://www.cosmos.esa.int/web/Gaia/exoplanets

The full *Gaia* DR4 exoplanet catalogue contains 8230 entries, including 72 Gaia-ASOIs from DR3, 8009 new Gaia-ASOIs (7535 TBO candidates and 474 MAO candidates) selected based on the criteria described in Section 2.2, 1053 new ASOIs selected as described in Ségransan & et al. (2026), of which 166 are not selected by our criteria because they fall below the $\mathcal{P}_{\rm exo}$ and $\mathcal{P}_{\rm low}$ thresholds or do not have a mass calculated in `nss_masses`. The catalogue further contains 60 Gaia-RVOI entries, including 40 new candidates, 10 DR3 RVOIs, and 10 known planets. The sample of Gaia-RVOIs has been selected as described in Section 8. The catalogue also contains 1007 Gaia-TROI entries from the `vari_planetary_transit` table: 204 sources in the known-planet group, 355 previously reported transit-like sources, and 448 additional sources. Of the latter, 362 are retained as new candidates after vetting (see Section 9 and Binnenfeld et al. 2026).

## 13. Summary and discussion: prospects toward DR5

**Table 3.** Number of *Gaia* DR4 TBO and MAO candidate exoplanets for different mass and probability ranges

| | $M_c < 30~\mathcal{M}_{\rm J}$ | $M_c < 20~\mathcal{M}_{\rm J}$ | $M_c < 13~\mathcal{M}_{\rm J}$ |
|---|---|---|---|
| **All** | 8230 | 5923 | 3654 |
| $\mathcal{P}_{\rm exo}, P_{\rm dark} > 0.5$ | 2829 | 2793 | 2303 |
| $\mathcal{P}_{\rm exo} = 1.0$ | 922 | 922 | 893 |
| $\mathcal{P}_{\rm low} > 0.5$ | 2350 | 222 | 82 |

Leveraging the 66 months of *Gaia* data utilized to produce the DR4 archive, in this work we have presented and described the first, long-awaited *Gaia* exoplanet candidate catalogue, and illustrated some aspects of its impact in the field based on investigations of its information content, quality, and limitations aimed at demonstrating the planet discovery potential achieved by *Gaia* within the DR4 boundaries.

The centrepiece is the sample of cold ($0.5 \lesssim a \lesssim 3.5$ au) giant planets ($M_c < 30~\mathcal{M}_{\rm J}$) uncovered by *Gaia* DR4 astrometry (naming convention: Gaia-ASOI-★). The *Gaia* DR4 catalogue of astrometric exoplanet candidates alone exceeds by a factor 1.27 the present-day sample of confirmed, validated, and candidate exoplanets maintained at `https://exoplanetarchive.ipac.caltech.edu/`, and is comparable in size to the catalogue at `https://exoplanet.eu/home/`. This is a very significant achievement: the *Gaia* DR4 astrometric exoplanet candidates catalogue provides a factor of 6.6 more candidates than the first major Kepler candidate data release in February 2011 (Borucki et al. 2011), twice as many as those selected in the final Kepler Data Release 25, and with only half of the full *Gaia* mission dataset analysed, it matches the full extent of the $> 8\,000$ Kepler Objects of Interest identified using the complete dataset of the Kepler mission (Thompson et al. 2018).

We have described the assumptions and caveats behind the catalogue production process, including the relevant diagnostics utilized for ranking the sub-sample of candidates (for which no confirmation was possible) in terms of false positive likelihood. Among the TBO candidates we identify 2503 with $\mathcal{P}_{\rm exo} > 0.5$, of which 855 have $\mathcal{P}_{\rm exo} = 1.0$, and 1053 candidates with $P_{\rm dark} > 0.5$ (see Ségransan & et al. 2026 for details). An additional 2291 candidates have $\mathcal{P}_{\rm low} > 0.5$ exclusively, bringing the total of high-confidence single exoplanet candidates to 59% of the full TBO sample. Among the MAO candidates, 160 have $\mathcal{P}_{\rm exo} > 0.5$. Of these, 67 companions have $\mathcal{P}_{\rm exo} = 1.0$. Finally, an additional 59 candidates have $\mathcal{P}_{\rm low} > 0.5$ exclusively, bringing the total of high-confidence exoplanet candidates in multiple systems to 46% of the full MAO sample. Table 3 shows a breakdown of total numbers of TBO+MAO candidates for representative ranges of planetary masses and probabilities[12].

We have discussed the basic statistical properties of the orbital solutions with one companion, presented arguments in support of the reliability of the solutions with 2 companions, but also showed that caution should be exercised when dealing with specific areas of the parameters space, particularly in the limit of very short orbital periods and magnitude of the astrometric signals close to the *Gaia* DR4 systematic noise floor.

Based on the updated knowledge of key stellar parameters such as mass and metallicity, we have provided benchmark statements on planetary parameters distributions and correlations with the stellar properties, and showed that the high-confidence candidate sample is primarily found around solar-type stars, while lower-mass primaries are likely affected by higher false-positive rates.

We have provided a sense of the reliability of the long-period orbital solutions based on cross-comparison with external catalogues, such as the Hipparcos-*Gaia* catalogues of astrometric accelerations and public RV databases of high-resolution spectrographs (HARPS, HIRES, CARMENES). Based on external catalogue information as well as converging results from the *Gaia*-only astrometric and spectroscopic channels we announce the confirmation of 8 TBO candidates, named Gaia-7 b through Gaia-14 b, discussed in Sections 6.1, 6.5 and 10.2.4, and listed in Table 4.

**Table 4.** Summary IDs of new confirmed *Gaia* exoplanets

| `source_id` | Catalogue Name | *Gaia* Naming |
|---|---|---|
| *Gaia* DR4 149005270337201792 | HD 26736 | Gaia-7 |
| *Gaia* DR4 6833477002991093888 | HD 200297 | Gaia-8 |
| *Gaia* DR4 1328866562170960384 | $\sigma^1$ CrB | Gaia-9 |
| *Gaia* DR4 6064303438971713920 | HD 120056 | Gaia-10 |
| *Gaia* DR4 5245128209236783616 | HD 89703 | Gaia-11 |
| *Gaia* DR4 5464191469967685504 | HD 85801 | Gaia-12 |
| *Gaia* DR4 1289189723013472000 | HD 131724 | Gaia-13 |
| *Gaia* DR4 2421123474787861120 | HD 224810 | Gaia-14 |

As a further demonstration of *Gaia* performance, we have made partial use of external RV data with two-fold aim. First, we have provide basic comparisons (robustness and biases in orbital parameter estimates) between *Gaia*-only solutions and solutions obtained either adopting priors from the spectroscopic orbits or directly combining astrometry and RV time-series. We have shown that the effective combination of the two techniques can resolve ambiguities in true companion properties (e.g., mass) and start making meaningful statements on the full three-dimensional architecture of multiple-planet systems and on the relative alignment of pairs planetary orbits (Section 7.3). Second, based on limited RV follow-up of a small, representative sample of new *Gaia* TBO candidates we have validated 19 of them (pending full confirmation from improved orbital phase coverage) and revealed the twin-binary nature of another 6.

[12] In Table 3 the row '$\mathcal{P}_{\rm low}$ only' indicates numbers of candidates when $\mathcal{P}_{\rm exo} < 0.1$, it is set identically equal to 0.0, or is not defined in `nss_masses`

We have then outlined the (internal and external) validation procedures and basic statistical properties of the samples of close-in ($a \lesssim 0.1$ au) exoplanet candidates unveiled by *Gaia* DR4 spectroscopy (naming convention: Gaia-RVOI-★) and transit photometry (naming convention: Gaia-TROI-★). Concerning spectroscopy, for pure single-lined (`SB1`) solutions (see Sect. 8), DR4 is certainly the best *Gaia* dataset, reaching very-low mass function regime for numerous systems, particularly due to the large number of transits with measured RVs. Nearing the noise limit, this necessitated a sensible but stringent filtering approach to avoid false positives due to intrinsic stellar RV variability (e.g., pulsations, starspots). After such filtering, based on quality information present in the *Gaia* catalogue, we further filtered the solutions on the basis of the related TESS light-curves, rejecting false positives produced by low-inclination eclipsing binaries. The final number of new spectroscopic candidates amounts to 40 systems still requiring confirmation. As for transit photometry, the *Gaia* DR4 processing substantially extends the DR3 proof of concept. The analysis covers 436 sources in the known-planet group and 355 previously reported transit-like sources, and retains 362 new candidates after vetting. Clear transit-like signals are also visible in the TESS photometry for roughly half of the new candidates. The catalogue demonstrates the value of the *Gaia* epoch photometry as a complementary all-sky transit data set, while also illustrating the limitations imposed by sparse sampling and the need for source-level vetting and external follow-up. The adopted *Gaia* transit parameters should be treated as initial estimates.

Finally, we have discussed the properties of sub-samples of astrometric candidates as a function of evolutionary properties of the hosts (young stars, WDs, UCDs), environment (binarity/multiplicity), and in the immediate vicinity of the Sun, to illustrate the breadth of scope of *Gaia* DR4 in a variety of aspects of exoplanetary science. We have concluded performing a simple experiment of occurrence rate calculations, representative of those that will be carried out in the future, to highlight the potential of *Gaia* DR4 astrometry for demographics studies but also to underline the complexity of the task at hand.

In summary, the *Gaia* DR4 catalogue of candidate and confirmed exoplanets presented in this work constitutes an enormous treasure trove for exoplanet science. It is provided for immediate exploitation by the community of reference, as a first defining legacy output from *Gaia* in the exoplanet field. The Final *Gaia* data release, DR5, will leverage the full 10.5 yr survey duration. Provided further improvements in calibration models will enable refinements in the astrometric global iterative solution that will bring the magnitude of the systematic errors close to the photon noise floor (Hernandez et al. 2026), particularly in the bright-star regime at $G < 13$ mag, the expectations are high for a much increased *Gaia* sensitivity to planetary-mass companions across the snowline, out to and beyond Jupiter-like orbital distances, and therefore for a significantly larger DR5 exoplanet candidate catalogue.

*Acknowledgements.* This work presents results from the European Space Agency (ESA) space mission *Gaia*. *Gaia* data are being processed by the *Gaia* Data Processing and Analysis Consortium (DPAC, `https://www.cosmos.esa.int/web/Gaia/dpac/consortium`). Funding for the DPAC is provided by national institutions, in particular the institutions participating in the *Gaia* Multilateral Agreement (MLA). The *Gaia* mission website is `https://www.cosmos.esa.int/Gaia`. The *Gaia* archive website is `https://archives.esac.esa.int/Gaia`. The detailed list of acknowledgements for the *Gaia* mission and data processing can be found in Gaia Collaboration et al. (2026) and at `https://gea.esac.esa.int/archive/documentation/GDR4/Miscellaneous/sec_acknowl`. Instructions for how to acknowledge the use of *Gaia* data are given at `https://www.cosmos.esa.int/web/Gaia-users/credits` M.P. acknowledges the financial support of the Italian Space Agency (ASI) under contract 2025-10-HH.0 "The Italian participation to the *Gaia* Data Processing and Analysis Consortium (DPAC)" in collaboration with the Italian National Institute of Astrophysics. This work has made use of the SIMBAD and VizieR databases and catalogue access tool at the CDS, Strasbourg (France), and NASA's Astrophysics Data System Bibliographic Services. This publication makes use of the Data & Analysis Center for Exoplanets (DACE), which is a facility based at the University of Geneva (CH) dedicated to extrasolar planets data visualisation, exchange and analysis. DACE is a platform of the Swiss National Centre of Competence in Research (NCCR) PlanetS, federating the Swiss expertise in Exoplanet research. The DACE platform is available at `https://dace.unige.ch`. This research has made use of the NASA Exoplanet Archive, which is operated by the California Institute of Technology, under contract with the National Aeronautics and Space Administration under the Exoplanet Exploration Program. This paper includes data collected by the TESS mission. Funding for the TESS mission is provided by the NASA's Science Mission Directorate. This work made use of `OverCite` (Shariat 2026), an in-editor citation tool for LaTeX. This work has made use of observations obtained with the Italian Telescopio Nazionale Galileo (TNG) operated by the Fundación Galileo Galilei (FGG) of the Istituto Nazionale di Astrofisica (INAF) at the Observatorio del Roque de los Muchachos (La Palma, Canary Islands, Spain). We acknowledge useful discussions with members of the Italian Global Architecture of Planetary Systems (GAPS, `https://www.gaps.inaf.it/`) for the execution of the RV follow-up program of new *Gaia* DR4 exoplanet candidates with the high-resolution visible spectrograph HARPS-N at the TNG. The HARPS-N project was funded by the Prodex Program of the Swiss Space Office (SSO), the Harvard-University Origin of Life Initiative (HUOLI), the Scottish Universities Physics Alliance (SUPA), the University of Geneva, the Smithsonian Astrophysical Observatory (SAO), the Italian National Astrophysical Institute (INAF), the University of St. Andrews, Queen's University Belfast and the University of Edinburgh.

## Authors and affiliations

*Gaia* Collaboration, A. Sozzetti[2], M. Pinamonti[2], U. Abbas[2], C. Babusiaux[3], A. Binnenfeld[4], Y. Damerdji[5,6,7], E. Gosset[6], S.T. Hodgkin[8], F. Arenou[9,10], D. Bashi[11,12,8], C. Cantero Mitjans[13], J.-B. Delisle[13], P. Giacobbe[2], B. Holl[13,14], P. Kervella[10,15], M.G. Lattanzi[2,16], I. Pagano[17], P. Panuzzo[9,10], D. Ségransan[13], M. Tsantaki[18], S. Zucker[19,20], A.G.A. Brown[21], A. Vallenari[22], J. Sahlmann[23], J.H.J. de Bruijne[24], T. Prusti[25,24], J. Bakker[23], A. Barbier[26], M. Biermann[27], O.L. Creevey[28], C. Ducourant[29], D.W. Evans[8], L. Eyer[13], C. Jordi[30,31,32], S.A. Klioner[33], U. Lammers[23], L. Lindegren[34], X. Luri[30,35,31], F. Mignard[28], S. Randich[18], P. Sartoretti[9,10], R. Smiljanic[36], P. Tanga[28,18], D. Teyssier[23,37], N.A. Walton[8], C. Aerts[38,39,40], C.A.L. Bailer-Jones[40], U. Bastian[27], M. Cropper[41], R. Drimmel[2], A. Hutton[23], F. Jansen[42], D. Katz[10], C. Nicolas[26], C. Soubiran[29], F. Thévenin[28], F. van Leeuwen[8], R. Andrae[40,43], M. Audard[13], R. Blomme[44], J. Castañeda[45,30,31], F. De Angeli[8], C. Fabricius[31,30,35], M. Fouesneau[40], Y. Frémat[44], L. Galluccio[28,46], A. Guerrier[26], U. Heiter[47], E. Masana[31,30,35], R. Messineo[48], K. Nienartowicz[49,14], F. Pailler[26], W. Roux[26], G.M. Seabroke[41], R. Sordo[22], G. Gracia-Abril[50,27], A. Mora[37], J. Portell[45,30,31], M. Altmann[27,51], K. Benson[41], J. Berthier[51], P.W. Burgess[8], D. Busonero[2], G. Busso[8], H. Cánovas[37], J.M. Carrasco[35,30,31], B. Carry[28], A. Cellino[2], N. Cheek[52], G. Clementini[53], M. Davidson[54], P. de Teodoro[23], L. Delchambre[6], A. Dell'Oro[18], E. Fraile Garcia[55], D. Garabato[56,57], P. García-Lario[23], N. Garralda Torres[58], P. Gavras[55], R. Haigron[9,10], N.C. Hambly[54], D.L. Harrison[8], D. Hatzidimitriou[59], J. Hernández[23], S. Jamal[40], G. Jevardat de Fombelle[13], S. Jordan[27], A. Krone-Martins[60,61], A.C. Lanzafame[17,62], A. Lobel[44], W. Löffler[27], A. Lorca[63], O. Marchal[64], P.M. Marrese[46,65], A. Moitinho[66,67], P. Montegriffo[53], K. Muinonen[68,69], M. Nuñez Campos[63], I. Oreshina-Slezak[28], P. Osborne[8], E. Pancino[18], T. Pauwels[44], A. Recio-Blanco[28], M. Riello[8], A.C. Robin[70], T. Roegiers[71], L.M. Sarro[72], C. Siopis[73,74], M. Smith[41], E. Utrilla[75], K. Weingrill[76], H. Zhao[77], P. Ábrahám[78,79], A. Abreu Aramburu[80], S. Ahmed[8], V.S. Akhmetov[2,81,82], B. Alessi[66], D. Almeida[66,67,83], G. Altavilla[46,65], M.A. Álvarez[56,57], F. Anders[30,35,31], R.I. Anderson[84], E. Anglada Varela[63], T. Antoja[30,35,31], S. Baig[85], D. Baines[23], S.G. Baker[41], L. Balaguer-Núñez[31,30,35], Z. Balog[27], C. Barache[51], A. Barbieri[86,22,13], M.A. Barstow[87], S. Bartolomé[45,30,31], J.-L. Bassilana[88], N. Baudeau[89], U. Becciani[17], M. Bellazzini[53], W. Beordo[2,90], M. Bernet[30,35,31], C. Bertolotto[48], S. Bertone[2,91], L. Bianchi[92], J. Bland-Hawthorn[93], T. Boch[64], C. Boeche[22], F. Boix Duran[31,30,35], A. Bombrun[94], D. Bossini[86,22], S. Bouquillon[51], J. Braine[29], L. Bramante[48], E. Breedt[8], N. Brouillet[29], B. Bucciarelli[2,90], A.G. Butkevich[2], R. Buzzi[2], I. Caballero[95], D. Cabezas[52], E. Caffau[10], R. Cancelliere[96], T. Cantat-Gaudin[40], D. Capilla Guilarte[8], R. Carballo[97], M.I. Carnerero[2], L. Casamiquela[10], A.R. Casey[98,99], M. Castellani[46], A. Castro-Ginard[35,30,31], V. Cesare[100], S. Chamarthi[8], P. Charlot[29], C. Chaudet[14], L. Chemin[101,64], A. Chiavassa[28], N. Chornay[14], D. Chosson[9,10], M. Chritin[13], W.J. Cooper[85,2], T. Cornez[88], A. Couanon[88], S. Cowell[8], N. Cristi-Cambiaso[28,102], M. Crosta[2,103], C. Crowley[104], M. Cruz Reyes[105], C. Dafonte[56,57], M. Dal Ponte[22], P. de Laverny[28], R. De March[48], G. De Somma[106,107], R. de Souza[108], A. de Torres[104], E.F. del Peloso[27], M. Delbo[28], A. Delgado[55], L. Denglos[26], T.E. Dharmawardena[40,99,98], F. Di Giacomo[22], C. Diener[8,109], E. Distefano[17], C. Dolding[41], I. Dolgakov[33], K. Dsilva[73,74], K. El-Badry[110,40], H. Enke[76], J.J. Escribano[37], P. Esquej[55], M. Fabrizio[46,65], S. Faes[9], S. Faigler[20], M. Fatović[111,112,106], G. Fedorets[113], A. Fernandez Centeno[52], J. Fernández-Hernández[55], P. Fernique[64], A. Fienga[114,115], F. Figueras[30,35,31], L. Filipello[2,90], C. Fouron[89], M. Gai[2], N. Gaillard[23,116], M. Galinier[117], A. Garcia-Serrano[31,30,35], A. Garofalo[53], E. Gerlach[33], R. Geyer[33], G. Gilmore[8,118], S. Girona[119], G. Giuffrida[46], A. Gomboc[120], A. Gomez[56], J. González-Núñez[52,121], M. Granvik[68,122], V. Gregori Barrera[31,30,35], B. Grieger[63], R. Guerra[23], R. Gutiérrez-Sánchez[123], S. Harnqvist[54], M. Haywood[10], A. Helmi[124], S.L. Hidalgo[125,126], T. Hilger[33], D. Hobbs[34], C. Hottier[9], H.E. Huckle[41], P. Huijse[38,127], J. Hurtado Moreno[45,30,31], M. Illingworth[54], Ó. Jiménez-Arranz[34], A. Jorissen[73,74], J. Juaristi Campillo[27], T. Juhasz[78], Z. Kaczmarek[27], I.N. Kallimanis[22,86], S. Khanna[2], G. Kordopatis[28], A.J. Korn[47], Á. Kóspál[78], Z. Kostrzewa-Rutkowska[21,58], K. Kruszyńska[128,129], V. Lainey[51], S. Lambert[130], A.F. Lanza[17], C. F. P. Laporte[10,131], A. Latorre[30], J.-F. Le Campion[29], Y. Lebreton[10,132], T. Lebzelter[79], S. Leccia[106], N. Leclerc[9,10], I. Lecoeur-Taibi[14], G. Lecoutre[70], S. Liao[16,2,133], L. Liberato[28], E. Licata[2], T.A. Lister[128], Z. Liu[51], J. López-Miralles[95], C. Loup[64], M. Madarász[78,134], L. Mahy[44], K. Makan[76], H. Manche[51], R. Manick[9], R.G. Mann[54], M. Manteiga[56,57], C.P. Marcellino[17], J.M. Marchant[135], M. Marconi[106], D. Marín Pina[30,31,136], S. Marinoni[46,65], D.J. Marshall[137], J. Martín Lozano[52], L. Martin Polo[52], J.M. Martín-Fleitas[63], G. Marton[78], C. Mas[13], D. Mascarenhas[88], A. Masip[45,30,31], S. Massalkhi[138], T. Mazeh[20], P.J. McMillan[87], J. Meichsner[33], J. Merc[139,125], S. Messina[17], Sz. Mészáros[78,140], N.R. Millar[8], A. Mints[76], D. Mohamed[141],

A. Mohandasan[70], D. Molina[35,30,31], R. Molinaro[106], L. Molnár[78,142], G. Monari[64], M. Monguió[30,143], A. Montero[52], L. Monti[53], S. Moreira[66,67], D. Morris[54], N. Mowlavi[13], R. Mudimadugula[76], T. Muraveva[53], C. Murphy[23], I. Musella[106], Z. Nagy[78], N. Nardetto[28], C. Navarrete[28,144], B. O'Brien[54], A. Ogden[8], J. Oliveira[95], C. Ordenovic[28], O. Orenstein[20,145], I. Ortiz de Landaluce[37], C. Pagani[87], J. Palacios Calatayud[52], L. Palaversa[112], P.A. Palicio[28,125,126], L. Pallas-Quintela[56,57], M. Pawlak[34], S. Payne-Wardenaar[27], S. Pearson[21], A. Penttilä[68], X. Pérez-Couto[56,57], S. Perina[2], J. Phillips[8], F.-X. Pineau[64], E. Plachy[78], G. Plum[146], E. Poggio[2], A. Polidoro[88], D. Pourbaix[†][73,147], A. Prša[148], L. Pulone[46], M. Rainer[149], C.M. Raiteri[2], P. Ramos[150,30,31], M. Ramos-Lerate[37], M. Ratajczak[129], P. Re Fiorentin[2], C. Reylé[70], L. Rimoldini[14], C. Rios Diaz[55], V. Ripepi[106], A. Riva[2], H.-W. Rix[40], G. Rixon[8], N. Robichon[10], C. Robin[88], M. Romero-Gómez[30,35,31], N. Rowell[54], D. Ruz Mieres[8], K.A. Rybicki[129], G. Sadowski[73,74], A. Sáez Núñez[31,30,35], A. Sagristà Sellés[27], L. Sairam[8], J. Saiz Santos[55], V. Sanchez Gimenez[31,30,35], N. Sanna[18], T. Santana-Ros[151,30], M. Sarasso[2], M. Schölch[30,35,31], M. Schultheis[28], E. Sciacca[17], M. Semczuk[30,35,31], E. Serpell[152], S. Shahaf[153], A. Siebert[64,154], L. Siltala[68,155], E. Slezak[28], R.L. Smart[2,85], O.N. Snaith[146,156,157], E. Solano[123], T. Soler-Terricabras[30,35,31], F. Solitro[48], D. Souami[10,158], F. Spoto[159], L.A. Squillante[48], I.A. Steele[135], H. Steidelmüller[33], M. Stuhlinger[52], L. Szabados[78], M. Szilágyi[78], F. Taris[51], M.B. Taylor[160], R. Teixeira[108], T. Tepper-Garcia[93], W. Thuillot[51], L. Tolomei[48], N. Tonello[119], F. Torra[55,30,31], G. Torralba Elipe[56,161,57], M. Trabucchi[86,22,13], E. Trentin[106], C. Turon[10], A. Ulla[162,163], N. Unger[13], M. van Leeuwen[8], O. Vanel[9,10], A. Vecchiato[2], M. Dirk[164,2], D. Vicente[119], E. Villar[58,30,31], S. Voutsinas[54], M. Weiler[31,30,35], M. Wicker[129], Ł. Wyrzykowski[129,165], A. Yoldas[8], J. Zorec[166], and A. Župić[56,57]

[1]

[2] INAF - Osservatorio Astrofisico di Torino, via Osservatorio 20, 10025 Pino Torinese (TO), Italy

[3] Univ. Grenoble Alpes, CNRS, IPAG, 38000 Grenoble, France

[4] Institute of Physics, Ecole Polytechnique Fédérale de Lausanne (EPFL), Observatoire de Sauverny, 1290 Versoix, Switzerland

[5] CRAAG - Centre de Recherche en Astronomie, Astrophysique et Géophysique, Route de l'Observatoire Bp 63 Bouzareah 16340 Algiers, Algeria

[6] Institut d'Astrophysique et de Géophysique, Université de Liège, 19c, Allée du 6 Août, B-4000 Liège, Belgium

[7] Research Center in Applied Mathematics, CRMA. Sidi Abdellah Scientific and Technological Hub, Algeria

[8] Institute of Astronomy, University of Cambridge, Madingley Road, Cambridge CB3 0HA, United Kingdom

[9] UNIDIA, Observatoire de Paris, Université PSL, CNRS, 5 Place Jules Janssen, 92190 Meudon, France

[10] LIRA, Observatoire de Paris, Université PSL, Sorbonne Université, Université Paris Cité, CY Cergy Paris Université, CNRS, 5 Place Jules Janssen, 92190 Meudon, France

[11] Astrophysics Group, Cavendish Laboratory, University of Cambridge, JJ Thomson Avenue, Cambridge CB3 0HE, United Kingdom

[12] Department of Physics, Bar-Ilan University, Ramat Gan 5290002, Israel

[13] Department of Astronomy, University of Geneva, Chemin Pegasi 51, 1290 Versoix, Switzerland

[14] Department of Astronomy, University of Geneva, Chemin d'Ecogia 16, 1290 Versoix, Switzerland

[15] French-Chilean Laboratory for Astronomy, IRL 3386, CNRS and U. de Chile, Casilla 36-D, Santiago, Chile

[16] Shanghai Astronomical Observatory, Chinese Academy of Sciences, 80 Nandan Road, Shanghai 200030, People's Republic of China

[17] INAF - Osservatorio Astrofisico di Catania, via S. Sofia 78, 95123 Catania, Italy

[18] INAF - Osservatorio Astrofisico di Arcetri, Largo Enrico Fermi 5, 50125 Firenze, Italy

[19] Department of Earth and Planetary Sciences, Tel Aviv University, Tel Aviv 6997801, Israel

[20] School of Physics and Astronomy, Tel Aviv University, Tel Aviv 6997801, Israel

[21] Leiden Observatory, Leiden University, Einsteinweg 55, 2333 CC Leiden, The Netherlands

[22] INAF - Osservatorio astronomico di Padova, Vicolo Osservatorio 5, 35122 Padova, Italy

[23] European Space Agency (ESA), European Space Astronomy Centre (ESAC), Camino bajo del Castillo, s/n, 28692 Villanueva de la Cañada, 28692 Madrid, Spain

[24] European Space Agency (ESA), European Space Research and Technology Centre (ESTEC), Keplerlaan 1, 2201AZ Noordwijk, The Netherlands

[25] Department of Theoretical Physics and Astrophysics, Faculty of Science, Masaryk University, Kotlářská 2, 611 37 Brno, Czechia

[26] CNES Centre Spatial de Toulouse, 18 avenue Edouard Belin, 31401 Toulouse Cedex 9, France

[27] Astronomisches Rechen-Institut, Zentrum für Astronomie der Universität Heidelberg, Mönchhofstr. 12-14, 69120 Heidelberg, Germany

[28] Université Côte d'Azur, Observatoire de la Côte d'Azur, CNRS, Laboratoire Lagrange, Bd de l'Observatoire, CS 34229, 06304 Nice Cedex 4, France

[29] Laboratoire d'astrophysique de Bordeaux, Univ. Bordeaux, CNRS, B18N, allée Geoffroy Saint-Hilaire, 33615 Pessac, France

[30] Institut de Ciències del Cosmos (ICCUB), Universitat de Barcelona (UB), Martí i Franquès 1, 08028 Barcelona, Spain

[31] Institut d'Estudis Espacials de Catalunya (IEEC), c. Esteve Terradas 1, 08860 Castelldefels (Barcelona), Spain

[32] Institut d'Estudis Catalans (IEC), c. del Carme 47, 08001 Barcelona, Spain

[33] Lohrmann Observatory, Technische Universität Dresden, Mommsenstraße 13, 01062 Dresden, Germany

[34] Lund Observatory, Division of Astrophysics, Department of Physics, Lund University, Box 118, 22100 Lund, Sweden

[35] Departament de Física Quàntica i Astrofísica (FQA), Universitat de Barcelona (UB), c. Martí i Franquès 1, 08028 Barcelona, Spain

[36] Nicolaus Copernicus Astronomical Center, Polish Academy of Sciences, ul. Bartycka 18, 00-716 Warsaw, Poland

[37] Telespazio UK S.L. for European Space Agency (ESA), European Space Astronomy Centre (ESAC), Camino bajo del Castillo, s/n, 28692 Villanueva de la Cañada, 28692 Madrid, Spain

[38] Institute of Astronomy, KU Leuven, Celestijnenlaan 200D, 3001 Leuven, Belgium

[39] Department of Astrophysics/IMAPP, Radboud University, P.O.Box 9010, 6500 GL Nijmegen, The Netherlands

[40] Max Planck Institute for Astronomy, Königstuhl 17, 69117 Heidelberg, Germany

[41] Mullard Space Science Laboratory, University College London, Holmbury St Mary, Dorking, Surrey RH5 6NT, United Kingdom

[42] European Space Agency (ESA, retired), European Space Research and Technology Centre (ESTEC), Keplerlaan 1, 2201AZ Noordwijk, The Netherlands

[43] Deutsches Zentrum für Astrophysik, Postplatz 1, 02826 Görlitz, Germany

[44] Royal Observatory of Belgium, Ringlaan 3, 1180 Brussels, Belgium

[45] DAPCOM Data Services, Vilabella, 5-7, 08500 Vic, Barcelona, Spain

[46] INAF - Osservatorio Astronomico di Roma, Via Frascati 33, 00078 Monte Porzio Catone (Roma), Italy

[47] Observational Astrophysics, Division of Astronomy and Space Physics, Department of Physics and Astronomy, Uppsala University, Box 524, 751 20 Uppsala, Sweden

[48] ALTEC S.p.a, Corso Marche, 79,10146 Torino, Italy

[49] Sednai Sàrl, Geneva, Switzerland

[50] Gaia DPAC Project Office, ESAC, Camino bajo del Castillo, s/n, Urbanización Villafranca del Castillo, Villanueva de la Cañada, 28692 Madrid, Spain

[51] LTE, Observatoire de Paris, Université PSL, Sorbonne Université, Université de Lille, LNE, CNRS, 61 avenue de l’Observatoire, Paris, 75014, France

[52] Serco Gestión de Negocios for European Space Agency (ESA), European Space Astronomy Centre (ESAC), Camino bajo del Castillo, s/n, 28692 Villanueva de la Cañada, 28692 Madrid, Spain

[53] INAF - Osservatorio di Astrofisica e Scienza dello Spazio di Bologna, via Piero Gobetti 93/3, 40129 Bologna, Italy

[54] Institute for Astronomy, University of Edinburgh, Royal Observatory, Blackford Hill, Edinburgh EH9 3HJ, United Kingdom

[55] Starion for European Space Agency (ESA), European Space Astronomy Centre (ESAC), Camino bajo del Castillo, s/n, 28692 Villanueva de la Cañada, 28692 Madrid, Spain

[56] Universidade da Coruña (UDC), Department of Computer Science and Information Technologies, Campus de Elviña s/n, 15071, A Coruña, Galicia, Spain

[57] CIGUS CITIC, Centre for Information and Communications Technologies Research, Universidade da Coruña, Campus de Elviña s/n, 15071 A Coruña, Galicia, Spain

[58] ATG Europe for European Space Agency (ESA), European Space Astronomy Centre (ESAC), Camino bajo del Castillo, s/n, 28692 Villanueva de la Cañada, 28692 Madrid, Spain

[59] Department of Physics, Section of Astrophysics, Astronomy and Mechanics, National and Kapodistrian University of Athens, University Campus Zografos, GR 15784, Athens, Greece

[60] Donald Bren School of Information and Computer Sciences, University of California, Irvine, CA 92697, USA

[61] Instituto de Astrofísica e Ciências do Espaço, Faculdade de Ciências, Universidade de Lisboa, Campo Grande, 1749-016 Lisboa, Portugal

[62] Dipartimento di Fisica e Astronomia "Ettore Majorana", Università di Catania, Via S. Sofia 64, 95123 Catania, Italy

[63] Aurora Technology for European Space Agency (ESA), European Space Astronomy Centre (ESAC), Camino bajo del Castillo, s/n, 28692 Villanueva de la Cañada, 28692 Madrid, Spain

[64] Université de Strasbourg, CNRS, Observatoire astronomique de Strasbourg, UMR 7550, 11 rue de l’Université, 67000 Strasbourg, France

[65] Space Science Data Center - ASI, Via del Politecnico SNC, 00133 Roma, Italy

[66] Universidade de Lisboa - Faculdade de Ciências, Campo Grande, 1749-016 Lisboa, Portugal

[67] LIP, Laboratory for Instrumentation and Experimental Particle Physics, Av. Prof. Gama Pinto 2, Lisbon 1649-003, Portugal

[68] Department of Physics, University of Helsinki, P.O. Box 64, 00014 Helsinki, Finland

[69] Finnish Geospatial Research Institute FGI, Vuorimiehentie 5, 02150 Espoo, Finland

[70] Université Marie et Louis Pasteur, CNRS, Observatoire des Sciences de l’Univers THETA Franche-Comté Bourgogne, Institut UTINAM, Observatoire de Besançon, BP 1615, 25010 Besançon Cedex, France

[71] HE Space Operations BV for European Space Agency (ESA), European Space Research and Technology Centre (ESTEC), Keplerlaan 1, 2201AZ Noordwijk, The Netherlands

[72] Dpto. de Inteligencia Artificial, UNED, c/ Juan del Rosal 16, 28040 Madrid, Spain

[73] Institut d’Astronomie et d’Astrophysique, Université Libre de Bruxelles CP 226, Avenue Franklin Roosevelt 50, 1050 Brussels, Belgium

[74] Brussels Laboratory of the Universe (BLU-ULB), Université libre de Bruxelles, Brussels, Belgium

[75] Aurora Technology for European Space Agency (ESA), European Space Astronomy Centre (ESAC), Camino bajo del Castillo, s/n, 28692 Villanueva de la Cañada, 28692 Madrid, Spain

[76] Leibniz Institute for Astrophysics Potsdam (AIP), An der Sternwarte 16, 14482 Potsdam, Germany

[77] Institute of Astronomy and Physics, Inner Mongolia University, Hohhot 010021, People’s Republic of China

[78] Konkoly Observatory, HUN-REN Research Centre for Astronomy and Earth Sciences, MTA Centre of Excellence, H-1121, Konkoly Thege Miklós út 15-17, Budapest, Hungary

[79] University of Vienna, Department of Astrophysics, Türkenschanzstraße 17, A1180 Vienna, Austria

[80] Universidad Complutense de Madrid, Av. Complutense, s/n, Moncloa - Aravaca, 28040 Madrid, Spain

[81] Main Astronomical Observatory, National Academy of Sciences of Ukraine, 27 Akademika Zabolotnoho St, 03143 Kyiv, Ukraine

[82] Institute of Astronomy, V.N.Karazin Kharkiv National University, Svobody sq. 4, 61022, Kharkiv, Ukraine

[83] CENTRA - Centro de Astrofísica e Gravitação, IST, Universidade de Lisboa, 1049-001 Lisboa, Portugal

[84] Institut für Astrophysik und Geophysik, Georg-August-Universität Göttingen, Friedrich-Hund-Platz 1, 37077 Göttingen, Germany

[85] Centre for Astrophysics Research, University of Hertfordshire, College Lane, AL10 9AB, Hatfield, United Kingdom

[86] Department of Physics and Astronomy G. Galilei, University of Padova, Vicolo dell’Osservatorio 3, 35122, Padova, Italy

[87] School of Physics and Astronomy, University of Leicester, University Road, Leicester LE1 7RH, United Kingdom

[88] Thales Services for CNES Centre Spatial de Toulouse, 18 avenue Edouard Belin, 31401 Toulouse Cedex 9, France

[89] Telespazio for CNES Centre Spatial de Toulouse, 18 avenue Edouard Belin, 31401 Toulouse Cedex 9, France

[90] University of Turin, Department of Physics, Via Pietro Giuria 1, 10125 Torino, Italy

[91] University of Maryland, College Park, MD, USA

[92] EURIX S.r.l., Corso Vittorio Emanuele II 61, 10128, Torino, Italy

[93] Sydney Institute for Astronomy, School of Physics, University of Sydney, NSW 2006, Australia

[94] bombrunbecker GmbH, Bergstr. 6, 69120 Heidelberg, Germany

[95] SSC Space for European Space Agency (ESA), European Space Astronomy Centre (ESAC), Camino bajo del Castillo, s/n, 28692 Villanueva de la Cañada, 28692 Madrid, Spain

[96] University of Turin, Department of Computer Sciences, Corso Svizzera 185, 10149 Torino, Italy

[97] Dpto. de Matemática Aplicada y Ciencias de la Computación, Univ. de Cantabria, ETS Ingenieros de Caminos, Canales y Puertos, Avda. de los Castros s/n, 39005 Santander, Spain

[98] Monash University, 10 College Walk, Monash University, Clayton, VIC 3800, Australia

[99] Center for Computational Astrophysics, Flatiron Institute, 162 Fifth Ave, New York, NY 10010, USA

[100] IRA, Medicina Radio Astronomical Station, INAF, Via Fiorentina 3513, 40059, Medicina (BO), Italy

[101] Universidad Andres Bello, Facultad de Ciencias Exactas, Departamento de Ciencias Físicas - Instituto de Astrofísica, Fernandez Concha 700, Las Condes, Santiago, Chile

[102] Centre d'Etudes et de Recherche de Grasse (CERGA), ACRI-ST, Avenue Nicolas Copernic, Grasse, 06130, Provence-Alpes-Côte-d'Azur, France

[103] University of Turin, Mathematical Department "G.Peano", Via Carlo Alberto 10, 10123 Torino, Italy

[104] HE Space Operations BV for European Space Agency (ESA), European Space Astronomy Centre (ESAC), Camino bajo del Castillo, s/n, 28692 Villanueva de la Cañada, 28692 Madrid, Spain

[105] Department of Physics and Astronomy, Johns Hopkins University, Baltimore, MD 21218, USA

[106] INAF - Osservatorio Astronomico di Capodimonte, Via Moiariello 16, 80131, Napoli, Italy

[107] Istituto Nazionale di Fisica Nucleare (INFN) – Sezione di Napoli, Complesso Universitario di Monte Sant'Angelo, Edificio G, Via Cinthia, 80126 Napoli, Italy

[108] Instituto de Astronomia, Geofìsica e Ciências Atmosféricas, Universidade de São Paulo, Rua do Matão, 1226, Cidade Universitaria, 05508-900 São Paulo, SP, Brazil

[109] State Secretariat for Education, Research and Innovation (SERI), Switzerland

[110] Department of Astronomy, California Institute of Technology, 1200 E. California Blvd., Pasadena, CA 91125, USA

[111] Dipartimento di Fisica "Ettore Pancini”, Università di Napoli Federico II, Via Cintia 80126, Naples, Italy

[112] Ruđer Bošković Institute, Bijenička cesta 54, 10000 Zagreb, Croatia

[113] Finnish Centre for Astronomy with ESO, University of Turku, FI-20014 Turku, Finland

[114] Université Côte d'Azur, Observatoire de la Côte d'Azur, CNRS, Laboratoire Géoazur, Bd de l'Observatoire, CS 34229, 06304 Nice Cedex 4, France

[115] IMCCE, Observatoire de Paris, Université PSL, CNRS, Sorbonne Université, Univ. Lille, 77 av. Denfert-Rochereau, 75014 Paris, France

[116] Forest, Nature and Landscape Unit, KU Leuven, Celestijnenlaan 200E, 3001 Leuven-Heverlee, Belgium

[117] Istituto di Astrofisica e Planetologia Spaziali, Istituto Nazionale di Astrofisica, via del Fosso del Cavaliere, 100, Rome, Italy

[118] Institute of Astrophysics, FORTH, Crete, Greece

[119] Barcelona Supercomputing Center (BSC), Plaça Eusebi Güell 1-3, 08034-Barcelona, Spain

[120] Center for Astrophysics and Cosmology, University of Nova Gorica, Vipavska 13, 5000 Nova Gorica, Slovenia

[121] Escola de Enxeñaría de Telecomunicación, Universidade de Vigo, Campus Lagoas-Marcosende, 36310 Vigo, Galicia, Spain

[122] Asteroid Engineering Laboratory, Luleå University of Technology, Box 848, 981 28 Kiruna, Sweden

[123] Departamento de Astrofísica, Centro de Astrobiología (CSIC-INTA), ESA-ESAC. Camino Bajo del Castillo s/n. 28692 Villanueva de la Cañada, Madrid, Spain

[124] Kapteyn Astronomical Institute, University of Groningen, Landleven 12, 9747 AD Groningen, The Netherlands

[125] IAC - Instituto de Astrofisica de Canarias, Via Láctea s/n, 38200 La Laguna S.C., Tenerife, Spain

[126] Department of Astrophysics, University of La Laguna, Via Láctea s/n, 38200 La Laguna S.C., Tenerife, Spain

[127] Millennium Institute of Astrophysics, Nuncio Monseñor Sotero Sanz 100, Of. 104, Providencia, Santiago, Chile

[128] Las Cumbres Observatory, 6740 Cortona Drive Suite 102, Goleta, CA 93117, USA

[129] Astronomical Observatory, University of Warsaw, Al. Ujazdowskie 4, 00-478 Warszawa, Poland

[130] SYRTE, Observatoire de Paris, Université PSL, CNRS, Sorbonne Université, LNE, 61 avenue de l'Observatoire 75014 Paris, France

[131] Kavli IPMU (WPI), UTIAS, The University of Tokyo, Kashiwa, Chiba 277-8583, Japan

[132] Université Rennes, CNRS, IPR (Institut de Physique de Rennes) - UMR 6251, 35000 Rennes, France

[133] University of Chinese Academy of Sciences, No.19(A) Yuquan Road, Shijingshan District, Beijing 100049, People's Republic of China

[134] Department of Experimental Physics, Institute of Physics, University of Szeged, Dóm tér 9, 6720 Szeged, Hungary

[135] Astrophysics Research Institute, Liverpool John Moores University, 146 Brownlow Hill, Liverpool L3 5RF, United Kingdom

[136] Institut für Theoretische Astrophysik, Zentrum für Astronomie der Universität Heidelberg, Mönchhofstr. 12-14, 69120 Heidelberg, Germany

[137] Institut de Recherche en Astrophysique et Planétologie (IRAP), CNRS, CNES, Université de Toulouse, France

[138] Quasar Science Resources, S.L. for European Space Agency (ESA), European Space Astronomy Centre (ESAC), Camino bajo del Castillo, s/n, 28692 Villanueva de la Cañada, 28692 Madrid, Spain

[139] Astronomical Institute, Faculty of Mathematics and Physics, Charles University, V Holešovičkách 2, 180 00 Prague, Czech Republic

[140] ELTE Eötvös Loránd University, Gothard Astrophysical Observatory, 9700, Szombathely, Szent Imre H. st. 112, Hungary

[141] SII for CNES Centre Spatial de Toulouse, 18 avenue Edouard Belin, 31401 Toulouse Cedex 9, France

[142] Institute of Physics and Astronomy, ELTE Eötvös Loránd University, H-1117, Pázmány Péter sétány 1A, Budapest, Hungary

[143] Dribia Data Research S.L., Pg. de Gràcia, 55, 3r 4a, 08007 Barcelona

[144] Departamento de Física, Universidad Técnica Federico Santa María, Vicuña Mackenna 3939, San Joaquín, Santiago de Chile, Chile

[145] Department of Computer Science and Applied Mathematics, Weizmann Institute of Science, Rehovot 7610001, Israel

[146] GEPI, Observatoire de Paris, Université PSL, CNRS, 5 Place Jules Janssen, 92190 Meudon, France

[147] F.R.S.-FNRS, Rue d'Egmont 5, 1000 Brussels, Belgium

[148] Villanova University, Department of Astrophysics and Planetary Science, 800 E Lancaster Avenue, Villanova PA 19085, USA

[149] INAF - Osservatorio Astronomico di Brera, via E. Bianchi, 46, 23807 Merate (LC), Italy

[150] National Astronomical Observatory of Japan, 2-21-1 Osawa, Mitaka, Tokyo 181-8588, Japan

[151] Departamento de Física, Ingeniería de Sistemas y Teoría de la Señal, Universidad de Alicante, Carr. San Vicente del Raspeig, s/n, 03690 San Vicente del Raspeig, Alicante, Spain

[152] Telespazio Germany for European Space Agency (ESA), European Space Operations Centre (ESOC), Robert-Bosch Strasse 5, 64293 Darmstadt, Germany

[153] Department of Particle Physics and Astrophysics, Weizmann Institute of Science, Rehovot 7610001, Israel

[154] Centre de Données Astronomique de Strasbourg, Strasbourg, France

[155] Department of Systems Innovation, University of Tokyo, Tokyo, 113-8656, Japan

[156] Research Software Engineering, Newcastle University, Newcastle upon Tyne, NE4 5TG, England, United Kingdom

[157] Astrophysics Group, Department of Physics and Astronomy, University of Exeter, Exeter EX4 4QL, United Kingdom

[158] naXys, Department of Mathematics, University of Namur, Rue de Bruxelles 61, 5000 Namur, Belgium

[159] Harvard-Smithsonian Center for Astrophysics, 60 Garden St., MS 15, Cambridge, MA 02138, USA

[160] H H Wills Physics Laboratory, University of Bristol, Tyndall Avenue, Bristol BS8 1TL, United Kingdom

[161] Escuela Superior de Ingeniería y Tecnología - Universidad Internacional de la Rioja, Spain

[162] Applied Physics Department, Universidade de Vigo, 36310 Vigo, Spain

[163] Centro de Investigaciõn Mariña, Universidade de Vigo, CIM/GEOMA, 36310 Vigo, Galicia, Spain

[164] University of Hertfordshire, Hertfordshire, United Kingdom

[165] Astrophysics Division, National Centre for Nuclear Research, Pasteura 7, 02-093, Warsaw, Poland

[166] Sorbonne Université, CNRS, UMR7095, Institut d'Astrophysique de Paris, 98bis bd. Arago, 75014 Paris, France

# Appendix A: Candidate Verification: Ground-based RVs

We selected a small sub-sample (a few tens) of DR4 astrometric TBO candidates around relatively bright stars amenable for validation with ground-based RV data as a benchmark performance verification experiment aimed at tackling the likelihood of false positives (astrophysical or otherwise). We focused on nearby ($d \lesssim 400$ pc), bright ($G \lesssim 12$ mag), solar-type ($0.7 \lesssim M_\star \lesssim 1.3$ $\mathrm{M}_\odot$), main-sequence or slightly evolved sub-giant ($\log g \gtrsim 4.0$) primaries over a range of metallicities and with no readily available precision RV information, around which candidates had been identified with exoplanet probabilities over the full range $0.0 < \mathcal{P}_{\mathrm{exo}} < 1.0$. Our three-fold goal was to i) provide an independent assessment of the robustness of the $\mathcal{P}_{\mathrm{exo}}$ parameter, ii) quantify the likelihood of spurious/incorrect solutions in the low significance regime of the astrometric orbits, long periods (approaching or slightly exceeding the duration of the *Gaia* observations), where aliasing due to sampling might be a factor, and iii) verify the consistency of the results with the expectations of occurrence for close F-G-K binaries with mass ratio close to the flux ratio.

We focused on a two-fold approach: a) snapshot observations (using high-resolution spectroscopy) to assess the binary scenario, and b) limited RV monitoring (a few observations spanned over as much as two observing semesters) to detect RV trends and verify their agreement with the *Gaia* orbital solutions (in terms of RV semi-amplitude K and period). We gathered 73 high-resolution spectra of 36 sources using the High Accuracy Radial velocity Planet Searcher – North (HARPS-N; Cosentino et al. 2012) spectrograph at the Italian Telescopio Nazionale Galileo (TNG). HARPS-N provides high-resolution ($R \sim 115\,000$) spectra spanning almost the entire optical range ($\lambda = 383 - 690$ nm). The data were reduced using the latest version of the HARPS-N Data Reduction Software (DRS v. 3.3.12, see, e.g., Dumusque et al. 2021).

Table A.1 lists the verification RVs. Figure A.1 compares the measured ground-based RVs with predictions of the *Gaia* solution for 19 high-probability candidates with at least two observations. In some cases significant phase shifts and RV offsets have been applied, but overall the RV variations for all sources are essentially compatible with the presence of companions with properties (period, mass) similar to those determined by *Gaia* astrometry. The remainder of the objects observed only once with HARPS-N is composed of well-behaved single-lined sources when $\mathcal{P}_{\mathrm{exo}}$ is high, and sources with clearly double-lined or asymmetric cross-correlation functions (CCFs) indicative of the presence of a stellar-mass secondary when $\mathcal{P}_{\mathrm{exo}}$ is low. Figure A.2 shows two examples for both cases. Two exceptions concern the sources *Gaia* DR4 1845977154281033984 and *Gaia* DR4 3947265023096655744. The former source, HD 200270, was initially classified with low $\mathcal{P}_{\mathrm{exo}}$, included in the HARPS-N verification sample and observed once before a revision of the companion mass estimate erased its $\mathcal{P}_{\mathrm{exo}}$ assignment. It is therefore not included in the candidate catalogue. The latter source, TYC 1445-745-1, has $\mathcal{P}_{\mathrm{exo}} \simeq 0.1$ but a well-behaved, single-lined CCF, therefore decreasing the likelihood of false positive.

**Table A.1.** Ground-based HARPS-N verification RVs

| `source_id` | $\mathcal{P}_{\rm exo}$ | Status | Time | RV | $\sigma_{\rm RV}$ |
| --- | --- | --- | --- | --- | --- |
| | | | BJD $-2\,400\,000$ | m s$^{-1}$ | m s$^{-1}$ |
| 1804992063781517056 | 0.99 | Validated | 60891.54210 | 25699.2 | 1.1 |
| | | | 60899.60766 | 25655.4 | 1.2 |
| | | | 60935.47232 | 25492.3 | 1.0 |
| | | | 60947.45013 | 25452.8 | 0.9 |
| | | | 61162.72885 | 25448.2 | 1.1 |
| 430690219417639680 | 0.80 | Validated | 60891.72271 | −17.6449 | 5.8 |
| | | | 60903.71737 | −17.7161 | 8.5 |
| | | | 60932.62595 | −17.9324 | 9.7 |
| | | | 60943.67114 | −17.9582 | 7.8 |
| | | | 60947.56945 | −17.9684 | 5.5 |
| | | | 60957.56113 | −17.9810 | 5.9 |
| | | | 61210.71846 | −17.8654 | 5.3 |
| 4463140593063336448 | 1.00 | Validated | 60891.45190 | −947.8 | 2.0 |
| | | | 61198.63855 | −903.6 | 3.3 |
| 2725049173267026560 | 1.00 | Validated | 60891.61851 | −29821.3 | 1.0 |
| | | | 60899.64215 | −29817.6 | 1.2 |
| | | | 0908.60084 | −29783.9 | 1.1 |
| | | | 60919.57462 | −29787.4 | 1.3 |
| | | | 61218.67432 | −29963.1 | 1.0 |
| 1340970948242036224 | 0.94 | Validated | 60894.49856 | −35318.2 | 1.3 |
| | | | 61168.67734 | −35612.4 | 1.4 |
| 2289290690588978688 | 0.97 | Validated | 60892.42812 | 2236.9 | 1.9 |
| | | | 60899.57866 | 2246.4 | 1.8 |
| | | | 61169.64646 | 2336.9 | 1.5 |
| 4573159753763051520 | 1.00 | Validated | 60892.51800 | −44069.5 | 1.9 |
| | | | 61173.60820 | −43909.0 | 1.5 |
| 4571943831342222464 | 0.99 | Validated | 60893.52214 | −39595.0 | 2.0 |
| | | | 61176.71691 | −39555.9 | 2.0 |
| 1321530929827748864 | 1.00 | Validated | 60893.42851 | −9351.0 | 1.5 |
| | | | 61176.65048 | −9342.6 | 1.6 |
| 4379679276739209216 | 0.57 | Validated | 60893.48508 | −56765.9 | 1.2 |
| | | | 61180.66647 | −57083.0 | 1.0 |
| 1772461642178473344 | 0.75 | Validated | 60920.56961 | 1836.4 | 1.5 |
| | | | 60932.59238 | 1821.2 | 2.3 |
| | | | 60949.47783 | 1798.8 | 1.1 |
| | | | 61212.62188 | 2010.3 | 1.3 |
| 2138017132062062080 | 1.00 | Single | 60920.54817 | −65437, 2 | 1.2 |
| 4601226918366107520 | 1.00 | Validated | 60920.45292 | −8656.1 | 1.9 |
| | | | 61209.63512 | −8639.7 | 1.3 |
| 4579641065574295296 | 1.00 | Validated | 60948.39278 | −16491.9 | 3.7 |
| | | | 61211.64197 | −16510.8 | 2.8 |
| 4283685555116850944 | 0.99 | Validated | 60921.41801 | −30430.8 | 1.4 |
| | | | 60933.43130 | −30376.7 | 2.6 |
| | | | 61211.61188 | −30524.1 | 1.1 |
| 1802152098264065920 | 1.00 | Validated | 60949.44428 | −1898.4 | 1.4 |
| | | | 661211.66610 | −2043.2 | 1.9 |
| 4513821963108970368 | 0.74 | Single | 60920.41197 | 21801.7 | 0.8 |
| 2222965469143611648 | 1.00 | Validated | 60932.57118 | −53363.2 | 4.0 |
| | | | 61212.67923 | −53398.7 | 1.8 |
| 1845977154281033984 | 0.00 | SB2 | 60921.40510 | 7432.6 | 7.0 |
| 1349396948226734080 | 1.0 | Single | 60934.36597 | −19335.7 | 2.3 |
| 3276081898111783296 | 1.0 | Single | 60955.61411 | 27176.9 | 3.9 |
| 3329351381055212800 | 0.40 | Single | 60957.69359 | −22942.9 | 7.0 |
| 294955405879653120 | 1.00 | Validated | 60981.44298 | −19979.5 | 1.3 |
| | | | 61013.45010 | −19954.2 | 0.8 |
| | | | 61069.40609 | −19934.9 | 0.8 |
| 2806709764422950528 | 1.00 | Single | 60995.38592 | −8917.2 | 1.9 |
| 3197409710841853696 | 1.00 | Single | 60982.54826 | 52523.3 | 2.5 |

**Table A.1.** continued.

| `source_id` | $\mathcal{P}_{\rm exo}$ | Status | Time | RV | $\sigma_{\rm RV}$ |
| --- | --- | --- | --- | --- | --- |
| | | | BJD $-2\,400\,000$ | m $s^{-1}$ | m $s^{-1}$ |
| 1918687411545919232 | 0.68 | Single | 60997.51612 | −3023.4 | 5.8 |
| 966886855903063808 | 0.53 | Validated | 61000.70402 | 4748.3 | 2.1 |
| | | | 61025.67318 | 4805.2 | 3.7 |
| | | | 61064.50594 | 4839.1 | 2.8 |
| 231618931920424704 | 0.99 | Validated | 61011.46821 | −15578.6 | 2.8 |
| | | | 61069.39114 | −15533.7 | 1.6 |
| 3947265023096655744 | 0.11 | Single | 61162.48504 | −27971.2 | 6.3 |
| 4586517273855533056 | 0.10 | SB2 | 61217.60641 | −17583.9 | 1.6 |
| | | | 61222.60538 | 17741.2 | 2.1 |
| 1332396716050312448 | 0.14 | SB2 | 61217.54337 | −66257.7 | 1.6 |
| 4573150717151924352 | 0.90 | SB2? | 61217.55571 | −11347.9 | 47.9 |
| 5324401691924638720 | 0.66 | Single | 61218.61958 | −51968.3 | 1.9 |
| 1397036351812470144 | 0.14 | Single | 61195.61087 | −34862.4 | 27.7 |
| 1265682473645284480 | 0.12 | SB2 | 61195.58971 | −515.4 | 8.8 |
| 4285410959411799936 | 0.09 | SB2 | 61196.63441 | 8277.1 | 54.3 |

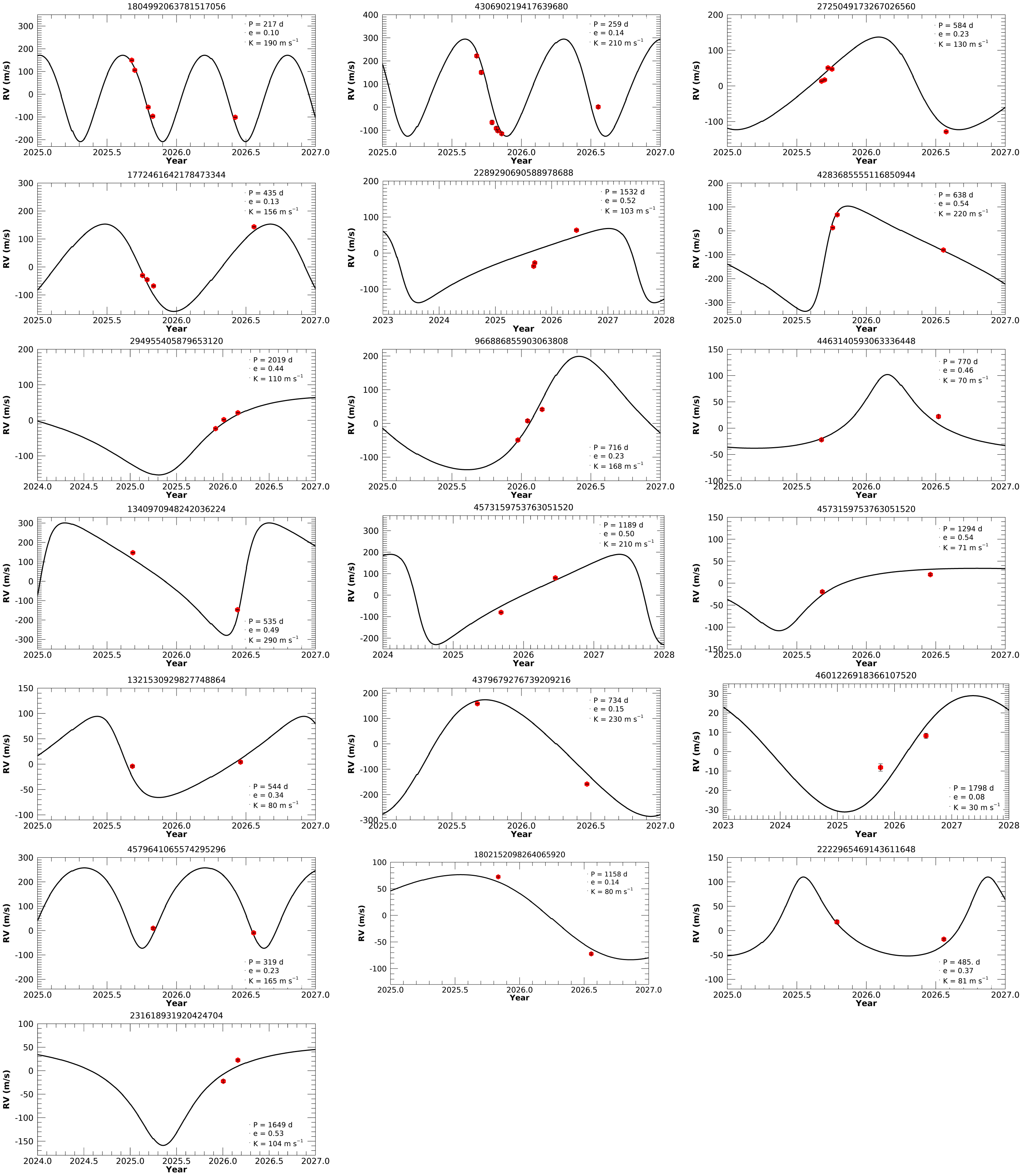

**Fig. A.1.** Comparison of ground-based verification RVs (red filled circles) to the expected RV orbit from the *Gaia* astrometric solution (solid lines) for 20 targets with multiple observations.

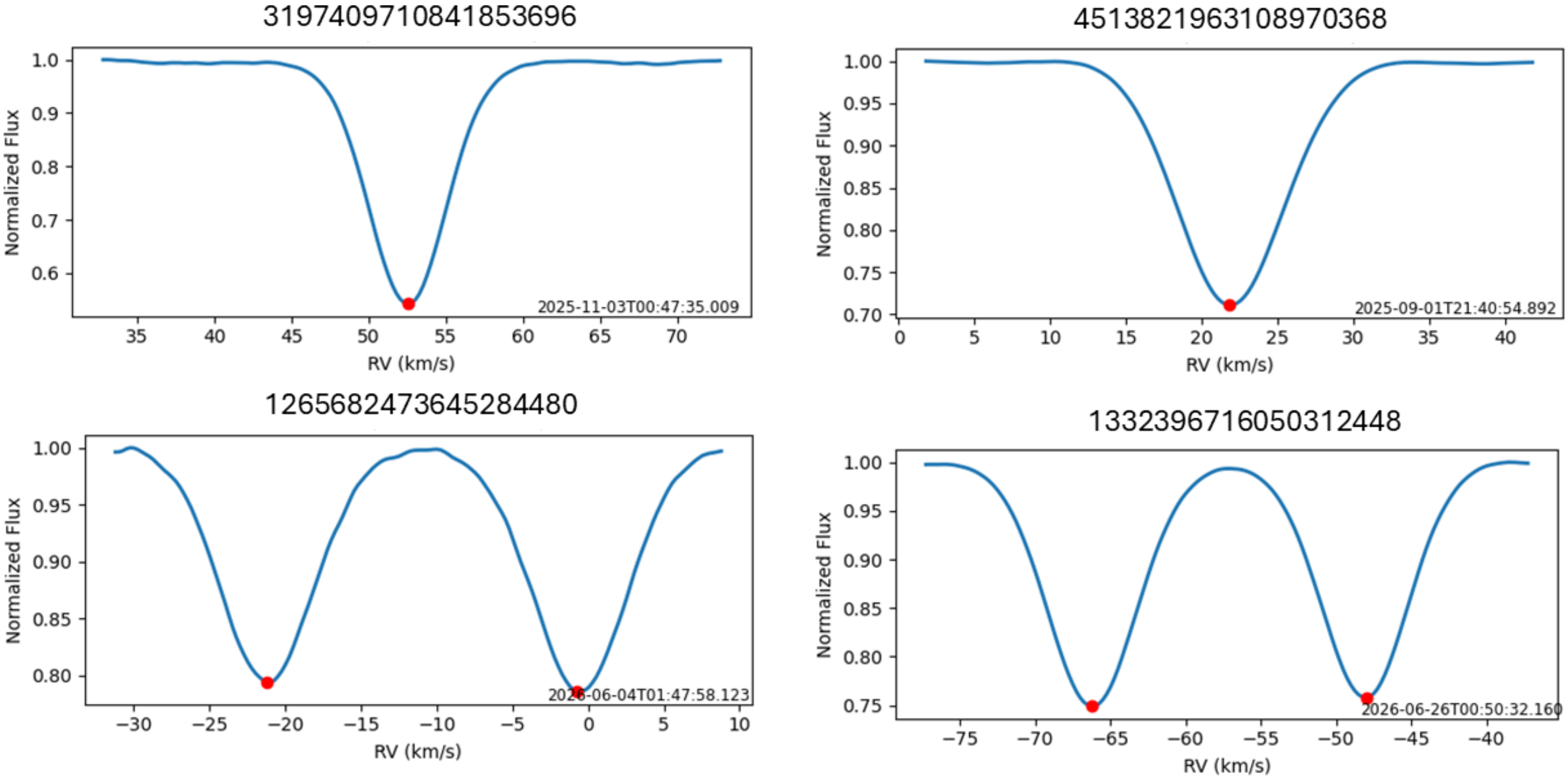

**Fig. A.2.** HARPS-N CCFs for a selection of candidates with one observation. Top: two high-probability candidates have well-behaved, single-lined CCFs. Bottom: for two low-probability candidates clear identification of double-lined binaries is obtained.

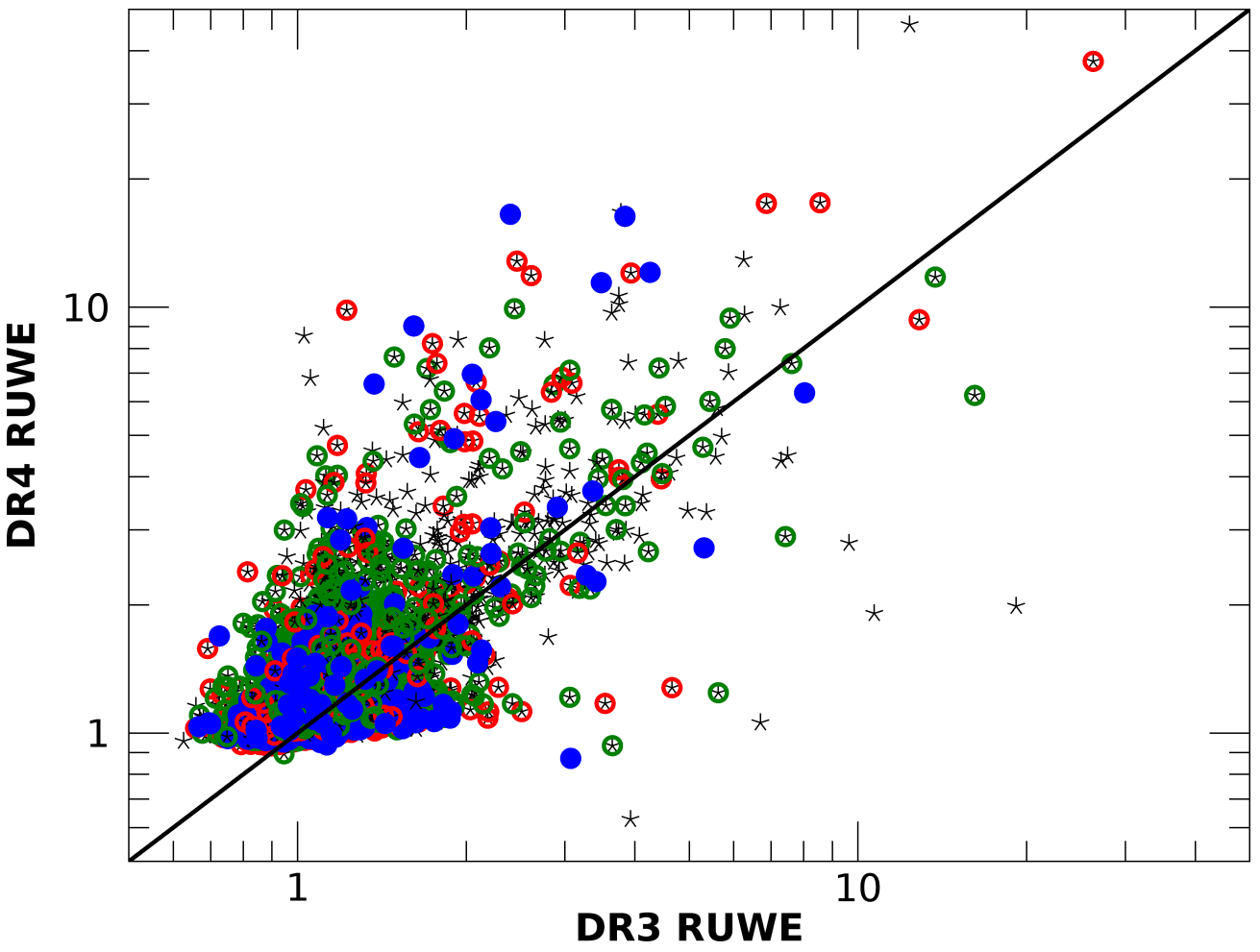

**Fig. B.1.** The relation between DR3 RUWE and DR4 RUWE. All TBO and MAO candidates are included. Symbols and colours as in Fig. 3 The solid black line represents the 1:1 relation.

## Appendix B: Noise-related properties of the TBO and MAO solutions

As DR4 provides improved calibration of systematic errors and a longer time baseline with respect to DR3, it is expected that the the accumulation of higher-quality astrometric data will allow to more clearly discern orbital motion effects in the residuals to a single-star fit. A comparison of the RUWE metric between DR3 and DR4 for the TBO and MAO candidates confirms this. As shown in Fig. B.1, DR4 RUWE is typically more elevated with respect to the DR3 value. For TBO candidates the DR3 and DR4 RUWE medians are 1.05 and 1.12, respectively, while for MAO candidates the corresponding values are 1.22 and 1.48, respectively. The largest RUWE values are observed for MAO candidates, for which the astrometric accelerations often indicate the presence of massive, possibly stellar companions at wide separations.

We summarize in Fig. B.2 a number of additional features of the TBO solutions that are connected to statistical metrics that capture their noise properties and significance and how they vary as a function of relevant parameters. In all panels we highlight the full sample of TBO candidates, those with $\mathcal{P}_{\rm exo} > 0.5$, those with $\mathcal{P}_{\rm low} > 0.5$ and those with $\mathcal{P}_{\rm exo} = 1.0$.

The top left panel of Fig. B.2 shows that the vast majority of TBO candidates (85%) have RUWE $< 1.4$, the standard threshold adopted in DR3 to perform orbital fits. The fraction grows to 93% for candidates with $\mathcal{P}_{\rm exo} = 1.0$, underlining the need to implement model selection procedures in the limit of low-amplitude signals, below 200 $\mu$as or so. There is a clear trend of increasing RUWE with increasing $a_0$, but we note a small fraction (2%) of candidates with $a_0 > 0.5$ mas and low RUWE $< 1.1$. The fact can be understood as these are TBO solutions for either very faint or very bright sources that have large measurement uncertainties.

The top right panel of Fig. B.2 shows that the fitted semi-major axis in TBO solutions is typically 2.4 times smaller than the magnitude of the AGIS excess noise term across a wide range of orbit sizes. This relation had already been seen for DR3 orbits by Holl et al. (2023b). This is normally interpreted to signify that the larger magnitude of the AGIS excess noise term captures the contribution from both orbital motion and residual unmodeled calibration errors.

The third and fourth panels of Fig. B.2 show that the uncorrelated $\sigma_{\rm jit}$ correlates with $G$ mag, as expected, and this translates in a correlation with stellar mass, in that the lowest-mass primaries are also the faintest sources. The median $\sigma_{\rm jit} = 17$ $\mu$as, which is typical of the *Gaia* sources in the sweet-spot range $9 \lesssim G \lesssim 13$ mag. We note the trend of increasing $\sigma_{\rm jit}$ for the brightest sources as a result of the increasing calibration errors in the very bright-star regime.

TBO solutions are expected to improve the modelling of *Gaia* DR4 time-series in a statistical sense, and the fifth panel of Fig. B.2 shows that $\sigma_{\rm jit}$ is usually a factor of several smaller than the AGIS excess noise term, which has a median of 65 $\mu$as for the TBO candidates. For $\sim 3\%$ of TBO solution we notice $\sigma_{\rm jit}$ formally exceeding the magnitude of the AGIS excess noise term.

The sixth panel of Fig. B.2 shows that $\sigma_{\rm jit}$ is typically almost one order of magnitude smaller than $a_0$ (in the median, $a_0/\sigma_{\rm jit} = 9.6$). The straightforward interpretation is that in a large fraction of cases the residual astrometric jitter is quite small, and the orbital motion effect explains for the most part the observed variability in the post-single-star fit.

The two bottom panels of Fig, B.2 show how the significance of the angular orbit size $a_0/\sigma_{a_0}$ varies with $a_0$ itself and $P$. As expected, $a_0/\sigma_{a_0}$ directly correlates with both parameters, as large-amplitude orbits will have smaller errors, and $a_0$ grows with $P$. The feature corresponding to an apparent threshold at $a_0/\sigma_{a_0} = 5.0$ for a large majority of TBO candidates comes from the filtering rules adopted for `Orbital` solutions, while `OrbitalPoorlyConstrained` and `OrbitalAlternative` solutions have more relaxed thresholds. The bottom left plot shows a significant number of solutions with low significance even in the limit of large $a_0$. The bottom right panel shows that these systematically corresponding to long-period orbits with $P$ exceeding the timespan of the *Gaia* DR4 observations.

The trends shown in Fig. B.2 fot TBO candidates are broadly reproduced in the case of MAO solutions, and are not shown here. One notable difference is observed in the correlation between AGIS DR4 excess noise and $a_0$: the median angular semi-major axis and AGIS DR4 excess noise are essentially the same.

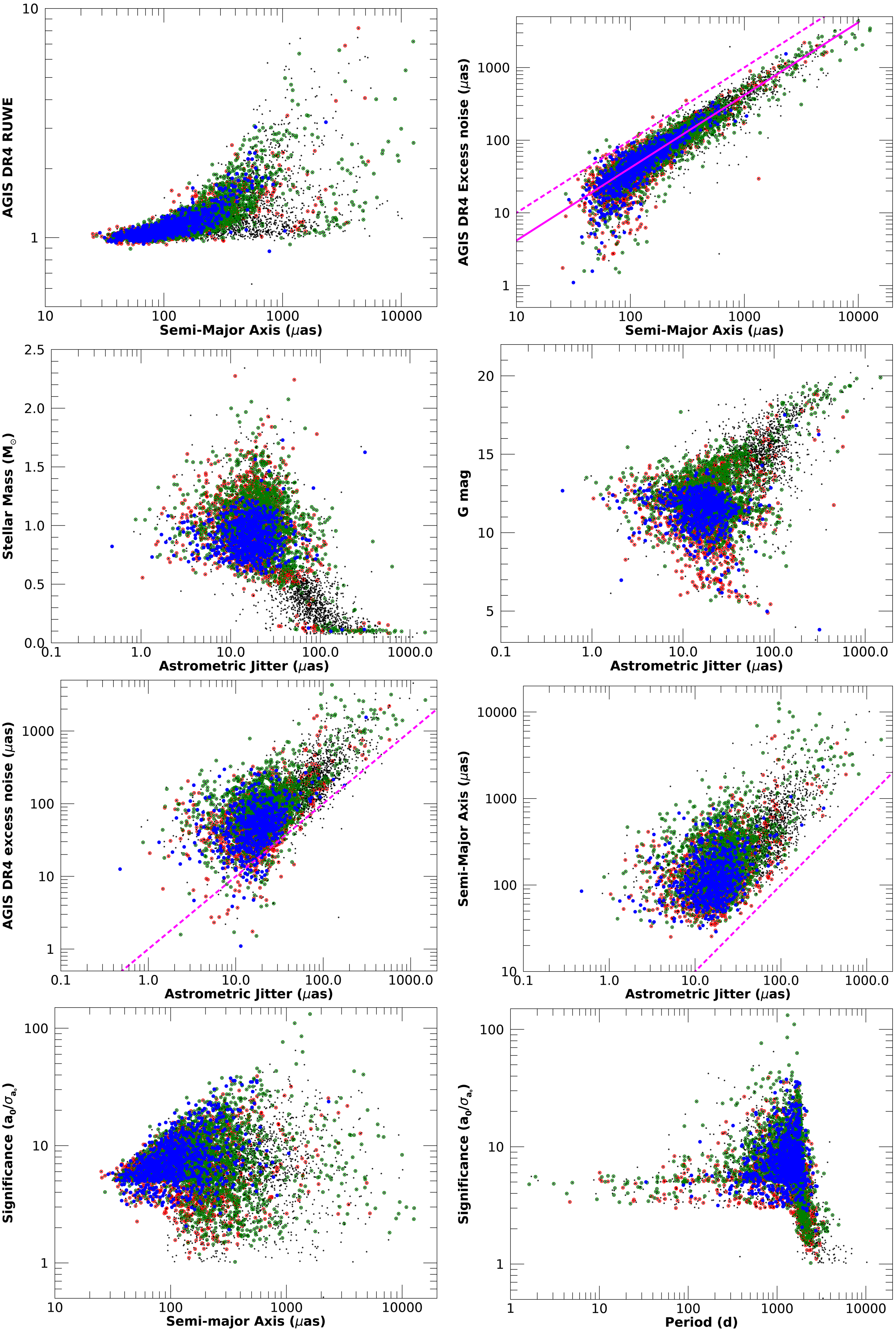

**Fig. B.2.** Noise-related properties of TBO solutions. Left panels, from top to bottom: DR4 RUWE vs $a_0$; $M_1$ vs. $\sigma_{\rm jit}$; DR4 AGIS excess noise vs. $\sigma_{\rm jit}$; $a_0/\sigma_{a_0}$ vs. $a_0$. Right, from top to bottom: DR4 AGIS excess noise vs. $a_0$; $G$ mag vs. $\sigma_{\rm jit}$; $a_0$ vs $\sigma_{\rm jit}$; $a_0/\sigma_{a_0}$ vs. $P$. Symbols and colours as in Fig. 3. Magenta long-dashed lines represent 1:1 relations. The magenta solid line is scaled by a factor of 2.4 in the top right panel.

## Appendix C: Additional Tables

This Appendix contains summary information on TBO and MAO solutions for sources with known exoplanetary companions (Table C.1 and Table C.2, respectively), and on new TBO and MAO candidates around sources within 20 pc from the Sun (Table C.3). The fourth table contains the basic definitions for all *Gaia* DR4 archive tables and solution types cited in the paper.

**Table C.1.** TBO solutions for sources with known exoplanetary companions.

| *Gaia* DR4 | Name | $P_{\mathrm{lit}}$ (days) | $P_{\mathrm{Gaia}}$ (days) | $e_{\mathrm{lit}}$ | $e_{\mathrm{Gaia}}$ | $M_{\mathrm{lit}}$ ($\mathcal{M}_{\mathrm{J}}$) | $M_c$ ($\mathcal{M}_{\mathrm{J}}$) | $a_0$ (mas) | $i$ (deg) | $\mathcal{P}_{\mathrm{exo}}/\mathcal{P}_{\mathrm{low}}$ |
|---|---|---|---|---|---|---|---|---|---|---|
| 5514929155583865216[1] | TIC 388682292 | 246.4 ± 1.4 | 248.3 ± 0.8 | 0.34 ± 0.07 | 0.41 ± 0.10 | 29 ± 2 | 13.8 ± 0.2 | 4.47 ± 0.35 | 36 ± 8 | 0.22 / 0.50 |
| 1457486023639239296[1] | Gaia-4 | 571.3 ± 1.3 | 581 ± 3 | 0.34 ± 0.02 | 0.45 ± 0.08 | 11.8 ± 0.7 | 10.58 ± 0.05 | 0.26 ± 0.01 | 121 ± 3 | 1.00 / 1.00 |
| 4963614887043956096[1] | TIC 77111651 | − − − | 540.2 ± 1 | − − − | 0.42 ± 0.03 | − − − | 13.00 ± 0.03 | 1.43 ± 0.03 | 150 ± 3 | 0.25 / 0.25 |
| 6110141563309613056[1] | PDS 70 | − − − | 852 ± 27 | − − − | 0.32 ± 0.30 | − − − | 6.6 ± 0.2 | 0.13 ± 0.02 | 123 ± 13 | 0.11 / 0.11 |
| 1385293808145621504[1] | 14 Her | 1774 ± 3 | 1733 ± 40 | 0.37 ± 0.00 | 0.35 ± 0.03 | 8.9 ± 1.5 | 7.1 ± 0.1 | 1.10 ± 0.03 | 138 ± 2 | 0.65 / 0.65 |
| 777254360337133312[1] | 47 UMa | 1078 ± 2 | 1164 ± 65 | 0.03 ± 0.01 | 0.12 ± 0.27 | 2.5 ± 0.1 | 1.9 ± 0.4 | 0.32 ± 0.04 | 65 ± 9 | 0.76 / 0.76 |
| 3740176925743994752[6] | 70 Vir | 116.69 ± 0.01 | 116.9 ± 0.3 | 0.40 ± 0.00 | 0.50 ± 0.08 | 7.42 ± 0.06 | 6.4 ± 0.1 | 0.25 ± 0.04 | 71 ± 12 | 0.00 / 0.00 |
| 2367734656180397952[1] | BD-17 0063 | 655.6 ± 0.6 | 664 ± 8 | 0.54 ± 0.01 | 0.55 ± 0.15 | 5.2 ± 0.2 | 4.98 ± 0.09 | 0.28 ± 0.04 | 77 ± 4 | 1.00 / 1.00 |
| 4634528720388462592[2] | GJ 3021 | 133.7 ± 0.2 | 134.1 ± 0.4 | 0.51 ± 0.02 | 0.67 ± 0.20 | 3.37 ± 0.09 | 3.63 ± 0.07 | 0.16 ± 0.04 | 95 ± 5 | 0.90 / 0.90 |
| 2627117287488522240[1] | GJ 849 | 1925 ± 7 | 1388 ± 88 | 0.03 ± 0.02 | 0.26 ± 0.13 | 0.9 ± 0.1 | 0.7 ± 0.2 | 0.35 ± 0.03 | 121 ± 9 | 0.05 / 0.05 |
| 2603090003484152064[1] | GJ 876 | 61.09 ± 0.01 | 60.8 ± 0.1 | 0.037 ± 0.002 | 0.25 ± 0.14 | 2.66 ± 0.05 | 2.05 ± 0.05 | 0.28 ± 0.02 | 126 ± 7 | 0.20 / 0.20 |
| 76868614540049408[1] | GJ 9066 | 771.4 ± 1.3 | 764 ± 5 | 0.46 ± 0.04 | 0.36 ± 0.06 | 0.21 ± 0.02 | 0.39 ± 0.01 | 0.52 ± 0.02 | 155 ± 7 | 1.00 / 1.00 |
| 3905603054348141440[3] | HD 106252 | 1535 ± 4 | 1763 ± 190 | 0.48 ± 0.01 | 0.67 ± 0.16 | 10.0 ± 0.8 | 9.3 ± 0.5 | 0.83 ± 0.22 | 58 ± 8 | 1.00 / 1.00 |
| 95652018353917056[2] | HD 10697 | 1075.4 ± 0.8 | 1090 ± 14 | 0.10 ± 0.01 | 0.10 ± 0.09 | 5.7 ± 0.6 | 6.2 ± 0.1 | 0.37 ± 0.02 | 113 ± 2 | 0.00 / 0.44 |
| 5842782219960409728[1] | HD 108341 | 1129 ± 7 | 1128 ± 16 | 0.85 ± 0.08 | 0.66 ± 0.11 | 3.5 ± 2.1 | 2.6 ± 0.1 | 0.14 ± 0.01 | 150 ± 16 | 1.00 / 1.00 |
| 3679242575447826432[1] | HD 111998 | 810 ± 6 | 801 ± 16 | 0.13 ± 0.04 | 0.35 ± 0.24 | 4.8 ± 0.2 | 5.0 ± 0.2 | 0.22 ± 0.03 | 99 ± 3 | 0.93 / 0.93 |
| 6080301367488384896[2] | HD 113538 | 1818 ± 24 | 2638 ± 1221 | 0.20 ± 0.04 | 0.58 ± 0.26 | 0.9 ± 0.1 | 0.8 ± 1.3 | 0.26 ± 0.06 | 113 ± 10 | 0.14 / 0.14 |
| 6166971574132849792[2] | HD 114386 | 937 ± 16 | 977 ± 33 | 0.23 ± 0.03 | 0.59 ± 0.22 | 1.1 ± 0.1 | 1.4 ± 0.2 | 0.12 ± 0.01 | 121 ± 11 | 1.00 / 1.00 |
| 1484890423248544256[1] | HD 125390 | 1757 ± 5 | 1856 ± 278 | 0.60 ± 0.02 | 0.58 ± 0.13 | 27.2 ± 2.2 | 21.9 ± 0.8 | 0.39 ± 0.05 | 108 ± 4 | 0.00 / 0.37 |
| 1594127865540229888[1] | HD 132406 | 908 ± 16 | 1023 ± 18 | 0.25 ± 0.07 | 0.41 ± 0.11 | 5.9 ± 0.6 | 5.9 ± 0.1 | 0.17 ± 0.02 | 126 ± 7 | 0.51 / 0.51 |
| 4415515934099120768[1] | HD 136118 | 1187 ± 2 | 1193 ± 18 | 0.34 ± 0.01 | 0.25 ± 0.09 | 13.1 ± 1.3 | 13.8 ± 0.1 | 0.52 ± 0.03 | 128 ± 4 | 0.76 / 0.76 |
| 1597757387783227008[1] | HD 139357 | 1125 ± 11 | 1078 ± 28 | 0.10 ± 0.02 | 0.49 ± 0.16 | 19.9 ± 3.9 | 17.0 ± 0.3 | 0.22 ± 0.02 | 107 ± 7 | 0.00 / 0.14 |
| 5768159705804908800[1] | HD 142022 A | 1928 ± 46 | 1806 ± 197 | 0.53 ± 0.20 | 0.62 ± 0.08 | 4.4 ± 3.2 | 4.8 ± 0.5 | 0.41 ± 0.06 | 107 ± 4 | 1.00 / 1.00 |
| 5991331601015519104[1] | HD 143361 | 1039 ± 2 | 1088 ± 58 | 0.20 ± 0.01 | 0.30 ± 0.24 | 3.5 ± 0.1 | 3.5 ± 0.3 | 0.13 ± 0.02 | 106 ± 9 | 0.54 / 0.54 |
| 5831054382288870912[1] | HD 147018 | 1008 ± 18 | 995 ± 14 | 0.13 ± 0.01 | 0.16 ± 0.08 | 6.6 ± 0.3 | 6.9 ± 0.1 | 0.35 ± 0.02 | 108 ± 2 | 1.00 / 1.00 |
| 340028235795364864[1] | HD 16175 | 990 ± 20 | 1039 ± 34 | 0.60 ± 0.11 | 0.80 ± 0.15 | 5.1 ± 0.8 | 5.2 ± 0.3 | 0.18 ± 0.03 | 51 ± 14 | 0.00 / 0.80 |
| 4070009007975710464[1] | HD 165131 | 2342.6 ± 1.3 | 2268 ± 395 | 0.67 ± 0.00 | 0.62 ± 0.10 | 18.7 ± 1.2 | 17.2 ± 0.7 | 0.99 ± 0.09 | 73 ± 3 | 0.75 / 0.84 |
| 4157584215800708736[1] | HD 168443 | 1753.1 ± 0.8 | 1607 ± 78 | 0.21 ± 0.00 | 0.38 ± 0.07 | 17.3 ± 1.7 | 17.4 ± 0.3 | 1.23 ± 0.10 | 80 ± 1 | 0.00 / 0.52 |
| 4048037707717866880[1] | HD 169830 | 1819 ± 6 | 1639 ± 92 | 0.25 ± 0.02 | 0.20 ± 0.06 | 7.7 ± 2.3 | 11.4 ± 0.4 | 0.70 ± 0.03 | 158 ± 15 | 0.00 / 0.43 |
| 4048636941542753152[1] | HD 171238 | 1515 ± 17 | 1510 ± 83 | 0.36 ± 0.03 | 0.28 ± 0.07 | 8.8 ± 2.4 | 7.8 ± 0.3 | 0.47 ± 0.03 | 143 ± 6 | 1.00 / 1.00 |
| 6421118739093252224[1] | HD 175167 | 1175 ± 25 | 1272 ± 23 | 0.51 ± 0.04 | 0.38 ± 0.08 | 14.8 ± 1.7 | 7.7 ± 0.1 | 0.25 ± 0.01 | 45 ± 6 | 0.00 / 0.42 |
| 2044341077844180736[6] | HD 178911 B | 71.48 ± 0.02 | 71.5 ± 0.1 | 0.11 ± 0.00 | 0.22 ± 0.11 | 8.0 ± 2.5 | 6.9 ± 0.1 | 0.07 ± 0.01 | 99 ± 10 | 0.00 / 0.00 |
| 2042983077905233792[2] | HD 180314 | 394.7 ± 0.1 | 396 ± 3 | 0.25 ± 0.01 | 0.46 ± 0.10 | 22.7 ± 0.2 | 30.9 ± 0.2 | 0.16 ± 0.01 | 51 ± 7 | 0.00 / 0.22 |
| 2029001447540053504[2] | HD 190228 | 1143.6 ± 1.7 | 1157 ± 34 | 0.56 ± 0.01 | 0.59 ± 0.15 | 5.0 ± 0.6 | 4.7 ± 0.2 | 0.17 ± 0.03 | 129 ± 6 | 0.00 / 0.11 |
| 2088526979830768512[1] | HD 191806 | 1603 ± 11 | 1849 ± 137 | 0.21 ± 0.03 | 0.21 ± 0.07 | 9.3 ± 0.9 | 13.7 ± 0.4 | 0.56 ± 0.05 | 53 ± 3 | 0.58 / 0.58 |
| 6454954010413575296[1] | HD 196050 | 1392 ± 4 | 1430 ± 142 | 0.20 ± 0.01 | 0.49 ± 0.19 | 4.7 ± 0.8 | 3.4 ± 0.6 | 0.17 ± 0.02 | 42 ± 12 | 0.47 / 0.47 |
| 2066437688140905600[2] | HD 197037 | 1035 ± 13 | 1107 ± 53 | 0.22 ± 0.07 | 0.36 ± 0.35 | 0.79 ± 0.05 | 0.9 ± 0.3 | 0.06 ± 0.02 | 109 ± 11 | 0.88 / 0.88 |
| 6348288635054855680[1] | HD 199509 | 99.6 ± 0.1 | 1945 ± 295 | 0.37 ± 0.09 | 0.51 ± 0.16 | 0.14 ± 0.01 | 3.4 ± 0.6 | 0.50 ± 0.10 | 87 ± 5 | 1.00 / 1.00 |
| 6832155218215202944[6] | HD 202206 | 256.26 ± 0.03 | 254 ± 2 | 0.43 ± 0.00 | 0.36 ± 0.08 | 21.6 ± 0.8 | 16.5 ± 0.1 | 0.31 ± 0.04 | 121 ± 7 | 0.00 / 0.00 |
| 4919009555730599936[3] | HD 2039 | 1120 ± 23 | 1170 ± 26 | 0.71 ± 0.05 | 0.75 ± 0.23 | 6.3 ± 1.2 | 4.3 ± 0.2 | 0.14 ± 0.04 | 111 ± 6 | 0.89 / 0.89 |
| 6828450688663428224[3] | HD 204313 | 2041.1 ± 1.8 | 2102 ± 594 | 0.10 ± 0.00 | 0.17 ± 0.14 | 4.6 ± 0.8 | 8.6 ± 1.3 | 0.65 ± 0.28 | 138 ± 14 | 0.86 / 0.86 |
| 5053536074700031616[2] | HD 20868 | 380.85 ± 0.09 | 382 ± 5 | 0.75 ± 0.00 | 0.83 ± 0.35 | 1.3 ± 0.6 | 1.8 ± 0.2 | 0.11 ± 0.10 | 118 ± 15 | 0.00 / 0.00 |
| 2198848918548722304[1] | HD 211403 | 223.8 ± 0.4 | 224 ± 2 | 0.08 ± 0.05 | 0.42 ± 0.24 | 5.5 ± 0.4 | 11.8 ± 0.2 | 0.10 ± 0.02 | 63 ± 10 | 0.71 / 0.72 |
| 6517058790835773440[1] | HD 213240 | 883 ± 8 | 901 ± 19 | 0.42 ± 0.01 | 0.43 ± 0.14 | 5.6 ± 0.3 | 4.7 ± 0.2 | 0.19 ± 0.01 | 126 ± 8 | 0.51 / 0.51 |
| 1889143121789650176[1] | HD 214823 | 1854.8 ± 1.4 | 2032 ± 264 | 0.16 ± 0.00 | 0.27 ± 0.09 | 18.6 ± 2.6 | 20.3 ± 0.7 | 0.53 ± 0.05 | 69 ± 3 | 0.00 / 0.50 |
| 6384510877400590336[1] | HD 216437 | 1359 ± 1 | 1383 ± 25 | 0.31 ± 0.01 | 0.42 ± 0.12 | 4.2 ± 0.7 | 2.5 ± 0.1 | 0.23 ± 0.02 | 124 ± 5 | 0.49 / 0.49 |
| 2650902026099857920[2] | HD 217786 | 1301.4 ± 0.8 | 1303 ± 7 | 0.31 ± 0.00 | 0.35 ± 0.02 | 13.8 ± 13 | 32.9 ± 0.1 | 1.35 ± 0.02 | 22 ± 3 | 0.00 / 0.53 |
| 6489603813690967808[1] | HD 221287 | 456 ± 7 | 457 ± 9 | 0.08 ± 0.11 | 0.49 ± 0.20 | 3.1 ± 0.8 | 4.5 ± 0.3 | 0.10 ± 0.02 | 17 ± 42 | 1.00 / 1.00 |
| 6353376831270492800[1] | HD 221420 | 10090 ± 725 | 1749 ± 50 | 0.14 ± 0.04 | 0.56 ± 0.09 | 22.9 ± 2.2 | 3.6 ± 0.2 | 0.30 ± 0.01 | 106 ± 5 | 0.00 / 0.77 |
| 2016655237613545728[1] | HD 221585 | 1173 ± 16 | 1089 ± 26 | 0.12 ± 0.07 | 0.74 ± 0.20 | 1.6 ± 0.1 | 2.4 ± 0.2 | 0.10 ± 0.02 | 149 ± 29 | 0.00 / 0.41 |
| 2440578577126302336[1] | HD 222582 | 572.4 ± 0.6 | 578 ± 6 | 0.73 ± 0.01 | 0.48 ± 0.18 | 8.4 ± 0.4 | 6.2 ± 0.1 | 0.22 ± 0.03 | 117 ± 7 | 0.73 / 0.73 |
| 6488009143872441216[1] | HD 224538 | 1202 ± 4 | 1166 ± 16 | 0.48 ± 0.01 | 0.49 ± 0.09 | 6.5 ± 1.1 | 10.8 ± 0.1 | 0.26 ± 0.02 | 34 ± 8 | 0.75 / 0.75 |
| 4733035238430992768[1] | HD 23079 | 735.7 ± 0.2 | 758 ± 18 | 0.07 ± 0.01 | 0.22 ± 0.33 | 2.7 ± 0.1 | 3.1 ± 0.2 | 0.16 ± 0.02 | 26 ± 18 | 0.87 / 0.87 |
| 790236569006916096[1] | HD 233832 | 2058 ± 43 | 1668 ± 107 | 0.36 ± 0.04 | 0.45 ± 0.16 | 1.8 ± 0.1 | 2.1 ± 0.3 | $v$0.13 ± 0.01 | 51 ± 8 | 1.00 / 1.00 |
| 224870885460646016[1] | HD 23596 | 1535 ± 9 | 1496 ± 50 | 0.28 ± 0.02 | 0.31 ± 0.06 | 11.9 ± 1.4 | 12.3 ± 0.2 | 0.53 ± 0.02 | 40 ± 4 | 0.53 / 0.53 |
| 4678605152248591488[3] | HD 27894 | 5019 ± 32 | 2220 ± 863 | 0.34 ± 0.03 | 0.25 ± 0.14 | 6.5 ± 0.7 | 4.5 ± 1.4 | 0.38 ± 0.11 | 84 ± 4 | 0.47 / 0.47 |
| 471536354830504448[1] | HD 29021 | 1365 ± 7 | 1346 ± 26 | 0.45 ± 0.01 | 0.34 ± 0.08 | 4.5 ± 0.7 | 3.7 ± 0.1 | 0.31 ± 0.02 | 139 ± 7 | 1.00 / 1.00 |
| 553480551264062848[1] | HD 33564 | 388 ± 3 | 400 ± 4 | 0.34 ± 0.02 | 0.30 ± 0.16 | 9.1 | 8.1 ± 0.2 | 0.37 ± 0.04 | 121 ± 7 | 1.00 / 1.00 |
| 4623036865373793408[1] | HD 39091 | 2088.8 ± 0.4 | 2249 ± 268 | 0.64 ± 0.00 | 0.63 ± 0.03 | 14.1 ± 0.4 | 10.5 ± 0.5 | 1.87 ± 0.23 | 64 ± 2 | 0.79 / 0.79 |
| 961428192989499904[1] | HD 40979 | 264.1 ± 0.2 | 258 ± 5 | 0.25 ± 0.01 | 0.25 ± 0.31 | 4.7 ± 0.3 | 3.3 ± 0.4 | 0.08 ± 0.01 | 105 ± 14 | 0.86 / 0.86 |
| 3380479015342121600[2] | HD 50554 | 1240 ± 8 | 1278 ± 49 | 0.48 ± 0.01 | 0.35 ± 0.17 | 5.8 ± 0.7 | 3.6 ± 0.2 | 0.27 ± 0.02 | 81 ± 5 | 0.93 / 0.93 |
| 3101382419728401408[2] | HD 52265 | 119.27 ± 0.02 | 73.1 ± 0.3 | 0.27 ± 0.02 | 0.33 ± 0.36 | 1.2 ± 0.1 | 6.0 ± 0.2 | 0.07 ± 0.02 | 100 ± 10 | 0.97 / 0.97 |
| 5214209564293214208[3] | HD 62364 | 5138 ± 23 | 5957 ± 5346 | 0.61 ± 0.01 | 0.57 ± 0.23 | 18.8 ± 0.7 | 16.7 ± 2.1 | 2.09 ± 1.64 | 129 ± 4 | 0.19 / 0.42 |
| 3083043390405346432[2] | HD 66428 | 2269 ± 6 | 1787 ± 72 | 0.47 ± 0.01 | 0.77 ± 0.22 | 10.9 ± 3.1 | 4.9 ± 0.2 | 0.30 ± 0.04 | 120 ± 10 | 0.84 / 0.84 |
| 5214002100193281920[2] | HD 68402 | 1103 ± 33 | 1258 ± 60 | 0.03 ± 0.06 | 0.31 ± 0.28 | 3.1 ± 0.4 | 1.9 ± 0.3 | 0.06 ± 0.01 | 54 ± 12 | 0.94 / 0.94 |
| 5540006949934104448[3] | HD 70642 | 2124 ± 14 | 2227 ± 508 | 0.17 ± 0.04 | 0.07 ± 0.19 | 1.99 ± 0.02 | 2.7 ± 0.9 | 0.39 ± 0.13 | 35 ± 11 | 0.98 / 0.98 |
| 5643762781311698048[2] | HD 73256 | 2690 ± 81 | 3292 ± 2427 | 0.16 ± 0.07 | 0.22 ± 0.12 | 16.0 ± 1.0 | 1.8 ± 2.4 | 2.09 ± 4.08 | 76 ± 11 | 0.00 / 0.00 |
| 581100382135253760[2] | HD 75302 | 4356 ± 142 | 10255 ± 16497 | 0.39 ± 0.11 | 0.95 ± 0.10 | 5.4 ± 0.5 | 3.9 ± 2.3 | 1.31 ± 1.26 | 38 ± 36 | 0.38 / 0.39 |
| 637329067477530368[1] | HD 81040 | 1002 ± 4 | 993 ± 19 | 0.53 ± 0.03 | 0.43 ± 0.07 | 7.2 ± 0.7 | 6.8 ± 0.1 | 0.40 ± 0.02 | 117 ± 4 | 1.00 / 1.00 |
| 5355799586503538176[1] | HD 89839 | 3391 ± 25 | 1608 ± 109 | 0.18 ± 0.01 | 0.54 ± 0.23 | 3.8 ± 0.1 | 2.6 ± 0.4 | 0.12 ± 0.01 | 59 ± 12 | 0.97 / 0.97 |
| 1133573746387113856[1] | HD 95544 | 2041 ± 223 | 1654 ± 91 | 0.05 ± 0.04 | 0.41 ± 0.15 | 6.0 ± 0.9 | 6.7 ± 0.3 | 0.21 ± 0.01 | 112 ± 5 | 0.00 / 0.43 |
| 6099000589942631424[1] | HIP 70849 | 3649 ± 18 | 3705 ± 851 | 0.65 ± 0.01 | 0.66 ± 0.09 | 4.5 ± 0.4 | 4.2 ± 0.5 | 1.10 ± 0.15 | 107 ± 2 | 0.47 / 0.47 |
| 4238527753544691712[2] | HIP 97233 | 1062 ± 9 | 1042 ± 10 | 0.63 ± 0.04 | 0.67 ± 0.16 | 19.2 ± 2.0 | 34.0 ± 0.2 | 0.54 ± 0.11 | 39 ± 6 | 0.00 / 0.22 |
| 3721126409323324416[1] | HR 5183 | 27000 ± 12000 | 1917 ± 734 | 0.84 ± 0.04 | 0.18 ± 0.37 | 3.2 ± 0.2 | 2.4 ± 1.8 | 0.23 ± 0.03 | 96 ± 9 | 0.58 / 0.58 |
| 2119602202081351168[1] | Kepler-94 | 820 ± 3 | 804 ± 15 | 0.00 ± 0.00 | 0.53 ± 0.17 | 9.8 ± 0.6 | 9.7 ± 0.1 | 0.11 ± 0.01 | 112 ± 6 | 1.00 / 1.00 |
| 541725187117160960[1] | TOI-1736 | 571.2 ± 0.5 | 567 ± 20 | 0.37 ± 0.00 | 0.16 ± 0.41 | 7.7 ± 0.3 | 8.1 ± 0.4 | 0.14 ± 0.03 | 89 ± 10 | 0.46 / 0.46 |
| 2144184945615891712[2] | TOI-2295 | 967 ± 4 | 1018 ± 46 | 0.19 ± 0.01 | 0.46 ± 0.25 | 5.6 ± 0.2 | 4.6 ± 0.4 | 0.07 ± 0.01 | 97 ± 7 | 0.01 / 0.01 |
| 12320268307415552[1] | TOI-2537 | 1920 ± 185 | 1416 ± 72 | 0.29 ± 0.06 | 0.09 ± 0.17 | 7.2 ± 0.5 | 6.8 ± 0.3 | 0.11 ± 0.01 | 100 ± 6 | 1.00 / 1.00 |
| 6129327525817451648[1] | TOI-756 | 149.4 ± 0.2 | 1389 ± 56 | 0.45 ± 0.01 | 0.56 ± 0.18 | 4.1 ± 0.1 | 4.1 ± 0.2 | 0.20 ± 0.03 | 110 ± 7 | 0.29 / 0.29 |

**Table C.1.** continued.

| *Gaia* DR4 | Name | $P_{\rm lit}$ (days) | $P_{\rm Gaia}$ (days) | $e_{\rm lit}$ | $e_{\rm Gaia}$ | $M_{\rm lit}$ ($\mathcal{M}_{\rm J}$) | $M_c$ ($\mathcal{M}_{\rm J}$) | $a_0$ (mas) | $i$ (deg) | $\mathcal{P}_{\rm exo}/\mathcal{P}_{\rm low}$ |
|---|---|---|---|---|---|---|---|---|---|---|
| 6099012478412247296[1] | WASP-132 | 1817 ± 44 | 1721 ± 224 | 0.12 ± 0.08 | 0.19 ± 0.22 | 5.2 ± 0.5 | 4.7 ± 0.6 | 0.13 ± 0.02 | 89 ± 6 | 1.00 / 1.00 |
| 4792774797545800832[2] | $\beta$ Pic | 1202 ± 19 | 1313 ± 55 | 0.31 ± 0.02 | 0.33 ± 0.32 | 8.7 ± 0.8 | 8.0 ± 0.3 | 0.77 ± 0.14 | 87 ± 6 | 1.00 / 1.00 |
| 348020482735930112[1] | $\upsilon$ And | 1276.5 ± 0.6 | 1247 ± 87 | 0.30 ± 0.01 | 0.12 ± 0.29 | 4.13 ± 0.03 | − − − | 0.53 ± 0.07 | 100 ± 8 | 0.00 / 0.00 |
| 3413793491812093824[1] | K2-284 | − − − | 1681 ± 250 | − − − | 0.19 ± 0.11 | − − − | 6.0 ± 0.5 | 0.22 ± 0.02 | 91 ± 6 | 1.00 / 1.00 |
| 6181420703109363712[1] | TIC 390586021 | − − − | 828 ± 11 | − − − | 0.54 ± 0.09 | − − − | 9.2 ± 0.1 | 0.18 ± 0.01 | 97 ± 4 | 1.00 / 1.00 |
| 1053809778428567680[1] | TOI-1260 | − − − | 1595 ± 195 | − − − | 0.57 ± 0.17 | − − − | 2.6 ± 0.5 | 0.13 ± 0.01 | 88 ± 4 | 1.00 / 1.00 |
| 1491634483976350720[1] | TOI-1416 | − − − | 12.50 ± 0.01 | − − − | 0.36 ± 0.31 | − − − | 27.3 ± 0.1 | 0.07 ± 0.01 | 83 ± 8 | 0.01 / 1.00 |
| 1998672961158273024[2] | TOI-1533 | − − − | 2290 ± 189 | − − − | 0.00 ± 0.00 | − − − | 8.4 ± 0.3 | 0.31 ± 0.04 | 88 ± 4 | 1.00 / 1.00 |
| 404433018447476096[2] | TOI-3693 | − − − | 708 ± 30 | − − − | 0.20 ± 0.64 | − − − | 3.3 ± 0.3 | 0.04 ± 0.01 | 90 ± 12 | 1.00 / 1.00 |
| 1682986856243884032[2] | TOI-5614 | − − − | 899 ± 33 | − − − | 0.64 ± 0.23 | − − − | 5.7 ± 0.2 | 0.07 ± 0.01 | 142 ± 26 | 0.92 / 0.92 |
| 5313031504751276032[3] | TOI-677 | − − − | 1504 ± 49 | − − − | 0.81 ± 0.19 | − − − | 9.6 ± 0.2 | 0.21 ± 0.05 | 95 ± 4 | 0.78 / 0.78 |
| 5044287532642519680[1] | TOI-929 | − − − | 1644 ± 201 | − − − | 0.06 ± 0.26 | − − − | 1.9 ± 0.5 | 0.06 ± 0.01 | 92 ± 8 | 1.00 / 1.00 |
| 6860535606196306304[3] | WASP-68 | − − − | 2683 ± 2590 | − − − | 0.79 ± 0.13 | − − − | 14.0 ± 4.1 | 0.23 ± 0.17 | 58 ± 13 | 0.21 / 0.30 |

**Table C.2.** MAO solutions for sources with known exoplanetary companions.

| *Gaia* DR4 | Name | $P_{\rm lit}$ (days) | $P_{\rm Gaia}$ (days) | $e_{\rm lit}$ | $e_{\rm Gaia}$ | $M_{\rm lit}$ ($\mathcal{M}_{\rm J}$) | $M_c$ ($\mathcal{M}_{\rm J}$) | $\mathrm{a}_0$ (mas) | $i$ (deg) | $\mathcal{P}_{\rm exo}/\mathcal{P}_{\rm low}$ |
|---|---|---|---|---|---|---|---|---|---|---|
| 1610837178107032192[4] | HD 128717 | 3420 ± 20 | 1485 ± 76 | 0.850 ± 0.002 | 0.58 ± 0.18 | 19.8 ± 0.5 | 11.7 ± 1.0 | 0.48 ± 0.15 | 68 ± 8 | 0.57 / 0.73 |
| 2832463659640297472[5] | HR 8799 | − − − | 471 ± 12 | − − − | 0.0 | − − − | 4.8 ± 0.5 | 0.13 ± 0.02 | 53 ± 9 | 0.75 / 0.75 |
| 5701750715316821248[5] | GJ 317 | 695.7 ± 0.3 | 706 ± 10 | 0.08 ± 0.01 | 0.00 ± 0.04 | 1.69 ± 0.04 | 1.4 ± 0.1 | 0.31 ± 0.02 | 72 ± 4 | 0.02 / 0.02 |
| 5925209583053212800[5] | GJ 676 A | 1051.5 ± 0.4 | 1036 ± 7 | 0.32 ± 0.00 | 0.32 ± 0.03 | 5.8 ± 0.5 | 4.71 ± 0.05 | 0.79 ± 0.02 | 114 ± 1 | 0.71 / 0.71 |
| 5855730584310531200[5] | HD 111232 | 1169. ± 0.5 | 1137 ± 21 | 0.21 ± 0.00 | 0.23 ± 0.05 | 7.9 ± 0.8 | 6.9 ± 0.2 | 0.55 ± 0.02 | 107 ± 2 | 0.99 / 0.99 |
| 1676282377934772608[4] | HD 113337 | 317 ± 2 | 328 ± 26 | 0.28 ± 0.04 | 0.47 ± 0.16 | 3.2 ± 0.4 | 9.1 ± 0.2 | 0.20 ± 0.02 | 140 ± 9 | 1.0 / 1.0 |
| 515574853541230720[5] | HD 13908 | 931 ± 17 | 1002 ± 25 | 0.1 ± 0.02 | 0.45 ± 0.15 | 5.1 ± 0.2 | 6.2 ± 0.3 | 0.14 ± 0.02 | 139 ± 9 | 0.00 / 0.63 |
| 1398218223733415552[5] | HD 141399 | 1070 ± 7 | 1255 ± 100 | 0.07 ± 0.03 | 0.44 ± 0.30 | 1.18 ± 0.08 | 1.4 ± 0.9 | 0.11 ± 0.04 | 51 ± 15 | 0.36 / 0.36 |
| 1631084478574318976[5] | HD 156279 | 133.4 ± 0.00 | 342 ± 5 | 0.65 ± 0.00 | 0.1 ± 0.20 | 9.4 ± 0.8 | 5.0 ± 0.3 | 0.15 ± 0.2 | 98 ± 9 | 0.00 / 0.00 |
| 4062446910648807168[5] | HD 164604 | 653.9 ± 1.6 | 666 ± 5 | 0.48 ± 0.02 | 0.20 ± 0.07 | 13.2 ± 1.6 | 10.6 ± 0.4 | 0.45 ± 0.02 | 35 ± 5 | 1.0 / 1.0 |
| 6434153380720177664[4] | HD 181433 | 1018.5 ± 1.1 | 1061 ± 33 | 0.24±, 0.01 | 0.40 ± 0.12 | 0.74 ± 0.03 | 2.4 ± 0.6 | 0.21 ± 0.02 | 50 ± 6 | 1.0 / 1.0 |
| 5287961677550103424[4] | HD 65216 | 577.6 ± 1.3 | 616 ± 25 | 0.27 ± 0.02 | 0.34 ± 0.75 | 1.29 ± 0.06 | 1.9 ± 0.8 | 0.09 ± 0.02 | 63 ± 14 | 1.0 / 1.0 |
| 2783854903410922496[5] | HIP 5763 | 30.0 ± 0.2 | 969 ± 7 | 0.05 ± 0.00 | 0.77 ± 0.06 | 0.51 ± 0.00 | 6.77 ± 0.09 | 0.55 ± 0.07 | 36 ± 9 | 0.91 / 0.91 |
| 6412595290592307840[5] | $\varepsilon$ Ind A | 25450 ± 3844 | 1.20 ± 0.00 | 0.25 ± 0.09 | 0.6 ± 0.2 | 6.5 ± 0.7 | 21.8 ± 0.2 | 0.24 ± 0.07 | 82 ± 11 | 0.12 / 1.0 |

**Table C.3.** New TBO and MAO candidates around sources within 20 pc from the Sun.

| Name | *Gaia* DR4 | $d$ (pc) | $M_1$ ($\mathrm{M}_\odot$) | $P_{\rm Gaia}$ (days) | $e_{\rm Gaia}$ | $M_c$ ($\mathcal{M}_{\rm J}$) | $\mathrm{a}_0$ (mas) | $i$ (deg) | $\mathcal{P}_{\rm exo}/\mathcal{P}_{\rm low}$ |
|---|---|---|---|---|---|---|---|---|---|
| HD 13579 | 520377795206114688[3] | 18.59 | 0.90 ± 0.23 | 1995 ± 553 | 0.17 ± 0.17 | 1.16 ± 1.14 | 0.24 ± 0.07 | 104 ± 4 | 0.99 / 0.99 |
| Ross 1063 | 2052469973468984192[1] | 17.38 | 0.43 ± 0.15 | 210.6 ± 0.3 | 0.42 ± 0.05 | 16.07 ± 0.08 | 1.09 ± 0.05 | 146 ± 4 | 0.45 / 0.45 |
| BD+45 2247 B | 1586968533013974528[1] | 11.73 | 0.17 ± 0.07 | 1809 ± 101 | 0.72 ± 0.12 | 5.44 ± 0.09 | 4.36 ± 0.34 | 79 ± 11 | 0.96 / 0.96 |
| G 261-23 | 2276449837884804480[1] | 16.99 | 0.16 ± 0.07 | 1147 ± 19 | 0.50 ± 0.10 | 0.77 ± 0.03 | 0.35 ± 0.03 | 33 ± 9 | 0.16 / 0.16 |
| LP 768-113 | 2450599697900838912[1] | 14.70 | 0.28 ± 0.12 | 1335 ± 107 | 0.22 ± 0.25 | 0.28 ± 0.20 | 0.12 ± 0.02 | 110 ± 9 | 0.44 / 0.44 |
| G 159-34 | 2506306454521815040[1] | 18.44 | 0.24 ± 0.10 | 1792 ± 45 | 0.72 ± 0.13 | 1.65 ± 0.05 | 0.68 ± 0.04 | 86 ± 4 | 0.42 / 0.42 |
| LP 655-48 | 3200303384927512960[1] | 9.75 | 0.09 ± 0.01 | 1114 ± 20 | 0.50 ± 0.18 | 0.49 ± 0.02 | 0.60 ± 0.11 | 72 ± 5 | 0.79 / 0.79 |
| LP 593-68 | 3257243312560240000[1] | 14.62 | 0.10 ± 0.01 | 2061 ± 427 | 0.62 ± 0.20 | 0.80 ± 0.19 | 0.84 ± 0.13 | 52 ± 9 | 0.63 / 0.63 |
| L 541-90 | 3466404092409078272[1] | 19.09 | 0.28 ± 0.13 | 1720 ± 47 | 0.69 ± 0.06 | 5.75 ± 0.07 | 1.95 ± 0.10 | 89 ± 1 | 0.16 / 0.16 |
| GJ 348 B | 3837746380705638656[3] | 18.10 | 0.89 ± 0.02 | 485 ± 12 | 0.59 ± 0.22 | 2.69 ± 0.27 | 0.25 ± 0.06 | 110 ± 4 | 1.00 / 1.00 |
| L 59-2 | 5266917261213622144[1] | 19.57 | 0.38 ± 0.14 | 1661 ± 200 | 0.68 ± 0.06 | 2.84 ± 0.31 | 0.80 ± 0.10 | 111 ± 3 | 0.19 / 0.19 |
| APMPM J0710-5704 | 5486916932205092352[1] | 17.10 | 0.31 ± 0.13 | 256.1 ± 0.4 | 0.11 ± 0.04 | 10.42 ± 0.06 | 1.04 ± 0.03 | 25 ± 5 | 0.14 / 0.14 |
| NAMEL362-29BC | 4996141155411984128[1] | 12.30 | 0.05 ± 0.04 | 717 ± 12 | 0.35 ± 0.14 | 1.52 ± 0.03 | 2.09 ± 0.21 | 41 ± 9 | 0.50 / 0.50 |
| LP 845-23 | 5655050092795276800[1] | 15.37 | 0.23 ± 0.11 | 92.8 ± 0.1 | 0.38 ± 0.08 | 8.24 ± 0.05 | 0.57 ± 0.03 | 70 ± 4 | 0.21 / 0.21 |
| HD 175224 B | 6637963425890391552[1] | 12.35 | 0.55 ± 0.16 | 1578 ± 187 | 0.42 ± 0.36 | 0.46 ± 0.41 | 0.16 ± 0.02 | 91 ± 10 | 0.56 / 0.56 |
| WT 795 | 6577573677445347584[1] | 14.22 | 0.20 ± 0.09 | 436 ± 10 | 0.45 ± 0.19 | 1.01 ± 0.09 | 0.27 ± 0.04 | 76 ± 6 | 0.47 / 0.47 |
| CD-33 13497 B | 6735656923825448320[1] | 16.07 | 0.13 ± 0.01 | 1118 ± 51 | 0.18 ± 0.21 | 0.48 ± 0.07 | 0.27 ± 0.03 | 119 ± 9 | 1.00 / 1.00 |
| L 714-88 | 6814962601568904576[1] | 19.43 | 0.33 ± 0.13 | 1923 ± 67 | 0.51 ± 0.04 | 14.31 ± 0.11 | 4.48 ± 0.16 | 103 ± 1 | 0.23 / 0.23 |
| WT 562 | 6437366909611503104[1] | 17.48 | 0.16 ± 0.07 | 527 ± 15 | 0.32 ± 0.31 | 0.34 ± 0.09 | 0.09 ± 0.02 | 50 ± 16 | 0.93 / 0.93 |
| LP 368-128 | 685103912857072640[2] | 6.36 | 0.10 ± 0.01 | 1985 ± 659 | 0.62 ± 0.22 | 0.12 ± 0.32 | 0.32 ± 0.09 | 94 ± 8 | 0.62 / 0.62 |
| G 85-52 | 3407785622839603968[2] | 12.16 | 0.44 ± 0.16 | 1.72 ± 0.00 | 0.00 ± 0.01 | 14.00 ± 0.10 | 0.07 ± 0.01 | 114 ± 16 | 0.39 / 0.48 |
| G 44-43 | 3864228496219589120[1] | 13.94 | 0.16 ± 0.07 | 1016 ± 14 | 0.50 ± 0.09 | 0.98 ± 0.03 | 0.47 ± 0.03 | 74 ± 4 | 0.83 / 0.83 |
| HD 52711 | 887822001246832384[2] | 18.96 | 1.04 ± 0.30 | 1.91 ± 0.00 | 0.08 ± 0.73 | 25.18 ± 0.17 | 0.05 ± 0.01 | 51 ± 29 | 0.02 / 0.88 |
| HD 76151 | 5760701787150565888[2] | 16.87 | 0.99 ± 0.28 | 1.62 ± 0.00 | 0.00 ± 0.01 | 26.18 ± 0.19 | 0.05 ± 0.01 | 105 ± 10 | 0.03 / 0.93 |
| UPM 0850-2822 | 5642693123990628480[2] | 17.37 | 0.23 ± 0.10 | 4.65 ± 0.00 | 0.53 ± 0.32 | 9.16 ± 0.10 | 0.10 ± 0.03 | 102 ± 11 | 0.50 / 0.51 |
| StKM1-1049 | 1554835340053676800[2] | 17.82 | 0.46 ± 0.15 | 76.7 ± 0.2 | 0.05 ± 0.35 | 1.60 ± 0.07 | 0.06 ± 0.01 | 68 ± 11 | 0.81 / 0.81 |
| UPM J0838-2843 | 5645479806157346688[2] | 13.64 | 0.36 ± 0.14 | 257 ± 1 | 0.14 ± 0.15 | 2.43 ± 0.05 | 0.29 ± 0.03 | 128 ± 10 | 0.45 / 0.45 |
| $\alpha$ Cir | 5849837854861497856[1] | 16.50 | 1.67 ± 0.33 | 347 ± 5 | 0.31 ± 0.28 | 11.62 ± 0.28 | 0.55 ± 0.11 | 57 ± 10. | 0.34 / 0.35 |
| $\beta$ Hyi | 4683897617110115200[2] | 7.53 | 0.86 ± 0.36 | 379 ± 6 | 0.00 ± 0.00 | 5.45 ± 0.19 | 1.15 ± 0.31 | 35 ± 14 | 0.00 / 1.00 |
| 2MASS J07003664+3157266 | 890663968224294400[4] | 11.31 | 0.05 ± 0.04 | 222 ± 3 | 0.45 ± 0.28 | 3.71 ± 0.07 | 2.50 ± 0.38 | 89 ± 9 | 0.50 / 0.50 |
| HD 75632 B | 1118916397393675648[4] | 11.59 | 0.60 ± 0.15 | 1.48 ± 0.00 | 0.48 ± 0.36 | 22.09 ± 0.19 | 0.08 ± 0.02 | 102 ± 9 | 0.09 / 0.94 |
| GJ 569 B | 1187851653286799488[5] | 10.01 | 0.09 ± 0.01 | 861 ± 4 | 0.19 ± 0.04 | 20.19 ± 0.03 | 15.57 ± 0.42 | 21 ± 5 | 0.06 / 0.61 |
| G 98-7 | 3449170488894369792[5] | 14.64 | 0.20 ± 0.08 | 4.90 ± 0.00 | 0.83 ± 0.26 | 9.69 ± 0.08 | 0.13 ± 0.03 | 90 ± 11 | 0.72 / 0.72 |
| HD 148653 A | 4467355154275146112[5] | 19.32 | 0.76 ± 0.17 | 83.0 ± 0.3 | 0.08 ± 0.33 | 3.40 ± 0.10 | 0.09 ± 0.02 | 113 ± 13 | 1.00 / 1.00 |

**Table C.3.** continued.

| Name | *Gaia* DR4 | $d$ | $M_1$ | $P_{\rm Gaia}$ | $e_{\rm Gaia}$ | $M_c$ | $\mathrm{a}_0$ | $i$ | $\mathcal{P}_{\rm exo}/\mathcal{P}_{\rm low}$ |
|---|---|---|---|---|---|---|---|---|---|
| | | (pc) | ($\mathrm{M}_\odot$) | (days) | | ($\mathcal{M}_{\rm J}$) | (mas) | (deg) | |
| GJ 65 A | 5140693571158739840[4] | 2.70 | $0.11 \pm 0.01$ | $1312 \pm 100$ | $0.33 \pm 0.12$ | $0.09 \pm 0.11$ | $0.47 \pm 0.17$ | $94 \pm 10$ | 0.99 / 0.99 |
| CD-51 10924 | 5925209583053212800[5] | 15.99 | $0.62 \pm 0.11$ | $1036 \pm 7$ | $0.32 \pm 0.03$ | $4.71 \pm 0.04$ | $0.79 \pm 0.02$ | $114 \pm 1$ | 0.71 / 0.71 |
| PM J22403-4931 B | 6517274535632335872[5] | 11.91 | $0.12 \pm 0.05$ | $275 \pm 2$ | $0.48 \pm 0.20$ | $0.83 \pm 0.03$ | $0.24 \pm 0.02$ | $73 \pm 6$ | 1.00 / 1.00 |

**Table C.4.** Definitions of terms from Gaia pipelines and archive tables, as defined in the Gaia DR4 archive and in the official online documentation.

| Name | Definition |
|---|---|
| Table names[7] | |
| `all_source_rvs` | This table contains information derived from the Radial Velocity Spectrometer (RVS), including radial velocities, spectral line broadening, GRVS magnitude and related parameters, along with various flags and ancillary data. |
| `ap_xp` | This table contains the astrophysical parameters of stars derived from mean XP spectra by ESP-UCD, ESP-ELS, GSP-Phot, and FLAME as part of the Apsis processing chain. |
| `gaia_exoplanet_candidates` | This table contains the full list of Gaia exoplanet candidates, from astrometry, radial velocity and photometry. |
| `gaia_source` | This table has an entry for each source observed by Gaia which is considered to have both high-quality astrometry and high-quality photometry from at least one module of the Gaia Data Processing and Analysis Consortium (DPAC). |
| `gbms_multiples` | List of multiple sources in the Gaia Bottom of the Main Sequence catalogue. |
| `nss_acceleration_astro` | This table contains non-single-star astrometric models for sources having a non-linear proper motion which is compatible with an acceleration solution. |
| `nss_masses` | Table of masses derived from the non-single stars (NSS) solutions with orbital parameters. |
| `nss_multiple_orbits` | This table contains non-single-star orbital models for sources compatible with solutions having more than two bodies. |
| `nss_resolved_pairs` | This table contains non-single-star astrometric models for resolved pairs of sources being physically bound (in contrast with chance alignment pairs). |
| `nss_two_body_orbit` | This table contains non-single-star orbital models for sources compatible with an orbital two-body solution. This covers astrometric binaries, spectroscopic binaries, eclipsing binaries and certain combinations thereof. |
| `rv_combined_orbital_solutions` | This table gives detailed information on all the Rv-Combined orbital solutions obtained for a selected subsample of known planetary systems. |

[1] `Orbital`

[2] `OrbitalAlternative`

[3] `OrbitalPoorlyConstrained`

[4] `OrbitalAlternativeJerk`

[5] `OrbitalAlternativeAcceleration`

[6] `AstroSpectroSB1`

**Table C.4.** continued.

| Name | Definition |
| --- | --- |
| `rv_constrained_multiple_systems` | This table gives detailed information on all the Rv-Constrained orbital solutions obtained for known multi-planet systems. |
| `rv_constrained_single_systems` | This table gives detailed information on all the Rv-Constrained orbital solutions obtained for known single-planet systems. |
| `vari_agn` | This table provides information on AGN properties. |
| `vari_cepheid` | This table describes the Cepheid stars. |
| `vari_compact_companion` | This table describes the compact companion candidates. |
| `vari_eclipsing_binary` | This table describes the properties of the eclipsing binaries resulting from the variability analysis. |
| `vari_flaring_star` | This table describes the flaring stars. |
| `vari_long_period_variable` | This table describes the Long Period Variable stars. |
| `vari_microlensing` | This table describes the microlensing events. |
| `vari_planetary_transit` | This table describes the Planetary Transit candidate events. |
| `vari_pms_oscillator` | This table describes the pre-main sequence oscillators. |
| `vari_rotation_modulation` | This table describes the solar-like stars with rotational modulation. |
| `vari_rrlyrae` | This table describes the RR Lyrae stars. |
| `vari_short_timescale` | This table describes the short-timescale sources. |
| `vari_yso` | This table contains information for the young stellar objects (YSO) sources. |
| Field names from archive tables | |
| `absmag_g_gspphot` | Absolute magnitude in G band from GSP-Phot Aeneas best library using BP/RP spectra, from `ap_xp` table. |
| `bootstrap_probability` | Probability of the period being robust to a bootstrap procedure, from `nss_two_body_orbit` table. |
| `exoplanet_candidate_hrd_proba` | Exoplanet candidate mass range probability, from `nss_masses` table. |
| `flux_ratio_upper` | Upper value of the flux ratio, from `nss_masses` table. |
| `lowmass_candidate_hrd_proba` | Brown dwarf candidate mass limit probability, from `nss_masses` table. |
| `m1_ref` | Reference for the primary mass, from `nss_masses` table. |
| `m2_lower` | Lower limit of the secondary mass, from `nss_masses` table. |
| `m2_upper` | Upper limit of the secondary mass, from `nss_masses` table. |
| `num_in_transit` | Number of in-transit observations, from `vari_planetary_transit` table. |
| `ruwe` | Renormalised unit weight error, from `gaia_source` table. |
| `significance` | The significance of the solution, from `nss_two_body_orbit` table. |
| `solution_type` | NSS model adopted, from various NSS tables. |
| `source_id` | Unique source identifier. |
| `solution_type` definitions | |
| `AstroSpectroSB1` | Combined astrometric + single lined spectroscopic orbital model, from `nss_two_body_orbit` table. |
| `AstroSpectroSB2` | Combined astrometric + double lined spectroscopic orbital model, from `nss_two_body_orbit` table. |

**Table C.4.** continued.

| Name | Definition |
| --- | --- |
| `DiverseJerk` | A resolved pair with common parallax but different proper motions and a significant acceleration and/or jerk term not associated with the visible-pair motion for at least one of the components, from `nss_resolved_pair` table. |
| `EclipsingSpectroSB2` | Combined eclipsing binary + double lined spectroscopic orbital model, from `nss_two_body_orbit` table. |
| `Orbital` | Orbital model for an astrometric binary, from `nss_two_body_orbit` table. |
| `OrbitalAlternative` | Alternative orbital model mainly for low S/N systems, from `nss_two_body_orbit` table. |
| `OrbitalAlternativeAcceleration` | Alternative orbital model mainly for low S/N systems, plus acceleration, from `nss_multiple_orbits` table. |
| `OrbitalAlternativeAccelerationExtRvConstrained` | Orbital model for an astrometric binary plus acceleration with constraints on the orbital parameters from an external orbital solution, from `rv_constrained_single_systems` table. |
| `OrbitalAlternativeExtRvConstrained` | Orbital model for an astrometric binary with constraints on the orbital parameters from an external orbital solution, from `rv_constrained_single_systems` table. |
| `OrbitalAlternativeJerk` | Alternative orbital model mainly for low S/N systems, plus jerk, from `nss_multiple_orbits` table. |
| `OrbitalAlternativeJerkExtRvConstrained` | Orbital model for an astrometric binary plus jerk with constraints on the orbital parameters from an external orbital solution, from `rv_constrained_single_systems` table. |
| `OrbitalAlternativeMultiple` | Alternative orbital model mainly for low S/N systems, two companions with astrometric orbits, from `nss_multiple_orbits` table. |
| `OrbitalAlternativeMultipleExtRvConstrained` | Orbital model for two astrometric companions with constraints on the orbital parameters from an external orbital solution, from `rv_constrained_multiple_systems` table. |
| `OrbitalPoorlyConstrained` | Orbital model for an astrometric binary but with low significance ($< 5$), from `nss_two_body_orbit` table. |
| `ResolvedPairAcceleration` | A resolved pair with common parallax but different proper motions and an acceleration term, from `nss_resolved_pair` table. |
| `ResolvedPairLinear` | A resolved pair with common parallax but different proper motions, from `nss_resolved_pair` table. |
| `SB1` | Single Lined Spectroscopic binary model, from `nss_two_body_orbit` table. |
| `SB1ScanAngle` | Single Lined Spectroscopic binary model plus harmonics of a scan angle model, from `nss_two_body_orbit` table. |
| `SB2` | Double Lined Spectroscopic binary model, from `nss_two_body_orbit` table. |
| `StochasticSB1ScanAngle` | Stochastic Single Lined Spectroscopic binary model, from `nss_two_body_orbit` table. |
| `TrendSB1` | Single Lined trend, from `nss_non_linear_spectro` table. |

[7] `nss_*_supp` tables are the same as the corresponding main one, but for supplementary sources that were processed separately.

# Appendix D: Orbital plots

This Appendix contains a selected sample of astrometric orbital plots of sources discussed in Sect. 3, 4, and 7. The figures corresponding to TBO (including examples of `AstroSpectroSB1`) and MAO solutions (Fig. D.1 to D.11) have been drawn using the notebook for plotting astrometric orbits from the public NSStool DR4 `python` package: [13]. The examples of orbits from the Rv-Combined analysis are drawn using an in-house python tool.

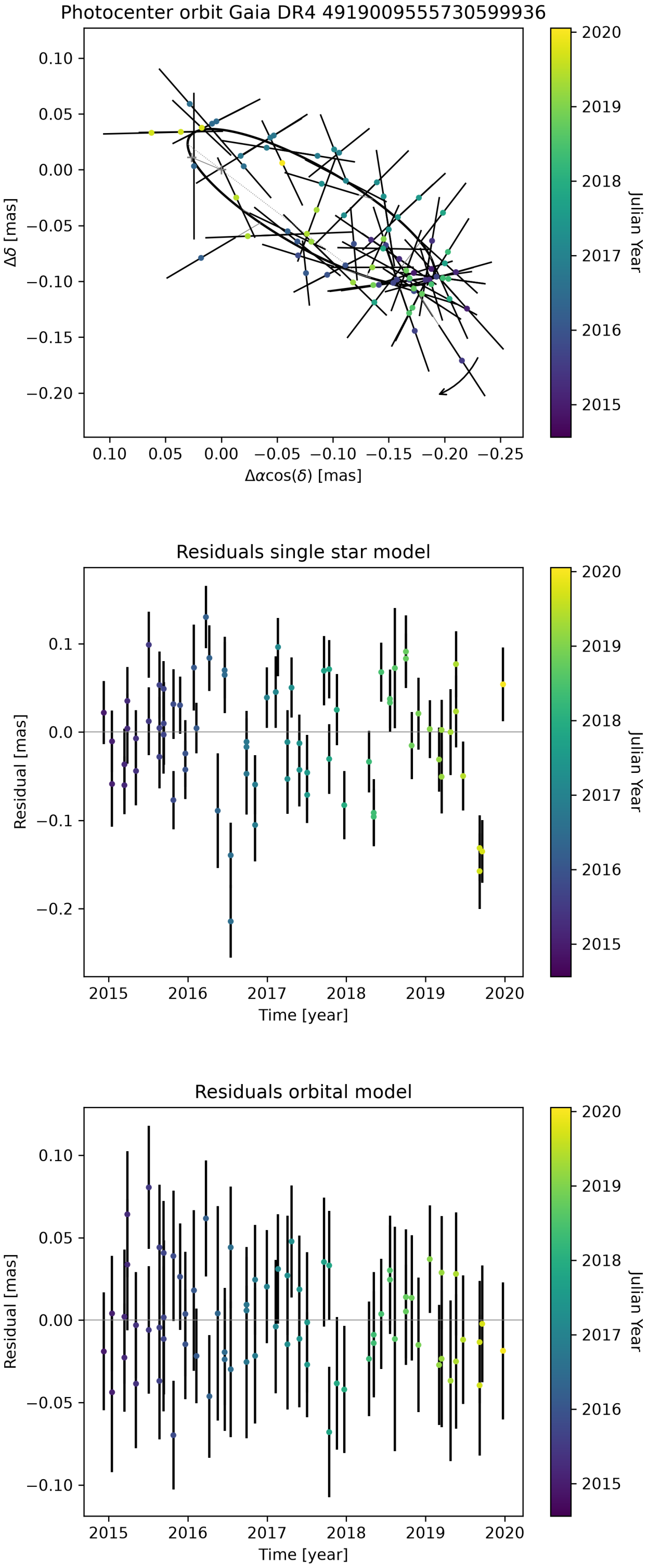

**Fig. D.1.** Top panel: Astrometric orbit of the TBO solution of HD 2039 (*Gaia* DR4 4919009555730599936). The black solid line shows the fitted photocentric orbital model, while coloured points indicate observational epoch astrometry, colour-coded by epoch time. Gray line segments connect observed positions ($\Delta\alpha \cos\delta, \Delta\delta$) to their corresponding modelled positions, and black bars represent astrometric measurement errors. Middle panel: astrometric residuals of single-star solution. Bottom panel: astrometric residuals of the TBO solution.

[13] https://www.cosmos.esa.int/web/gaia/dr4-nss-tools

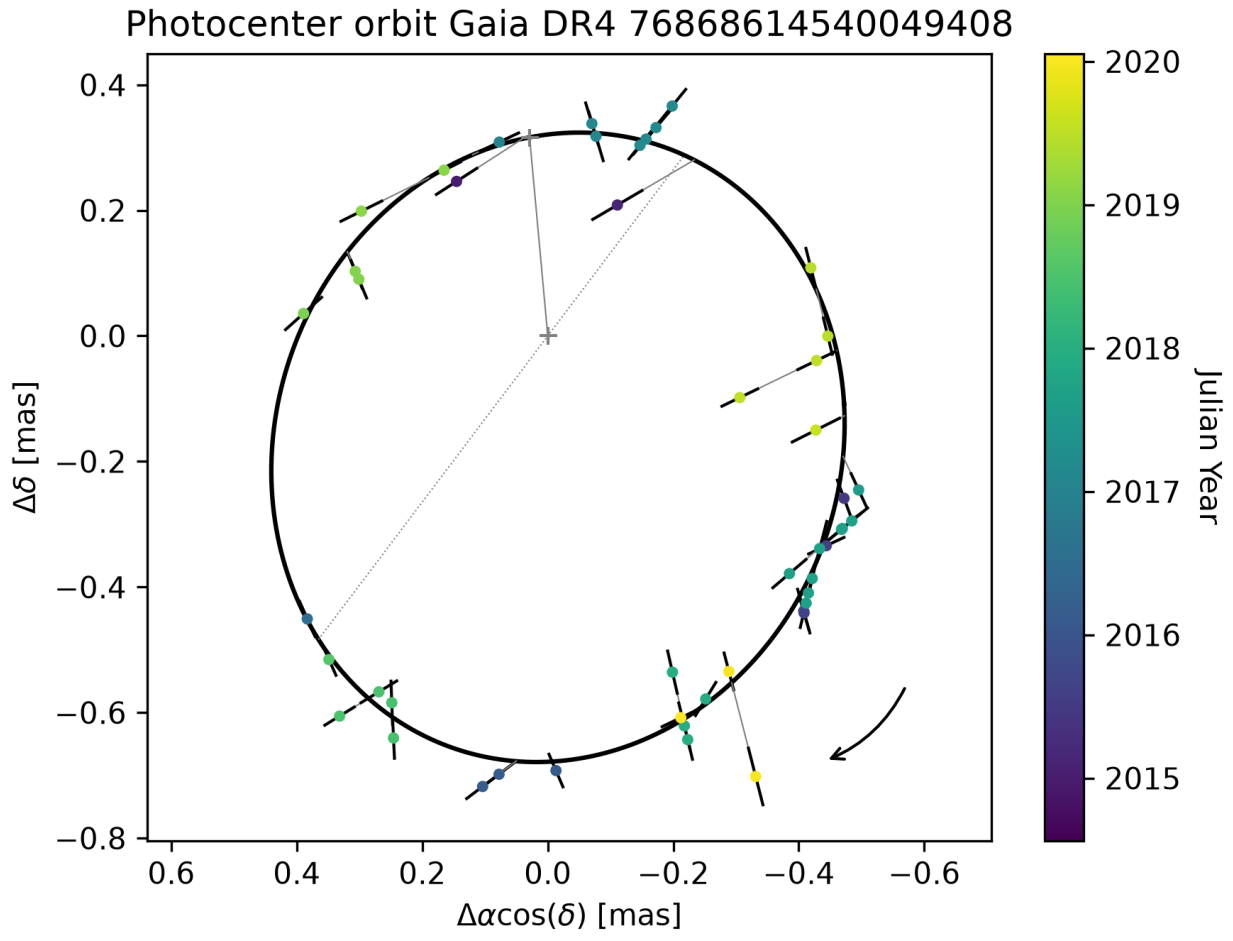

**Fig. D.2.** Astrometric orbit of the TBO solution of GJ 9066 (Gaia DR4 76868614540049408), as in the top panel of Fig. D.1.

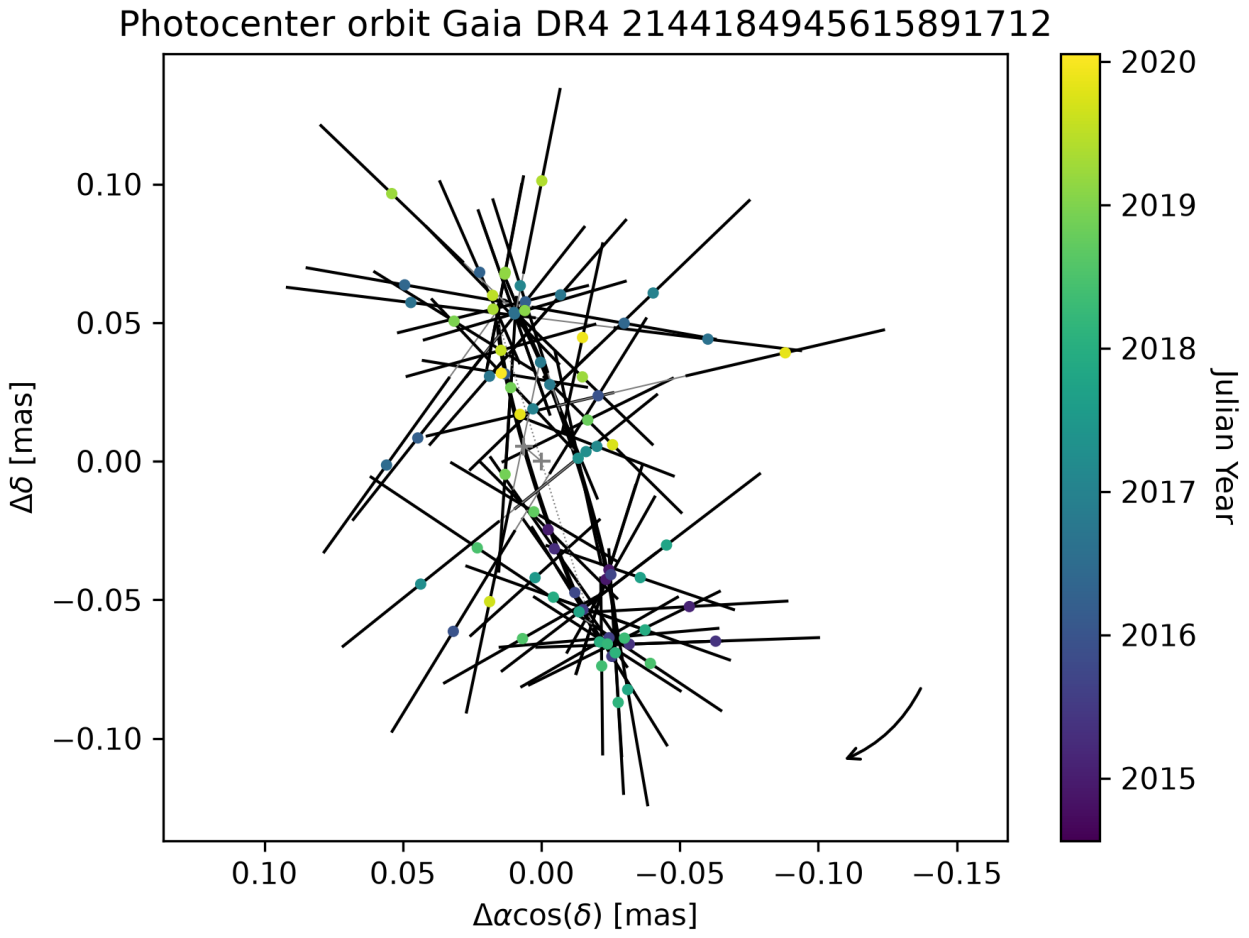

**Fig. D.3.** Astrometric orbit of the TBO solution of TOI-2295 (*Gaia* DR4 2144184945615891712), as in the top panel of Fig. D.1.

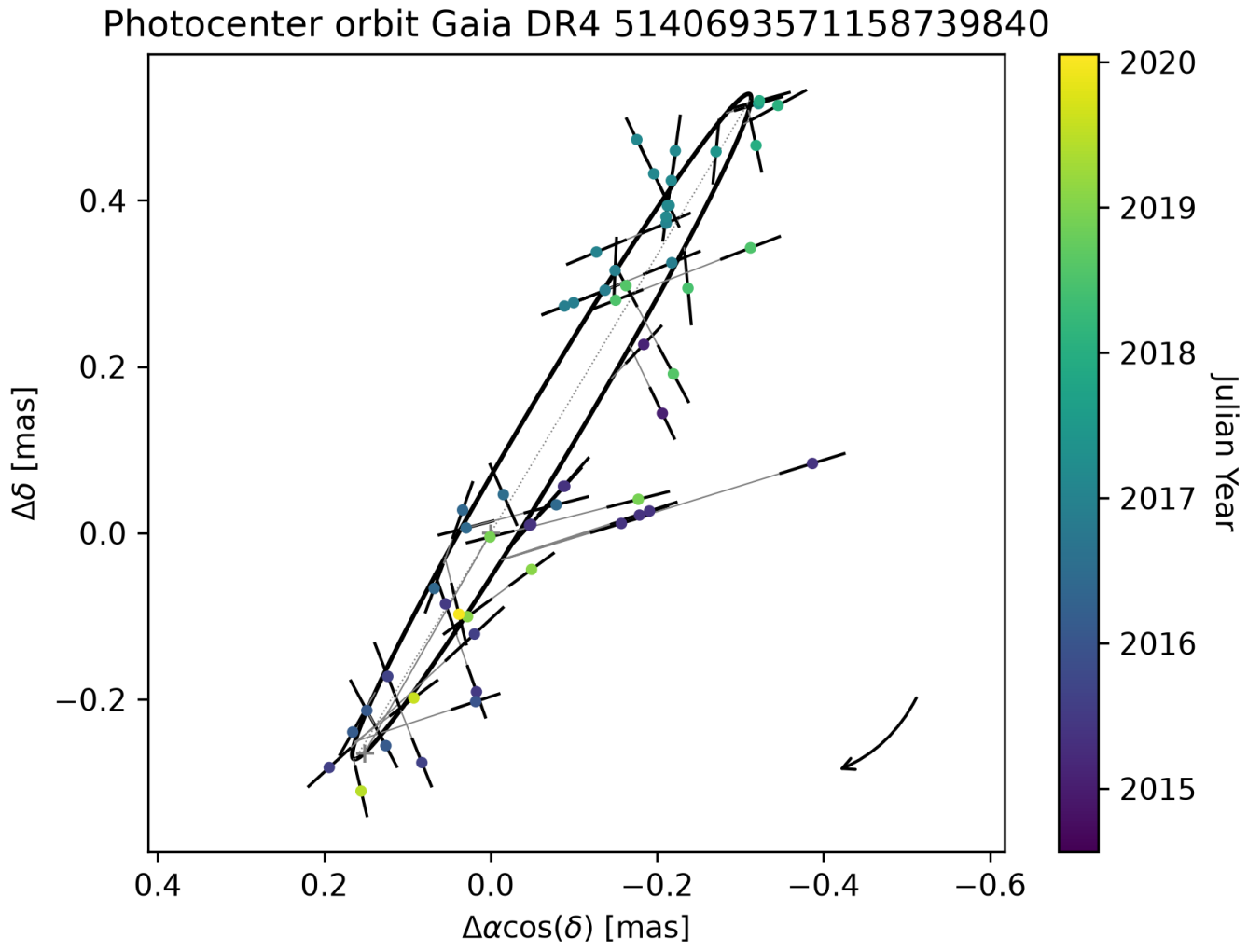

**Fig. D.4.** Astrometric orbit of the MAO solution of GJ 65 A (*Gaia* DR4 5140693571158739840), as in the top panel of Fig. D.1.

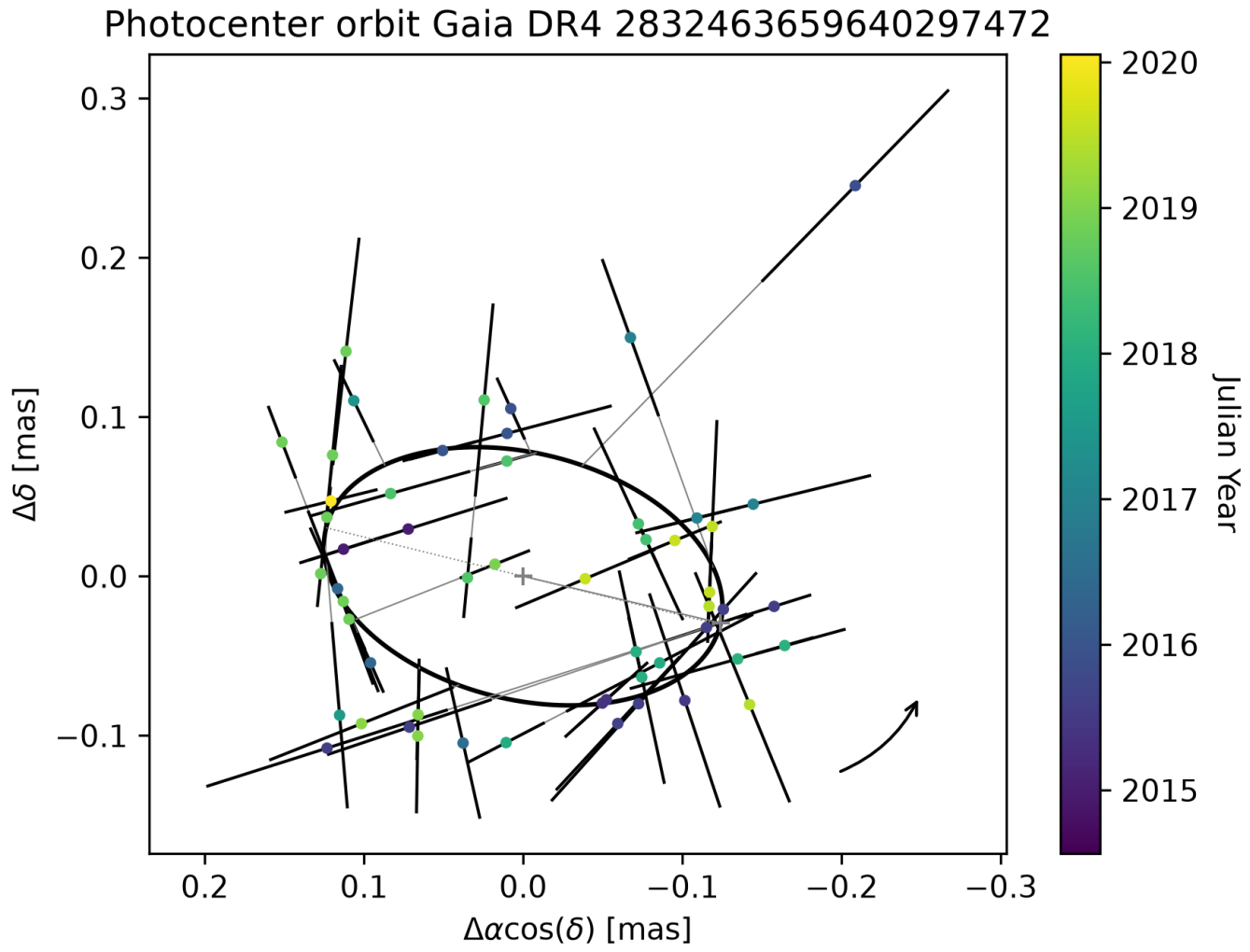

**Fig. D.5.** Astrometric orbit of the MAO solution of HR 8799 (*Gaia* DR4 2832463659640297472), as in the top panel of Fig. D.1.

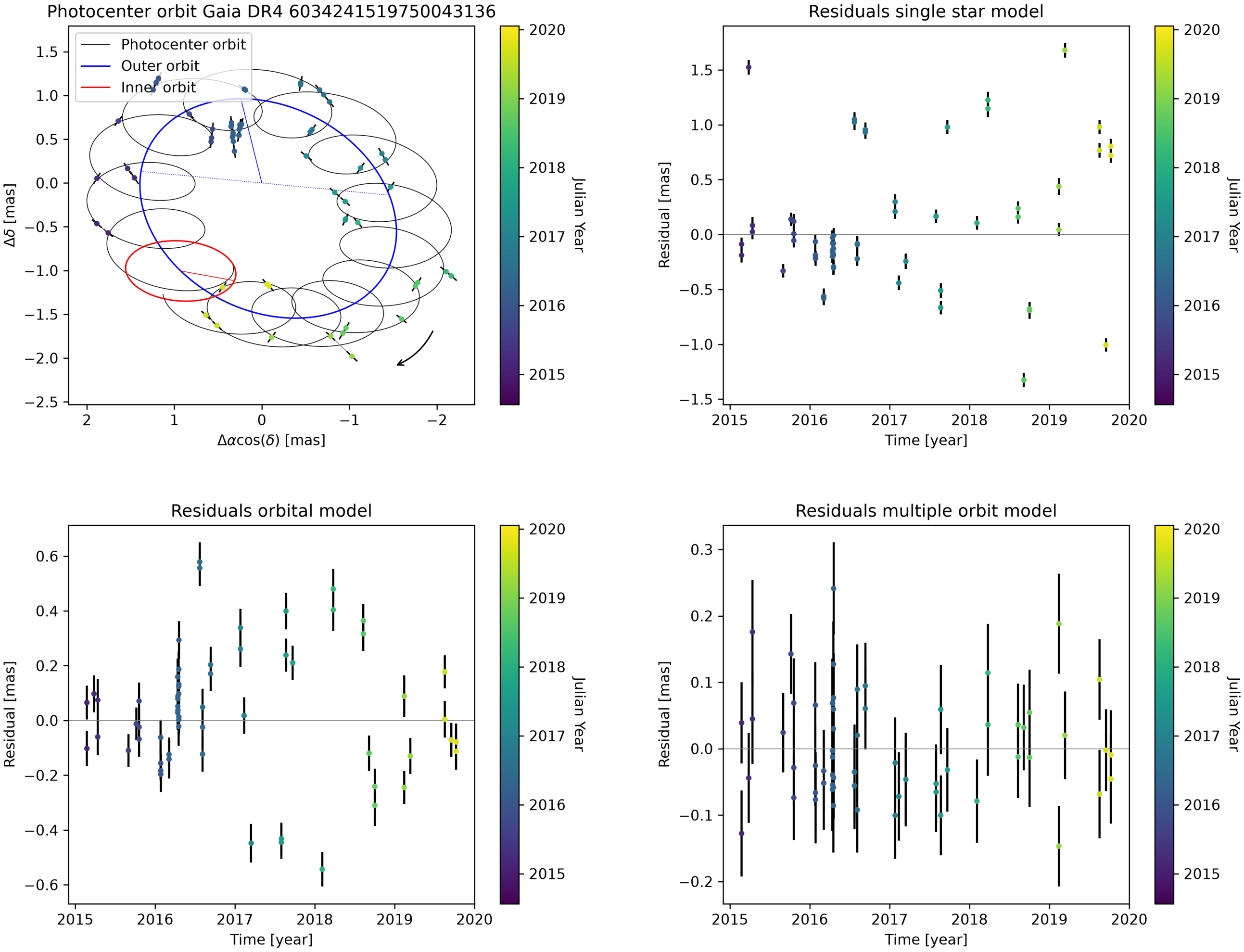

**Fig. D.6.** Top left: astrometric orbit of the MAO solution of *Gaia* DR4 6034241519750043136. The black solid line shows the fitted photocentric orbital model, while coloured points indicate observational epoch astrometry, colour-coded by epoch time. The blue and red solid lines show the individual orbits of the outer and inner companions respectively. Gray line segments connect observed positions ($\Delta\alpha \cos\delta, \Delta\delta$) to their corresponding modelled positions, and black bars represent astrometric measurement errors. Top right: astrometric residuals of the single-star solution. Bottom left: astrometric residuals of the TBO solution. Bottom right: astrometric residuals of the MAO solution.

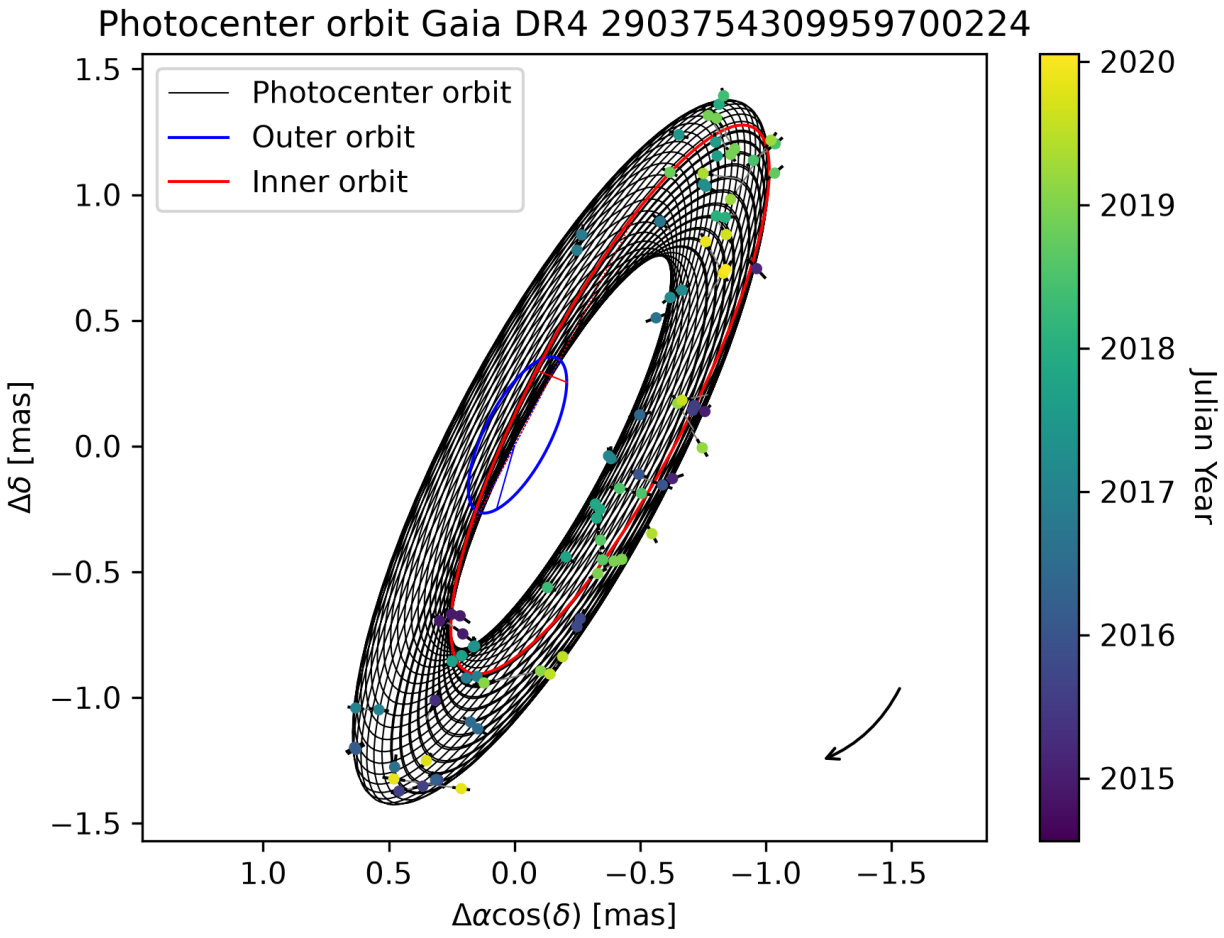

**Fig. D.7.** Astrometric orbit of the MAO solution of PM J05434-3041 (*Gaia* DR4 2903754309959700224), as in the top left panel of Fig. D.6.

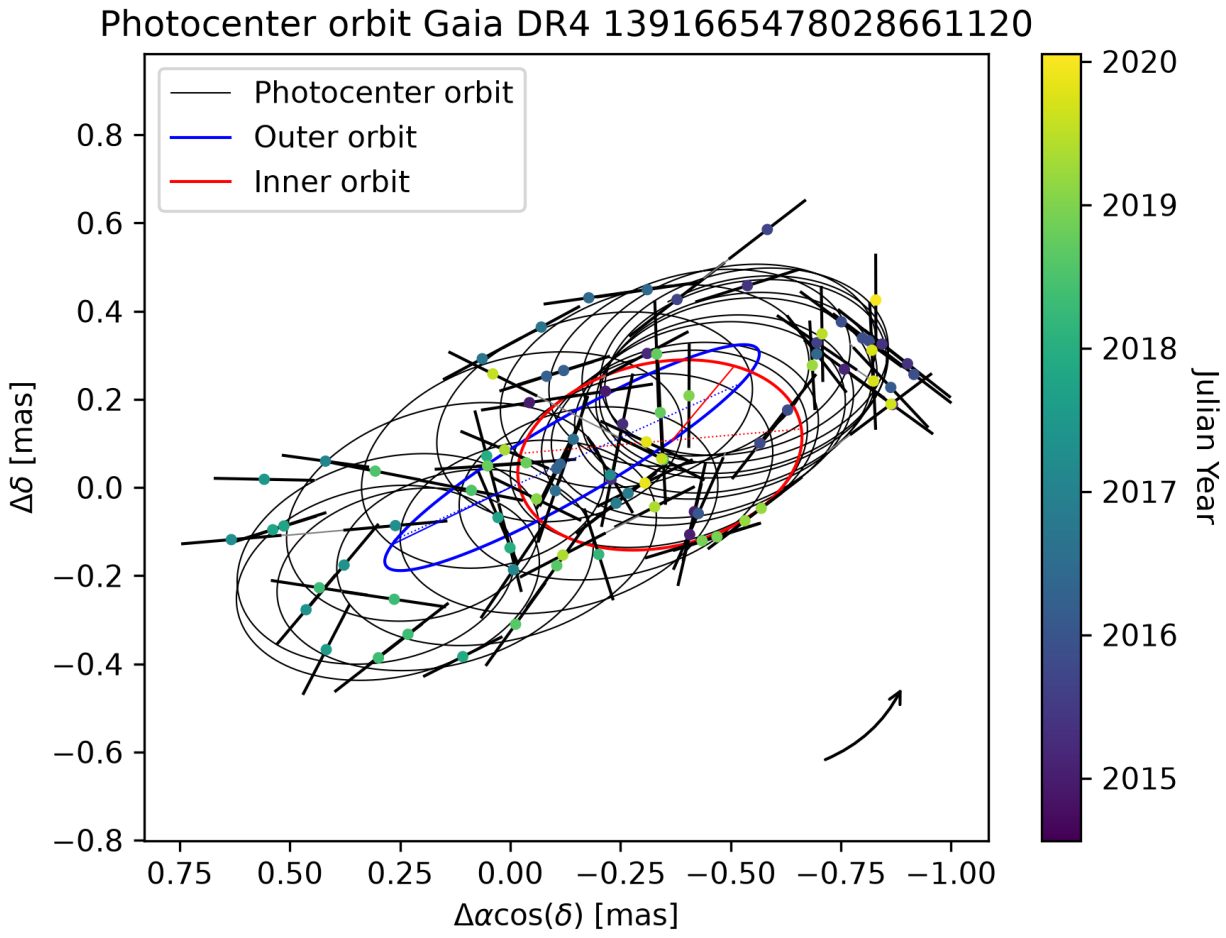

**Fig. D.8.** Astrometric orbit of the MAO solution of *Gaia* DR4 1391665478028661120, as in the top left panel of Fig. D.6.

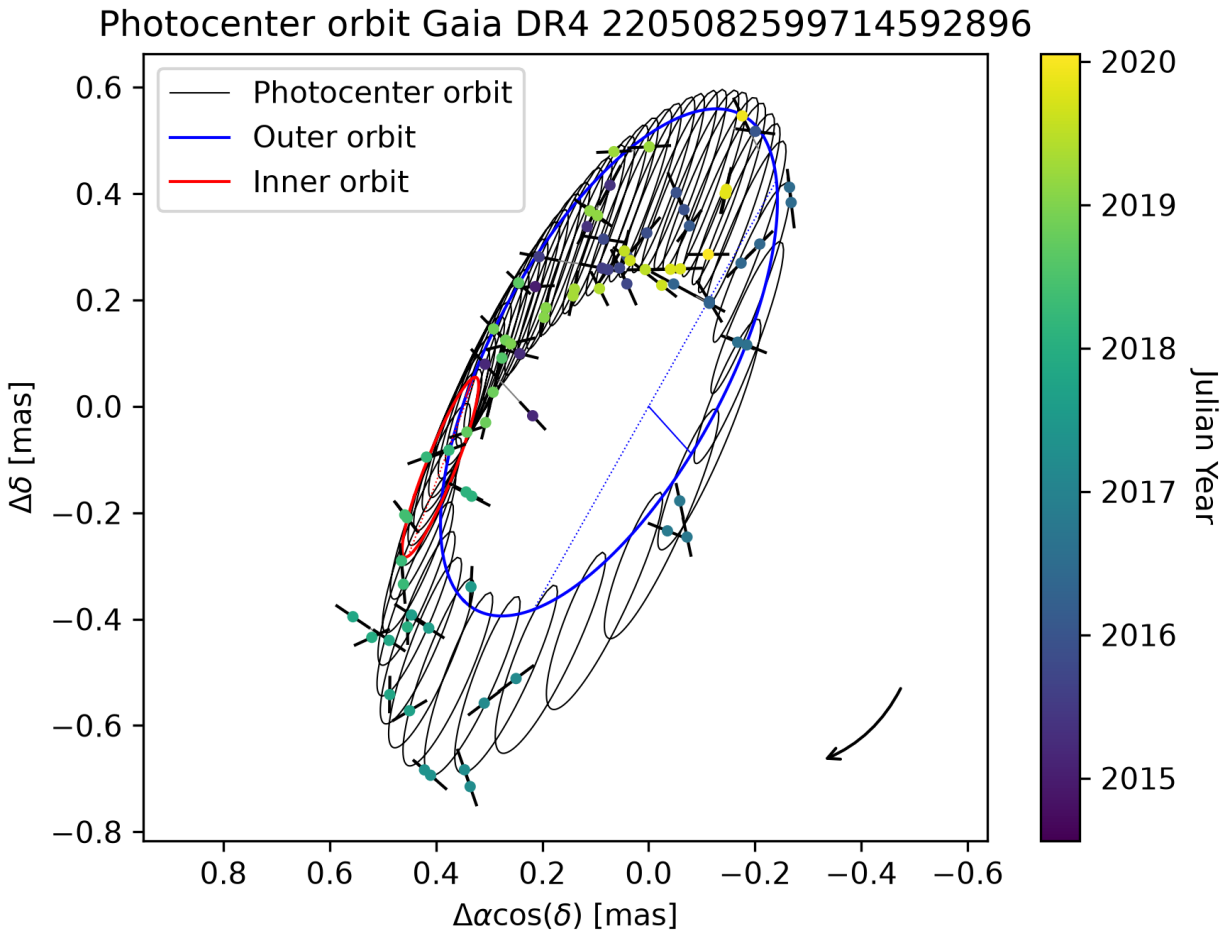

**Fig. D.9.** Astrometric orbit of the MAO solution of TYC 4268-772-1 (*Gaia* DR4 2205082599714592896), as in the top left panel of Fig. D.6.

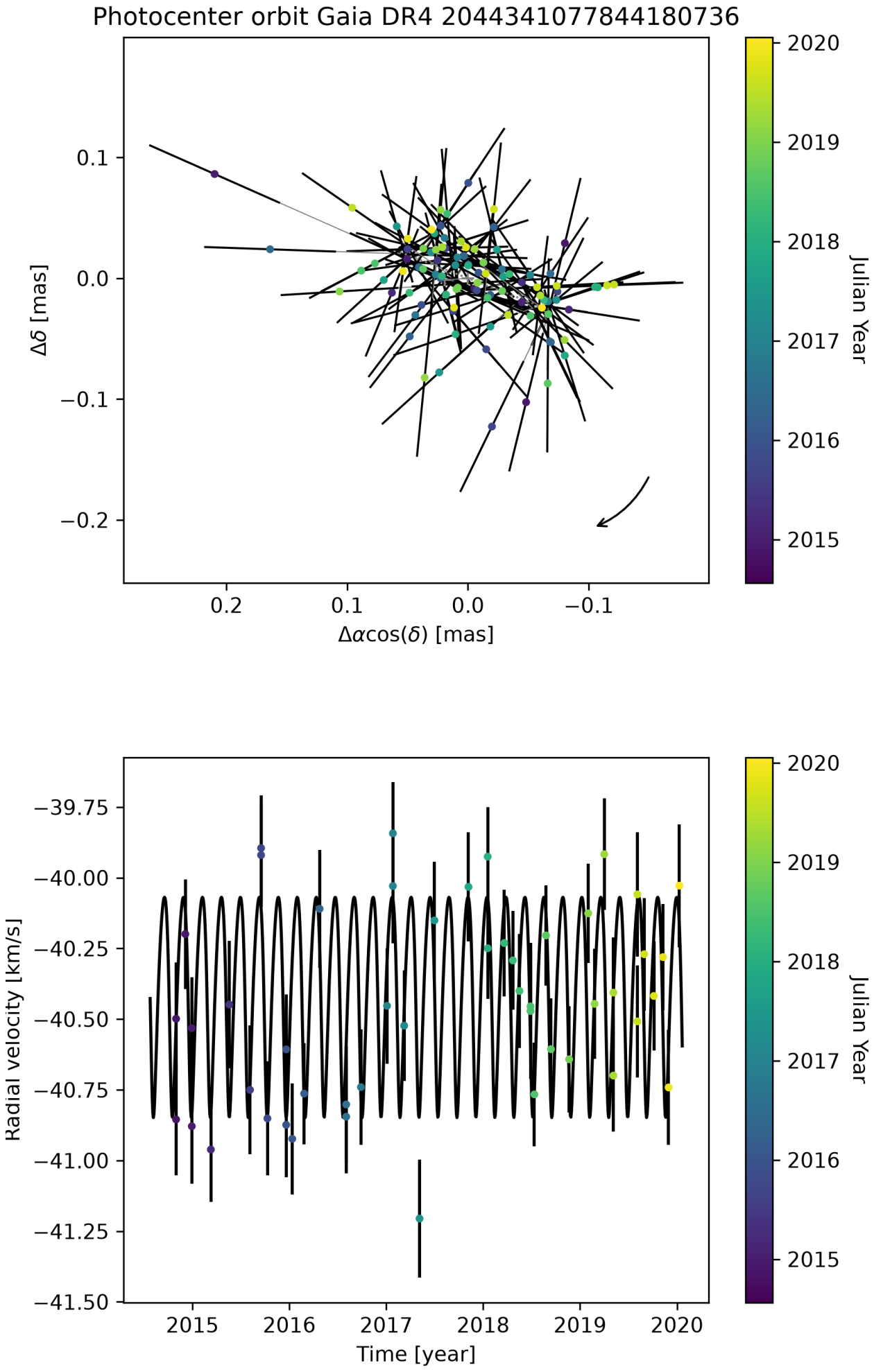

**Fig. D.10.** Astrometric (top) and RVs (bottom) orbital motion of HD 178911 B (*Gaia* DR4 2044341077844180736) as fitted in the `AstroSpectroSB1` model. The black solid line shows the fitted orbital model, while coloured points indicate observational epoch astrometry, colour-coded by epoch time, and black bars represent measurement errors.

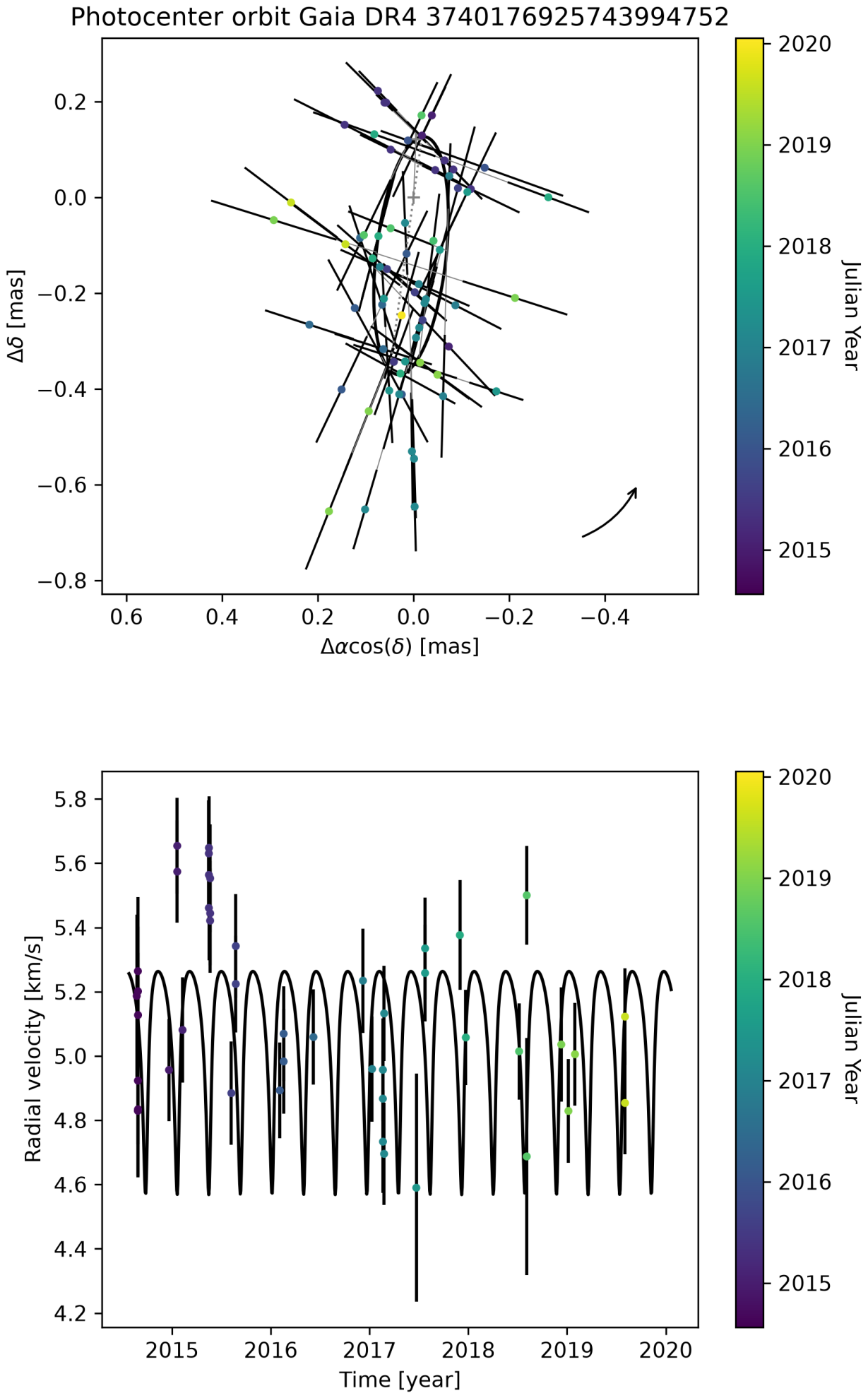

**Fig. D.11.** Astrometric (top) and RVs (bottom) orbital motion of 70 Vir (*Gaia* DR4 3740176925743994752) as fitted in the `AstroSpectroSB1` model, as in Fig. D.10.

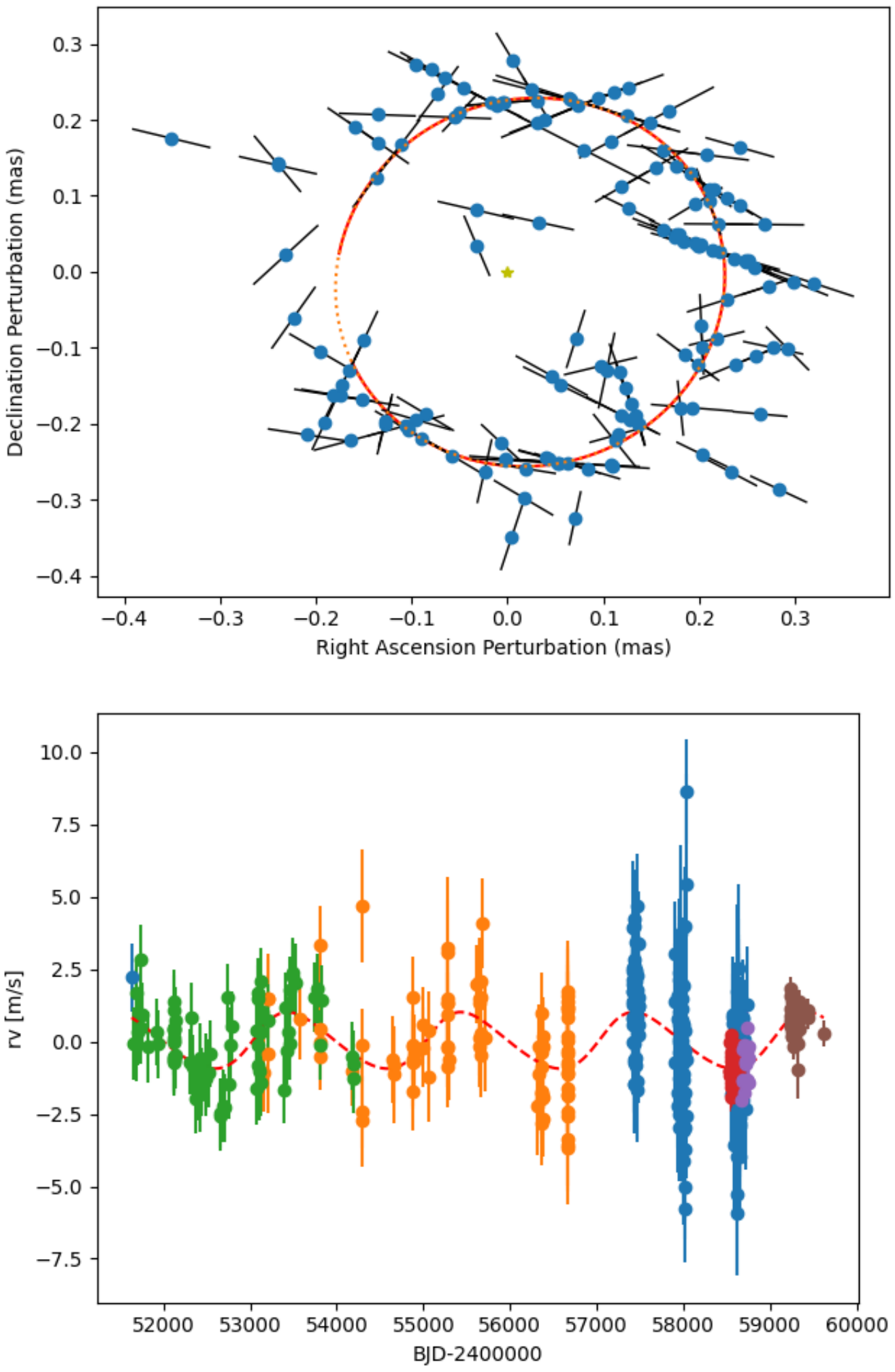

**Fig. D.12.** Astrometric (top) and RVs (bottom) orbital motion of Proxima Cen (*Gaia* DR4 5853498713190525696) as fitted in the single-Keplerian RvCombined model. *Top:* the red solid line shows the fitted photocentric orbital model during *Gaia* DR4 observations, while the red dotted line shows the remaining part of the orbit. The blue points indicate observational epoch astrometry, and black bars represent astrometric measurement errors. *Bottom:* the red dashed line represent the RV Keplerian model, while the coloured points show the literature RV measurements (after offset correction), with different colours indicating different instruments.

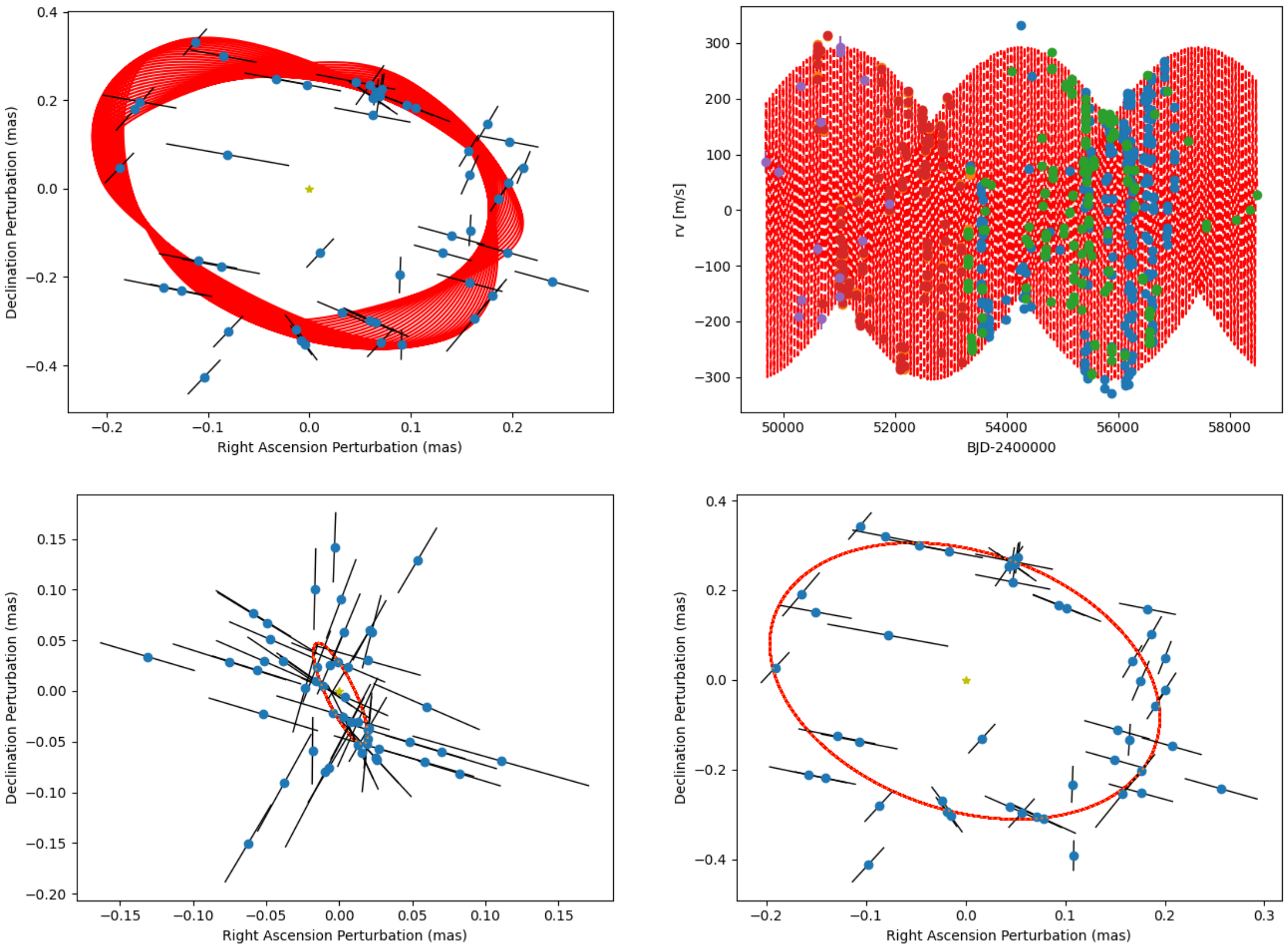

**Fig. D.13.** Astrometric and RVs orbital motion of GJ 876 *Gaia* DR4 2603090003484152064) as fitted in the two-Keplerian RvCombined model. The top panels show the astrometric and RV combined motion as in Fig. D.12, while the bottom panels show the individual astrometric orbits of the two companions.

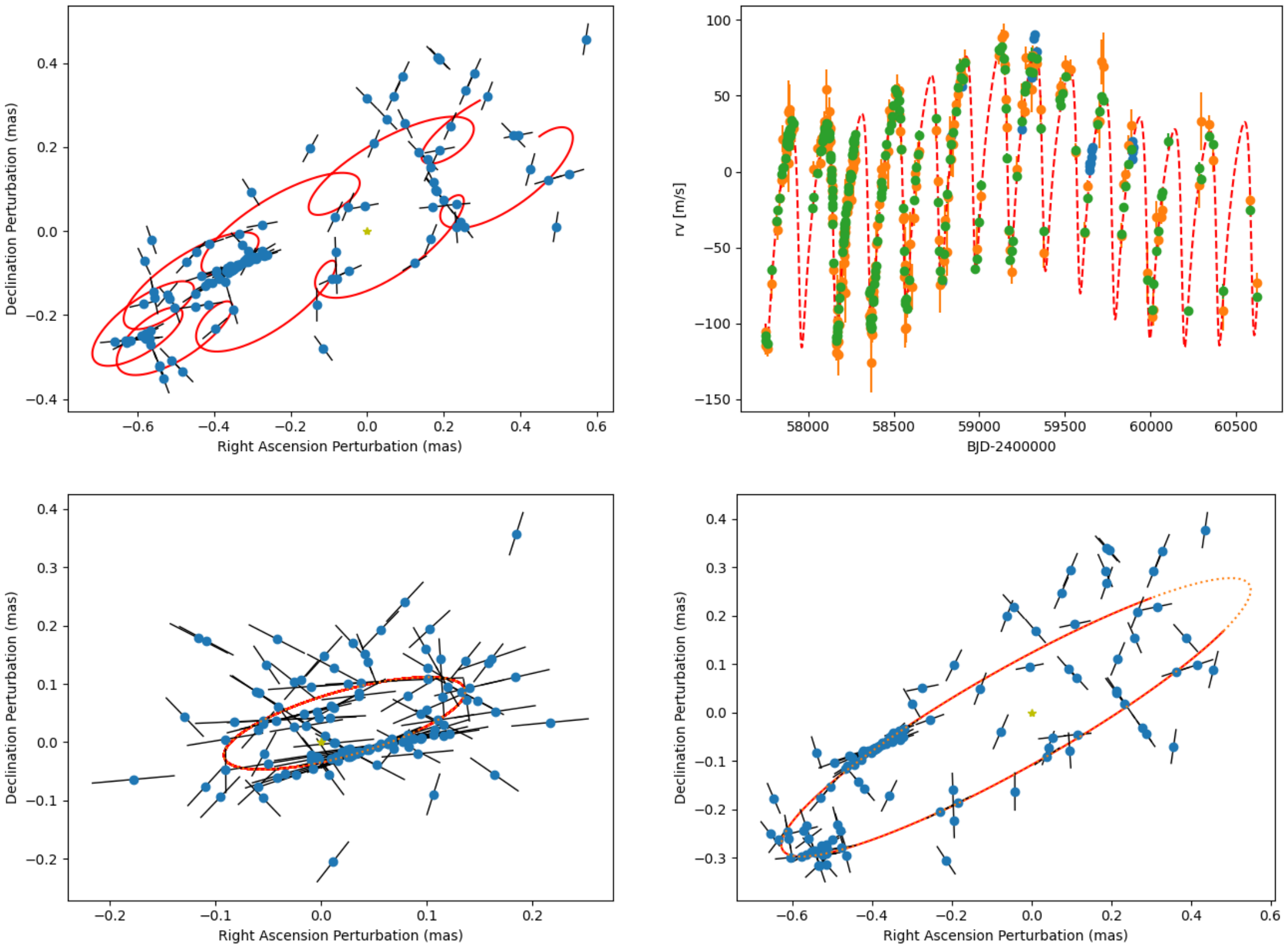

**Fig. D.14.** Astrometric and RVs orbital motion of GJ 3512 (*Gaia* DR4 1040827088726734976) as fitted in the two-Keplerian RvCombined model, as in Fig. D.13.

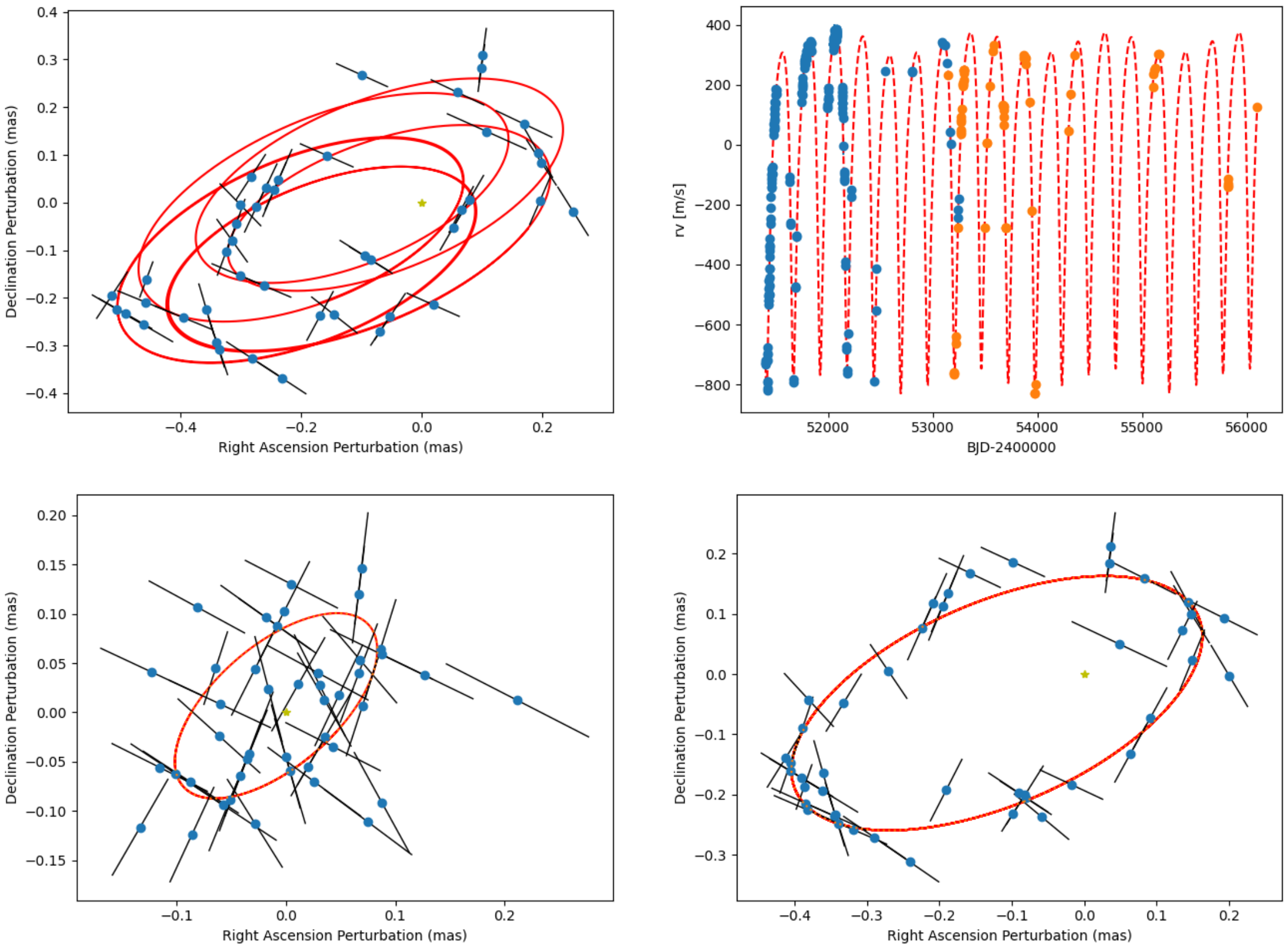

**Fig. D.15.** Astrometric and RVs orbital motion of HD 202206 (*Gaia* DR4 6832155218215202944) as fitted in the two-Keplerian RvCombined model, as in Fig. D.13.

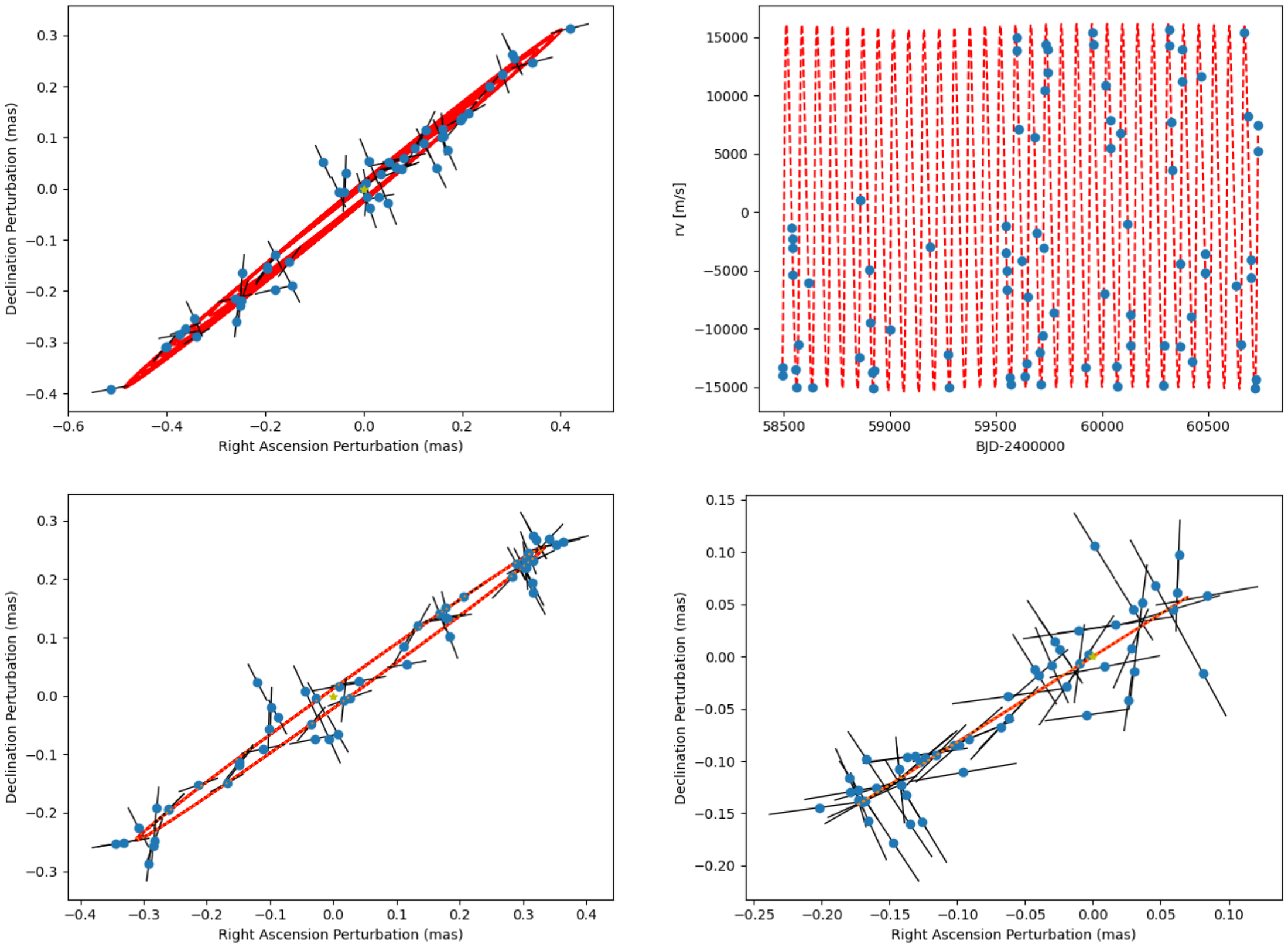

**Fig. D.16.** Astrometric and RVs orbital motion of BEBOP-4 (*Gaia* DR4 3961485079994112896) as fitted in the two-Keplerian RvCombined model, as in Fig. D.13.